\documentclass{article}

\usepackage[english]{babel}

\usepackage[letterpaper,top=2cm,bottom=2cm,left=3cm,right=3cm,marginparwidth=1.75cm]{geometry}

\usepackage{cite}
\usepackage{authblk}
\usepackage[normalem]{ulem}
\usepackage{amsmath}
\usepackage{amssymb}
\usepackage{mathrsfs}
\usepackage{graphicx}
\usepackage[colorlinks=true, allcolors=blue]{hyperref}
\usepackage{tikz-feynman}
\usetikzlibrary{intersections}
\usetikzlibrary{calc}
\definecolor{bulkblue}{RGB}{32,80,143}
\definecolor{bulkred}{RGB}{154,45,57}
\numberwithin{equation}{section}

\newcommand{\dd}{\mathrm{d}}
\newcommand{\DD}{\mathcal{D}}
\newcommand{\AdS}{\text{AdS}}
\newcommand{\CFT}{\text{CFT}}

\newcommand{\hs}{\hspace{0.5cm}}
\newcommand{\pr}{^{\,\prime}}
\newcommand{\no}[1]{\, :\! #1\! :}

\newcommand{\Ocal}{\mathcal O}

\newcommand{\lR}{\lambda_{\mathcal R}}
\newcommand{\Dtwo}{\Delta_{\mathcal O^2}}

\newcommand{\Cno}{C_{\Ocal\Ocal\Ocal_{n,\ell}}}
\newcommand{\Clo}{C_{\Ocal\Ocal\Ocal_{0,\ell}}}
\newcommand{\Coo}{C_{\Ocal\Ocal\Ocal^2}}

\title{AdS/CFT and Holographic Renormalization at Loop Order}

\author[a,b]{Ernesto Bianchi}
\author[c]{Iv\'an Mu\~noz}
\author[d]{Kostas Skenderis}

\affil[a]{Dipartimento di Fisica ``Ettore Pancini'', Universit\`a degli Studi di Napoli Federico II,
Monte S. Angelo, Via Cintia, 80126 Napoli, Italy}
\affil[b]{INFN, Sezione di Napoli, Monte S. Angelo, Via Cintia, 80126 Napoli, Italy}
\affil[b]{Facultad de F\'isica, Pontificia Universidad Cat\'olica de Chile, Santiago, Chile}
\affil[c]{STAG Research Centre \& Mathematical Sciences, University of Southampton,\\
Highfield, Southampton SO17 1BJ, United Kingdom}

\date{}

\usepackage{environ}
\usepackage{tikz}
\tikzset{Witten diagram/.style={execute at begin picture={%
\draw[blue,fill=white!20] circle[radius=\pgfkeysvalueof{/tikz/Witten/radius}];
}},vertex/.style={circle,fill,inner sep=1.5pt,node
contents={}},
Witten/.cd,radius/.initial=2cm}
\NewEnviron{wittendiagram}[1][]{\vcenter{\hbox{\begin{tikzpicture}[Witten diagram,#1]%
\BODY
\end{tikzpicture}}}}

\tikzset{sWitten diagram/.style={execute at begin picture={%
\draw[blue,fill=white!20] circle[radius=\pgfkeysvalueof{/tikz/sWitten/radius}];
}},vertex/.style={circle,fill,inner sep=1.0pt,node
contents={}},
sWitten/.cd,radius/.initial=1cm}
\NewEnviron{swittendiagram}[1][]{\vcenter{\hbox{\begin{tikzpicture}[sWitten diagram,#1]%
\BODY
\end{tikzpicture}}}}

\begin{document}
\maketitle
\begin{center}
\small
E-mail:
\href{mailto:ernesto.bianchipalacios@unina.it}{\texttt{ernesto.bianchipalacios@unina.it}},
\href{mailto:iimunoz1@uc.cl}{\texttt{iimunoz1@uc.cl}},
\href{mailto:K.Skenderis@soton.ac.uk}{\texttt{K.Skenderis@soton.ac.uk}}
\end{center}
\begin{abstract}

We develop a systematic framework for holographic renormalization at
loop order, treating both ultraviolet divergences at coincident bulk
points and infrared divergences associated with the infinite volume
of AdS. The loop-level AdS/CFT dictionary is formulated in terms of
the renormalized on-shell bulk 1PI effective action as a functional
of the boundary conditions. We discuss an AdS-invariant geodesic
point-splitting regulator, the renormalization of the bulk parameters
and boundary sources, and the boundary counterterms. We develop a
position-space method for computing bulk integrals that makes full
use of AdS isometries, obtaining explicit expressions for a number
of loop integrals.

We apply this framework to scalar $\Phi^4$ theory with Dirichlet
boundary conditions in AdS$_{d+1}$, computing the renormalized
two-point function to two-loop order and the connected four-point
function to one-loop order for $d<7$ and $\Delta>d/2$. The scheme-dependence (finite
counterterms) is fixed
by prescribing the physical conformal dimensions of the dual operator
and its lowest scalar double-trace operator. In two explicit examples,
in AdS$_4$ and AdS$_5$, we extract anomalous dimensions and OPE
coefficients of leading-twist double-trace operators, obtaining
results expressed in terms of physical CFT data.

\end{abstract}

\newpage
\tableofcontents
\newpage
\section{Introduction and summary of results}

The AdS/CFT conjecture \cite{JM1,Gubser:1998bc,Witten} has been
around for almost 30 years. The majority of the work has been done
at tree level in the bulk, which corresponds to leading-order
results in the 't Hooft large $N$ limit in the dual CFT. Setting
up a precise holographic dictionary that applies at loop level
requires dealing with the UV infinities that are present in loop
computations, in addition to the IR infinities due to the infinite
volume of spacetime. The purpose of this paper is to present a
systematic framework for the regularization and renormalization
of both UV and IR divergences in AdS, and to develop new methods
for computing the Feynman integrals that enter the renormalized
correlators. An outline of the framework was presented in
\cite{Banados:2022nhj}. Here we develop it in detail and work out
explicit examples, while in follow-up work \cite{integrals} we
will further develop the methods for computing bulk integrals.

The computation of bulk quantum corrections is important on
general grounds. One of the promises of the AdS/CFT duality is
that it would provide a new route to quantum gravity, where the
bulk is defined by the dual CFT. To realize this possibility,
we need a precise holographic dictionary beyond tree level.
There has been substantial progress in this direction over the
last 15 years. Several complementary approaches have been
developed, including Mellin-space techniques and unitarity methods
\cite{Penedones:2010ue,Fitzpatrick:2011hu,Fitzpatrick:2011dm,
Yuan:2017vgp,Yuan:2018qva,Meltzer:2019nbs,Herderschee:2025znl},
direct computations of loop integrals in position and momentum
space
\cite{Bertan:2018khc,Bertan:2018afl,Albayrak:2020bso,
Heckelbacher:2022fbx,Chowdhury:2023khl,Chowdhury:2024snc,
Xiao:2026prw},
and methods based on spectral representations
\cite{Giombi:2017hpr,Liu:2018jhs,Carmi:2018qzm,Carmi:2019ocp,
Costantino:2020vdu,Carmi:2021dsn,Fichet:2021pbn,Carmi:2024tzj,
Cacciatori:2024zbe,Carmi:2026spv,Bassett:2026igj}.
In parallel, the successes of the conformal bootstrap have made
possible the reconstruction of bulk loop amplitudes from CFT data
and the computation of non-planar corrections to these data
\cite{Aharony:2016dwx,Alday:2017xua,Aprile:2017bgs,
Aprile:2017xsp,Ghosh:2018bgd,Ponomarev:2019ofr,Huang:2021xws,
Drummond:2022dxw,Bissi:2025tci}.
Renormalization group methods have also been developed for
constructing CFT correlators from bulk quantum field theories
\cite{Frob:2022onc}.

Our approach complements these developments by focusing on the
interplay between bulk UV renormalization and holographic
renormalization, and by formulating the renormalized AdS/CFT
dictionary in terms of the on-shell bulk quantum effective
action. An important ingredient is a methodology for computing
bulk integrals that makes full use of the AdS isometries.
Moreover, we show how the finite ambiguities arising in bulk
renormalization may be fixed directly in terms of physical
CFT data.

Another motivation is to seek structural support for the AdS/CFT conjecture. Although there have been an enormous number of successful checks of the AdS/CFT correspondence, the majority of them have been done in very symmetric theories (for example, ${\cal N}=4$ SYM in $d=4$) and one may wonder whether the successes are due to the high degree of (super)symmetry. We will provide two general structural checks for the duality, which are independent of any additional symmetries that any specific example may have. 
First, following \cite{Banados:2024kza}, we will show that AdS
amplitudes in $(d+1)$ dimensions satisfy the $d$-dimensional
conformal Ward identities at separated points, to arbitrary
order in perturbation theory. Second, we will examine the
structure of the divergences of bulk amplitudes and demonstrate
in our explicit computations that, after bulk renormalization
and renormalization of the boundary sources, the remaining
divergences have the locality properties expected of correlators
of a $d$-dimensional local CFT.

\begin{figure}[h]
    \centering
    \scalebox{0.7}{
\begin{tikzpicture}[
  boundary/.style={draw=blue,line width=0.7pt},
  bb/.style={draw=bulkblue,line width=1.05pt},
  bulk/.style={draw=bulkred,line width=1.05pt},
  every node/.style={font=\normalsize},
  vertex/.style={circle,fill=black,inner sep=1.65pt},
  bpoint/.style={circle,fill=black,inner sep=1.45pt}
]
  \def\R{3.3}
  \draw[boundary] (0,0) circle[radius=\R];
  \def\rbulk{2.05}
  \node[above=3pt] at (0,\R) {$\partial\mathrm{AdS}_{d+1}$};
  \node at (0,2.50) {$\mathrm{AdS}_{d+1}$};

  \coordinate (y1) at (140:\R);
  \coordinate (y2) at (180:\R);
  \coordinate (y3) at (220:\R);
  \coordinate (yn2) at (320:\R);
  \coordinate (yn1) at (0:\R);
  \coordinate (yn) at (40:\R);
  \node[below left=1pt] at (y3) {$\vec y_3$};
  \node[above left=1pt] at (y1) {$\vec y_1$};
  \node[left=3pt] at (y2) {$\vec y_2$};
  \node[below right=1pt] at (yn2) {$\vec y_{n-2}$};
  \node[right=3pt] at (yn1) {$\vec y_{n-1}$};
  \node[above right=1pt] at (yn) {$\vec y_n$};
  \node[below=4pt] at (270:\R) {$\cdots$};

  \coordinate (x1) at (140:\rbulk);
  \coordinate (x2) at (200:\rbulk);
  \coordinate (x3) at (320:\rbulk);
  \coordinate (x4) at (20:\rbulk);
  \coordinate (x5) at (-0.70,-0.28);
  \coordinate (x6) at (0,1.13);
  \coordinate (x7) at (0.70,-0.28);

  \draw[bb] (y1)--(x1) (y2)--(x2) (y3)--(x2)
            (yn2)--(x3) (yn1)--(x4) (yn)--(x4);

  \draw[bulk] (x1)--(x2);
  \draw[bulk] (x2)--(x5) (x5)--(x7) (x7)--(x3);
  \draw[bulk] (x5) to[bend left=21] (x6);
  \draw[bulk] (x5) to[bend right=21] (x6);
  \draw[bulk] (x6) to[bend left=21] (x7);
  \draw[bulk] (x6) to[bend right=21] (x7);
  \draw[bulk] (x3) to[bend left=18] (x4);
  \draw[bulk] (x3) to[bend right=18] (x4);
  \draw[bulk] (x1) .. controls (-1.13,1.72) and (-0.72,1.85) ..
     (-0.64,1.38) .. controls (-0.50,1.02) and (-1.14,1.00) .. (x1);

  \foreach \p in {y1,y2,y3,yn2,yn1,yn}
    \node[bpoint] at (\p) {};
  \foreach \p in {x1,x2,x3,x4,x5,x6,x7}
    \node[vertex] at (\p) {};
  \node[below right=6pt] at (x1) {$x_1$};
  \node[above right=3pt] at (x2) {$x_2$};
  \node[left=4pt] at (x3) {$x_3$};
  \node[above left=3pt] at (x4) {$x_4$};
  \node[below right=2pt] at (x5) {$x_5$};
  \node[above=3pt] at (x6) {$x_6$};
  \node[below left=2pt] at (x7) {$x_7$};

  \draw[bb] (-3.55,-4.06)--(-2.92,-4.06);
  \node[right=3pt,anchor=west] at (-2.92,-4.06)
     {$K_\Delta(x,\vec y)$};
  \draw[bulk] (0.10,-4.06)--(0.73,-4.06);
  \node[right=3pt,anchor=west] at (0.73,-4.06)
     {$G_\Delta(x,x')$};
\end{tikzpicture}
}
\caption{A Witten diagram with seven bulk quartic vertices. 
The full perturbative amplitude is obtained by summing over all possible diagrams constructed by joining the bulk-to-boundary propagators $K_\Delta(x,\vec y)$ with bulk vertices and connecting bulk vertices to one another and to themselves using bulk-to-bulk propagators $G_\Delta(x,x')$. All bulk vertex positions are integrated over.
The blue outer circle denotes the boundary of AdS.
\label{fig:Witten}}
\end{figure}
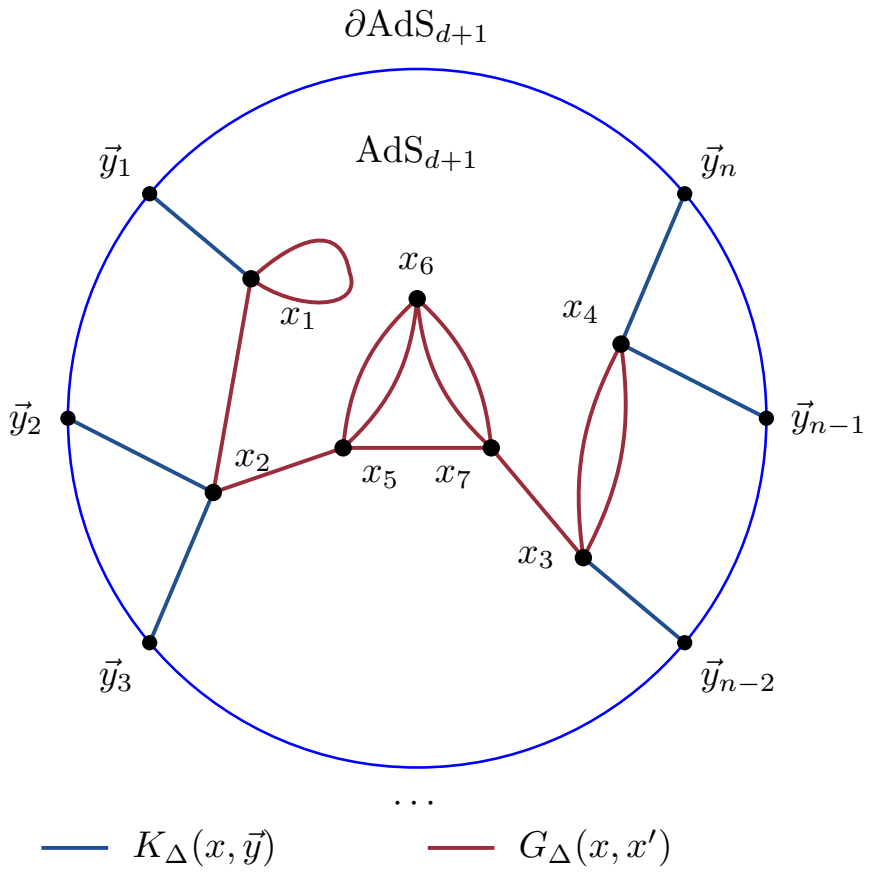

To explain the first point, recall that 
$n$-point AdS amplitudes are constructed in perturbation theory by Witten diagrams which are obtained by joining $n$ boundary points to bulk vertices using bulk-to-boundary propagators, $K_\Delta(x,\vec y)$, and then connecting these vertices to themselves and other bulk vertices using bulk-to-bulk propagators, $G_\Delta(x,x')$, integrating over all bulk vertices and summing over all admissible possibilities. Fig. \ref{fig:Witten} illustrates a diagram with seven quartic vertices.
AdS invariance implies that bulk-to-bulk propagators and the integration measure at each vertex are invariant under changes of variables that amount to isometries and that bulk-to-boundary propagators transform as CFT primary fields at the boundary point. Using these facts, one then finds that the $n$-point AdS${}_{d+1}$ amplitudes transform as CFT${}_d$ $n$-point functions, to arbitrary order in perturbation theory.  

In CFT, conformal invariance fixes 2- and 3-point functions up to constants, and higher-point functions up to functions of cross-ratios. 
One may recast AdS amplitudes in CFT form by a change of integration variables in all bulk vertices such that the dependence of the integrals on the boundary points is as minimal as possible. These changes of variables are AdS isometries, which implement the conformal map of three boundary points to prescribed values, which we take to be $(\infty, \vec{0}, \hat{n})$, where $\hat{n}$ is a unit (boundary) vector. In the resulting CFT form, the constants that appear in 2- and 3-point functions are given in terms of bulk integrals that do not depend on the boundary points, and the functions of cross-ratios for higher-point functions are given by bulk integrals that depend on the boundary points only through cross-ratios. 

There are different sequences of transformations that result in AdS${}_{d+1}$ amplitudes taking the form of CFT${}_d$ correlators and this leads to different but equivalent representations of the functions of cross-ratios. The different sequences amount to different selections of 3 points out of $n$, which are mapped to $(\infty, \vec{0}, \hat{n})$.
Using a 4-point function, we illustrate how the equivalent representations are related by crossing symmetry. It would be interesting to understand whether the relations obtained by the different mappings are equivalent to crossing (as opposed to following from crossing).     

We now discuss the second point regarding the structure of divergences at coincident points. The manipulations we described in the previous paragraphs are formal in that the integrals in the Witten diagrams may diverge. At tree level, there are only IR divergences due to the infinite volume of spacetime. The UV/IR connection \cite{Susskind:1998dq} connects these IR divergences with the UV divergences of the dual CFT and as such 
the AdS/CFT duality requires that the IR divergences are local. Indeed, this is the case  for AdS gravity coupled to matter \cite{Henningson:1998gx, deHaro:2000vlm, Papadimitriou:2004ap}. In addition, anomalies are also reproduced correctly \cite{ Henningson:1998gx} so at tree level AdS amplitudes have the analytic structure of correlation functions of a large  $N$ local CFT. At loop level, one has to deal with both UV and IR divergences. 

In QFT, IR divergences are not meant to be renormalized. Rather they should cancel in the computation of the right observables. Correspondingly, the UV/IR connection suggests that the bulk theory should be finite, not renormalizable. This is consistent with the fact that we expect the bulk theory to be a string theory. We will consider, however, perturbation theory starting from the low-energy gravitational theory, so a UV regulator will be needed and we will renormalize the UV divergences as in an EFT. 

For the bulk IR cutoff, we take the usual radial cut-off used since the early days of AdS/CFT \cite{Henningson:1998gx}.
For the bulk UV cut-off, we will use a version of geodesic point-splitting. Given two points in AdS, $x_1$ and $x_2$, their chordal distance $\xi(x_1, x_2)$ (defined in \eqref{eq::AdSInvariantXi}) is invariant under AdS isometries that act simultaneously on $x_1$ and $x_2$. AdS invariance implies that the bulk-to-bulk propagator is a function of $\xi$ only. %
To regulate divergences due to bulk points becoming coincident, we displace $x_2$ along a geodesic, $x_2(\tau)$, with $x_2(0)= x_2$ and $\tau$ is the affine parameter along the geodesic. We show that there is a choice of geodesic such that (i) $\xi_\tau\equiv \xi(x_1, x_2(\tau))$ is still AdS invariant and (ii) there are no coincident points when $\tau \neq 0$, {\it i.e.} $x_2(\tau) \neq x_1$.
In other words, $\tau$ regulates the bulk short-distance singularities.
While $\xi=1$ at coincident points, the regulated chordal distance satisfies $\xi_\tau <1$.
 Replacing $\xi$ by $\xi_\tau$ in the bulk-to-bulk propagators, we find that all UV divergences in Witten diagrams are regulated, and
we recover the regulator used in \cite{Bertan:2018khc, Bertan:2018afl}.

\begin{figure}[h]
    \centering
    \begin{tikzpicture}
        \draw[blue, thick] (0,0) circle (2.0cm);
       \draw[bulkblue, dashed] (0,0) circle (1.8cm);
        \draw[thick, red, dotted] (0,0) circle (0.2cm);
        \draw (0.2,0) -- (1.8,0);
        \draw (0.2,0.1) node[above]{$2 e^{-\tau}$};
        \draw (0.0,-0.2) node[below]{UV};
        \draw (1.5,0) node[above]{$\varepsilon$};
         \draw (1.0,0.9) node[above]{IR};
        \draw (1, 0) node[below]{$\rho$};
    \end{tikzpicture}
\caption{In Fefferman--Graham coordinates adapted to a reference
point (see \eqref{eq: FG}), both the bulk UV and IR regulators admit a
geometric representation. The regulated radial range is
$\varepsilon\leq\rho\leq 2e^{-\tau}$.
The inner cut-off is defined relative to the reference point.
\label{Fig: cutoff}}
\end{figure}
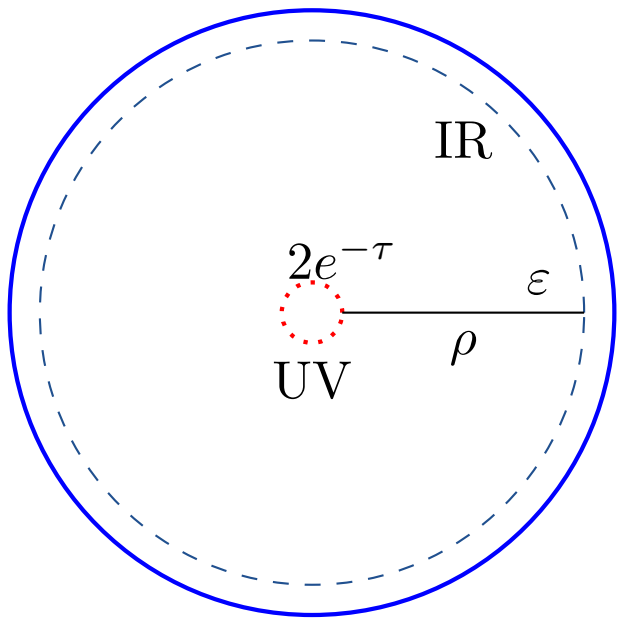

One may also geometrize the UV regulator as follows. One may introduce
new coordinates in EAdS$_{d+1}$ by choosing a reference point $x_0$
and then labelling any other point by its chordal distance to $x_0$
and its angular position on the sphere $S^d$ that surrounds $x_0$.
Since EAdS is a homogeneous space, the resulting metric does not depend
on the choice of $x_0$, and the chordal distance plays the role of the
radial coordinate. A further change of variables takes $\xi$ to $\rho$,
the Fefferman--Graham radial coordinate, see the discussion around
\eqref{eq: FG}. In these adapted coordinates both UV and IR regulators admit
a geometric interpretation. Implementing the bulk IR cut-off at
$\rho=\varepsilon$, the regulated radial range becomes
$\varepsilon\leq\rho\leq 2e^{-\tau}$, see Fig.~\ref{Fig: cutoff}.
The bulk UV cut-off thus amounts, in these coordinates, to excising
a small region around the centre of AdS. In accordance with the
holographic UV/IR connection, this admits an interpretation as an IR
cut-off from the boundary perspective. The excision is defined relative
to the reference point, whose choice is arbitrary by homogeneity.
While the geometric picture is conceptually pleasing, we find it
more useful for practical computations to stay with the original
Poincar\'e coordinates and use regulated bulk-to-bulk propagators.

With the regulators in place, one may develop power-counting arguments for UV and IR divergences. 
The power counting for UV divergences agrees with that in flat space. This is expected, as the UV structure should be insensitive to the IR structure that is dictated by the cosmological constant. As mentioned, the UV infinities are controlled by coincident limits of bulk-to-bulk propagators. Our regulated bulk-to-bulk propagators are given by Gauss hypergeometric functions and using their properties one may readily compute analytically the structure of UV divergences to any desired order in perturbation theory. This makes it possible to carry out renormalization explicitly. 
Since the UV regulator preserves AdS invariance, the subtraction
of bulk UV divergences may be performed without introducing any
additional breaking of conformal invariance. The usual conformal
anomalies associated with the renormalization of boundary
correlators may, of course, still be present. These are associated with bulk IR divergences.

There are new IR divergences at loop order. At the orders considered in this paper, all of them are consistent with the AdS amplitudes being equal to correlators of a local CFT. This provides new structural evidence for the AdS/CFT duality. There is an interesting connection between UV and IR infinities related to anomalous dimensions that we will describe after we discuss the renormalized AdS/CFT dictionary.

The basic AdS/CFT dictionary relates the partition function of string theory in AdS to the generating functional of CFT correlators. The partition function depends on the fields 
$\varphi_{B(0)}^I(\vec{x})$ that parameterize the boundary conditions for the bulk fields $\Phi^I(x)$ (we use $\Phi^I$ to denote collectively all bulk fields), and the parameters $p_B^i$ that enter the definition of the bulk theory. In the low-energy (super)gravity approximation the parameters are the masses of the fields and the coupling constants in the bulk action. To renormalize the theory, we need to introduce $Z$ factors both for the sources and the parameters, 
\begin{equation}
    \varphi_{B(0)}^I(\vec{x}) = Z^I(\varepsilon,\tau)\varphi_{(0)}^I(\vec{x})\,,\hs p_B^i = Z^i(\varepsilon,\tau)p^i\,,
\end{equation}
and a boundary counterterm $B[\Phi^I;p_B^i;\varepsilon]$ located at the regulated surface $z=\varepsilon$. Then the theory is renormalizable if the following limit exists:
\begin{equation}\label{intro: reneffact}
    \Gamma_\AdS^\text{Ren}[\varphi_{\mathcal{R}(0)}^I;p_\mathcal{R}^i] = \lim_{\varepsilon\rightarrow0}\lim_{\tau\rightarrow0}
        \Gamma_\AdS^\text{Sub}[\varphi_{(0)}^I;p^i+\Pi^i;F; \varepsilon,\tau]\,,
\end{equation}
where 
\begin{equation}
    \Gamma_\AdS^\text{Sub}[\varphi_{(0)}^I;p^i+\Pi^i;F; \varepsilon,\tau] =
    \Gamma_\AdS^\text{Reg}[Z^I\varphi_{(0)}^I;Z^ip^i;\varepsilon,\tau]+B[\Phi^I;Z^ip^i;\varepsilon,\tau]
\end{equation}
is the subtracted effective action. 

Let us unpack these relations. $\Gamma_\AdS^\text{Reg}[Z^I\varphi_{(0)}^I;Z^ip^i;\varepsilon,\tau]$ is the regulated {\it on-shell} effective action.
It may be computed in perturbation theory using the background field method by splitting $\Phi^I$
into background, $\phi^I[\varphi_{B(0)}^I]$, and fluctuating, $h^I$, parts, integrating out $h^I$ and computing the regulated effective action using 1PI graphs, and finally evaluating the effective action on its extremum w.r.t. background, 
\begin{equation}
    \Phi^I = \phi^I[\varphi_{B(0)}^I]+h^I\,,\hs\frac{\delta\Gamma^{\rm reg}_\AdS}{\delta\phi^I} = 0\,.
\end{equation}
The boundary terms $B[\Phi^I;Z^ip^i;\varepsilon,\tau]$ at tree level are the usual boundary counterterms \cite{Henningson:1998gx, deHaro:2000vlm}. At loop level, these remain the same with the only difference that the parameters are replaced by renormalized parameters and the sources by the renormalized sources. 
$\Pi^i$ are finite corrections due to loops, and $F$ is a set of constants that specify the renormalization scheme. These originate from the fact that when we renormalize a theory we need to separate a finite part from an infinite quantity. This process always has a finite ambiguity (since ``$\infty + F = \infty$'', with $F$ a constant). To fix this ambiguity we need to impose renormalization conditions. The renormalized sources $\varphi_{\mathcal{R}(0)}^I$ and renormalized parameters $p_\mathcal{R}^i$ on the l.h.s. of \eqref{intro: reneffact} are defined after the renormalization conditions are imposed. 
Finally, the limit should be taken in the order indicated:
$\tau\rightarrow 0$ with $\varepsilon$ fixed, followed by
$\varepsilon\rightarrow 0$. In this procedure, UV divergent
but IR convergent subintegrals are renormalized on full AdS,
as discussed in sections \ref{sec:ren1pi} and
\ref{sec:UVintegrals}. Note that at tree level we reproduce
the usual AdS/CFT prescription of computing the
(holographically renormalized) on-shell action \cite{Kostas}.
Renormalized AdS amplitudes are obtained by differentiating $\Gamma_\AdS^\text{Ren}$ w.r.t. the renormalized sources.

Renormalization conditions are used to fix the scheme dependence that remains after the infinities have been canceled. In renormalizable theories, this amounts to supplying a finite number of observable parameters, while in non-renormalizable ones we need an infinite number of such parameters. In general, one would need one physical input for every parameter that appears in the bulk action. The renormalization conditions we will use are to specify part of the CFT data. In the example of the $\Phi^4$ theory, the bulk action contains two parameters, the mass of $\Phi$ and the self-coupling, and we will see that all scheme dependence may be fixed by providing the dimension $\Delta$ of the dual operator ${\cal O}$ and the dimension $\Delta_{{\cal O}^2}$ of its double-trace ${\cal O}^2$. We will discuss this further below when we summarize our results for this example.

\begin{figure}[h]
    \centering
    \begin{tikzpicture}
        \draw[blue,thick] (0,0) circle (1cm);
        \draw[black] (-1,0) -- (1,0);
        \draw (0,0) -- (1,0) node[right]{$\vec{y}_2$};
        \draw (-1,0) node[left]{$\vec{y}_1$} -- (0,0) node[below]{$x$};
        \filldraw[black] (-1,0) circle (1.5pt);
        \filldraw[black] (1,0) circle (1.5pt);
        \filldraw[black] (0,0) circle (1.5pt);
        \draw[black] (0,0.35) circle (0.35cm);
    \end{tikzpicture}
    \     \hspace{0.7cm}
    \begin{tikzpicture}
        \draw[blue,thick] (0,0) circle (1cm);
        \draw (-1,0) node[left]{$\vec{y}_1$} -- (0,0) node[below]{$x$};
        \draw (0,0) -- (1,0) node[right]{$\vec{y}_2$};
        \filldraw[black] (-1,0) circle (1.5pt);
        \filldraw[black] (0,0) circle (1.5pt);
        \filldraw[black] (1,0) circle (1.5pt);
    \end{tikzpicture}
   \caption{Anomalous dimensions arise as a combination of UV and IR divergences. The tadpole  diagram on the left is UV (and IR) divergent. To renormalize the UV divergence we introduce a mass counterterm and this contributes the diagram on the right. The total answer is still IR divergent and its divergence is exactly of the type associated with anomalous dimensions. \label{Fig: AnDim}}
    \end{figure}
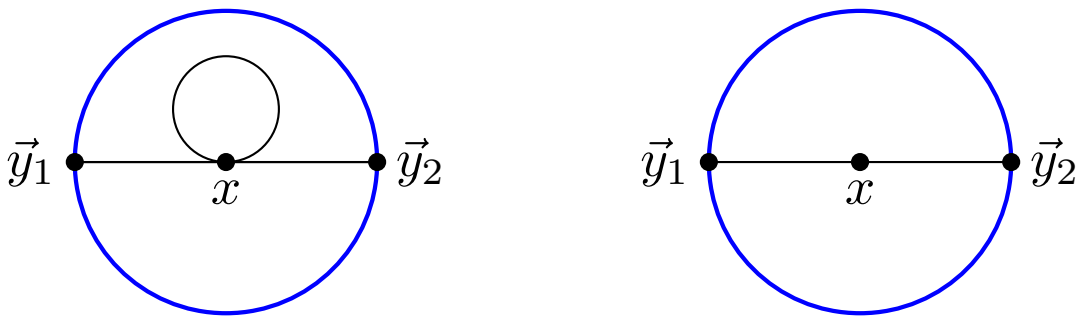

We will shortly discuss how to explicitly compute the finite renormalized correlators. We first, however, address the issue of anomalous dimensions. In QFT, anomalous dimensions arise from quantum corrections to classical scaling and they are associated with UV infinities. In a large $N$ CFT, operators may receive $1/N^2$ corrections, $\Delta = \Delta_0 + \frac{1}{N^2} \Delta_1 +\cdots, $ and one may determine these by computing the 2-point function,
\begin{align} \label{eq: CFT AnDim}
\langle {\cal O}_\Delta(\vec{y}_1)   {\cal O}_\Delta(\vec{y}_2) \rangle_{\varepsilon}  \sim 
\frac{1}{y_{12}^{2 \Delta}} = 
\frac{1}{y_{12}^{2 \Delta_0}} \left(1 -{\frac{1}{N^2} \Delta_1} \log \frac{y_{12}^2}{{ \varepsilon^2}} + \cdots \right)
\end{align}
where $y_{2}^2 = (\vec{y}_1-\vec{y}_2)^2$ and $\varepsilon$ is a UV regulator.  By the AdS/CFT correspondence, the CFT UV divergences should be linked with bulk IR divergences. On the other hand, $1/N^2$ corrections should be associated with bulk loops. The way this happens exhibits an interesting interplay between UV and IR issues, which is entirely consistent with the AdS/CFT duality.  Recall that the conformal dimension is related to the mass (via $m^2 = \Delta (\Delta -d)$), so the $1/N^2$ correction should originate from a one-loop correction to the mass. The relevant graph (for $\Phi^4$ theory) is shown on the left panel of Fig. \ref{Fig: AnDim}. This diagram is UV (and IR) divergent. To cancel the infinity we need a mass counterterm, and this gives the diagram shown in the right panel of Fig. \ref{Fig: AnDim}. The UV renormalized 2-point function is still IR divergent and its divergence is exactly of the type shown in \eqref{eq: CFT AnDim}.

Having renormalized the theory, the next task is to compute the renormalized correlators. This requires computing the Witten-Feynman diagrams that appear in such computations. We develop a new methodology for computing such diagrams by exploiting the AdS symmetries. As discussed earlier, AdS amplitudes transform as CFT correlators, and this implies that loop integrals also transform  non-trivially.  We show that the class of integrals illustrated in Fig. \ref{fig:generalvertex2} may be reduced to simpler objects that are invariant under AdS isometries. The integral in Fig. \ref{fig:generalvertex2} presents a general loop-level integral given by 
\begin{align}\label{intro:generalUVint1}
    I^{d}_{\Delta_1,\dotsc,\Delta_n}(x,\vec{y}_1,\dotsc,\vec{y}_n;\tau) &= 
    \prod_{i=1}^n \left[\int\dd^{d+1}x_i\sqrt{g(x_i)} K_{\Delta_i}(x_i,\vec{y}_i)\right] 
    G(x, x_1, \ldots, x_n; \tau)\,.
\end{align}
 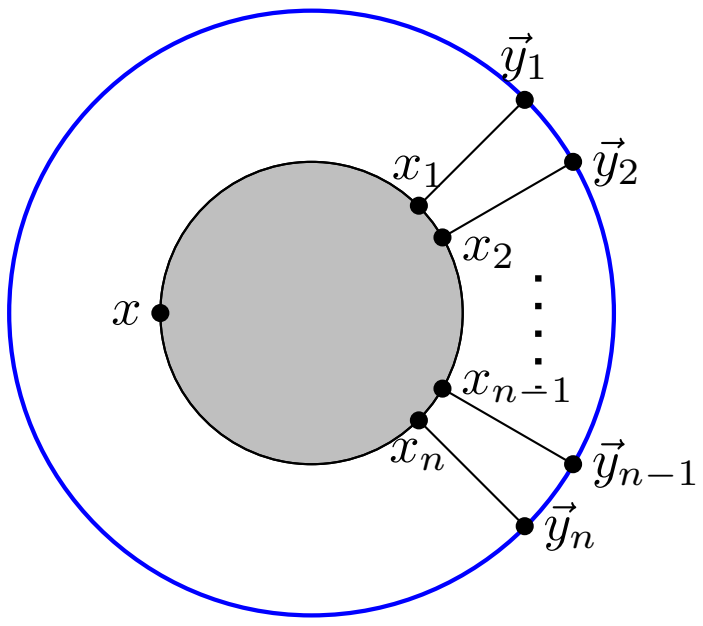
\begin{figure}[h]
    \centering
    \begin{tikzpicture}
        \draw[blue,thick] (0,0) circle (2cm);
        \filldraw[color=black,fill=black!25] (0,0) circle (1cm);
        \draw[black] (0,0) circle (1cm);
        \draw (0.71,0.71) node[above] {$x_1$} -- (1.41,1.41) node[above]{$\vec{y}_1$};
        \draw (0.87,0.4) node[right] {$x_2$};
        \draw (0.866,1/2) -- (1.73,1) node[right]{$\vec{y}_2$};
        \draw (0.866,-1/2) node[right] {$x_{n{-}1}$}   -- (1.73,-1) node[right]{$\vec{y}_{n{-}1}$};
       \draw (0.71,-0.71) node[below] {$x_n$} -- (1.41,-1.41) node[right]{$\vec{y}_{n}$};
        \draw[loosely dotted,very thick] (1.5,0.25) -- (1.5,-0.5);
        \draw (-1,0) node[left]{$x$};
       \filldraw[black] (0.71,.71) circle (1.5pt);
        \filldraw[black] (-1,0) circle (1.5pt);
        \filldraw[black] (0.866,1/2) circle (1.5pt);
        \filldraw[black] (1.73,1) circle (1.5pt);
         \filldraw[black] (0.866,-1/2) circle (1.5pt);
        \filldraw[black] (1.73,-1) circle (1.5pt);
        \filldraw[black] (1.41,1.41) circle (1.5pt);
        \filldraw[black] (1.41,-1.41)   circle (1.5pt);
        \filldraw[black] (0.71,-0.71)  circle (1.5pt);
    \end{tikzpicture}
   \caption{General vertex integral associated with one bulk point and $n$ boundary insertions. The blue (outer) circle represents the boundary of AdS, the
shaded region represents general (loop) interactions that connect the bulk points $x, x_1, \ldots, x_n$. The boundary points $\vec{y}_1, \ldots,\vec{y}_n$ are connected to the internal points via bulk-to-boundary propagators and we integrate over $x_1, \ldots, x_n$.  \label{fig:generalvertex2}}
   \end{figure}   
The integral is specified by one bulk point, $x$, and $n$ boundary points, $\vec{y}_1, \ldots, \vec{y}_n$. The boundary points are associated with boundary conditions for bulk fields $\Phi_i$ ($i=1, {\ldots}, n$) corresponding to dual operators of dimension $\Delta_i$, and $G(x, x_1, \ldots, x_n; \tau)$ is a general (multi-loop) diagram that connects the bulk points $x, x_1, \ldots, x_n$, constructed using bulk-to-bulk propagators and bulk vertices. The boundary points $\vec{y}_i$ are connected to bulk points, $x_i$, via bulk-to-boundary propagators $K_{\Delta_i}(x_i,\vec{y}_i)$, and we integrate over $x_1, \ldots, x_n$ (but not over $x$). 
We will call these integrals ``vertex integrals'' as they represent effective vertices that connect one bulk point to $n$ boundary points. We show that when there are no IR divergences, the AdS isometries fix the vertex integral to be of the form
\begin{equation}\label{intro: generalUVint2}
    I^{d}_{\Delta_1,\dotsc,\Delta_n}(x,\vec{y}_1,\dotsc,\vec{y}_n;\tau) = K_{\Delta_1}(x,\vec{y}_1)\dotsm K_{\Delta_n}(x,\vec{y}_n)\chi^{d}_{\Delta_1,\dotsc,\Delta_n}(X_{ij};\tau)\,,
\end{equation}
where the coefficient $\chi^{d}_{\Delta_1,\dotsc,\Delta_n}$ is a function of the $n(n-1)/2$ combinations 
\begin{equation}
    X_{ij} \equiv K(x,\vec{y}_i)K(x,\vec{y}_j)|\vec{y}_{ij}|^2, \qquad  K(x, \vec{y}_j) = \frac{z}{z^2 + (\vec{x}-\vec{y}_j)^2} \qquad (i < j),
\end{equation}
and $\vec{y}_{ij}=\vec{y}_i-\vec{y}_j$. We explicitly compute the functions $\chi^{d}_{\Delta_1,\dotsc,\Delta_n}(X_{ij};\tau)$ for $n=0, 1, 2$ and up to two loops in the regulated $\Phi^4$ theory. The answers are given in terms of convergent sums for general $d$ and $\Delta$. When $\Delta=d-1$ or $\Delta=d-2$ the sums can be performed exactly in terms of hypergeometric functions and Kamp\'e de F\'eriet functions.

The reduction formula \eqref{intro: generalUVint2} also admits an interpretation as
a generalization of an integral eigenvalue problem, see the
discussion around \eqref{eq: eigen}.  The bulk diagram defines an integral
kernel which maps a product of bulk-to-boundary propagators
to the same product evaluated at a common bulk point, multiplied
by an AdS-invariant function. For $n=1$, this is a standard
eigenvalue problem encountered in harmonic analysis on symmetric
spaces, with the bulk-to-boundary propagators playing the role
of non-Euclidean plane waves. For $n>1$, the analogue of the
eigenvalue is a function of the invariants $X_{ij}$.
It would be interesting to explore whether this formulation
can lead to new methods for computing AdS loop integrals.

We illustrate all aspects discussed so far with $\Phi^4$ in AdS, defined in \eqref{zphi4}, and compute the dual 2-point function to two-loop order and the 4-point function to one-loop order. 
This example has been a toy model used for bulk loop computations since the seminal work of \cite{Heemskerk:2009pn}.
We find that these correlators can be renormalized without the need of additional bulk terms for general $\Delta$ and through boundary dimension $d=6$ \footnote{This result is special to the observables and perturbative orders considered. Four-point on-shell scattering amplitudes in six flat dimensions can also be renormalized at one loop using the original on-shell parameters (see appendix \ref{app: phi4}). Higher-loop and/or higher-point correlators will require the introduction of new bulk local terms to cancel divergences.}. 
The 2-point function takes the same form as the tree-level expression but with the tree-level dimension $\Delta^{[0]}$ replaced by the renormalized dimension $\Delta_{{\cal R}}$, including in the normalization factors. Strictly speaking, this is a choice of scheme related to the renormalization of the sources, but for scalar fields this scheme may be used without loss of generality. The renormalized dimension $\Delta_{\cal R}$ is scheme-dependent and one of our renormalization conditions  is to set its value equal to the physical dimension of the operator,
$\Delta(\lambda)$, which is assumed to be known as a function of $\lambda$,
\begin{equation}
    \Delta_\mathcal{R} = \Delta(\lambda)\quad (= \Delta^{[0]} + \lambda \Delta^{[1]} + \lambda^2 \Delta^{[2]} + \cdots)
\end{equation}
where $\Delta^{[0]}$ is the tree-level (planar) dimension.

The 4-point AdS amplitude can be brought to a manifest CFT form, 
\begin{equation}\label{intro: eq:4ptfnloop}
    \langle\mathcal{O}_{\Delta_\mathcal{R}}(\vec{y}_1)\mathcal{O}_{\Delta_\mathcal{R}}(\vec{y}_2)\mathcal{O}_{\Delta_\mathcal{R}}(\vec{y}_3)\mathcal{O}_{\Delta_\mathcal{R}}(\vec{y}_4)\rangle_{\rm conn} = \frac{F(u,v)}{\underset{i<j}{\prod}(y_{ij}^2)^\frac{\Delta_\mathcal{R}}{3}}\,,
\end{equation}
where $\Delta_{\cal R}$ is precisely the renormalized dimension determined by the calculation of the 2-point function and $F(u,v)$ is a function of the cross-ratios, which was calculated by the bulk 1-loop computation to be,
\begin{equation}\label{intro:fncrossloop}
    F(u,v) = \frac{\pi^\frac{d}{2}}{2}\frac{c_{\Delta_\mathcal{R}}^4}{\Gamma(\Delta_\mathcal{R})^2}(uv)^\frac{\Delta_\mathcal{R}}{3}\left(-(\lambda+\lambda^2F_{\lambda,2})\hat{H}_0+\frac{\lambda^2}{2}\sum_{i=0}^\infty\left[\text{Con}[c_i]\hat{H}_i+d_i\partial_\epsilon\big(\hat{H}_{i+\epsilon}\big)_{\epsilon=0}\right]\times3\right)\,.
\end{equation}
The notation is 
explained fully in section \ref{sec: RenCor}. In brief, the functions $\hat{H}_{i}$ are related to Appell $F_4$ hypergeometric functions, see \eqref{eq: H}, Con[$c_i$] and $d_i$ are constants that are extracted from the functions $\chi^{d}_{\Delta_1,\dotsc,\Delta_n}(X_{ij};\tau)$ in \eqref{intro: generalUVint2}, and `$\times 3$' indicates the three channels, $s$, $t$ and $u$. Finally, $F_{\lambda, 2}$ is a constant associated with the scheme dependence due to the subtraction in the 1-loop 4-point function. We fix this scheme dependence by assuming as known the dimension of the double-trace operator ${\cal O}^2$, $\Delta_{{\cal O}^2} (\lambda)$,
\begin{equation} \label{intro: deltaOsq}
    \Delta_{\mathcal{O}^2} (\lambda)= \Delta^{[0]}_{\mathcal{O}^2}(\Delta(\lambda))+\lambda\Delta^{[1]}_{\mathcal{O}^2}(\Delta(\lambda))+\lambda^2\Delta^{[2]}_{\mathcal{O}^2}(\Delta(\lambda))+\dotsb,
\end{equation}
In our case, when $\lambda=0$ the bulk theory represents generalized free fields and thus,
\begin{equation}
  \Delta^{[0]}_{\mathcal{O}^2}= 2 \Delta\, ,  
\end{equation}
and the order $\lambda$ term is also uniquely fixed in terms of $\Delta$ by the double OPE limit of the 4-point function, $\vec{y}_1\to\vec{y}_2$ and $\vec{y}_3\to\vec{y}_4$, {\it i.e.} $u\to0$ and $v\to1$,
\begin{equation}
   \Delta^{[1]}_{\mathcal{O}^2}=  \frac{c_{\Delta}^2}{(2\Delta-d)^2}\frac{\pi^\frac{d}{2}}{2}\frac{\Gamma(2\Delta-\frac{d}{2})}{\Gamma(2\Delta)}.
\end{equation}
The first part of $\Delta_{\mathcal{O}^2} (\lambda)$ which is not uniquely determined by tree-level data is $\Delta^{[2]}_{\mathcal{O}^2}$ and supplying this coefficient is equivalent to fixing $F_{\lambda,2}$. The general formula is given in \eqref{F_lambda,2}. An equivalent way to fix the scheme is to define a renormalized coupling, $\lambda_R$, given in \eqref{lambda_ren}. With this definition the dimension of the double-trace operator is given by
\begin{equation} \label{intro: O2alt}
    \Delta^\mathcal{R}_{\mathcal{O}^2}(\Delta) = 2\Delta + \lambda_\mathcal{R}\Delta^{\mathcal{R}[1]}_{\mathcal{O}^2}(\Delta)+\mathcal{O}(\lambda^3).
\end{equation}
The renormalization conditions also have a bulk interpretation.
The renormalization condition on $\Delta$ fixes the physical
mass of $\Phi$, while the difference
$\Delta_{\mathcal O^2}-2\Delta$ is the binding energy, in AdS
units, of the lowest two-particle state. The renormalized
coupling $\lambda_{\cal R}$ is defined such that this binding
energy retains its tree-level functional dependence on the
coupling and the physical dimension $\Delta$. From the CFT
perspective, this amounts to fixing the anomalous dimension
of ${\cal O}^2$ extracted from the double OPE limit of the
4-point function, $u\to0$ and $v\to1$. Within the bulk effective
theory considered here, the remaining CFT data may then be
expressed in terms of the physical dimensions of ${\cal O}$
and ${\cal O}^2$, independently of the choice of finite bulk
counterterms.

We illustrate the general results with two examples for which we
can obtain particularly explicit expressions: scalar $\Phi^4$
theory in AdS$_4$ and AdS$_5$, with tree-level dimensions
$\Delta^{[0]}=2$ and $\Delta^{[0]}=3$, respectively.
In both cases, after imposing the renormalization conditions,
the two-point function takes the form
\begin{equation}
    \langle\mathcal{O}(\vec{y}_1)\mathcal{O}(\vec{y}_2)\rangle
    =\frac{(2\Delta-d)c_\Delta}{y_{12}^{2\Delta}}\,,
\end{equation}
where, from now on, $\Delta$ denotes the physical dimension
$\Delta(\lambda)$, and similarly $\Delta_{\mathcal{O}^2}$ denotes
the physical dimension of the leading scalar double-trace operator.

The first example, $\Phi^4$ theory in AdS$_4$ with tree-level
mass $m^2=-2$, was previously studied in \cite{Bertan:2018khc,Bertan:2018afl,Heckelbacher:2022fbx}.
We reproduce their results after accounting for the different
renormalization prescriptions and also obtain new results for
the OPE coefficients. This example is particularly simple
because the infinite sum in \eqref{intro:fncrossloop} truncates to the $i=0$ term.
The finite part of the coupling counterterm and the renormalized
coupling are given by
\begin{equation}
    F_{\lambda,2}=16\pi^2\Delta_{\mathcal{O}^2}^{[2]}
    +\frac{18\ln2-25}{96\pi^2}\,,\qquad
    \lambda_\mathcal{R}=\lambda+
    16\pi^2\lambda^2\Delta_{\mathcal{O}^2}^{[2]}
    +\mathcal{O}(\lambda^3)\,.
\end{equation}
The function of cross-ratios takes the simple form
\begin{equation}
    F(u,v)=-\frac{\pi^{3/2}c_\Delta^4\lambda_\mathcal{R}}
    {2\Gamma(\Delta)^2}(uv)^{\Delta/3}
    \left[
    \left(1+\lambda_\mathcal{R}
    \frac{18\ln2-7}{96\pi^2}\right)\hat{H}_0
    +\frac{\lambda_\mathcal{R}}{32\pi^2}
    \left.\partial_\beta\hat{H}_\beta\right|_{\beta=0}
    \times3
    \right]+\mathcal{O}(\lambda_\mathcal{R}^3)\,,
\end{equation}
where the notation $\times3$ indicates the sum over the three
channels of the one-loop diagram, and applies only to the term
involving the derivative of $\hat{H}_\beta$.

From this result we extract the conformal dimensions and OPE
coefficients of the double-trace operators. For the leading-twist
spinning double-trace operators
$\mathcal{O}_{0,\ell}
=[\mathcal{O}\partial_{\mu_1}\cdots
\partial_{\mu_\ell}\mathcal{O}]_{\rm primary}$,
we find
\begin{equation}
    \Delta_{0,\ell}
    =2\Delta+\ell-
    \frac{6(\Delta_{\mathcal{O}^2}-2\Delta)^2}
    {\ell(\ell+1)(\ell+2)(\ell+3)}
    +\mathcal{O}(\lambda^3)\,,
    \qquad \ell=2,4,\ldots\,.
\end{equation}
Note that this result is expressed entirely in terms of the
physical dimensions of the operators $\mathcal{O}$ and
$\mathcal{O}^2$, which are the inputs of our computation.
The result is thus manifestly independent of the finite
counterterms.

The OPE coefficients also take a simple form. For the
leading-twist spinning operators we obtain
\begin{equation}
    \mathcal{C}_{\mathcal{O}\mathcal{O}\mathcal{O}_{0,\ell}}(\lambda)
    =
    \mathcal{C}_{\mathcal{O}\mathcal{O}\mathcal{O}_{0,\ell}}^{[0]}
    (\Delta)
    \left[
    1-\frac{6(\Delta_{\mathcal{O}^2}-2\Delta)^2}{(\ell)_4}
    \left(1+H_{\ell+1}-H_{2\ell+2}
    -\frac{1}{\ell+3}\right)
    \right]
    +\mathcal{O}(\lambda^3)\,,
\end{equation}
where $H_k$ are harmonic numbers and
$\mathcal{C}_{\mathcal{O}\mathcal{O}\mathcal{O}_{0,\ell}}$
are the coefficients appearing in the conformal block expansion,
related to the squares of the OPE coefficients. The tree-level
coefficients are given by
\begin{equation}
    \mathcal{C}_{\mathcal{O}\mathcal{O}\mathcal{O}_{0,\ell}}^{[0]}
    (\Delta)
    =
    2(2\Delta-d)^2c_\Delta^2
    \frac{(\Delta)_\ell^2}
    {\ell!(2\Delta+\ell-1)_\ell}\,,
    \qquad \ell=0,2,4,\ldots\,.
\end{equation}
For the leading scalar double-trace operator we find
\begin{equation}
    \mathcal{C}_{\mathcal{O}\mathcal{O}\mathcal{O}^2}^{[2]}
    (\Delta(\lambda))
    =
    \frac{\Delta_{\mathcal{O}^2}^{[2]}}{3\pi^4}
    +\frac{5}{1152\pi^8}\,.
\end{equation}
The anomalous dimensions agree with the results of
\cite{Bertan:2018khc,Bertan:2018afl,Heckelbacher:2022fbx},
after accounting for the different renormalization prescriptions.
The result for the OPE coefficient of the leading scalar
double-trace operator agrees with \cite{Bertan:2018khc,Bertan:2018afl},
while the result for the leading-twist spinning operators extends
the spin-2 result of \cite{Bertan:2018khc} to arbitrary even spin.

Our second example is $\Phi^4$ theory in AdS$_5$ with tree-level
mass $m^2=-3$. Unlike the first example, the bulk theory is
non-renormalizable, but the two- and four-point functions
we consider can be renormalized to the order considered
without introducing additional bulk interactions. In this case
the infinite sum in \eqref{intro:fncrossloop} does not truncate. Nevertheless,
the sum that determines the renormalization of the coupling
can be performed in closed form, yielding
\begin{equation}
    F_{\lambda,2}=40\pi^2\Delta_{\mathcal{O}^2}^{[2]}
    -\frac{1}{462}-\frac{569}{7200\pi^2}\,,\qquad
    \lambda_\mathcal{R}=\lambda+
    40\pi^2\lambda^2\Delta_{\mathcal{O}^2}^{[2]}
    +\mathcal{O}(\lambda^3)\,.
\end{equation}
The function of cross-ratios is given by
\begin{align}
    F(u,v)={}&-\frac{\pi^2c_\Delta^4\lambda_\mathcal{R}}
    {2\Gamma(\Delta)^2}(uv)^{\Delta/3}
    \left[
    \left(1-\lambda_\mathcal{R}
    \left(\frac{1}{462}+\frac{569}{7200\pi^2}\right)\right)
    \hat{H}_0
    \right.
    \nonumber\\
    &\left.
    -\frac{3\lambda_\mathcal{R}}{1024\pi^2}
    \sum_{i=0}^\infty
    \left.\partial_\beta\left(
    \frac{(\beta+1)^2(\beta+2)^2}{(\beta-\frac12)_4}
    \hat{H}_\beta\right)\right|_{\beta=i}
    \times3
    \right]
    +\mathcal{O}(\lambda_\mathcal{R}^3)\,.
\end{align}
The infinite sum may also be expressed in terms of a finite
sum of Srivastava--Daoust generalized Lauricella hypergeometric
functions of three variables and their parameter derivatives.

Remarkably, despite the more complicated form of the four-point
function, the conformal dimensions of the leading-twist
operators can again be obtained in closed form. Expressed in
terms of physical conformal dimensions, the result is
\begin{align}
    \Delta_{0,\ell}={}&2\Delta+\ell+
    \frac{25(\Delta_{\mathcal{O}^2}-2\Delta)^2}
    {256(\ell-\frac12)_7}
    \left\{
    (2\ell+5)[(\ell+2)(\ell+3)-21]
    [3(\ell+2)(\ell+3)+20]
    \right.
    \nonumber\\
    &\left.
    -6(\ell+2)(\ell+3)
    [(\ell+2)^2(\ell+3)^2-14(\ell+2)(\ell+3)+60]
    \psi^{(1)}(\ell+3)
    \right\}
    +\mathcal{O}(\lambda^3)\,,
    \qquad \ell=2,4,\ldots\,,
\end{align}
where $\psi^{(1)}$ is the trigamma function.

The second-order OPE coefficient for the leading scalar
double-trace operator is
\begin{equation}
    \mathcal{C}_{\mathcal{O}\mathcal{O}\mathcal{O}^2}^{[2]}
    (\Delta(\lambda))
    =
    \frac{344}{15\pi^4}\Delta_{\mathcal{O}^2}^{[2]}
    +\frac{1}{100\pi^8}
    \left[
    \frac{12811\pi^2}{320166}
    +\frac{80\zeta(3)}{77}
    -\frac{592553}{623700}
    \right]\,.
\end{equation}
We also obtain an expression for the OPE coefficients of the
leading-twist spinning operators, in terms of an infinite sum
which can be performed separately for each spin. For example,
for $\ell=2$ we find
\begin{equation}
    \mathcal{C}_{\mathcal{O}\mathcal{O}\mathcal{O}_{0,2}}^{[2]}
    =
    \frac{1}{100\pi^8}
    \left[
    -\frac{113767}{189189}
    +\frac{6047290\pi^2}{63126063}
    -\frac{2400\zeta(3)}{7007}
    \right]\,.
\end{equation}

In both examples the anomalous dimensions exhibit the expected
large-spin behaviour,
\begin{equation}
    \Delta_{0,\ell}-2\Delta-\ell
    \underset{\ell\to\infty}{\sim}
    \begin{cases}
        -\displaystyle\frac{6(\Delta_{\mathcal{O}^2}-2\Delta)^2}
        {\ell^4}\,, & d=3,\quad\Delta^{[0]}=2\,,\\[6pt]
        -\displaystyle\frac{120(\Delta_{\mathcal{O}^2}-2\Delta)^2}
        {\ell^6}\,, & d=4,\quad\Delta^{[0]}=3\,.
    \end{cases}
\end{equation}
Thus, in both examples the anomalous dimensions decay as
$\ell^{-2\Delta^{[0]}}$. This is consistent with the general
results of the analytic conformal bootstrap, which relate the
large-spin behavior of anomalous dimensions to the twist
of the operators exchanged in the crossed channel
\cite{Komargodski:2012ek,Fitzpatrick:2012yx,Caron-Huot:2017vep}.
In the scalar theories considered here, the relevant exchanged
operator is the leading scalar double-trace operator, whose
tree-level twist is $2\Delta^{[0]}$. Our methods may also be
used to compute the CFT data of higher-twist operators.

The paper is organized as follows. In section \ref{sec: AdSasCFT}
we review how AdS isometries bring Witten diagrams into the form
of CFT correlators. In section \ref{sec:HRloop} we formulate
holographic renormalization at loop order, discussing the bulk
UV and IR regulators, counterterms and the construction of the
renormalized on-shell 1PI effective action. In section
\ref{sec:integrals} we study the convergence of bulk integrals
and develop a method for their computation that makes use of
the AdS isometries. In section \ref{sec:phi4} we apply the
formalism to $\Phi^4$ theory through order $\lambda^2$, discuss
the renormalization conditions and extract CFT data in two
explicit examples. We conclude in section \ref{sec:outlook}
with an outlook. The appendices contain details of conformal
and AdS transformations, the derivation of the bare and regulated
propagators, the mathematical formulae and master integrals used
in this work, and a discussion of one-loop four-point scattering
amplitudes in flat space.

\subsection{Notations and conventions}

We work in the Poincar\'e patch of EAdS$_{d+1}$, with unit AdS radius and coordinates $x^\mu=(z,x^i)$:
\begin{equation} \label{intro: AdS}
    \dd s^2 = \frac{\dd z^2+\dd\vec{x}^2}{z^2}, \qquad z>0,
\end{equation}
with the conformal boundary situated at $z=0$. Greek indices $\mu$ and Latin indices $i$ correspond to bulk and boundary directions, respectively.

For a scalar field of mass $m^2=\Delta(\Delta-d)$, the corresponding Green's function in AdS of scaling dimension $\Delta$, also known as the bulk-to-bulk propagator, is given by
\begin{equation}\label{BtB_hyper}
    G_\Delta(x,x') = \frac{c_\Delta}{2^{\Delta+1}\nu}\xi^\Delta{}_2F_1\left(\begin{matrix}
        \frac{\Delta}{2},\ \frac{\Delta+1}{2}\\
        \nu+1
    \end{matrix}\,;\,\xi^2\right),
\end{equation}
where
\begin{equation}
    c_\Delta=\frac{\Gamma(\Delta)}{\pi^{\frac{d}{2}}\Gamma(\nu)},\quad \nu=\Delta-\frac{d}{2}.
\end{equation}
Here $\xi$ is the AdS-invariant chordal variable
\begin{equation}
    \xi(x,x')
    =
    \frac{
        2zz'
    }{
        z^2+z'^2+
        (\vec{x}-\vec{x}^{\,\prime})^2
    },
\label{eq::AdSInvariantXi}
\end{equation}
Taking one of the bulk points of the propagator to the conformal boundary of AdS also defines a bulk-to-boundary propagator
\begin{equation}\label{eq:bulk bound prop}
K_\Delta(x, \vec{y}) =c_\Delta \left[\frac{z}{z^2+(\vec{x}-\vec{y})^2}\right]^\Delta.
\end{equation} 

\section{AdS amplitudes are CFT correlators} \label{sec: AdSasCFT}

Conformal invariance fixes the form of 2-point and 3-point functions, up to a number of constants, and the form of higher-point functions up to functions of cross-ratios. The constants and the functions of cross-ratios depend on the specific CFT but the form of the correlators is independent of it. In the AdS/CFT correspondence the AdS isometries play the role of conformal transformations,  so AdS isometries alone should suffice to show that the AdS${}_{d+1}$ amplitudes indeed take the form of $d$-dimensional CFT correlators. We have shown in \cite{Banados:2024kza} that for finite AdS amplitudes, or more generally for regulated amplitudes that are invariant under AdS isometries, this is indeed the case to all loop orders. 
The purpose of this paper is to relax these assumptions and work out the implications of (bulk) IR and UV divergences. We start, however, by summarizing the results of \cite{Banados:2024kza}. We discuss scalar operators, but the discussion readily generalizes (albeit with a lot of technicalities) to general spinning operators.  

\begin{figure}[h]
    \centering
    \begin{tikzpicture}
        \draw[blue,thick] (0,0) circle (2cm);
        \filldraw[color=black,fill=black!25] (0,0) circle (1cm) node{$G_2$};
        \draw (-2,0) node[left]{$\vec{y}_1$} -- (-1,0) node[right]{$x_1$};
        \draw (1,0) node[left]{$x_2$} -- (2,0) node[right]{$\vec{y}_2$};
        \node [above] at (-1.5, 0.01) {${K}_{\Delta_1}$};
        \node [above] at (1.5, 0.01) {${K}_{\Delta_2}$};
        \filldraw[black] (-2,0) circle (1.5pt);
        \filldraw[black] (-1,0) circle (1.5pt);
        \filldraw[black] (1,0) circle (1.5pt);
        \filldraw[black] (2,0) circle (1.5pt);
    \end{tikzpicture}
    \caption{General 2-point function. The blue (outer) circle represents the boundary of AdS, and the shaded region represents general (loop) interactions that connect the bulk points $x_1, x_2$.} \label{fig:2pt}
\end{figure}
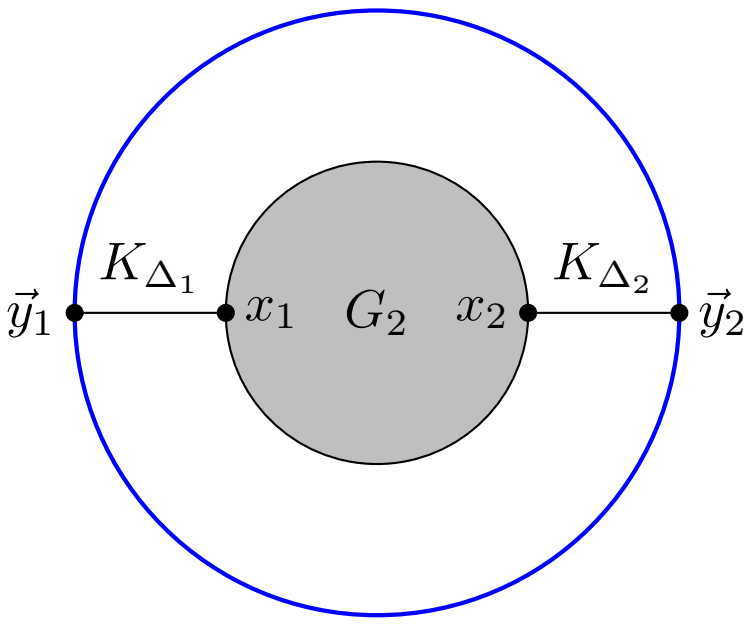

\paragraph{2-point function} A general 2-point function, 
illustrated in Fig. \ref{fig:2pt}, is given by
\begin{equation} \label{2pt}
    I_2(\vec{y}_1,\vec{y}_2) = \int_{x_1}\int_{x_2}K_{\Delta_1}(x_1,\vec{y}_1)G_2(x_1,x_2)K_{\Delta_2}(x_2,\vec{y}_2)\ ,
\end{equation}
where we use the shorthand notation,
$\int_x = \int d^{d+1} x \sqrt{\det g}$. $K_{\Delta}(x,\vec{y})$ denotes the bulk-to-boundary propagator associated with a bulk field with mass $m^2 = \Delta (\Delta-d)$
that joins the boundary point $\vec{y}$ to the bulk point $x=(z, \vec{x})$ and 
$G_2(x_1, x_2)$ denote amputated bulk $2$-point functions. 

Using the transformation properties of the bulk-to-boundary and bulk-to-bulk propagators under AdS isometries (reviewed in appendix \ref{app: preliminaries}) one can show that by suitable changes of integration variables that amount to isometries  one may extract all dependence on the external points $\vec{y}_1$ and $\vec{y}_2$ 
from \eqref{2pt} leading to 
\begin{equation}
    I_2(\Vec{y}_1, \Vec{y}_2) = \frac{C_2}{|\vec{y}_{12}|^{2 \Delta}}, \qquad C_2 = \int_{x_1}\int_{x_2}K_{\Delta_1}(x_1,\vec{0})G_2(x_1,x_2)K_{\Delta_2}(x_2,\hat{y}_{21})
\end{equation}
where $\hat{y}_{12} = \vec{y}_{12}/|\vec{y}_{12}|$ and $\vec{y}_{12}=\vec{y}_1 -\vec{y}_2$. The sequence of transformations consists essentially of the conformal transformations that map any two points $(\vec{y}_1, \vec{y}_2)$ to $(\vec{0}, \hat{n})$, where $\hat{n}$ is a unit vector
(see \cite{Banados:2024kza} for the details).
Rotational invariance implies that $C_2$ is independent of $\hat{y}_{12}$ and is thus a constant. Consistency with the transformation property of $I_2(\vec{y}_1, \vec{y}_2)$ under inversions implies that $\Delta_1=\Delta_2=\Delta$ \cite{Banados:2024kza}.

\begin{figure}[h]
    \centering
    \begin{tikzpicture}
        \draw[blue,thick] (0,0) circle (2cm);
        \filldraw[color=black,fill=black!25] (0,0) circle (1cm) node{$G_3$};
        \node [right] at (-1.5, 1.0) {${K}_{\Delta_1}$};
        \draw (-1.73,1) node[left]{$\vec{y}_1$} -- (-0.86,0.5) node[right]{$x_1$};
        \draw (0.86,0.5) node[left]{$x_2$} -- (1.73,1) node[right]{$\vec{y}_2$};
        \node [right] at (0.55, 1.0) {${K}_{\Delta_2}$};
        \draw (0,-1) node[above]{$x_3$} -- (0,-2) node[below]{$\vec{y}_3$};
        \node [right] at (0.01, -1.5) {${K}_{\Delta_3}$};
        \filldraw[black] (-1.73,1) circle (1.5pt);
        \filldraw[black] (-0.86,0.5) circle (1.5pt);
        \filldraw[black] (1.73,1) circle (1.5pt);
        \filldraw[black] (0,-1) circle (1.5pt);
        \filldraw[black] (0,-2) circle (1.5pt);
        \filldraw[black] (0.86,0.5) circle (1.5pt);
    \end{tikzpicture}
    \caption{General 3-point function. The blue (outer) circle represents the boundary of AdS, and the shaded region represents general (loop) interactions that connect the bulk points $x_1, x_2, x_3$. \label{fig:3pt}}
\end{figure}
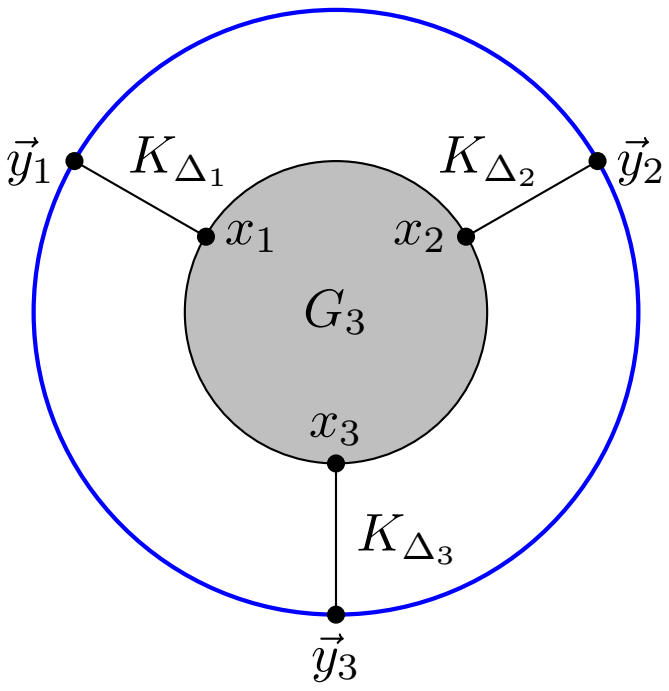

\paragraph{3-point function}  The general 3-point function, see Fig. \ref{fig:3pt}, is given by
\begin{equation}
    I_3(\vec{y}_1,\vec{y}_2,\vec{y}_3) = \int_{x_1}\int_{x_2}\int_{x_3} K_{\Delta_1}(x_1,\vec{y}_1)K_{\Delta_2}(x_2,\vec{y}_2)K_{\Delta_3}(x_3,\vec{y}_3)G_3(x_1,x_2,x_3),
\end{equation}
where $G_3(x_1, x_2, x_3)$ is the amputated bulk 3-point function.

As in the case of 2-point functions, a sequence of changes of integration variables that amount to conformal transformations that map any three points $(\vec{y}_1, \vec{y}_2, \vec{y}_3)$ to $(\infty, \vec{0}, \hat{n})$ suffices to remove all dependence of the integral on the external points, leading to 
\begin{equation}
    I_3(\vec{y}_1,\vec{y}_2,\vec{y}_3) = \frac{C_3}{|\vec{y}_{12}|^{\Delta_1+\Delta_2-\Delta_3}|\vec{y}_{13}|^{\Delta_1+\Delta_3-\Delta_2}|\vec{y}_{23}|^{\Delta_2+\Delta_3-\Delta_1}}\, ,
\end{equation}
with 
\begin{equation} \label{c3}
C_3=\int_{x_1}\int_{x_2}\int_{x_3}c_{\Delta_1} z_1^{\Delta_1}K_{\Delta_2}(x_2,\vec{0})K_{\Delta_3}(x_3,\hat{y}'_{31,21}) G_3(x_1,x_2,x_3)
\end{equation}
This integral appears to depend on the unit vector
$\hat{y}'_{31,21} = (\vec{y}^{\,\prime}_{31}-\vec{y}^{\,\prime}_{21})/|\vec{y}^{\,\prime}_{31}-\vec{y}^{\,\prime}_{21}|
$,
where $\vec{y}^2_{ij}=(\vec{y}_i-\vec{y}_j)^2$ and $\vec{y}{}^{\prime}=\vec{y}/y^2$ is an inversion, but  rotational invariance implies that $C_3$ is a constant.

\paragraph{$4$-point functions} 
The  general 4-point function, see Fig. \ref{fig:4pt}, is given by
\begin{equation} \label{I4}
    I_4(\vec{y}_1,\vec{y}_2,\vec{y}_3,\vec{y}_4) = \int_{x_1} \int_{x_2}\int_{x_3}\int_{x_4}K_{\Delta_1}(x_1,\vec{y}_1)K_{\Delta_2}(x_2,\vec{y}_2)K_{\Delta_3}(x_3,\vec{y}_3)K_{\Delta_4}(x_4,\vec{y}_4)G_4(x_1,x_2,x_3,x_4),
\end{equation}
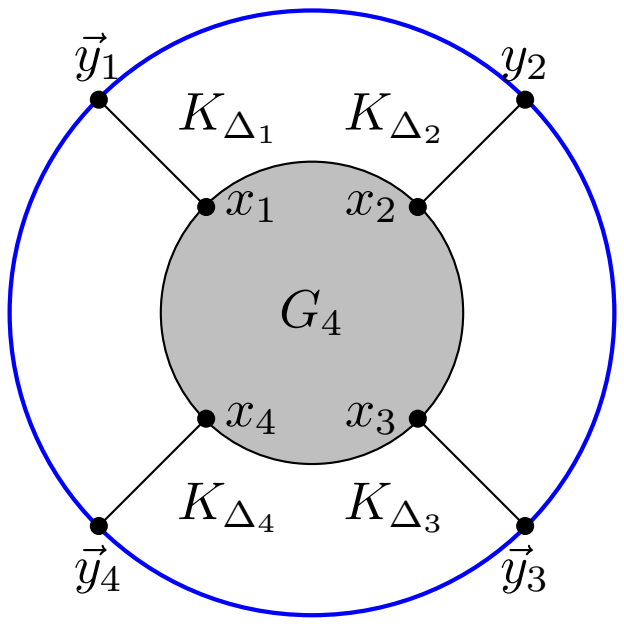
\begin{figure}[h]
    \centering
    \begin{tikzpicture}
        \draw[blue,thick] (0,0) circle (2cm);
        \filldraw[color=black,fill=black!25] (0,0) circle (1cm) node{$G_4$};
        \draw (-1.41,1.41) node[above]{$\vec{y}_1$} -- (-0.7,0.7) node[right]{$x_1$};
          \node [above] at (-0.55, 1.0) {${K}_{\Delta_1}$};
        \draw (0.7,0.7) node[left]{$x_2$} -- (1.41,1.41) node[above]{$y_2$};
        \node [above] at (0.55, 1.0) {${K}_{\Delta_2}$};
        \draw (0.7,-0.7) node[left]{$x_3$} -- (1.41,-1.41) node[below]{$\vec{y}_3$};
         \node [below] at (0.55, -1.0) {${K}_{\Delta_3}$};
        \draw (-0.7,-0.7) node[right]{$x_4$} -- (-1.41,-1.41) node[below]{$\vec{y}_4$};
         \node [below] at (-0.55, -1) {${K}_{\Delta_4}$};
        \filldraw[black] (-1.41,1.41) circle (1.5pt);
        \filldraw[black] (-0.7,0.7) circle (1.5pt);
        \filldraw[black] (0.7,0.7) circle (1.5pt);
        \filldraw[black] (1.41,1.41) circle (1.5pt);
        \filldraw[black] (0.7,-0.7) circle (1.5pt);
        \filldraw[black] (1.41,-1.41) circle (1.5pt);
        \filldraw[black] (-0.7,-0.7) circle (1.5pt);
        \filldraw[black] (-1.41,-1.41) circle (1.5pt);
    \end{tikzpicture}
    \caption{General 4-point function. The blue (outer) circle represents the boundary of AdS, and the shaded region represents general (loop) interactions that connect the bulk points $x_1, x_2, x_3, x_4$. \label{fig:4pt}}
\end{figure}
where $G_4(x_1,x_2,x_3,x_4)$ is the amputated bulk-to-bulk 4-point function. 

We use conformal transformations that map any four points $(\vec{y}_1, \vec{y}_2, \vec{y}_3, \vec{y}_4)$ to $(\infty, \vec{0}, \hat{n}, \vec{x})$. An example of such sequence is the following: we first translate by $\vec{y}_1$,
\begin{equation}
 (\vec{y}_1, \vec{y}_2, \vec{y}_3, \vec{y}_4) \rightarrow
 (\vec{0}, \vec{y}_{21}, \vec{y}_{31}, \vec{y}_{41})\, ,
\end{equation}
then we invert,
\begin{equation}
(\vec{0}, \vec{y}_{21}, \vec{y}_{31}, \vec{y}_{41}) \rightarrow (\infty, \vec{y}^{\ \prime}_{21}, \vec{y}^{\ \prime}_{31}, \vec{y}^{\ \prime}_{41})\, ,    
\end{equation}
we translate by $\vec{y}^{\ \prime}_{21}$,
\begin{equation}
(\infty, \vec{y}^{\ \prime}_{21}, \vec{y}^{\ \prime}_{31}, \vec{y}^{\ \prime}_{41}) \rightarrow
(\infty, \vec{0}, \vec{y}^{\ \prime}_{31}-\vec{y}^{\ \prime}_{21},\vec{y}^{\ \prime}_{41}-\vec{y}^{\ \prime}_{21})\, , 
\end{equation}
we rescale by $|\vec{y}^{\ \prime}_{31}-\vec{y}^{\ \prime}_{21}|$,
\begin{equation}
 (\infty, \vec{0}, \vec{y}^{\ \prime}_{31}-\vec{y}^{\ \prime}_{21}, \vec{y}^{\ \prime}_{41}-\vec{y}^{\ \prime}_{21}) \rightarrow  
 (\infty, \vec{0}, \hat{y}^{\ \prime}_{31, 21}, \frac{\hat{y}'_{41,21}}{\sqrt{v}})
\end{equation}
where $\hat{y}'_{ij,kl}$ is the unit vector of $\vec{y}^{\,\prime}_{ij}-\vec{y}^{\,\prime}_{kl}$ and $v$ is a function of the two conformal cross-ratios,
\begin{equation} \label{eq: cross-ratios}
     u = \frac{y_{12}^2y_{34}^2}{y_{13}^2y_{24}^2}\,,\hs 
     v = \frac{y_{14}^2y_{23}^2}{y_{13}^2y_{24}^2}\,,
\end{equation}
Thus, we have indeed managed to map $(\vec{y}_1, \vec{y}_2, \vec{y}_3, \vec{y}_4)$ to $(\infty, \vec{0}, \hat{n}, \vec{x})$ with $\hat{n} = \hat{y}^{\ \prime}_{31, 21}$ and $\vec{x}=\hat{y}'_{41,21}/\sqrt{v}$. Lorentz (rotational in Euclidean space) invariance then implies that any Lorentz invariant function will only depend on the inner products, and thus it will be a function of $|x|$ and $\hat{n} \cdot \vec{x}$, which in our case are $1/\sqrt{v}$ and $\hat{y}'_{31,21}\cdot\hat{y}'_{41,21} = (1+v-u)/(2\sqrt{v})$. 

The integral $I_4$ can be processed by a sequence of changes of variables that amount to the above transformations (see \cite{Banados:2024kza} for the details) yielding,
\begin{equation} \label{I4_1}
    I_4 = \frac{u^{\Delta_{34}^{(4)}}v^{\Delta_{14}^{(4)}-\Delta_4}}{\underset{i<j}\prod (y^2_{ij})^{\Delta_{ij}^{(4)}}}\int_{x_1}\dotsm\int_{x_4}c_{\Delta_1}z_1^{\Delta_1}K_{\Delta_2}(x_2,\vec{0})K_{\Delta_3}(x_3,\hat{y}'_{31,21})K_{\Delta_4}\left(x_4,\frac{\hat{y}'_{41,21}}{\sqrt{v}}\right)G_4(x_1,\dotsc,x_4)\,.
\end{equation}
where 
\begin{equation}
   \Delta_{ij}^{(4)} = \hat{\Delta}_{ij}^{(4)} + \delta^{(4)}_{ij}, \quad \hat{\Delta}_{ij}^{(4)} =  \frac{1}{n-2}\left(\Delta_i+\Delta_j-\frac{\Delta_T}{n-1}\right), \qquad i<j \, . 
\end{equation}
where $\Delta_T = \sum \Delta_i$ and $\delta^{(n)}_{ij}$ is a symmetric hollow matrix ({\it i.e.} symmetric with zeros on the diagonal) satisfying the homogeneous linear equations:  
\begin{equation}
\sum_{j=1}^4 \delta^{(4)}_{ij} =0, \qquad i=1,2,3,4. 
\end{equation}
Equation \eqref{I4_1} is valid for any choice of $\delta_{ij}^{(4)}$. Thus, we find that the 4-point Witten diagram takes the form of the CFT 4-point function
\begin{equation}\label{I4v1}
    I_4 = \frac{u^{\Delta_{34}^{(4)}}v^{\Delta_{14}^{(4)}-\Delta_4}}{\underset{i<j}\prod (y^2_{ij})^{\Delta_{ij}^{(4)}}}f_{\Delta_1,\Delta_2,\Delta_3,\Delta_4}\left(\frac{1}{\sqrt{v}},\frac{1+v-u}{2\sqrt{v}}\right)\,.
\end{equation}
where $f_{\Delta_1,\Delta_2,\Delta_3,\Delta_4}$ is a function of two variables (given by the integral in \eqref{I4_1}).

In the discussion so far, we considered a specific subset of the 4 points to map to $0, \infty$ and $\hat{n}$, but any choice would be as good. For example, consider performing the mapping $(\vec{y}_1,\vec{y}_2,\vec{y}_3,\vec{y}_4)\rightarrow(\vec{0},\infty,\hat{n},\vec{x})$. Following the same steps leads to
\begin{equation}\label{I4v2}
    I_4 = \frac{u^{\Delta_{34}^{(4)}}v^{\Delta_{14}^{(4)}}}{\underset{i<j}\prod (y^2_{ij})^{\Delta_{ij}^{(4)}}}\int_{x_1}\dotsm\int_{x_4}K_{\Delta_1}(x_1,\vec{0})c_{\Delta_2}z_2^{\Delta_2}K_{\Delta_3}(x_3,\hat{y}'_{32,12})K_{\Delta_4}(x_4,\sqrt{v}\,\hat{y}'_{42,12})G_4(x_1,\dotsc,x_4)\,.
\end{equation}
The remaining integral is a function of $\sqrt{v}$ and $\hat{y}'_{32,12}\cdot\hat{y}'_{42,12} = (1+v-u)/(2\sqrt{v})$ (same as before), then
\begin{equation}
    I_4 = \frac{u^{\Delta_{34}^{(4)}}v^{\Delta_{14}^{(4)}}}{\underset{i<j}\prod (y^2_{ij})^{\Delta_{ij}^{(4)}}}g_{\Delta_1,\Delta_2,\Delta_3,\Delta_4}\left(\sqrt{v},\frac{1+v-u}{2\sqrt{v}}\right)\,,
\end{equation}
for a function $g$ which in general is different from $f$. Since $I_4$ is the same as before, one has a relation between $f$ and $g$
\begin{equation}
    v^{-\Delta_4}f_{\Delta_1,\Delta_2,\Delta_3,\Delta_4}\left(\frac{1}{\sqrt{v}},\frac{1+v-u}{2\sqrt{v}}\right) = g_{\Delta_1,\Delta_2,\Delta_3,\Delta_4}\left(\sqrt{v},\frac{1+v-u}{2\sqrt{v}}\right)\,.
\end{equation}
Similar relations can be obtained comparing different mappings.

When the Witten diagrams have symmetry, more constraining relations can be found. Consider for instance diagrams exhibiting symmetry in $x_1$ and $x_2$
\begin{equation}
    G_4(x_1,x_2,\dotsc) = G_4(x_2,x_1,\dotsc).
\end{equation}
Relabeling $x_1\leftrightarrow x_2$ in the definition of $g$ one has $g_{\Delta_1,\Delta_2,\Delta_3,\Delta_4} = f_{\Delta_2,\Delta_1,\Delta_3,\Delta_4}$, then from the relation above
\begin{equation} \label{crossing}
    v^{-\Delta_4}f_{\Delta_1,\Delta_2,\Delta_3,\Delta_4}\left(\frac{1}{\sqrt{v}},\frac{1+v-u}{2\sqrt{v}}\right) = f_{\Delta_2,\Delta_1,\Delta_3,\Delta_4}\left(\sqrt{v},\frac{1+v-u}{2\sqrt{v}}\right)\,.
\end{equation}
The symmetry in the diagram allowed us to derive a relation for the function $f$ itself. We identify this relation as the invariance of $I_4$ under the crossing $(\vec{y}_1,\Delta_1)\leftrightarrow(\vec{y}_2,\Delta_2)$. Indeed, under such crossing
\begin{equation}
    u \rightarrow \frac{u}{v}\,,\hs v \rightarrow \frac{1}{v},
\end{equation}
and invariance of $I_4$ under the replacement above implies
\begin{align}
    \frac{u^{\Delta_{34}^{(4)}}v^{\Delta_{14}^{(4)}-\Delta_4}}{\underset{i<j}\prod (y^2_{ij})^{\Delta_{ij}^{(4)}}}f_{\Delta_1,\Delta_2,\Delta_3,\Delta_4}\left(\frac{1}{\sqrt{v}},\frac{1+v-u}{2\sqrt{v}}\right) &\overset{!}{=} \frac{\left(\frac{u}{v}\right)^{\Delta_{34}^{(4)}}\left(\frac{1}{v}\right)^{\Delta_{24}^{(4)}-\Delta_4}}{\underset{i<j}\prod (y^2_{ij})^{\Delta_{ij}^{(4)}}}f_{\Delta_2,\Delta_1,\Delta_3,\Delta_4}\left(\sqrt{v},\frac{1+v-u}{2\sqrt{v}}\right)\,,\nonumber \\
   \Rightarrow \quad v^{\Delta_{14}^{(4)}-\Delta_4}f_{\Delta_1,\Delta_2,\Delta_3,\Delta_4}\left(\frac{1}{\sqrt{v}},\frac{1+v-u}{2\sqrt{v}}\right) &\overset{!}{=} v^{\Delta_4-\Delta_{24}^{(4)}-\Delta_{34}^{(4)}}f_{\Delta_2,\Delta_1,\Delta_3,\Delta_4}\left(\sqrt{v},\frac{1+v-u}{2\sqrt{v}}\right)\,, \nonumber \\
   \Rightarrow \quad v^{-\Delta_4}f_{\Delta_1,\Delta_2,\Delta_3,\Delta_4}\left(\frac{1}{\sqrt{v}},\frac{1+v-u}{2\sqrt{v}}\right) &\overset{!}{=} f_{\Delta_2,\Delta_1,\Delta_3,\Delta_4}\left(\sqrt{v},\frac{1+v-u}{2\sqrt{v}}\right)\,,
\end{align}
where we used that $\Delta_4 = \Delta_{14}^{(4)}+\Delta_{24}^{(4)}+\Delta_{34}^{(4)}$. This is indeed the relation obtained earlier in \eqref{crossing} by means of different mappings.

\paragraph{$n$-point functions} The discussion generalises straightforwardly to any $n$-point function, see Fig. \ref{fig:npt}, 
\begin{equation}
    I_n(\vec{y}_1,\dotsm,\vec{y}_n) = \int_{x_1}\dotsm\int_{x_n}\prod_{i=1}^n K_{\Delta_i}(x_i,\vec{y}_i)\ G_n(x_1,\dotsm,x_n)\,,
\end{equation}
\begin{figure}[h]
    \centering
    \begin{tikzpicture}
        \draw[blue,thick] (0,0) circle (2cm);
        \filldraw[color=black,fill=black!25] (0,0) circle (1cm) node{$G_n$};
        \draw (-1.41,1.41) -- (-0.7,0.7);
        \draw (-2,0) node[left]{$\vec{y}_1$} -- (-1,0) node[right]{$x_1$};
        \draw (2,0) node[right]{$\vec{y}_n$} -- (1,0) node[left]{$x_n$};
        \node [above] at (-1.5, 0) {${K}_{\Delta_1}$};
        \draw (0.7,0.7) -- (1.41,1.41);
        \node [above] at (1.5, 0) {${K}_{\Delta_n}$};
        \draw[loosely dotted,very thick] (-0.4,1.4) -- (0.4,1.4);
        \draw[loosely dotted,very thick] (-0.4,-1.4) -- (0.4,-1.4);
        \draw (0.7,-0.7) -- (1.41,-1.41);
        \draw (-0.7,-0.7) -- (-1.41,-1.41);
        \filldraw[black] (-1.41,1.41) circle (1.5pt);
        \filldraw[black] (-0.7,0.7) circle (1.5pt);
        \filldraw[black] (-2,0) circle (1.5pt);
        \filldraw[black] (-1,0) circle (1.5pt);
        \filldraw[black] (1,0) circle (1.5pt);
        \filldraw[black] (2,0) circle (1.5pt);
        \filldraw[black] (0.7,0.7) circle (1.5pt);
        \filldraw[black] (1.41,1.41) circle (1.5pt);
        \filldraw[black] (0.7,-0.7) circle (1.5pt);
        \filldraw[black] (1.41,-1.41) circle (1.5pt);
        \filldraw[black] (-0.7,-0.7) circle (1.5pt);
        \filldraw[black] (-1.41,-1.41) circle (1.5pt);
    \end{tikzpicture}
    \caption{General n-point function. The blue (outer) circle represents the boundary of AdS, and the shaded region represents general (loop) interactions that connect the bulk points $x_1,\dotsc,x_n$. \label{fig:npt}}
\end{figure}
One may follow the same steps to establish that $I_n$ 
may be brought to the form of a CFT $n$-point function, see \cite{Banados:2024kza} for the details. 
This is achieved by a sequence of changes of integration variables that amount to isometries that map $(\vec{y}_1,\dotsc,\vec{y}_n)\rightarrow(\infty,\vec{0},\hat{n},\vec{x}_1,\dotsc,\vec{x}_{n-3})$. The final expression depends on a general function of all inner products, {\it i.e.} with $(n-3)$ lengths, $|\vec{x}_1|,\dotsc,|\vec{x}_{n-3}|$, and  $(n-3)(n-2)/2$ angles, which is precisely equal to the number of cross-ratios $(n-3)+(n-3)(n-2)/2 = n(n-3)/2$ \footnote{When $n>d+2$ this is an over-counting because of Gram determinant relations, see for example \cite{Osborn1}.}. Similarly to the discussion above, one may also derive the constraints due to crossing by considering all possible choices of 3 vectors to be mapped to $\infty, \vec{0}$ and $\hat{n}$.

\section{Holographic Renormalization at Loop Order}\label{sec:HRloop}

The AdS/CFT correspondence dictionary \cite{Gubser:1998bc, Witten} relates quantities that are formally divergent. At leading (tree) order in the bulk there are IR divergences due to the infinite volume of the spacetime, which correspond to the usual UV divergences of the QFT at the boundary. To construct a sensible dictionary between both sides these divergences must be renormalized. The relevant object in the bulk at tree level is the renormalized on-shell action $S^\text{Ren}_\AdS$ as a function of the fields parametrizing the boundary conditions. This then acts as a generating functional of connected correlators of primary operators $\mathcal{O}_{\Delta_I}$. The on-shell action is obtained by  evaluating the bulk gravitational action on the solution of the bulk equations of motion.  At subleading (loop) order in the correspondence one also has UV divergences in the bulk coming from quantum corrections, which by the UV/IR connection \cite{Susskind:1998dq} are expected to be mapped to IR divergences in the boundary theory. In this case, to have a sensible dictionary at loop level the relevant object to construct in the bulk is the renormalized on-shell 1PI effective action $\Gamma^\text{Ren}_\AdS$, where bulk solutions are obtained by extremizing the full quantum effective action in AdS: $\delta \Gamma^\text{Ren}_\AdS/\delta\Phi^I = 0$. At tree level $\Gamma_\AdS$ reduces to $S_\AdS$ and one recovers the standard AdS/CFT prescription. The construction of a holographic dictionary that is valid at the renormalized level is known as holographic renormalization, and it is the purpose of this section to introduce a methodology that is valid to all orders in the bulk loop expansion. In subsection \ref{sec:reg} we present our IR and UV regularization schemes to regulate the corresponding divergences of the bulk theory, while in subsection \ref{sec:ct} we present the counterterms needed to renormalize them. Once regulators and counterterms have been introduced, in subsection \ref{sec:ren1pi} we discuss the construction of the renormalized bulk 1PI effective action, leading to the dictionary with the boundary theory in subsection \ref{sec:ex1pt}.

\subsection{Regularization}\label{sec:reg}

The physics of IR and UV divergences is different and one needs to be able to distinguish between them, which requires separate regulators. Dimensional regularization is often a convenient scheme; however, it regulates both divergences at the same time and one would need to devise a way to separate the two before it can be meaningfully used at loop order in AdS. Of course, if only one type of divergence is present in a given diagram then dimensional regularization can be used unambiguously. Here we aim for a setup that is always valid. The IR regulator is the standard radial cut-off introduced in \cite{Witten, Henningson:1998gx}, while the UV regulator is an AdS-invariant point-splitting method, which we call geodesic point-splitting.
This UV regularization prescription was first introduced in \cite{Bertan:2018khc, Bertan:2018afl}, and we showed in \cite{Banados:2022nhj} that it can be understood as an AdS-invariant point-splitting.

\subsubsection{IR regulator}

Infrared divergences come from the infinite volume of AdS as one approaches its conformal boundary situated at $z=0$ in Poincar\'e coordinates, with $z$ the bulk radial direction. These divergences are present already in the classical action and continue to be present at loop order in the effective action, for instance, through contributions quadratic in the fields which are responsible for quantum corrections to the mass term. We will adopt the usual scheme and regularize the AdS volume by adding a hard cut-off $\varepsilon\ll1$ to the bulk radial direction away from the conformal boundary: $z\geq\varepsilon>0$. In this scheme, subtraction of the infrared divergent terms is performed at the regulated surface $z=\varepsilon$,  after which renormalized quantities are obtained by removing the regulator $\varepsilon\rightarrow0$.
For brevity, we will often use $\int_x\equiv\int_{z\geq\varepsilon}\dd^{d+1}x\sqrt{g}$ to denote the regularized volume element.

\subsubsection{UV regulator}\label{sec:uvreg}

Ultraviolet divergences arise from short-distance singularities due to quantum corrections in AdS and thus they become relevant in the AdS/CFT correspondence at subleading order in the $1/N$ expansion. As the short-distance behavior should be independent of long-distance properties, one expects these divergences to be similar to the corresponding ones in flat space.

The UV-IR connection implies that the bulk UV divergences are mapped to IR divergences in the dual CFT\footnote{Originally, the UV-IR connection \cite{Susskind:1998dq} related UV divergences of the boundary theory with near-boundary IR divergences in the bulk. However, given the relation between the AdS radial coordinate and the RG scale of the dual QFT and the monotonicity properties of RG flows, a UV-IR connection  must also hold in the opposite direction with UV in the bulk and IR in the boundary.}. Now, IR divergences in CFTs do not spoil the conformal invariance of the theory, and conformal invariance in AdS/CFT follows from AdS covariance in the bulk. This suggests one should be able to regularize the UV divergences in the bulk in a way that preserves the AdS symmetry. Here we will show this is indeed possible by explicitly constructing one such regularization scheme: geodesic point-splitting. The bulk-to-bulk propagator $G_\Delta(x_1,x_2)$ is a function of the invariant (chordal) distance $u(x_1,x_2)$ between the two points, and UV divergences come from the coincident point $x_1=x_2$, where $u=0$. The idea of geodesic point-splitting consists in replacing one of the two points in $u$ by a geodesic parameterized by its (Euclidean) proper time $\tau$ that passes through it at $\tau=0$: $x_2\rightarrow x_2(\tau),\ x_2(0)=x_2$. As long as $\tau\neq0$, then $u(x_2,x_2(\tau))\neq0$ and short-distance singularities are effectively regularized, with $\tau$ acting as the regulator. As we will see, from all possible geodesics that pass through the point $x_2$, there is a subset that precisely leaves $u(x_1,x_2(\tau))$ invariant under simultaneous isometry transformations of both points $x_1$ and $x_2$, preserving the AdS covariance in the bulk and hence the conformal invariance at the boundary.

To discuss the UV regulator in more detail we need AdS geodesics. These can be derived from the Lagrangian
\begin{equation}
    L = \frac{\dd s}{\dd \tau} = \frac{1}{z}\sqrt{\left(\frac{\dd z}{\dd\tau}\right)^2+\left(\frac{\dd\vec{x}}{\dd\tau}\right)^2}\,,
\end{equation}
with $z,\vec{x}$ the Poincar\'e coordinates, and $\tau$ the proper time as the affine parameter along the geodesics. The resulting equation for $\vec{x}$ can be recast in the form
\begin{equation}
    \frac{\dd\vec{x}}{\dd\tau} = \frac{\vec{A}z}{\sqrt{1-A^2z^2}}\left|\frac{\dd z}{\dd\tau}\right|\,,
\end{equation}
where $\vec{A}$ is an integration constant. Integrating it directly between $\tau=0$ and some $\tau>0$
\begin{equation}
    \vec{x}-\vec{x}_0 = \pm\frac{\vec{A}}{A^2}\left(\sqrt{1-A^2z_0^2}-\sqrt{1-A^2z^2}\right)\,,
\end{equation}
where $(z_0, \vec{x}_0)$ is the position at $\tau=0$, and the upper and lower signs correspond respectively to positive and negative values of the velocity $\dd z/\dd \tau$ at $z=z_0$.
The expression for $z$ as a function of $\tau$ is more easily derived from the line element, leading to the equation
\begin{equation}
    \frac{1}{z\sqrt{1-A^2z^2}}\left|\frac{\dd z}{\dd\tau}\right| = 1\,,
\end{equation}
which integrates to
\begin{equation}\label{zgeodesic}
    z = \frac{z_0}{\cosh\tau\mp\sinh\tau\sqrt{1-A^2z_0^2}}\,.
\end{equation}
Replacing this result back in the expression for $\vec{x}$ we obtain,
\begin{equation}\label{xgeodesic}
    \vec{x} = \vec{x}_0+\frac{z_0^2\sinh\tau\vec{A}}{\cosh\tau\mp\sinh\tau\sqrt{1-A^2z_0^2}}\,.
\end{equation}
Equations \eqref{zgeodesic} and \eqref{xgeodesic} constitute an infinite family of geodesics $x=(z,\vec{x})$ in AdS parameterized by $\tau$, one for each value and direction of $\vec{A}$, that pass through the point $x_0=(z_0,\vec{x}_0)$ at a proper time $\tau=0$. Geodesic point-splitting consists in replacing one of the points in $u(x_1,x_2)=(x_1-x_2)^2/(2z_1z_2)$, say $x_2$, by such geodesics resulting in the expression
\begin{align}
    u\left(x_1,x_2(\tau)\right) =&\, -1+\cosh\tau\left[1+u(x_1,x_2)\right]\nonumber\\
    &-\frac{\sinh\tau}{2z_1z_2}\left(2z_2^2\vec{A}\cdot(\vec{x}_1-\vec{x}_2)\pm\sqrt{1-A^2z_2^2}\left[z_1^2-z_2^2+(\vec{x}_1-\vec{x}_2)^2\right]\right)\,.
\end{align}
The first two terms are invariant under AdS isometries; however, in general the last term breaks AdS invariance for arbitrary geodesics connecting the points $x_2$ and $x_2(\tau)$, encoded in this term by $\vec{A}$. A sufficient condition for AdS invariance is that the last term vanishes. This is achieved by
\begin{equation}\label{specgeod}
    \vec{A} = \mp\frac{\text{sign}\left[\hat{n}\cdot(\vec{x}_1-\vec{x}_2)\right]\left[z_1^2-z_2^2+(\vec{x}_1-\vec{x}_2)^2\right]}{\sqrt{\left[z_1^2-z_2^2+(\vec{x}_1-\vec{x}_2)^2\right]^2+4z_2^2\left[\hat{n}\cdot(\vec{x}_1-\vec{x}_2)\right]^2}}\frac{\hat{n}}{z_2}\,,
\end{equation}
where $\hat{n}$ is a unit vector pointing in the direction of $\vec{x}_2(\tau)-\vec{x}_2$.
Note that this value of $\vec{A}$ still represents infinitely many possible geodesics, namely one for each direction $\hat{n}$ which can be arbitrarily chosen. For $d>1$, a simple choice is where the regulated position $x_2(\tau)$ is placed perpendicular to the line of $\vec{x}_1$ and $\vec{x}_2$: $\hat{n}\cdot(\vec{x}_1-\vec{x}_2)=0$, resulting in the geodesic
\begin{equation}
    \vec{A} = \frac{\hat{n}}{z_2}\,,\hs x_2(\tau)=\left(\frac{z_2}{\cosh\tau},\ \vec{x}_2+z_2\tanh\tau\,\hat{n}\right)\,.
\end{equation}
The class of geodesics described by \eqref{specgeod} allows us then to define a regularized version of the chordal distance
\begin{equation}
    u_\tau(x_1,x_2) \equiv u\left(x_1,x_2(\tau)\right) = -1+\cosh\tau\left[1+u(x_1,x_2)\right]\,,
\end{equation}
which manifestly preserves invariance under AdS isometries that act simultaneously on $x_1$ and $x_2$. At coincident points: $u_\tau(x_2,x_2) = -1+\cosh\tau>0$, and the regularized distance is strictly greater than 0, as expected. One might be worried that $u_\tau$ may vanish for non-trivial values of $x_1,x_2,\tau$ producing a singularity elsewhere.  However, solving for $u_\tau=0$ one finds the condition $1+u=1/\cosh\tau$. Since $u\geq0$ and $\cosh\tau>1$ for $\tau>0$, the LHS is equal to or greater than 1 while the RHS is always less than 1, implying the condition is never met. The only possibility to have $u_\tau=0$ is when $\tau=0$, corresponding simply to the original singularity at $u=0$.

Geodesic point-splitting further allows us to define a regularized bulk-to-bulk propagator. The propagator being a function of $u(x_1,x_2)$ can be regularized by replacing this quantity by its regularized version $u_\tau(x_1,x_2)$, a procedure that is valid at the level of perturbation theory and Witten diagrams. In terms of $\xi=1/(1+u)$, the regularized propagator becomes a function of $\xi_\tau\equiv1/(1+u_\tau) = \xi/\cosh\tau$. We define then the regularized version of $G_\Delta(\xi)$ by
\begin{equation}
    G_{\tau,\Delta}(\xi) \equiv G_\Delta(\xi_\tau)\,,\hs\xi_\tau = \frac{\xi}{\cosh\tau}\,.
\end{equation}
Divergences come from the coincident point $\xi=1$. For $\tau>0$, $\xi_\tau$ is strictly less than 1 and short-distance singularities coming from the bulk propagator are regularized in an AdS-invariant way. For small $\tau$ the regulated $\xi_\tau$ becomes $\xi_\tau=\xi/(1+\epsilon)$ with $\epsilon=\tau^2/2$, and we recover the scheme used in \cite{Bertan:2018khc, Bertan:2018afl}.
This discussion suffices for perturbative bulk computations: one may check (and we will do so explicitly later on) that using regularized propagators is sufficient to regulate loop diagrams. 

The derivation we presented here makes manifest that this is a bulk
UV regulator. We will now present a different characterization of
the regularized propagator that also makes manifest its geometric
interpretation and its connection, via the holographic UV/IR
correspondence, to a boundary IR cut-off.
Note that formulas \eqref{zgeodesic} and \eqref{xgeodesic} for geodesics can also be seen to define a coordinate system in AdS, with the bulk point $(z,\vec{x})$ expressed in the variables $(\tau,\vec{A})$ around the reference point $(z_0,\vec{x}_0)$. In other words, we label the spacetime points by the geodesic that connects them to $(z_0,\vec{x}_0)$, labeled by $\vec{A}$ and the value of the affine parameter required to go to this point along this geodesic.
We will refer to these coordinates as geodesic coordinates. Introducing 
$\xi$ and $\psi$ via $\cosh\tau=1/\xi$ and $Az_0=\sin\psi$ with $\xi\in[0,1]$ and $\psi\in[0,\pi]$, we can relate the original Poincar\'{e} coordinates $(z, \vec{x})$ to the new coordinates $(\xi, \psi, \hat{n})$ via
\begin{align}\label{geodcoord}
    z &= \frac{z_0\xi}{1 - \cos\psi\sqrt{1-\xi^2}}\,,\\
    \vec{x} &= \vec{x}_0+\frac{z_0\sin\psi\sqrt{1-\xi^2}}{1-\cos\psi\sqrt{1-\xi^2}}\hat{n}\,, \nonumber
\end{align}
One can invert these relations to express $(\xi,\psi)$ in terms of $(z,|\vec{x}|)$
\begin{equation} \label{xigeod}
    \xi=\frac{2zz_0}{z^2+z_0^2+(\vec{x}-\vec{x}_0)^2}\,,
    \qquad
    \cot\psi=
    \frac{z^2-z_0^2+(\vec{x}-\vec{x}_0)^2}
    {2z_0|\vec{x}-\vec{x}_0|}\,.
\end{equation}
It follows from \eqref{xigeod} that $\xi$ is the chordal distance between the reference point $x_0$ and the point $x$.

In geodesic coordinates and by writing $\hat{n}$ in spherical coordinates, the AdS line element takes the simple form
\begin{align}
    \dd s^2 &= \frac{\dd\xi^2}{\xi^2(1-\xi^2)}+\frac{(1-\xi^2)}{\xi^2}\left(\dd\psi^2+\sin^2\psi\,\dd\Omega_{d-1}^2\right)\,, \nonumber \\
    &= \frac{\dd\xi^2}{\xi^2(1-\xi^2)}+\frac{(1-\xi^2)}{\xi^2}\dd\Omega_d^2\,,
\label{eq: xi_metric}
\end{align}
independent of the reference point $x_0=(z_0,\vec{x}_0)$, as expected for a homogeneous symmetric space. This metric can be seen to parametrize AdS space as a foliation of $d$-spheres, where $\xi$ acts as the bulk radial direction with the conformal boundary at $\xi=0$ and the center of AdS at $\xi=1$. From \eqref{xigeod}, one can see that these two regions correspond to taking the point $x_0$ as our center, with the conformal boundary reached once one is infinitely far from it. Thus, the independence of the metric from $x_0$ is equivalent to the statement that in AdS taking any point as its center is a valid choice. Note that the metric can be brought into a more familiar form by reparametrizing the radial coordinate by $\xi = 4\rho/(4+\rho^2)$, resulting in the line element
\begin{equation} \label{eq: FG}
    \dd s^2 = \frac{1}{\rho^2}\left[\dd\rho^2+\left(1-\frac{\rho^2}{4}\right)^2\dd\Omega_d^2\right]\,.
\end{equation}
This is a standard representation of AdS in a Fefferman--Graham coordinate system when the boundary conformal structure is represented by the standard metric on a unit $d$-sphere. Another useful change of variables is to set $\rho=2e^{-r}$,
where $r\geq 0$ is the geodesic distance from $x_0$. This takes \eqref{eq: FG} to
\begin{equation} \label{eq: geod_polar}
    ds^2 = dr^2 + \sinh^2 r d \Omega^2_d\, .
\end{equation}

The Laplacian in geodesic coordinates takes the form
\begin{equation}
    \Box = \frac{1}{\sqrt{g}}\partial_\mu(\sqrt{g}g^{\mu\nu}\partial_\nu) = \Box_\xi + \frac{\xi^2}{1-\xi^2}\Box_{S^d}\,,
\end{equation}
with $\Box_{S^d}$ the angular part constructed from the metric of a unit $d$-sphere, and
\begin{equation}\label{boxxi}
    \Box_\xi = \xi^2(1-\xi^2)\partial_\xi^2+(1-d-2\xi^2)\xi\partial_\xi\,.
\end{equation}
We are interested in the bulk-to-bulk propagator. It corresponds to the Green's function of the wave operator $-\Box+m^2$ in AdS, which in geodesic coordinates can be formulated as
\begin{equation}
    \left(-\Box_\xi-\frac{\xi^2}{1-\xi^2}\Box_{S^d}+m^2\right)G_\Delta(\xi,\vec{\Omega};\xi',\vec{\Omega}\pr) = \frac{1}{\sqrt{g}}\delta(\xi-\xi')\delta(\vec{\Omega}-\vec{\Omega}\pr)\,,
\end{equation}
where $\vec{\Omega}$ are the angular coordinates on the unit $d$-sphere. 
In principle, one can solve this equation by expanding $G_\Delta$ in eigenfunctions of $\Box_{S^d}$ (spherical harmonics) and then solving the resulting radial equation for $\xi$. However, one can simplify the calculation by exploiting the fact that the propagator is an AdS bi-scalar in $(\xi,\vec{\Omega})$ and $(\xi',\vec{\Omega}\pr)$, and as explained above $\xi$ itself is the bi-scalar $\xi(x,x_0)$ (chordal distance) when expressed in Poincar\'e coordinates. Since there is only one independent bi-scalar function of two points, this implies one can always write the propagator as $G_\Delta(\xi(x,x_0))$, independent of $\vec{\Omega}(x,x_0)$ (which is not a bi-scalar, otherwise it would be expressible in terms of $\xi$). Thus, the analysis of the Green's equation is simplified by changing variables to $x,x_0$, allowing us to completely drop the angular part of the Laplacian and focusing only in its spherically symmetric piece
\begin{equation}\label{greeneq}
    (-\Box_\xi+m^2)G_\Delta(\xi(x,x_0)) = \frac{1}{\sqrt{g}}\delta(x-x_0)\,.
\end{equation}
A complete derivation of the propagator from this equation is given in appendix \ref{app:bareprop}. This discussion parallels that of the derivation of the 
Green's function in flat space and spherical coordinates, since the radial coordinate $r$ also happens to be the Euclidean bi-scalar $r(\vec{x},\vec{x}_0)=|\vec{x}-\vec{x}_0|$ of flat space, and thus one can express the propagator solely in terms of this variable, with the equation for $G(r(\vec{x},\vec{x}_0))$ corresponding only to the radial part of the full Laplacian.

The regularized bulk-to-bulk propagator is a function of $\xi_\tau=\xi/\cosh\tau$. 
Having derived the equation for the bare propagator in terms of $\xi$ we can now present a differential equation whose solution is the regularized propagator. 
Indeed, one can proceed by replacing $\xi$ by $\xi_\tau$ in \eqref{greeneq}
\begin{equation}
    (-\Box_\xi+m^2)\ \rightarrow\ c(\xi,\tau)(-\Box_{\xi_\tau}+m^2)\,,
\end{equation}
with $\Box_{\xi_\tau}$ corresponding to \eqref{boxxi} with $\xi \to \xi_\tau$, and $c(\xi,\tau)$ a factor (to be determined shortly) which should be regular in $0<\xi<1$. Requiring the regularized radial differential operator to be formally symmetric with respect to the original AdS measure, away from the reference point, fixes the \(\xi\)-dependence of this factor up to a constant,
\begin{equation}
    c(\xi,\tau) = c(\tau)\sqrt{\frac{g_{\xi_\tau}}{g_\xi}}\,,\hs \sqrt{g_\xi} = \frac{(1-\xi^2)^\frac{d-1}{2}}{\xi^{d+1}}\,,
\end{equation}
where $\sqrt{g_\xi}$ is the radial part of the determinant $\sqrt{g}$ in geodesic coordinates. Further imposing $c(0)=1$ for the remaining constant ensures the deformed Green's equation reduces to the original one for vanishing regulator $\tau$, with its solutions continuously connected to $G_\Delta(\xi)$. The regularized equation of interest is
\begin{equation}\label{defgreeneq}
    c(\tau)\sqrt{\frac{g_{\xi_\tau}}{g_\xi}}(-\Box_{\xi_\tau}+m^2)G_{\tau,\Delta}(\xi(x,x_0)) = \frac{1}{\sqrt{g}}\delta(x-x_0)\,,\hs c(0)=1\,.
\end{equation}
The solution to this equation has been worked out in complete detail in \ref{app:regprop}. By construction, it is precisely proportional to $G_\Delta(\xi_\tau)$ with its normalization constant depending on the value of $c(\tau)$, with the case $G_{\tau,\Delta}(\xi) = G_\Delta(\xi_\tau)$ corresponding to the special value given in \eqref{ctaunorm}. Equation \eqref{defgreeneq} is understood in the weak divergence-form sense specified in Appendix \ref{app:regprop}. Although the construction involves a choice of reference point \(x_0\), the homogeneity of AdS ensures that the equations associated with different choices of \(x_0\) are related by AdS isometries. The resulting regularized propagator is an AdS-invariant biscalar.

The regularized Green's equation \eqref{defgreeneq} also makes manifest the
geometric interpretation of the regulator. Indeed, as shown in
Appendix \ref{app:regprop}, upon changing integration variable from $\xi$ to
$\xi_\tau$, the weak form of the regularized Green's equation takes
the form of the usual radial equation integrated over the truncated
radial range
\begin{equation}
    0\leq\xi_\tau\leq\frac{1}{\cosh\tau}\,.
\end{equation}
In terms of the geodesic radial coordinate introduced in \eqref{eq: geod_polar},
this corresponds to
\begin{equation}
    \cosh r_\tau=\cosh\tau\cosh r\,,\qquad r_\tau\geq\tau\,,
\end{equation}
while in the Fefferman--Graham coordinates of \eqref{eq: FG} it corresponds
to $\rho_\tau\leq 2e^{-\tau}$. The normalization of the Green's
function is then determined by the flux through the inner boundary.
Thus, as with the bulk IR regulator $\varepsilon$, the bulk UV
regulator $\tau$ may be geometrized, but now by cutting off the deep
interior of AdS in coordinates adapted to one of the arguments of
the propagator. Since the reference point may be chosen arbitrarily,
the prescription preserves AdS isometries. The UV/IR
connection then provides an interpretation of this bulk UV
regulator as an IR cut-off from the boundary perspective.

\subsection{Counterterms}\label{sec:ct}

The bulk theory is a function of the bare sources $\varphi_{B(0)}^I(\vec{x})$ that parametrize the boundary conditions for the fields $\Phi^I(x)$, and a number of bare couplings $p_B^i$ that describe their masses and interactions. As discussed in the previous section, this theory will in general be divergent and we will regulate the infrared divergences by adding a hard cut-off to the bulk radial direction while for ultraviolet divergences we will adopt a geodesic point-splitting scheme, introducing the IR and UV regulators $\varepsilon$ and $\tau$ respectively. At the classical level, a boundary counterterm $B[\Phi^I;p_B^i;\varepsilon]$ located at the regulated surface $z=\varepsilon$ suffices to absorb all divergences of the bulk theory\footnote{While counterterms were originally introduced in order for the on-shell action to be finite \cite{Henningson:1998gx, Henningson:1998ey,Balasubramanian:1999re, deHaro:2000vlm,Papadimitriou:2004ap,Kostas}, they are more fundamentally required for the (appropriate) variational problem to be well-posed \cite{Papadimitriou:2005ii, Andrade:2006pg}; they depend only on data required to set up the variational problem and as such they are off-shell data. The explicit form of the counterterms may be obtained 
using the solution of the field equations near the conformal boundary, either by following the steps outlined in \cite{Kostas} or by using the radial Hamiltonian formalism of \cite{Papadimitriou:2004ap}.}; however, at loop order, when one also has divergences in the deep interior of AdS this is no longer the case. As usual for QFTs, we will absorb these by also introducing $Z$-factors for the bare bulk parameters\footnote{In certain cases one needs to consider more general $Z^I$ factors to allow for source mixing between operators. In fact, already at tree level one needs to consider such mixing to renormalize a certain class of 3- and higher-point functions \cite{Bzowski:2015pba}}
\begin{equation}
    \varphi_{B(0)}^I(\vec{x}) = Z^I(\varepsilon,\tau)\varphi_{(0)}^I(\vec{x})\,,\hs p_B^i = Z^i(\varepsilon,\tau)p^i\,,
\end{equation}
which, in principle, may depend on both regulators. Source counterterms are expected for bulk fields receiving mass renormalization: since bulk masses are directly related to conformal dimensions at the boundary, sources of operators must renormalize to account for the corrected dimensions, implying (as we will see) an $\varepsilon$-dependence in the factors $Z^I$.

\subsection{Renormalized 1PI effective action}\label{sec:ren1pi}

Having introduced regulators and counterterms, the next step is to obtain the renormalized on-shell 1PI effective action in the bulk, and consequently the exact holographic 1-point functions. The theory on AdS is often given in terms of a bare action $S_\AdS[\Phi^I;p_B^i]$ depending on the off-shell fields $\Phi^I$ and their bare couplings $p_B^i$, which in turn defines the (Euclidean\footnote{The results may be generalized to Lorentzian signature following \cite{Skenderis:2008dh, Skenderis:2008dg}.}) gravitational path integral
\begin{equation}\label{zads}
    Z_\AdS[\varphi_{B(0)}^I;p_B^i] = \int_{\Phi^I\sim\varphi_{B(0)}^I}\hspace{-0.8cm}\DD\Phi^I\ e^{-S_\AdS[\Phi^I;p_B^i]}\,,
\end{equation}
as a functional of the boundary conditions $\varphi_{B(0)}
^I$ for the bulk fields. Introducing bulk sources $J_I$ for the fields $\Phi^I$, the generating functional of connected graphs is given by $W_\AdS[J_I] = -\ln Z_\AdS[J_I]$.  The effective action is obtained from $W_\AdS[J_I]$ by a Legendre transform
\begin{equation}\label{effLT}
    \Gamma_\AdS[\Phi^I] = W_\AdS[J_I]-\int\dd^{d+1}x\sqrt{g}\ J_I(x)\Phi^I(x)\,,
\end{equation}
which trades the variable $J_I$ for $\Phi^I$. Since $W_\AdS[J_I]$ is independent of $\Phi^I$ and $\Gamma_\AdS[\Phi^I]$ independent of $J_I$, one has the variations
\begin{equation}\label{eq: Gammaeqn}
    \frac{\delta W_\AdS[J_I]}{\delta J_I} = \Phi^I\,,\hs\frac{\delta\Gamma_\AdS[\Phi^I]}{\delta\Phi^I}=-J_I\,. 
\end{equation}
The first equation gives an implicit relation $\Phi^I=\Phi^I[J_I]$ which may be inverted to obtain $J_I=J_I[\Phi^I]$ and substituted back into \eqref{effLT}. This step can be carried out perturbatively (as we will illustrate in later sections) and results  
in a perturbative construction of $\Gamma_\AdS$ as a function of $\Phi^I$ in terms of loop corrections around the classical action $S_\AdS$. Loop corrections are weighted by $\hbar$, which appears as a factor $1/\hbar$ in front of the action in \eqref{zads}. We work in natural units, $\hbar=1$. In standard supergravity normalization the overall factor in the action is $1/(16\pi G)$, where $G$ is Newton's constant, so $16\pi G$ plays the role of $\hbar$ in the loop expansion.
In the usual large-$N$ gauge-theory examples, the factor $1/(16\pi G)$ is proportional to $N^2$ (see, for example, section 2 of \cite{Bianchi:2001de}). Then bulk loop corrections correspond to $1/N^2$ non-planar corrections in the dual CFT.

In AdS/CFT, the correspondence involves the partition function in the presence of non-trivial boundary conditions but with no bulk sources turned on, as in \eqref{zads}. We can still proceed to compute the effective action by adding sources to $Z_\AdS$ and follow the steps above,  but at the end we should set the sources to zero. One ends up with  $\Gamma_\AdS[\Phi^I]$ in terms of now on-shell fields $\Phi^I$ that satisfy the equations of motion, 
\begin{equation}\label{eq: Gammaeqn0}
    \frac{\delta\Gamma_\AdS}{\delta\Phi^I}=0\, ,  
\end{equation}
where this equation comes from setting $J_I=0$ in \eqref{eq: Gammaeqn}. At tree level,
$\Gamma_\AdS=S_\AdS$, and one recovers the standard AdS/CFT prescription, where one is instructed to compute the on-shell value of the action. We now find that the same prescription is valid to all orders in the bulk loop expansion provided we replace the classical action by the effective action.

Equivalently, one may construct the effective action directly from \eqref{zads} without the addition of bulk sources using the method of background fields \cite{Abbott:1981ke}. This method consists in expanding the bulk fields $\Phi^I$ into a background part $\phi^I$ and a quantum fluctuation $h^I$: $\Phi^I=\phi^I+h^I$. In principle, any split into background and fluctuating parts is valid, and indeed the theory is invariant under $\delta \phi^I = f^I, \ \delta h^I= - f^I$, for arbitrary $f^I$. The choice usually made in the literature is to take $\phi^I$ as a solution of the classical theory: $\delta S_\AdS/\delta\phi^I=0$. Different choices lead to different-looking intermediate results, but upon suitable resummation all choices lead to the same final results. The choice which is simplest is to expand around the true extremum of the full theory, {\it i.e.} $\delta\Gamma_\AdS/\delta\phi^I = 0$, instead of a classical solution.  This choice also has the advantage of allowing the direct identification of the background fields $\phi^I$ with the on-shell fields \eqref{eq: Gammaeqn0} obtained from the Legendre transform method. In this decomposition, the $\phi^I$ only appear as external lines with the internal loops involving only  the fluctuating fields $h^I$. Therefore, in this expansion the boundary conditions $\varphi^I_{B(0)}$ for the bulk fields $\Phi^I$ are carried by the background fields $\phi^I$. All this can then be summarized by using as variables
\begin{equation}
    \Phi^I = \phi^I[\varphi_{B(0)}^I]+h^I\,,\hs\frac{\delta\Gamma_\AdS}{\delta\phi^I} = 0\,,
\end{equation}
where $h^I$ vanish (at the rate of normalizable modes) at the conformal boundary.
Performing this change of variables in \eqref{zads}, one integrates out $h^I$ perturbatively in the small bulk couplings and the effective action is identified from the resulting normalized path integral restricted to 1PI terms in $\phi^I$ \footnote{The background field method often involves terms linear in the quantum fluctuations $h^I$, which, after integration, lead to non-vanishing contributions to the 1-point functions (tadpoles), and, for higher-point functions, to non-1PI terms. Since in the derivation of the effective action one is instructed to restrict the path integral only to 1PI contributions, these terms linear in $h^I$ can be simply discarded or made to vanish exactly by defining a modified action with the tadpoles subtracted: $S_\AdS[\Phi^I]\rightarrow S_\AdS[\Phi^I]-h^I\delta S_\AdS[\phi^I]/\delta\phi^I$.}
\begin{equation}\label{effbfm}
    e^{-\Gamma_\AdS[\varphi_{B(0)}^I;p_B^i]} = \frac{Z_\AdS[\varphi_{B(0)}^I;p_B^i]}{Z_\AdS[0;p_B^i]}\bigg\vert_\text{1PI}\,.
\end{equation}
The bare 1PI effective action, derived either from the Legendre transform or the background field method, is a formal quantity as it suffers from both infrared and ultraviolet divergences. Regularizing these defines the regularized effective action $\Gamma_\AdS^\text{Reg}[\varphi_{B(0)}^I;p_B^i;\varepsilon,\tau]$, and our aim is to cancel the divergences 
by introducing boundary counterterms and $Z$-factors for the bare bulk parameters $\varphi_{B(0)}^I$ and $p_B^i$ as discussed in \ref{sec:ct}, leading to the subtracted effective action,
\begin{equation}\label{subeffact}
    \Gamma_\AdS^\text{Sub}[\varphi_{(0)}^I;p^i+\Pi^i;F;\varepsilon,\tau] = \Gamma_\AdS^\text{Reg}[Z^I\varphi_{(0)}^I;Z^ip^i;\varepsilon,\tau]+B[\Phi^I;Z^ip^i;\varepsilon,\tau]\,,
\end{equation}
where the boundary counterterms $B$ should be expressed covariantly in terms of the on-shell fields $\Phi^I$ and the induced metric at the regulated surface $z=\varepsilon$. Here $\Pi^i$ on the LHS denotes the finite contributions that the bulk couplings $p^i$ receive from the loop corrections, after the subtraction of all divergent terms has been made. This subtraction comes with a set of arbitrary constants $F$ that parametrize its scheme-dependence, capturing the fact that subtractions in different schemes may differ by finite terms. %
To fix the scheme-dependent constants $F$ we need to supply renormalization conditions. These could be provided either by comparing the same observable with a string theory computation or via the AdS/CFT by comparing with the dual CFT.
In the absence of reliable renormalization conditions, one may consider combinations of observables that are scheme independent. We discuss the renormalization conditions in section \ref{sec: ren cond}. After this process has been carried out, the renormalized on-shell 1PI effective action is finally obtained by taking the limit of vanishing regulators
\begin{equation}\label{reneffact}
    \Gamma_\AdS^\text{Ren}[\varphi_{\mathcal{R}(0)}^I;p_\mathcal{R}^i] = \lim_{\varepsilon\rightarrow0}\lim_{\tau\rightarrow0}\Gamma_\AdS^\text{Sub}[\varphi_{(0)}^I;p^i+\Pi^i;F; \varepsilon,\tau]\,,
\end{equation}
in terms of renormalized sources $\varphi_{\mathcal{R}(0)}^I$ and renormalized bulk couplings $p_\mathcal{R}^i$. Note the order in which the limits are taken: we first take $\tau\rightarrow0$ with $\varepsilon$ fixed, and at the end remove the IR regulator, $\varepsilon\rightarrow0$. 
In general, dealing first with the UV divergences through the bulk $Z$-factors allows for the construction of an (effective) action in terms of (renormalized) sources and bulk couplings, analogous to the action in the classical case. With the $\tau\rightarrow0$ limit taken, this leads to the correct identification of the asymptotic expansion of the bulk fields, with the remaining IR divergences being the usual boundary divergences present in holography, which are dealt by the boundary counterterm $B$, after which the last limit $\varepsilon\rightarrow0$ may be evaluated. There is an important qualification: when we have integrals that are UV divergent but IR finite, we will perform the computation with the IR regulator set to zero. The reason is that the IR regulator breaks AdS isometries and retaining it would unnecessarily break this symmetry. This issue is further discussed in section \ref{sec:UVintegrals}.

\subsection{Exact 1-point functions}\label{sec:ex1pt}

The standard prescription $W_\CFT=S_\AdS^\text{Ren}$ is modified at loop order to
\begin{equation}
    W_\CFT[\varphi_{\mathcal{R}(0)}^I;\Delta_\mathcal{R}^I,C_\mathcal{R}^{IJK}] = \Gamma_\AdS^\text{Ren}[\varphi_{\mathcal{R}(0)}^I;p_\mathcal{R}^i]\,,
\end{equation}
where the CFT data that define the boundary theory (renormalized dimensions $\Delta_\mathcal{R}^I$ and renormalized OPE coefficients $C_\mathcal{R}^{IJK}$) are expressed in terms of the renormalized bulk data $p_\mathcal{R}^i$. Correlation functions of boundary operators $\mathcal{O}_{\Delta_\mathcal{R}^I}$ dual to the bulk fields $\Phi^I$, are computed by functionally differentiating $\Gamma_\AdS^\text{Ren}$ with respect to the renormalized sources $\varphi_{\mathcal{R}(0)}^I$. The variation of $\Gamma_\AdS^\text{Ren}$ consists of two terms, a bulk term which vanishes by the equations of motion of the fields $\Phi^I$, and a boundary term expressible in terms of the variations $\delta\varphi^I_{\mathcal{R}(0)}$. Correlation functions are computed from this boundary term, starting from the exact holographic 1-point functions in the presence of sources,
\begin{equation}\label{exact1pt}
    \langle\mathcal{O}_{\Delta^I_\mathcal{R}}(\vec{x})\rangle_{\varphi^I_{\mathcal{R}(0)}} = \frac{-1}{\sqrt{g_{(0)}}}\frac{\delta\Gamma_\AdS^\text{Ren}[\varphi_{\mathcal{R}(0)}^I;p_\mathcal{R}^i]}{\delta\varphi_{\mathcal{R}(0)}^I(\vec{x})}\,,
\end{equation}
where $g_{(0)ij}$ is the boundary metric.

To illustrate the method of holographic renormalization at loop order we work out in full detail the renormalization of an interacting scalar field with Dirichlet boundary conditions on a fixed AdS background in section \ref{sec:phi4}. In this case, once the bulk loops have been properly renormalized, the scalar field has an asymptotic expansion of the form
\begin{equation}
    \Phi(x) = z^{d-\Delta_\mathcal{R}}\varphi_{\mathcal{R}(0)}(\vec{x})+\dotsb+z^{\Delta_\mathcal{R}}\varphi_{(2\nu_\mathcal{R})}(\vec{x})+\dotsb\,,
\end{equation}
where $\varphi_{(2\nu_\mathcal{R})}$ is the term that contains (to loop order) the non-trivial information about the boundary correlators. The tree-level mass and coupling $m^2,\lambda$ of the field have been renormalized to the values $m_\mathcal{R}^2,\lambda_\mathcal{R}$, with the conformal dimension $\Delta_\mathcal{R}$ written in terms of the renormalized mass: $\Delta_\mathcal{R}(\Delta_\mathcal{R}-d)=m_\mathcal{R}^2$. The transformation properties of $\varphi_{\mathcal{R}(0)}$ and $\varphi_{(2\nu_\mathcal{R})}$ under conformal transformations 
are precisely those of a source and 1-point function of an operator of dimension $\Delta_\mathcal{R}$. In this example, the variation of the renormalized effective action is found to be
\begin{equation}
    \delta\Gamma_\AdS^\text{Ren}[\varphi_{\mathcal{R}(0)};m_\mathcal{R}^2,\lambda_\mathcal{R}] = -\int\dd^dx\ 2\nu_\mathcal{R}\varphi_{(2\nu_\mathcal{R})}(\vec{x})\delta\varphi_{\mathcal{R}(0)}(\vec{x})\,,
\end{equation}
leading to the exact 1-point function
\begin{equation}
    \langle\mathcal{O}_{\Delta_\mathcal{R}}(\vec{x})\rangle_{\varphi_{\mathcal{R}(0)}} = 2\nu_\mathcal{R}\varphi_{(2\nu_\mathcal{R})}(\vec{x})\,,
\end{equation}
up to local terms in $\varphi_{\mathcal{R}(0)}$ when $\nu_\mathcal{R}=\Delta_\mathcal{R}-d/2\in\mathbb{N}$. The explicit construction of the exact 1-point functions requires working out a number of loop integrals on AdS. These will be analyzed next in section \ref{sec:integrals}, before moving to the concrete example of a scalar $\Phi^4$ theory in section \ref{sec:phi4}.

\section{Bulk integrals}\label{sec:integrals}

Perturbative computations require the ability to compute the integrals that arise in Feynman diagrams. There is considerable literature on how to compute such integrals in flat space. The majority of such computations are done in momentum space, exploiting the translational isometries of flat space. AdS has different isometries and as such flat-space techniques are not well-suited for the computation of AdS integrals. The AdS isometries act geometrically in position space and this suggests that
the computation of Witten--Feynman integrals may be simpler in position space.

The computation of Witten diagrams dates back to the early days of the AdS/CFT correspondence. The early literature 
was mostly limited to tree-level graphs, originally computed by brute force calculations in position space \cite{Freedman0, Freedman1, DHoker:1998ecp, Freedman4, Freedman2, DHoker:1998bqu}. In more recent times,  a variety of different techniques were introduced (in momentum space, Mellin space, spectral/split representations, using embedding and ambient formalisms, conformal bootstrap) each exhibiting different advantages, disadvantages and features, see   \cite{Albayrak:2020isk, Albayrak:2018tam, Albayrak:2019asr, Raju:2010by, Raju:2011mp, Bzowski:2015pba, Bzowski:2020kfw, Bzowski:2019kwd, Penedones:2010ue, Fitzpatrick:2011ia, Rastelli:2016nze, Rastelli:2017udc, Paulos:2011ie, Nandan:2011wc, Rastelli:2019gtj, Chen:2017xdz, Chu:2023pea, Costa:2014kfa, Sleight:2016dba, Bekaert:2015tva, Bekaert:2014cea, Alday:2017gde, Gopakumar:2016wkt, Caron-Huot:2018kta, Henriksson:2017eej, Li:2023azu, Alday:2022lkk} for a (non-exhaustive) list of (relatively) recent treatments of tree-level Witten diagrams. In the last decade or so, there have also been works on Witten diagrams at loop order, also using a variety of methods, see e.g. \cite{Albayrak:2020isk, Chowdhury:2023khl, Chowdhury:2024snc, Bertan:2018afl, Bertan:2018khc, Banados:2022nhj, Banados:2024kza, Carmi:2019ocp, Carmi:2021dsn, Carmi:2024tzj, Yuan:2017vgp, Yuan:2018qva, Cardona:2017tsw, Aharony:2016dwx, Alday:2017xua, Aprile:2017bgs, Aprile:2017qoy, Alday:2017vkk, Alday:2021ajh, Alday:2019nin, Giombi:2017hpr}. Progress, however, has been gradual and one of the main reasons is simply technical: the expressions for the AdS propagators are complicated and this leads to integrals that are difficult to compute. The purpose of this section is to initiate a systematic computation  of loop integrals in AdS in position space. 

There are two main issues that we address in this section. The first is to determine which integrals are finite, and which integrals need a subtraction. This question is crucial for renormalization.
We will do this by establishing suitable power-counting. In our case the integral can diverge in the UV, the IR, or both, so we need different power-counting 
for the two cases.  

The second main issue is to set up a methodology that efficiently uses the AdS isometries in order to facilitate the explicit computation of both divergent and finite parts of the integrals. The divergent part is needed in order to renormalize the theory, and then the finite part enters in the renormalized expression of correlators.
In flat space it is well-known that one can use Lorentz invariance to reduce tensor integrals to scalar ones \cite{Passarino:1978jh}: the tensorial integrals may be written in terms of scalar integrals multiplied by tensors constructed out of the metric and momenta, so at the end only scalar integrals need to be computed. In AdS the integrals that appear in Witten diagrams have specific transformation properties under AdS isometries.  As in flat space, we can write such integrals in terms of a part that accounts for the transformation under AdS isometries, multiplied by integrals which are invariant under AdS isometries. In this section we initiate such a systematic approach and carry it out for the integrals that will appear in the example we will discuss  in section \ref{sec:phi4}. A fuller discussion of the material presented in this section will be presented in upcoming work \cite{integrals}.

\subsection{Power counting}\label{sec:converg}

In this subsection, we determine when to expect UV and IR divergences in bulk loop diagrams. Our analysis will be restricted to the class of diagrams we analyze in section \ref{sec:phi4}, but the general methodology can be applied to any diagram. In local QFTs, UV infinities are local so holography requires that IR infinities in the bulk are also local to match the analytic structure of the boundary theory. Indeed, at tree level the IR infinities of AdS gravity are local, as shown by explicit computation in \cite{Henningson:1998gx, deHaro:2000vlm} and established in generality in \cite{Papadimitriou:2004ap}. One of the questions we would like to answer in this work is whether this continues to be the case at loop order. 

Many bulk loop diagrams are constructed from vertices of the form
\begin{equation}\label{genbulkvert}
    \int\dd^{d+1}x_2\sqrt{g_2}\ G_\Delta^N(x_1,x_2)K_{\Delta_1}(x_2,\vec{y}_1)\dotsm K_{\Delta_n}(x_2,\vec{y}_n)\,,
\end{equation}
\begin{figure}[h]
    \centering
    \begin{tikzpicture}
        \draw[blue,thick] (0,0) circle (2cm);
        \draw[black] (0,0) circle (1cm);
        \draw (1,0) -- (1.41,1.41) node[above]{$\vec{y}_1$};
        \draw (1,0) -- (1.73,1) node[right]{$\vec{y}_2$};
        \draw (1,0) -- (1.73,-1) node[right]{$\vec{y}_{n-1}$};
        \draw (1,0) -- (1.41,-1.41) node[below]{$\vec{y}_n$};
        \draw[loosely dotted,very thick] (1.5,0.3) -- (1.5,-0.3);
        \draw[loosely dotted,very thick] (0,0.5) -- (0,-0.5);
        \draw (-1,0) node[right]{$x_1$} .. controls (-0.5,1) and (0.5,1) .. (1,0) node[left]{$x_2$};
        \draw (-1,0) .. controls (-0.5,-1) and (0.5,-1) .. (1,0);
        \filldraw[black] (-1,0) circle (1.5pt);
        \filldraw[black] (1,0) circle (1.5pt);
        \filldraw[black] (1.73,1) circle (1.5pt);
        \filldraw[black] (1.41,1.41) circle (1.5pt);
        \filldraw[black] (1.41,-1.41) circle (1.5pt);
        \filldraw[black] (1.73,-1) circle (1.5pt);
    \end{tikzpicture}
    \caption{General vertex integral of $N$ internal legs in the bulk, and $n$ external legs extending to the boundary of AdS. The blue (outer) circle represents the boundary of AdS.}
    \label{fig:generalvertex}
\end{figure}
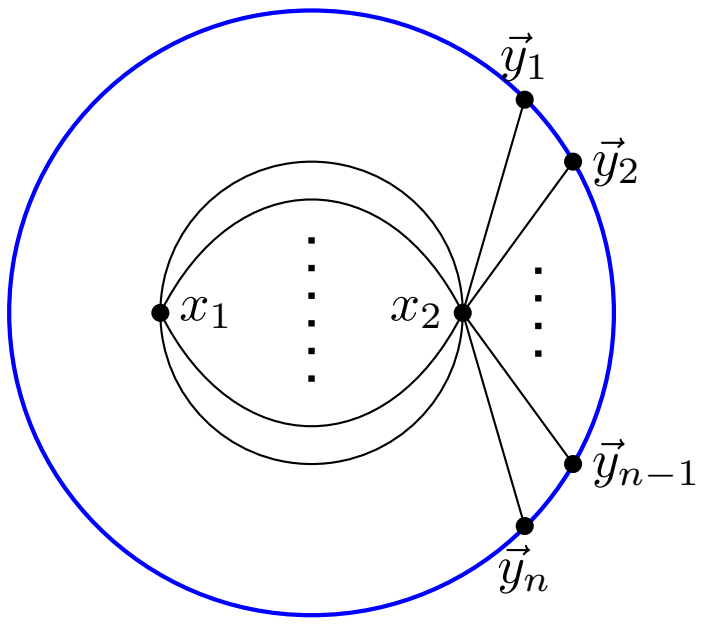
consisting of $N$ internal legs between the interior points $x_1$ and $x_2$, and $n$ external legs from $x_2$ to the boundary points $\vec{y}_i$ (see Fig. \ref{fig:generalvertex}), integrated over $x_2$. For such a general vertex, we would like to know when to expect infinities. Infrared (IR) divergences can arise as the integral approaches the conformal boundary $z_2=0$, while ultraviolet (UV) divergences are expected at the coincident point $x_1=x_2$. Both types of divergences can be studied with simple power-counting in the appropriate variable. In the case of IR divergences, a suitable choice is the radial coordinate $z_2$, where each of the constituents of \eqref{genbulkvert} has an expansion near $z_2=0$ of the form
\begin{equation}
    \sqrt{g_2} = z_2^{-d-1}\,,\hs G_\Delta(x_1,x_2)\sim z_2^\Delta\,,\hs K_{\Delta_i}(x_2,\vec{y}_i)\sim z_2^{d-\Delta_i}(\text{local})+z_2^{\Delta_i}(\text{non-local})\,,
\end{equation}
where local terms in $K_{\Delta_i}$ have support on $\vec{x}_2=\vec{y}_i$, {\it i.e.} they are proportional to $\delta(\vec{x}_2-\vec{y}_i)$ and its derivatives. In this region, the integrand of \eqref{genbulkvert} behaves as
\begin{align}\label{irdivint2}
    z_2\rightarrow0:\sqrt{g_2}\,G_\Delta^N(x_1,x_2)K_{\Delta_1}(x_2,\vec{y}_1)\dotsm K_{\Delta_n}(x_2,\vec{y}_n)\sim&\sum_{i<j}z_2^{N\Delta+d+\underset{k\neq i,j}{\sum}\text{min}(d-\Delta_k,\Delta_k)-\Delta_i-\Delta_j-1}(\text{local})\nonumber\\
    &\hspace{-1.2cm}+\sum_iz_2^{N\Delta+\Delta_T+\text{min}(d-\Delta_i,\Delta_i)-\Delta_i-d-1}(\text{non-local}),
\end{align}
where $\Delta_T=\sum\Delta_i$, and $\text{min}(d-\Delta_i,\Delta_i)$ picks the minimum value between $d-\Delta_i$ and $\Delta_i$. The local contributions arise from the product of at least two local pieces from the $K_{\Delta_i}$ (one delta function kills the integral over $\vec{x}_2$ and any additional delta function makes the term local in $\vec{y}_i$). These are IR convergent when
\begin{equation}
    N\Delta+d+\sum_{k\neq i,j}\text{min}(d-\Delta_k,\Delta_k)-\Delta_i-\Delta_j > 0\,,\hs i<j\,.
\end{equation}
For instance when all $\Delta_i>\frac{d}{2}$, each $K_{\Delta_i}$ contributes to the local part with a factor of $z_2^{d-\Delta_i}$ and the condition above reduces to
\begin{equation} \label{local_div}
    N\Delta-\Delta_T+d(n-1) > 0\,.
\end{equation}
These terms produce local contributions to holographic correlators, and when divergent they are renormalized with boundary counterterms through holographic renormalization, as usual.

We are interested in possible infinities due to the non-local terms in \eqref{irdivint2}, which contain at most one local factor coming from the $K_{\Delta_i}$. Such infinities cannot be renormalized  using boundary counterterms and if present will yield non-local divergent contributions to the holographic correlators. IR convergence of these terms yields two conditions, depending on which of $d-\Delta_i$ and $\Delta_i$ is smaller:
\begin{equation}
    N\Delta+\Delta_T-d>0\,,\hs N\Delta+\Delta_T-2\Delta_i>0\,.\label{eq:irdivcond}
\end{equation}
These conditions provide the IR convergence criteria for the general vertex \eqref{genbulkvert} (taking for granted that any local divergence has already been taken care of by boundary counterterms). For instance, with this understanding, when $n=0$ the vertex converges in the IR for $N\Delta-d>0$, when $n=1$ it converges for $N\Delta+\Delta_1-d>0$ and $N\Delta-\Delta_1>0$, when $n=2$ it converges for $N\Delta+\Delta_1+\Delta_2-d>0$ and $N\Delta-|\Delta_1-\Delta_2|>0$, and so on. A special case (which will be relevant in section \ref{sec:phi4}) is when the dimensions of all internal and external legs composing the vertex are equal: $\Delta_i=\Delta$. When this is the case, one can factor out the $\Delta$ in the second condition in \eqref{eq:irdivcond} reducing to $N+n-2>0$, $n\neq0$. The two divergent cases of interest where this convergence condition is not met are $N=0$, $n=2$, and $N=n=1$, corresponding to the $\int K_\Delta K_\Delta$ and $\int G_\Delta K_\Delta$ integrals. These will be analyzed in detail in \ref{sec: IR Integrals}, and in particular we will discuss how these apparent non-local divergences are consistent with the locality of the dual QFT. About the convergence of the integral at $z_2=\infty$, this point can be mapped to $z_2=0$ by an inversion at the bulk point $x_2$, and the resulting convergence conditions are the same as those derived above\footnote{To verify this explicitly, note that the AdS measure is invariant under inversions in $x_2$, and so is the bulk-to-bulk propagator provided one also inverts $x_1$, however $x_1$ does not affect the expansion of $G_\Delta(x_1,x_2)$ near the inverted point $z_2=0$. In turn, the bulk-to-boundary propagator transforms as a boundary CFT primary operator under the inversion that acts on both $x_2$ and $\vec{y}_i$, see \eqref{K_transform}. Then, for $\vec{y}_i\neq\vec{0}$ this transformation does not affect either the expansion of $K_{\Delta_i}(x_2,\vec{y}_i)$ near $z_2=0$. Therefore, provided that $\vec{y}_i\neq\vec{0}$ for all $i$, the conditions for convergence as $z_2\rightarrow\infty$ are exactly the same as those for $z_2\rightarrow0$. One may also check that if one of the boundary points, say the $l$-th, is at $\vec{y}_l = \vec{0}$, the $z_2=0$ convergence conditions still guarantee convergence of the integral at $z_2 \to \infty$. Thus, in all cases IR convergence at $z_2 \to \infty$ is guaranteed by the conditions obtained at $z_2=0$.}.

Moving now to the UV, a suitable variable for power counting is the chordal distance $\xi(x_1,x_2)$. It is convenient then to recast the general vertex \eqref{genbulkvert} in geodesic coordinates (defined in \eqref{geodcoord}), where $\xi$ acts as the bulk radial direction, with the other $d$ boundary coordinates being the sphere $S^d$. In these coordinates the AdS metric takes the form in \eqref{eq: xi_metric}, and the vertex reads
\begin{equation}
    \int\dd\Omega_d\int\dd\xi\sqrt{g_\xi}\ G_\Delta^N(\xi)K_{\Delta_1}\left(x_2(x_1,\xi,\vec{\Omega}),\vec{y}_1\right)\dotsm K_{\Delta_n}\left(x_2(x_1,\xi,\vec{\Omega}),\vec{y}_n\right)\,.
\end{equation}
Near the coincident point $\xi=1$, the relevant terms composing the vertex have an expansion of the form
\begin{equation}
    \sqrt{g_\xi}\sim(1-\xi^2)^\frac{d-1}{2}\,,\hs G_\Delta(\xi)\sim(1-\xi^2)^{-\frac{d-1}{2}}\,,\hs x_2(x_1,\xi,\vec{\Omega})\sim x_1\,,
\end{equation}
where the first equation follows from \eqref{eq: xi_metric}, the second from \eqref{eq: xi_BtB} and the third from \eqref{geodcoord} (with $x \to x_2, \ x_0 \to x_1$). Thus the integrand in \eqref{genbulkvert} goes as
\begin{equation}
    \xi\rightarrow1:\hs\sqrt{g_\xi}\ G_\Delta^N(\xi)K_{\Delta_1}\left(x_2(x_1,\xi,\vec{\Omega}),\vec{y}_1\right)\dotsm K_{\Delta_n}\left(x_2(x_1,\xi,\vec{\Omega}),\vec{y}_n\right)\sim(1-\xi^2)^{-\frac{1}{2}(d-1)(N-1)}\,.
\end{equation}
Convergence in the UV then requires $-\frac{1}{2}(d-1)(N-1)+1>0$, or equivalently
\begin{equation}\label{uvconvcrit}
    d<\frac{N+1}{N-1}\,.
\end{equation}
For a given $d$, the UV convergence of the general vertex \eqref{genbulkvert} depends only on the power $N$ of the bulk-to-bulk propagator. For instance, when $N=1$ the vertex is UV finite for all $d$, when $N=2$ it converges for $d<3$, when $N=3$ it converges for $d<2$, and so on. Since the UV is independent of the curvature of spacetime at large scales, one expects the same convergence criteria to apply for the equivalent diagram in flat space: at large momentum $k$, each of the $N$ propagators running in the loop contributes with a factor of $1/k^2$ and we integrate over the $N-1$ unconstrained momenta $\dd^{d+1}k$. The superficial degree of divergence $D$, defined as the number of momenta in the numerator minus in the denominator, is then
\begin{equation}  \label{def:D}
    \int\frac{(\dd^{d+1}k)^{N-1}}{(k^2)^N}\ \implies\ D = (d+1)(N-1)-2N\,.
\end{equation}
Convergence requires $D<0$, or equivalently $d<(N+1)/(N-1)$, agreeing with the condition \eqref{uvconvcrit} found in AdS.

\subsection{AdS symmetries and reduction of integrals} \label{sec: ads_iso}

Having established the conditions for UV and IR convergence, we now
turn to the explicit computation of bulk integrals. Our strategy is
to exploit the AdS isometries to separate the transformation properties
of an integral from its non-trivial functional dependence. This is
analogous to the use of Lorentz symmetry in the tensor reduction of
flat-space Feynman integrals. Consider the vertex integrals introduced
in \eqref{intro:generalUVint1} and illustrated in Fig.~\ref{fig:generalvertex2}, whose definition we reproduce here for convenience:
\begin{align}\label{eq:generalUVint1}
    I^{d}_{\Delta_1,\dotsc,\Delta_n}(x,\vec{y}_1,\dotsc,\vec{y}_n;\tau) &= 
    \prod_{i=1}^n \left[\int\dd^{d+1}x_i\sqrt{g(x_i)} K_{\Delta_i}(x_i,\vec{y}_i)\right] 
    G(x, x_1, \ldots, x_n; \tau)\,.
\end{align}
The objective is to reduce the computation of these integrals to
that of functions that are invariant under AdS isometries. When
the integrals are IR convergent, there is no need to introduce the
IR regulator, while our UV regularization prescription preserves
the AdS isometries. We may therefore use AdS transformations as
changes of integration variables without modifying the integration
region. The transformation properties of the vertex integral are
then entirely dictated by those of the external bulk-to-boundary
propagators. As we will show, this allows us to factor out a product
of bulk-to-boundary propagators, connecting the bulk point $x$ to
the boundary points $\vec{y}_i$, leaving a function of AdS-invariant
combinations of these points. Thus,
\begin{equation}\label{eq:generalUVint2}
    I^{d}_{\Delta_1,\dotsc,\Delta_n}(x,\vec{y}_1,\dotsc,\vec{y}_n;\tau) = K_{\Delta_1}(x,\vec{y}_1)\dotsm K_{\Delta_n}(x,\vec{y}_n)\chi^{d}_{\Delta_1,\dotsc,\Delta_n}(X_{ij};\tau)\,,
\end{equation}
where the coefficient $\chi^{d}_{\Delta_1,\dotsc,\Delta_n}$ is a function of the $n(n-1)/2$ combinations 
\begin{equation}
    X_{ij} \equiv K(x,\vec{y}_i)K(x,\vec{y}_j)|\vec{y}_{ij}|^2, \qquad  K(x, \vec{y}_j) = \frac{z}{z^2 + (\vec{x}-\vec{y}_j)^2} \qquad (i < j),
\end{equation}
and $\vec{y}_{ij}=\vec{y}_i-\vec{y}_j$.
As explained in appendix \ref{app: preliminaries}, $X_{ij}$ are invariant under AdS isometries, and thus so is the function $\chi^{d}_{\Delta_1,\dotsc,\Delta_n}$. 

Equation \eqref{eq:generalUVint2} is proved using the transformation properties of the integral under AdS isometries, which may be worked out following \cite{Banados:2024kza}. Recall that the bulk-to-boundary and bulk-to-bulk propagators transform under AdS isometries as (see \cite{Banados:2024kza} and  appendix \ref{app: preliminaries}),
\begin{equation}
    K_{\Delta_i}(x',\vec{y}_i\pr) = \Omega^{-\Delta_i}(\vec{y}_i)K_{\Delta_i}(x,\vec{y}_i)\,,\hs G_{\tau,\Delta}(x_1',x_2') = G_{\tau,\Delta}(x_1,x_2)\,,
\end{equation}
where the primed coordinates are obtained by acting with an isometry on the original coordinates, see \eqref{AdSconf_1}-\eqref{AdSconf_4}. For the boundary points, this is the same as the action of the $d$-dimensional conformal group. 
Since the bulk diagram $G(x, x_1, \ldots, x_n; \tau)$ is constructed out of bulk-to-bulk propagators and bulk vertices, both of which are invariant under AdS isometries, it is invariant under isometry transformations that act simultaneously on all points,
\begin{equation}
   G(x', x'_1, \ldots, x'_n; \tau) = G(x, x_1, \ldots, x_n; \tau).
\end{equation}
This in turn leads to the transformation rule for the integral \eqref{eq:generalUVint1}
\begin{equation}
    I^{d}_{\Delta_1,\dotsc,\Delta_n}(x',\vec{y}_1\pr,\dotsc,\vec{y}_n\pr;\tau) = \Omega^{-\Delta_1}(\vec{y}_1)\dotsm\Omega^{-\Delta_n}(\vec{y}_n)I^{d}_{\Delta_1,\dotsc,\Delta_n}(x,\vec{y}_1,\dotsc,\vec{y}_n;\tau)\,.
\end{equation}
This is the same transformation property as that of a CFT $n$-point function (but note that we need to transform simultaneously the bulk point $x$ as well). We can thus solve this equation following the same method used to solve the conformal Ward identities: $I^{d}_{\Delta_1,\dotsc,\Delta_n}$ is given by a product of bulk-to-boundary propagators, which ensures the correct transformation of the integral, multiplied by an arbitrary function of AdS-invariant combinations of the points $x$ and $\vec{y}_1,\dotsc,\vec{y}_n$.  As explained in appendix \ref{app: preliminaries}, these invariant ratios are precisely given by the combinations $X_{ij}$, see the  discussion around \eqref{app: Xij_inv}, leading thus to \eqref{eq:generalUVint2}. A more general discussion of this method, including the case of an arbitrary number of bulk and boundary points will be presented elsewhere \cite{integrals}.

Equation \eqref{eq:generalUVint2} can also be thought of as a multi-dimensional integral eigenvalue problem,
\begin{equation} \label{eq: eigen}
\int_{x_1} \cdots \int_{x_n}
     {\cal K}(x; \{x_i\}) {\cal V}(\{x_i\}) = \chi {\cal V}(x)
\end{equation}
where $\int_{x_i} \equiv \int\dd^{d+1}x_i\sqrt{g(x_i)}$,
the kernel ${\cal K}(x; \{x_i\})$ is the $(n+1)$-point function $G(x, x_1, \ldots x_n)$, the eigenfunction is
\begin{equation}
  {\cal V}(\{x_i\}) = \prod_{i=1}^n K_{\Delta_i}(x_i, \vec{y}_i)  
\end{equation}
and the eigenvalue is
\begin{equation}
    \chi=\chi^{d}_{\Delta_1,\dotsc,\Delta_n}(X_{ij};\tau)\, .
\end{equation}
It would be interesting to understand the implications of this formulation.

In summary, the computation of the integrals of the type  \eqref{eq:generalUVint1} reduces to the computation of the function $\chi^{d}_{\Delta_1,\dotsc,\Delta_n}(X_{ij};\tau)$, which is invariant under AdS isometries. In this paper we will restrict our attention to cases relevant for the discussion in section \ref{sec:phi4}. In particular, all integrals we discuss are of the special form,
\begin{equation}\label{genbulkvert_reg}
    I^{d, N}_{\Delta;\Delta_1,\dotsc,\Delta_n}(x,\vec{y}_1,\dotsc,\vec{y}_n;\tau) = \int\dd^{d+1}x_2\sqrt{g_2}\ \left(G_{\tau, \Delta}(x_1,x_2)\right)^NK_{\Delta_1}(x_2,\vec{y}_1)\dotsm K_{\Delta_n}(x_2,\vec{y}_n)\,.
\end{equation}
Specializing \eqref{eq:generalUVint2} to these integrals we have  
\begin{equation} \label{NBtB_int}
   I^{d, N}_{\Delta;\Delta_1,\dotsc,\Delta_n}(x,\vec{y}_1,\dotsc,\vec{y}_n;\tau)  = K_{\Delta_1}(x,\vec{y}_1)\dotsm K_{\Delta_n}(x,\vec{y}_n)\chi^{d,N}_{\Delta;\Delta_1,\dotsc,\Delta_n}(X_{ij};\tau)\,,
\end{equation}
and we will present the computation of  $\chi^{d,N}_{\Delta;\Delta_1,\dotsc,\Delta_n}(X_{ij};\tau)$ for several such cases in the next few sections.
When IR divergences are present, the integrals transform anomalously under AdS isometries and \eqref{eq:generalUVint2} does not hold. We will discuss the computation of IR divergent integrals in section \ref{sec: IR Integrals}.

\subsection{Finite integrals}\label{sec:finint}

Before delving into the computation of IR and UV divergent integrals, we discuss an interesting class of integrals composed of a chain of bulk-to-bulk propagators (see Fig. \ref{fig:chainGG}), appearing in the so-called self-energy or mass-shift diagrams in AdS
\begin{equation}\label{eq:chainGG}
    B_n(x_1,x_2) = \int_{w_1}\dotsm\int_{w_n}G_\Delta(x_1,w_1)G_\Delta(w_1,w_2)\dotsm G_\Delta(w_{n-1},w_n)G_\Delta(w_n,x_2)\,,
\end{equation}
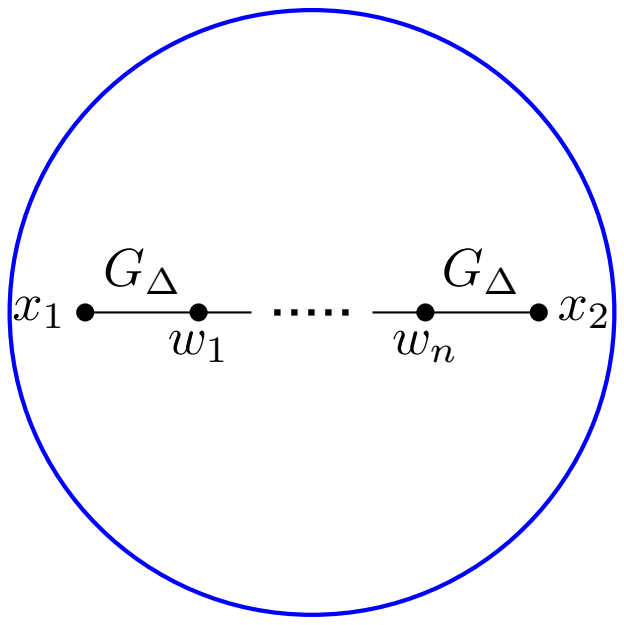
\begin{figure}[h]
    \centering
    \begin{tikzpicture}
        \draw[blue,thick] (0,0) circle (2cm);
        \filldraw[black] (-1.5,0) circle (1.5pt);
        \filldraw[black] (-0.75,0) circle (1.5pt);
        \filldraw[black] (1.5,0) circle (1.5pt);
        \filldraw[black] (0.75,0) circle (1.5pt);
        \draw (-1.5,0) node[left]{$x_1$} -- (-0.75,0) node[below]{$w_1$};
        \draw (1.5,0) node[right]{$x_2$} -- (0.75,0) node[below]{$w_n$};
        \draw (-0.75,0) -- (-0.4,0);
        \draw (0.75,0) -- (0.4,0);
        \node [above] at (-1.12,0) {$G_\Delta$};
        \node [above] at (1.12,0) {$G_\Delta$};
        \draw[dotted,very thick] (-0.25,0) -- (0.25,0);
    \end{tikzpicture}
    \caption{Integral composed by a chain of bulk-to-bulk propagators $G_\Delta$.}
    \label{fig:chainGG}
\end{figure}
where $\int_{w_i}\equiv\int\dd^{d+1}w_i\sqrt{g_i}$. A simple power-counting argument shows that the integral is IR convergent for $\Delta>d/2$, and UV convergent as long as the chain is not closed to a loop, {\it i.e.}, $x_1\neq x_2$. The integral is invariant under AdS isometries,
\begin{equation}
    B_n(x_1', x_2') = B_n(x_1, x_2)\, ,
\end{equation}
as follows from the same transformation properties of the bulk-to-bulk propagators, so the answer will be a function only of the chordal distance $\xi(x_1, x_2)$.

One could try solving for $B_n$ directly using the known expression for the propagator. However there is a better way that comes from noticing that this tower of integrals arises as a perturbative manipulation of Green's equation in the parameter $\Delta$. The calculation goes as follows: consider the Green's equation for $G_\Delta$ under the shift $\Delta\rightarrow\Delta+\gamma$
\begin{equation}
    (-\Box+m^2+2\nu\gamma+\gamma^2)G_{\Delta+\gamma}(x_1,x_2) = \frac{1}{\sqrt{g}}\delta(x_1-x_2)\,,
\end{equation}
where $m^2=\Delta(\Delta-d)$ and $\nu=\Delta-d/2$. The RHS is left unchanged as it is independent of $\Delta$. By treating $\gamma$ as a small parameter, we may expand the Green's function,
\begin{equation}
    G_{\Delta+\gamma}(x_1,x_2) = F_{\{0\}}(x_1,x_2)+\gamma F_{\{1\}}(x_1,x_2)+\gamma^2F_{\{2\}}(x_1,x_2)+\mathcal{O}(\gamma^3)\,,
\end{equation}
and solve the Green's equation perturbatively at each order in $\gamma$, leading to the set of equations, which up to order $\gamma^2$ read,
\begin{align}
    \mathcal{O}(\gamma^0):\hs(-\Box+m^2)F_{\{0\}}(x_1,x_2) &= \frac{1}{\sqrt{g}}\delta(x_1-x_2)\,,\\
    \mathcal{O}(\gamma^1):\hs(-\Box+m^2)F_{\{1\}}(x_1,x_2) &= -2\nu F_{\{0\}}(x_1,x_2)\,,\\
    \mathcal{O}(\gamma^2):\hs(-\Box+m^2)F_{\{2\}}(x_1,x_2) &= -F_{\{0\}}(x_1,x_2)-2\nu F_{\{1\}}(x_1,x_2)\,.
\end{align}
The leading-order term corresponds to the unperturbed propagator $G_\Delta$, while the subleading terms may be determined in terms of the chain of propagators $B_n$ defined in \eqref{eq:chainGG}, obtaining
\begin{equation}
    G_{\Delta+\gamma}(x_1,x_2) = G_\Delta(x_1,x_2)-2\nu\gamma B_1(x_1,x_2)+\gamma^2\left[4\nu^2B_2(x_1,x_2)-B_1(x_1,x_2)\right]+\mathcal{O}(\gamma^3)\,,
\end{equation}
up to homogeneous solutions of $(-\Box+m^2)$ proportional to the bulk-to-boundary propagator, which are set to $0$ given the normalizable boundary behavior of $G_{\Delta+\gamma}$. Since the exact form of $G_\Delta$ is known, we can contrast this perturbative expansion with the actual expansion of the propagator in the parameter $\Delta$
\begin{equation}
    G_{\Delta+\gamma}(x_1,x_2) = G_\Delta(x_1,x_2)+\gamma\frac{\dd}{\dd\Delta}G_\Delta(x_1,x_2)+\frac{\gamma^2}{2}\frac{\dd^2}{\dd\Delta^2}G_\Delta(x_1,x_2)+\mathcal{O}(\gamma^3)\,,
\end{equation}
obtaining the values for the integrals $B_1$ and $B_2$,
\begin{align}
    B_1(x_1,x_2) &= -\frac{1}{2\nu}\frac{\dd}{\dd\Delta}G_\Delta(x_1,x_2)\,,\label{eq:I1finite}\\
    B_2(x_1,x_2) &= \frac{1}{8\nu^2}\frac{\dd^2}{\dd\Delta^2}G_\Delta(x_1,x_2)-\frac{1}{8\nu^3}\frac{\dd}{\dd\Delta}G_\Delta(x_1,x_2)\,.\label{eq:I2finite}
\end{align}
In general, the expressions for $B_1,\dotsc,B_n$ are obtained by solving the Green's equation to order $\gamma^n$ in the perturbative parameter. As a consistency check of these results, note that the integral $B_n$ must satisfy the recurrence relation,
\begin{equation}\label{Ineqcheck}
    (-\Box+m^2)B_n(x_1,x_2) = B_{n-1}(x_1,x_2)\,,\hs B_0(x_1,x_2)\equiv G_\Delta(x_1,x_2)\,.
\end{equation}
This can be checked with the formula
\begin{equation}
    \Box\frac{\dd^k}{\dd\Delta^k}G_\Delta(x_1,x_2) = \frac{\dd^k}{\dd\Delta^k}\left[\Delta(\Delta-d)G_\Delta(x_1,x_2)\right]\,,\hs k\in\mathbb{N}\,,
\end{equation}
obtained by acting with $\dd^k/\dd\Delta^k$ on the Green's equation, and commuting it with $\Box$. For instance, when $k=1$ and $k=2$ one has
\begin{equation}
    (-\Box+m^2)\frac{\dd}{\dd\Delta}G_\Delta = -2\nu G_\Delta\,,\hs(-\Box+m^2)\frac{\dd^2}{\dd\Delta^2}G_\Delta = -2G_\Delta-4\nu\frac{\dd}{\dd\Delta}G_\Delta\,.
\end{equation}
Acting with $(-\Box+m^2)$ to the values found in \eqref{eq:I1finite} and \eqref{eq:I2finite}, and using the relations above, leads to
\begin{equation}
    (-\Box+m^2)B_1 = G_\Delta = B_0\,,\hs(-\Box+m^2)B_2 = -\frac{1}{2\nu}\frac{\dd}{\dd\Delta}G_\Delta = B_1\,,
\end{equation}
as expected from the consistency check \eqref{Ineqcheck}.

\subsection{IR divergent integrals} \label{sec: IR Integrals}

In this subsection, we show the computation of the most basic, yet essential, IR divergent vertices present in every bulk theory at loop order: the $\int K_\Delta K_\Delta$ and $\int G_\Delta K_\Delta$ integrals. As discussed in subsection \ref{sec:converg}, these two diagrams have a non-local IR divergence. However, far from being a problem, this is precisely what is needed to encode  anomalous dimensions in the boundary theory. %
Keeping track of the IR regulator $0<\varepsilon\leq z$ needed at tree level for the holographic renormalization of the boundary divergences naturally regularizes the contributions at loop level by adding a hard cut-off to the integrals in the bulk radial direction. These integrals will then be computed with this regulator, for arbitrary values of $d$ and $\Delta$.

\subsubsection{\texorpdfstring{$\int K_\Delta K_\Delta$}{} Integral}

The regularized integral we want to compute is\footnote{For an alternative computation of this integral under a different regulator and $|\vec{y}_{12}|>0$, see {\it e.g.} \cite{Giombi:2017hpr}.}
\begin{equation}\label{kkintegral}
    I(\vec{y}_1,\vec{y}_2;\varepsilon) = \int_{z\geq\varepsilon}\dd^{d+1}x\sqrt{g}\ K_\Delta(x,\vec{y}_1)K_\Delta(x,\vec{y}_2).
\end{equation}
Before computing its value, we can study the dependence on $\varepsilon$ by differentiating with respect to the regulator, taking the small regulator limit, and then integrating the resulting expression back. In general, one obtains the regulator-expansion of the integral in terms of finite integrals. In our case, since the bulk-to-boundary propagator has delta-function support at leading order,  
these integrals can be trivially evaluated, and this process delivers the exact $\varepsilon$-expansion of the integral almost completely (up to an integration constant). To do this, it is convenient to remove the $|\vec{y}_{12}|$ dependence of the integrand through isometry transformations, following similar steps as in our analysis in section \ref{sec: AdSasCFT}: shifting the vertex point $x$ by $x\to x+\vec{y}_2$, and then rescaling it by $x\to|\vec{y}_{12}|x$ yields
\begin{equation}
    I = \frac{1}{|\vec{y}_{12}|^{2\Delta}}\int_{z\geq\sigma}\dd^{d+1}x\sqrt{g}\ K_\Delta(x,\hat{y}_{12})K_\Delta(x,\vec{0})\,.
\end{equation}
where $\sigma\equiv\varepsilon/|\vec{y}_{12}|$.
After removing the overall factor $|\vec{y}_{12}|^{-2\Delta}$, the remaining integral is a function of $\sigma$ only. Differentiating with respect to $\sigma$ we get,
\begin{equation}
    \frac{\dd}{\dd\sigma}\left(|\vec{y}_{12}|^{2\Delta}I\right) = -\int\dd^dx\sqrt{g}\ K_\Delta(x,\hat{y}_{12})K_\Delta(x,\vec{0})\Big|_{z=\sigma}\,.
\end{equation}
Evaluating at $z=\sigma$, as $\varepsilon\rightarrow0$, $\sigma\rightarrow0$ and we can use the known expansion of $K_\Delta$, where the Dirac delta functions trivially evaluate the boundary integrals
\begin{equation}
    \frac{\dd}{\dd\sigma}\left(|\vec{y}_{12}|^{2\Delta}I\right) = -\sigma^{-2\nu-1}\delta(\hat{y}_{12})+\dotsb-\frac{2c_\Delta}{\sigma}+\mathcal{O}(\sigma^{-1<})\,.
\end{equation}
Integrating back in $\sigma$ one obtains
\begin{equation}
    |\vec{y}_{12}|^{2\Delta}I = \frac{\sigma^{-2\nu}}{2\nu}\delta(\hat{y}_{12})+\dotsb-2c_\Delta\ln\sigma -c_\Delta C
    +\mathcal{O}(\sigma^{0<})\,,
\end{equation}
with $C$ an integration constant. And finally, reverting back to $\varepsilon$ one finds
\begin{equation}\label{kkintdiff}
    I(\vec{y}_1,\vec{y}_2;\varepsilon) = \frac{\varepsilon^{-2\nu}}{2\nu}\delta(\vec{y}_{12})+\dotsb+\frac{c_\Delta}{|\vec{y}_{12}|^{2\Delta}}\ln\left(\frac{|\vec{y}_{12}|^2}{\varepsilon^2e^C}\right)+\mathcal{O}(\varepsilon^{0<})\,.
\end{equation}
We will shortly see that indeed $I(\vec{y}_1,\vec{y}_2;\varepsilon)$ has this expansion with $C=\psi(\Delta)-\psi(\nu)$. Notice the leading terms are divergent and local, consistent with the analysis in \eqref{local_div}. The non-local term, logarithmically divergent, is the clear signature of anomalous dimensions.

\begin{figure}[h]
    \centering
    \begin{tikzpicture}
        \draw[blue,thick] (0,0) circle (2cm);
        \draw (-2,0) node[left]{$\vec{y}_1$} -- (0,0) node[below]{$x$};
        \node [above] at (-1,0) {$K_\Delta$};
        \node [above] at (1,0) {$K_\Delta$};
        \draw (0,0) -- (2,0) node[right]{$\vec{y}_2$};
        \filldraw[black] (-2,0) circle (1.5pt);
        \filldraw[black] (0,0) circle (1.5pt);
        \filldraw[black] (2,0) circle (1.5pt);
    \end{tikzpicture}
    \caption{$\int K_\Delta K_\Delta$ integral \label{fig:KK}}
\end{figure}
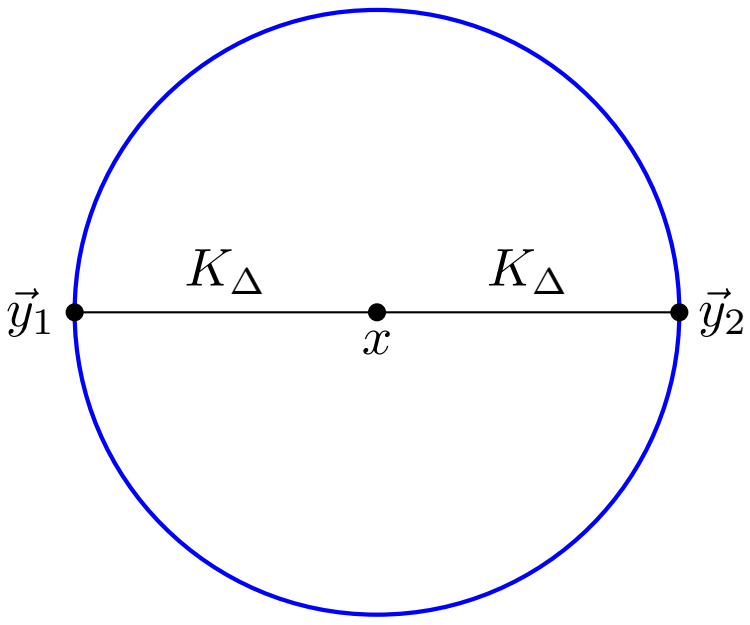

Let us now move to the direct computation of the integral. The distributional behavior of the result above suggests we should solve it in momentum space. The momentum representation of the bulk-to-boundary propagator for $\nu>0$ is given by
\begin{equation}\label{momkrep}
    K_\Delta(x,\vec{y}) = \frac{z^\frac{d}{2}}{2^{\nu-1}\Gamma(\nu)}\int\frac{\dd^dp}{(2\pi)^d}\ p^\nu K_\nu(pz)e^{-i\vec{p}(\vec{x}-\vec{y})}\,,
\end{equation}
where $p=|\vec{p}|$ and $K_\nu(pz)$ is the modified Bessel function of the second kind (Macdonald function). Substituting in \eqref{kkintegral}, performing the $\vec{x}$ integral in terms of a Dirac delta, and using it to trivially evaluate one of the momentum integrals, one obtains
\begin{equation}
    I = \frac{1}{4^{\nu-1}\Gamma(\nu)^2}\int\frac{\dd^dp}{(2\pi)^d}\ p^{2\nu}e^{-i\vec{p}(\vec{y}_1-\vec{y}_2)}\int_\varepsilon^\infty\frac{\dd z}{z}\ K_\nu^2(pz)\,.
\end{equation}
Using \eqref{kkdxG}, the regularized $z$ integral can be computed in terms of a Meijer G-function
\begin{equation}
    \int_\varepsilon^\infty\frac{\dd z}{z}\ K_\nu^2(pz) = \frac{\sqrt{\pi}}{4}G^{4,0}_{2,4}\left(\begin{matrix}
        \frac{1}{2},\ 1\\
        \nu,\ 0,\ 0,\ -\nu
    \end{matrix}\,\bigg|\,p^2\varepsilon^2\right)\,,
\end{equation}
thus obtaining
\begin{equation}\label{kkmeijer}
    I = \frac{\sqrt{\pi}}{4^\nu\Gamma(\nu)^2}\int\frac{\dd^dp}{(2\pi)^d}\ p^{2\nu}G^{4,0}_{2,4}\left(\begin{matrix}
        \frac{1}{2},\ 1\\
        \nu,\ 0,\ 0,\ -\nu
    \end{matrix}\,\bigg|\,p^2\varepsilon^2\right)e^{-i\vec{p}(\vec{y}_1-\vec{y}_2)}\,.
\end{equation}
So far this is exact in $\varepsilon$. For arbitrary values of $\nu$, the asymptotic expansion of the Meijer G-function for small argument has been derived in \eqref{meij_nonInt} and using 
\eqref{FT1} and \eqref{Fn0} we obtain
\begin{equation} \label{nu-non_int}
    I = \frac{\varepsilon^{-2\nu}}{\Gamma(\nu)^2}\sum_{k=0}^{\lfloor\nu\rfloor}\frac{\Gamma(2\nu-k)\Gamma(\nu-k)^2}{\Gamma(2\nu+1-2k)k!}\left(\frac{\varepsilon^2\Box}{4}\right)^k\delta(\vec{y}_{12})+\frac{c_\Delta}{|\vec{y}_{12}|^{2\Delta}}\ln\left[\frac{|\vec{y}_{12}|^2}{\varepsilon^2e^{\psi(\Delta)-\psi(\nu)}}\right]+\mathcal{O}(\varepsilon^{0<})\,,
\end{equation}
where $\lfloor\nu\rfloor$ is the integer part of $\nu$. This confirms \eqref{kkintdiff} and determines the integration constant $C=\psi(\Delta)-\psi(\nu)$, as claimed. 

When $\nu$ is an integer, a special analysis is required as the $k=\nu$ coefficient is infinite and $1/|\vec{y}_{12}|^{2 \Delta} \ln |\vec{y}_{12}|^2$ is not well defined as a distribution. The final result is of the same form as \eqref{nu-non_int} but with the $k=\nu$ term in the sum suitably modified and  
$1/|\vec{y}_{12}|^{2 \Delta} \ln |\vec{y}_{12}|^2$ replaced by its renormalized version. We will present the derivation of the special cases  elsewhere \cite{integrals}.

\subsubsection{\texorpdfstring{$\int G_\Delta K_\Delta$}{} Integral}\label{sec:GKint}

The other important IR divergent integral is
\begin{equation}\label{gkintegral}
    I(x_1,\vec{y}_2;\varepsilon) = \int_{z_2\geq\varepsilon}\dd^{d+1}x_2\sqrt{g_2}\ G_\Delta(x_1,x_2)K_\Delta(x_2,\vec{y}_2)\,.
\end{equation}
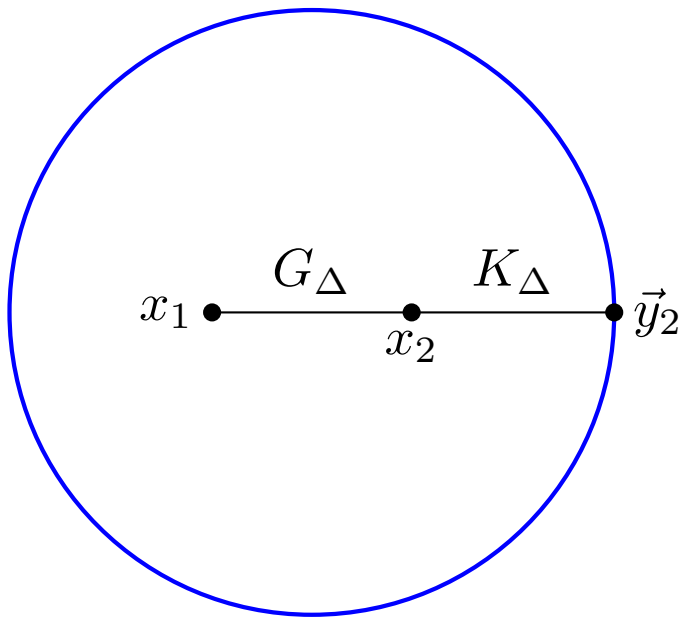
\begin{figure}[h]
    \centering
    \begin{tikzpicture}
        \draw[blue,thick] (0,0) circle (2cm);
        \draw (-0.66,0) node[left]{$x_1$} -- (0.66,0) node[below]{$x_2$};
        \draw (0.66,0) -- (2,0) node[right]{$\vec{y}_2$};
        \node [above] at (0,0) {$G_\Delta$};
        \node [above] at (1.33,0) {$K_\Delta$};
        \filldraw[black] (-0.66,0) circle (1.5pt);
        \filldraw[black] (0.66,0) circle (1.5pt);
        \filldraw[black] (2,0) circle (1.5pt);
    \end{tikzpicture}
    \caption{$\int G_\Delta K_\Delta$ integral \label{fig:GK}}
\end{figure}
Similarly to the $\int K_\Delta K_\Delta$ integral, we can study the dependence of the integral on the regulator $\varepsilon$ by using the differentiation trick and exploiting the fact that to leading order in the $\varepsilon$-expansion the bulk-to-boundary propagator has delta-function support in the boundary coordinates, thus obtaining the exact value of the integral to the relevant order in $\varepsilon$, up to an integration constant. Before doing this, it is convenient to remove all dependence on the external points $x_1$ and $\vec{y}_2$ from the integrand through isometry transformations on the vertex $x_2$. This is achieved by the following sequence: translating by $x_2\to x_2+\vec{y}_2$, inverting $x_2\to x_2/x_2^2$, translating again by $x_2\to x_2+\vec{x}_1^{\,\prime\prime}$, rescaling $x_2\to z_1''x_2$, and finally inverting back
\begin{equation}
    I = z_1''^\Delta\int_{z_2\geq\sigma}\dd^{d+1}x_2\sqrt{g_2}\ G_\Delta\left((1,\vec{0}),x_2\right)K_\Delta(x_2,\vec{0})\,,
\end{equation}
where $x_1''=x_1'/x_1'^2$ and $x_1'=x_1-\vec{y}_2$. The remaining integral is a function of $\sigma\equiv\varepsilon z_1''$. Differentiating it then with respect to $\sigma$
\begin{equation}
    \frac{\dd}{\dd\sigma}\left(\frac{I}{z_1''^\Delta}\right) = -\int\dd^dx_2\sqrt{g_2}\ G_\Delta\left((1,\vec{0}),x_2\right)K_\Delta(x_2,\vec{0})\Big|_{z_2=\sigma}\,.
\end{equation}
Evaluating at $z=\sigma$, as $\varepsilon\rightarrow0$, $\sigma\rightarrow0$ and we can use the known expansions of $K_\Delta$ and $G_\Delta$, where the Dirac delta functions trivially evaluate the boundary integrals
\begin{equation}
    \frac{\dd}{\dd\sigma}\left(\frac{I}{z_1''^\Delta}\right) = -\frac{c_\Delta}{2\nu\sigma}+\mathcal{O}(\sigma^{-1<})\,.
\end{equation}
Integrating back in $\sigma$
\begin{equation}
    \frac{I}{z_1''^\Delta} = -\frac{c_\Delta}{2\nu}\ln\sigma-\frac{c_\Delta}{2\nu}C+\mathcal{O}(\sigma^{0<})\,,
\end{equation}
where $C$ is an integration constant. Finally, reverting back to $\varepsilon$ and to the original coordinates one obtains the result
\begin{equation}\label{gkintdiff}
    I(x_1,\vec{y}_2;\varepsilon) = -\frac{1}{2\nu}K_\Delta(x_1,\vec{y}_2)\ln\left[\varepsilon K(x_1,\vec{y}_2)e^C\right]+\mathcal{O}(\varepsilon^{0<})\,,
\end{equation}
where $K(x_1,\vec{y}_2)=z_1/[z_1^2+(\vec{x}_1-\vec{y}_2)^2]$. As we will see now, this is indeed the correct expansion of \eqref{gkintegral} with a value of $C=\psi(\Delta)-\psi(\nu)-1/(2\nu)$.

Moving now to the explicit computation of the integral, as for $\int K_\Delta K_\Delta$, we will do it in momentum space. In addition to \eqref{momkrep}, we also need the momentum representation of the bulk-to-bulk propagator, given by
\begin{equation}\label{momgrep}
    G_\Delta(x,x') = (zz')^\frac{d}{2}\int\frac{\dd^dp}{(2\pi)^d}\ e^{-i\vec{p}(\vec{x}-\vec{x}\pr)}\begin{cases}
        I_\nu(pz)K_\nu(pz'),\ z<z'\\
        I_\nu(pz')K_\nu(pz),\ z>z'
    \end{cases},
\end{equation}
with $I_\nu(pz)$ the modified Bessel function of the first kind. After performing the $\vec{x}$ integral in terms of a Dirac delta and using it to evaluate one of the momentum integrals
\begin{equation}
    I = \frac{z_1^\frac{d}{2}}{2^{\nu-1}\Gamma(\nu)}\int\frac{\dd^dp}{(2\pi)^d}\ p^\nu e^{-i\vec{p}(\vec{x}_1-\vec{y}_2)}\int_\varepsilon^\infty\frac{\dd z_2}{z_2}\ K_\nu(pz_2)\begin{cases}
        I_\nu(pz_1)K_\nu(pz_2),\ z_1<z_2\\
        I_\nu(pz_2)K_\nu(pz_1),\ z_1>z_2
    \end{cases}.
\end{equation}
Using \eqref{kkdxG} and \eqref{ikdxG}, the regularized $z_2$ integral can be computed in terms of Meijer G-functions
\begin{align}
    \int_\varepsilon^{z_1}\frac{\dd z_2}{z_2}\ K_\nu(pz_2)I_\nu(pz_2) &= \frac{1}{4\sqrt{\pi}}G^{3,1}_{2,4}\left(\begin{matrix}
        \frac{1}{2},\ 1\\
        \nu,\ 0,\ 0,\ -\nu
    \end{matrix}\,\bigg|\,p^2\varepsilon^2\right)-\frac{1}{4\sqrt{\pi}}G^{3,1}_{2,4}\left(\begin{matrix}
        \frac{1}{2},\ 1\\
        \nu,\ 0,\ 0,\ -\nu
    \end{matrix}\,\bigg|\,p^2z_1^2\right)\,,\\
    \int_{z_1}^\infty\frac{\dd z_2}{z_2}\ K_\nu^2(pz_2) &= \frac{\sqrt{\pi}}{4}G^{4,0}_{2,4}\left(\begin{matrix}
        \frac{1}{2},\ 1\\
        \nu,\ 0,\ 0,\ -\nu
    \end{matrix}\,\bigg|\,p^2z_1^2\right)\,.
\end{align}
The two Meijer functions, which depend on $z_1$, combine together to form $\partial_\nu K_\nu(pz_1)$ through the identity \eqref{meijidentity}, thus obtaining
\begin{equation}
    I = \frac{z_1^\frac{d}{2}}{2^{\nu-1}\Gamma(\nu)}\int\frac{\dd^dp}{(2\pi)^d}\ p^\nu\left[\frac{K_\nu(pz_1)}{4\sqrt{\pi}}G^{3,1}_{2,4}\left(\begin{matrix}
        \frac{1}{2},\ 1\\
        \nu,\ 0,\ 0,\ -\nu
    \end{matrix}\,\bigg|\,p^2\varepsilon^2\right)-\frac{1}{2\nu}\partial_\nu K_\nu(pz_1)\right]e^{-i\vec{p}(\vec{x}_1-\vec{y}_2)}\,.
\end{equation}
This expression is exact in $\varepsilon$. To leading order, the asymptotic expansion of the Meijer G-function for small argument is the same for both integer and non-integer values of $\nu>0$, as can be seen from \eqref{meij2_nonInt} and \eqref{Meij2_int}, leading to the momentum representation of $K_\Delta$ \eqref{momkrep} and its derivative
\begin{equation}
    I = -\frac{1}{2\nu}\left(-\frac{1}{2\nu}+\ln\varepsilon+\partial_\nu\right)K_\Delta(x_1,\vec{y}_2)+\mathcal{O}(\varepsilon^{0<})\,.
\end{equation}
By acting with $\partial_\nu$ on the position space representation of the propagator, one finally obtains
\begin{equation}\label{GKint}
    I = -\frac{1}{2\nu}K_\Delta(x_1,\vec{y}_2)\ln\left[\varepsilon K(x_1,\vec{y}_2)e^{\psi(\Delta)-\psi(\nu)-\frac{1}{2\nu}}\right]+\mathcal{O}(\varepsilon^{0<})\,,
\end{equation}
confirming the claim in \eqref{gkintdiff}.

At the level of the 2-point function, loop corrections proportional to $\int K_\Delta K_\Delta$ are seen to renormalize the dimension of the tree-level term $1/|\vec{y}_{12}|^{2\Delta}$ from $\Delta$ to some value $\Delta+\gamma$. At the level of the field, the same corrections now proportional to $\int G_\Delta K_\Delta$ are seen to renormalize the dimension of the tree-level propagator $K_\Delta$ from $\Delta$ to $\Delta+\gamma'$. Since in the latter, the 2-point function may be extracted from the near-boundary expansion of the field, consistency for the values found for $\int K_\Delta K_\Delta$ and $\int G_\Delta K_\Delta$ requires $\gamma \overset{!}{=} \gamma'$. One can easily check this is indeed the case.

\subsubsection{Chain of IR divergent integrals}\label{sec:GGKint}

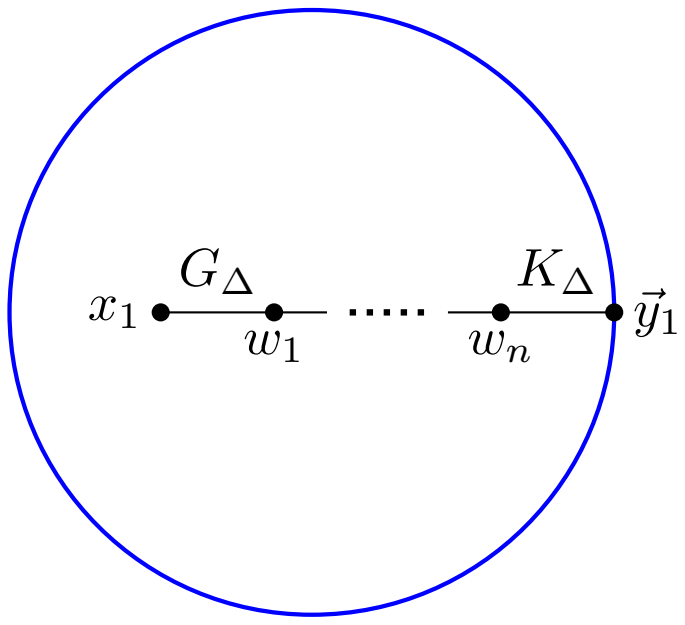
\begin{figure}[h]
    \centering
    \begin{tikzpicture}
        \draw[blue,thick] (0,0) circle (2cm);
        \filldraw[black] (-1,0) circle (1.5pt);
        \filldraw[black] (-0.25,0) circle (1.5pt);
        \filldraw[black] (2,0) circle (1.5pt);
        \filldraw[black] (1.25,0) circle (1.5pt);
        \draw (-1,0) node[left]{$x_1$} -- (-0.25,0) node[below]{$w_1$};
        \draw (2,0) node[right]{$\vec{y}_1$} -- (1.25,0) node[below]{$w_n$};
        \draw (-0.25,0) -- (0.1,0);
        \draw (1.25,0) -- (0.9,0);
        \node [above] at (-0.62,0) {$G_\Delta$};
        \node [above] at (1.62,0) {$K_\Delta$};
        \draw[dotted,very thick] (0.25,0) -- (0.75,0);
    \end{tikzpicture}
    \caption{Integral composed by a chain of bulk-to-bulk propagators $G_\Delta$ ending on a bulk-to-boundary propagator $K_\Delta$.}
    \label{fig:chainGK}
\end{figure}

We showed the explicit computation of IR vertices relevant at lowest loop order. At higher order, one needs the more general chain of IR integrals (see Fig. \ref{fig:chainGK})
\begin{equation}\label{eq:chainGK}
    I_n(x,\vec{y};\varepsilon) = \int_{w_1}\dotsm\int_{w_n}G_\Delta(x,w_1)G_\Delta(w_1,w_2)\dotsm G_\Delta(w_{n-1},w_n)K_\Delta(w_n,\vec{y})\,,
\end{equation}
where $\int_{w_i}\equiv\int_{z_i\geq\varepsilon}\dd^{d+1}w_i\sqrt{g_i}$ denotes the regularized volume element. One may try solving for $I_n$ directly using the known expressions for the propagators, but, analogously to the calculation performed in section \ref{sec:finint}, their value can be obtained from a perturbative analysis of a bulk scalar field in the parameter $\Delta$. 

Consider the equation of motion for a scalar $\phi(x)$ with the usual holographic boundary conditions, under the shift $\Delta\rightarrow\Delta+\gamma$
\begin{equation}\label{eq:eomgammaphi}
    (-\Box+m^2+2\nu\gamma+\gamma^2)\phi(x)=0\,,\hs\lim_{z\rightarrow0}z^{\Delta+\gamma-d}\phi(x) = \varphi^{(\Delta+\gamma)}_{(0)}(\vec{x})\,,\hs\lim_{z\rightarrow\infty}\phi(x) = 0\,,
\end{equation}
where we have written explicitly the dimension associated with the source $\varphi_{(0)}$. As usual, we can solve for $\phi(x)$ in terms of a bulk-to-boundary propagator
\begin{equation}\label{eq:exactsolphi}
    \phi(x) = \int\dd^dy\ K_{\Delta+\gamma}(x,\vec{y})\varphi^{(\Delta+\gamma)}_{(0)}(\vec{y})\,,
\end{equation}
which is just the known propagator $K_\Delta$ but with $\Delta \to \Delta+\gamma$. If we treat the parameter $\gamma$ as small, we can contrast this exact solution with a perturbative analysis of \eqref{eq:eomgammaphi}: expanding the field in $\gamma$ we obtain,
\begin{equation}
    \phi(x) = F_{\{0\}}(x)+\gamma F_{\{1\}}(x)+\gamma^2F_{\{2\}}(x)+\mathcal{O}(\gamma^3)\,,
\end{equation}
and solving the equation of motion perturbatively at each order leads to a set of equations. The ones up to order $\gamma^2$ are:
\begin{align}
    \mathcal{O}(\gamma^0):\hs(-\Box+m^2)F_{\{0\}}(x) &= 0\,,\\
    \mathcal{O}(\gamma^1):\hs(-\Box+m^2)F_{\{1\}}(x) &= -2\nu F_{\{0\}}(x)\,,\\
    \mathcal{O}(\gamma^2):\hs(-\Box+m^2)F_{\{2\}}(x) &= -F_{\{0\}}(x)-2\nu F_{\{1\}}(x)\,.
\end{align}
The leading term corresponds of course to the unperturbed solution,
\begin{equation}
    F_{\{0\}}(x) = \int\dd^dy\ K_\Delta(x,\vec{y})\varphi^{(\Delta)}_{(0)}(\vec{y})\,,
\end{equation}
while the subleading terms may be determined in terms of the IR chain of propagators defined in \eqref{eq:chainGK}, obtaining for the field
\begin{equation}\label{eq:pertsolphi}
    \phi(x) = \int\dd^dy\left[K_\Delta(x,\vec{y})-2\nu\gamma I_1(x,\vec{y};\varepsilon)+\gamma^2\left[4\nu^2I_2(x,\vec{y};\varepsilon)-I_1(x,\vec{y};\varepsilon)\right]+\mathcal{O}(\gamma^3)\right]\varphi^{(\Delta)}_{(0)}(\vec{y})\,.
\end{equation}
In turn, the boundary condition at $z=\varepsilon\rightarrow0$ relates the perturbed source $\varphi^{(\Delta+\gamma)}_{(0)}$ with the unperturbed one $\varphi^{(\Delta)}_{(0)}$ through a factor of $\varepsilon^\gamma$,
\begin{equation}\label{eq:sourcerel}
    \varphi^{(\Delta+\gamma)}_{(0)}(\vec{x}) = C_\gamma \varepsilon^\gamma\varphi^{(\Delta)}_{(0)}(\vec{x})\,,
\end{equation}
where $C_\gamma$ is a constant, which is scheme-dependent as it may be modified by redefinitions of the IR regulator $\varepsilon$. Note the relation above ensures the correct transformation of $\varphi^{(\Delta+\gamma)}_{(0)}$ as a conformal source of dimension $d-\Delta-\gamma$. Indeed, under a bulk rescaling:
\begin{align}
    \varphi^{(\Delta+\gamma)}_{(0)}(\lambda\vec{x}) &= C_\gamma (\lambda\varepsilon)^\gamma\varphi^{(\Delta)}_{(0)}(\lambda\vec{x})
    =\lambda^{-(d-\Delta-\gamma)}\varphi^{(\Delta+\gamma)}_{(0)}(\vec{x})\,,
\end{align}
which is the correct transformation rule. Substituting \eqref{eq:sourcerel} in \eqref{eq:exactsolphi} and comparing with \eqref{eq:pertsolphi} leads to
\begin{equation}
    C_\gamma \varepsilon^\gamma K_{\Delta+\gamma}(x,\vec{y}) = K_\Delta(x,\vec{y})-2\nu\gamma I_1(x,\vec{y};\varepsilon)+\gamma^2\left[4\nu^2I_2(x,\vec{y};\varepsilon)-I_1(x,\vec{y};\varepsilon)\right]+\mathcal{O}(\gamma^3)\,.\label{eq:TSexp}
\end{equation}
The value of the integrals $I_n$ may then be directly read from the expansion of the LHS in powers of $\gamma$. Expanding each term as
\begin{align}
    C_\gamma =&\, 1+\gamma C_1+\gamma^2 C_2+\mathcal{O}(\gamma^3)\,,\\
    \varepsilon^\gamma =&\, 1+\gamma\ln\varepsilon+\frac{\gamma^2}{2}\ln^2\varepsilon+\mathcal{O}(\gamma^3)\,,\\
    K_{\Delta+\gamma}(x,\vec{y}) =&\, K_\Delta(x,\vec{y})\left[1+\gamma\ln\left[K(x,\vec{y})e^{\psi(\Delta)-\psi(\nu)}\right]\right.\nonumber\\
    &\left.\hspace{1.6cm}+\frac{\gamma^2}{2}\left(\ln^2\left[K(x,\vec{y})e^{\psi(\Delta)-\psi(\nu)}\right]+\psi'(\Delta)-\psi'(\nu)\right)+\mathcal{O}(\gamma^3)\right]\,,
\end{align}
leads to %
\begin{align}
    I_1(x,\vec{y};\varepsilon) =& -\frac{1}{2\nu}K_\Delta(x,\vec{y})\ln\left[\varepsilon K(x,\vec{y})e^{\psi(\Delta)-\psi(\nu)+C_1}\right]\,,\label{eq:schemeC1}\\
    I_2(x,\vec{y};\varepsilon) =&\, \frac{1}{8\nu^2}K_\Delta(x,\vec{y})\left(\ln^2\left[\varepsilon K(x,\vec{y})e^{\psi(\Delta)-\psi(\nu)+C_1}\right]+\psi'(\Delta)-\psi'(\nu)+2C_2-C_1^2\right)\nonumber\\
    &-\frac{1}{8\nu^3}K_\Delta(x,\vec{y})\ln\left[\varepsilon K(x,\vec{y})e^{\psi(\Delta)-\psi(\nu)+C_1}\right]\,,\label{eq:schemeC2}
\end{align}
where we recall that $K(x,\vec{y})=z/[z^2+(\vec{x}-\vec{y})^2]$. 
The scheme-dependent constants $C_1$ and $C_2$ may be determined from the explicit computation of the integrals in a specific scheme. For instance, from the result of $I_1$ obtained in \eqref{GKint} we readily see that in this scheme $C_1 = -1/(2\nu)$.

As a consistency check, note the integrals $I_n$ must satisfy the recurrence relation
\begin{equation}
    (-\Box+m^2)I_n(x,\vec{y};\varepsilon) = I_{n-1}(x,\vec{y};\varepsilon)\,,\hs I_0(x,\vec{y};\varepsilon) \equiv K_\Delta(x,\vec{y})\,.
\end{equation}
This may be easily checked with the formula
\begin{equation}
    (-\Box+m^2)\left[K_\Delta\ln^n(\mu K)\right] = -2\nu nK_\Delta\ln^{n-1}(\mu K)-n(n-1)K_\Delta\ln^{n-2}(\mu K)\,,
\end{equation}
finding perfect agreement for the values found for $I_1$ and $I_2$.

\subsection{UV divergent integrals}\label{sec:UVintegrals}

We discussed the evaluation of IR divergent integrals present in bulk loops, which lead to corrections to the conformal dimensions in the dual CFT. The anomalous dimensions for single-trace operators 
are dictated by the UV divergences in 2-point functions, while divergences associated with higher-point functions  dictate corrections to other CFT data. Formally, the CFT data are corrected from the UV divergences in AdS by an infinite amount, and a subtraction scheme, supplemented by renormalization conditions, must be adopted in the bulk to extract the finite, physical values for these corrections.

In this subsection, we work out the UV divergent bulk loop integrals of the form \eqref{genbulkvert_reg} which are relevant for the discussion in section \ref{sec:phi4}: the $\int G^2_\Delta$, $\int G^3_\Delta K_\Delta$ and $\int G^2_\Delta K_\Delta K_\Delta$ integrals, using the UV regularization scheme of geodesic point-splitting introduced in \ref{sec:uvreg}. From the discussion in subsection \ref{sec:converg}, these integrals are IR finite so we can use the full power of AdS isometries following the discussion of subsection \ref{sec: ads_iso}.
The strategy will be to solve for the three vertices directly in position space, writing the bulk propagator $G_\Delta(\xi)$ in its series representation in $\xi$, and compute them in terms of the more fundamental vertices between $\xi$ and $K$ defined in \eqref{fundvertex}, whose master formulas have been derived in appendix \ref{app:Vert}. When possible, these series may then be resummed to find closed-form expressions.

In general, when a UV divergent vertex integral is IR convergent, we perform
the integral over the full AdS space, without introducing the IR
cut-off. This allows us to make full use of the AdS isometries.
There is also a further reason for adopting this prescription.
If a hard IR cut-off is imposed on all bulk vertices, the region
of integration responsible for the bulk UV divergences is
truncated when coincident vertices approach the regulated
surface. This may lead to additional UV divergences localized
at $z=\varepsilon$, with superficial degree of divergence
$D_{\partial}=D-1$, where $D$ is given in \eqref{def:D}.
By renormalizing the IR convergent UV subdiagrams on full AdS
before performing the remaining IR regulated integrations,
we avoid such cut-off induced surface divergences.

\subsubsection{Series for \texorpdfstring{$G_\Delta^N$}{}}

The loop integrals we are interested in involve powers of the bulk-to-bulk propagator $G_\Delta$. To solve these, we need a convenient representation for $G_\Delta^N$ for some positive integer $N>1$. Recall that the expression for the propagator is given by
\begin{equation} \label{BtB_hyper1}
    G_\Delta(\xi) = \frac{c_\Delta}{2^{\Delta+1}\nu}\xi^\Delta{}_2F_1\left(\begin{matrix}
        \frac{\Delta}{2},\ \frac{\Delta+1}{2}\\
        \nu+1
    \end{matrix}\,;\,\xi^2\right)\,.
\end{equation}
By taking its $N$th power, we can write $G_\Delta^N$ as the following series in $\xi$
\begin{equation} \label{gkncoef}
    G_\Delta^N(\xi) = \left(\frac{c_\Delta}{2^{\Delta+1}\nu}\right)^N\sum_{k=0}^\infty g_{k,N}\xi^{N\Delta+2k}\,,
\end{equation}
where we introduced the coefficient $g_{k,N}$, defined by
\begin{equation}\label{gkncoef1}
   \left[ _2F_1\left(\begin{matrix}
    \frac{\Delta}{2},\ \frac{\Delta+1}{2}\\
    \nu+1
    \end{matrix}\,;\,\xi^2\right)\right]^N \equiv \sum_{k=0}^\infty g_{k,N}\xi^{2k}\,.
\end{equation}
One can directly check that
\begin{equation}\label{g0ngk1}
    g_{0,N} = 1\,,\hs g_{k,1} = \frac{\left(\frac{\Delta}{2}\right)_k\left(\frac{\Delta+1}{2}\right)_k}{(\nu+1)_k\,k!}\,.
\end{equation}
An application of the multinomial theorem yields the general solution,
\begin{equation} \label{general_gkN}
    g_{k, N} = \sum_{n_1 + 2n_2 + \dots + kn_k = k} \frac{N!}{(N-N_k)!} \prod_{i=1}^k \frac{1}{n_i!} \left[ \frac{\left(\frac{\Delta}{2}\right)_i \left(\frac{\Delta + 1}{2}\right)_i}{(\nu+1)_i\, i!} \right]^{n_i}, \quad N_k = \sum_{i=1}^k n_i,\quad N_k\leq N.
\end{equation}
Alternatively, one can describe the general case via the recursion formula,
\begin{equation}
    g_{0, N} = 1, \quad
    g_{k, N} = \frac{1}{k} \sum_{i=1}^k \big[i(N + 1) - k\big] \frac{\left(\frac{\Delta}{2}\right)_i \left(\frac{\Delta + 1}{2}\right)_i}{(\nu+1)_i\, i!} g_{k-i, N} \quad (\text{for } k \ge 1)
\end{equation}
For the class of loop diagrams that we study in this section, we will be able to write them as a single series involving the coefficient $g_{k,N}$. 

Divergences are expected at the coincident point $\xi=1$. Checking for the convergence of $G_\Delta^N(\xi)$, from \eqref{gkncoef} one sees that for large $k$
\begin{equation}
    \frac{g_{k+1,N}}{g_{k,N}}\frac{\xi^{2k+2}}{\xi^{2k}} = \left[1+\left(\frac{N(d-1)}{2}-1\right)\frac{1}{k}+\mathcal{O}\left(\frac{1}{k^2}\right)\right]\xi^2\,,
\end{equation}
and thus performing the ratio test
\begin{equation}
    \lim_{k\rightarrow\infty}\frac{g_{k+1,N}}{g_{k,N}}\frac{\xi^{2k+2}}{\xi^{2k}} = \xi^2\,,
\end{equation}
the series converges for $0\leq\xi^2<1$. As $\xi\rightarrow1$, the ratio test is inconclusive and one must look at the subleading term in the expansion of $g_{k+1,N}/g_{k,N}$ through Raabe's test
\begin{equation}\label{raabetest}
    \lim_{k\rightarrow\infty}k\left(\frac{g_{k+1,N}}{g_{k,N}}-1\right) = \frac{N(d-1)}{2}-1\,,
\end{equation}
where convergence requires the limit to be less than $-1$, implying in our case $d<1$. Since we are interested in $d\geq1$, the bulk propagator at coincident points is always divergent. Despite this, bulk loop integrals involving $G_\Delta^N(\xi)$ are expected to have a softer divergence near the region $\xi=1$, given by the convergence analysis in \eqref{uvconvcrit}.

The UV regularization scheme amounts to replacing the argument of $G_\Delta(\xi)$ by $\xi\rightarrow\xi_\tau\equiv\xi/\cosh\tau$ with $0<\tau\ll1$, rendering $\xi_\tau$ strictly less than 1, so the series for the regularized propagator $G_{\tau,\Delta}(\xi)\equiv G_\Delta(\xi_\tau)$ is always convergent, as can be seen from the analysis above. The regularized series representation for $G_\Delta^N$ we will use to compute the UV integrals is then
\begin{equation}\label{regGNrep}
    G_{\tau,\Delta}^N(\xi) = \left(\frac{c_\Delta}{2^{\Delta+1}\nu}\right)^N\sum_{k=0}^\infty g_{k,N}\left(\frac{\xi}{\cosh\tau}\right)^{N\Delta+2k}\,,
\end{equation}
with the bare integrals simply recovered for vanishing regulator $\tau=0$.

\subsubsection{\texorpdfstring{$\int G_\Delta^2$}{} Integral}\label{sec:G2int}

\begin{figure}[h]
    \centering
    \begin{tikzpicture}
        \draw[blue,thick] (0,0) circle (2cm);
        \draw[black] (0,0) circle (0.66cm);
        \node [above] at (0,0.66) {$G^2_\Delta$};
        \filldraw[black] (-0.66,0) circle (1.5pt);
        \filldraw[black] (0.66,0) circle (1.5pt);
        \node [left] at (-0.66,0) {$x_1$};
        \node [right] at (0.66,0) {$x_2$};
    \end{tikzpicture}
    \caption{$\int G_\Delta^2$ integral}
    \label{figG2}
\end{figure}
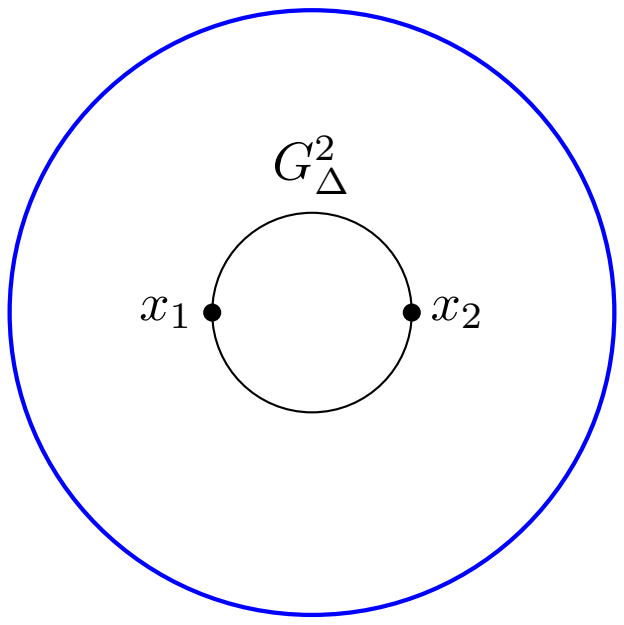

The first loop integral we will study is $\int G_\Delta^2$ (see Fig. \ref{figG2}), relevant for the figure-eight diagram in Fig. \ref{fig:wittdiag2pt}. Writing it in terms of the regularized propagator $G_{\tau,\Delta}$, the regularized integral to consider is
\begin{equation}\label{G2int}
    I^{d,2}_\Delta(x_1;\tau) = \int\dd^{d+1}x_2\sqrt{g_2}\ G_{\tau,\Delta}^2(x_1,x_2)\,,
\end{equation}
where IR convergence requires $\Delta-\frac{d}{2}>0$. The results in \eqref{NBtB_int}
imply that the integral is actually independent of $x_1$:
\begin{equation} \label{GN}
    I^{d,2}_\Delta(x_1;\tau) = \chi_\Delta^{d,2}(\tau)\,.
\end{equation}
To determine the value of the coefficient $\chi_\Delta^{d,2}(\tau)$, we will compute \eqref{G2int} using the series representation of the regularized propagator \eqref{regGNrep}. This leads to 
\begin{equation}
    I^{d,2}_\Delta(x_1;\tau) = \left(\frac{c_\Delta}{2^{\Delta+1}\nu}\right)^2\sum_{k=0}^\infty g_{k,2}\left(\frac{1}{\cosh\tau}\right)^{2\Delta+2k}V_{2\Delta+2k}(x_1)\,,
\end{equation}
where $V_{2\Delta+2k}(x_1)$ is the fundamental vertex defined in \eqref{fundvertex} with no external legs to the boundary, and whose general solution has been derived in \eqref{fundvert0}. Using this result we find
\begin{equation}\label{muNcoeff}
    \chi_\Delta^{d,2}(\tau) = \pi^\frac{d+1}{2}\left(\frac{c_\Delta}{2^{\Delta+1}\nu}\right)^2\sum_{k=0}^\infty g_{k,2}\frac{\Gamma\left(\Delta-\frac{d}{2}+k\right)}{\Gamma\left(\Delta+\frac{1}{2}+k\right)}\left(\frac{1}{\cosh\tau}\right)^{2\Delta+2k}\,.
\end{equation}
Note that as $\tau\rightarrow0$, Raabe's test (as in \eqref{raabetest}) shows that the bare loop $\chi_\Delta^{d,2}(\tau=0)$ is convergent for $d<3$, consistent with our earlier analysis in \eqref{uvconvcrit} when $N=2$. This expression constitutes the exact value of the coefficient; however, its divergent part may be obtained explicitly by going back to the loop integral and expanding it around the divergent region $\xi=1$, keeping only the finite number of terms that contribute to the divergence. This expansion can be achieved with the hypergeometric transformation \eqref{eulertr2}, allowing us to write the propagator as
\begin{equation}\label{eq:expGxi1}
    G_{\tau,\Delta}(\xi) = \frac{\Gamma\big(\frac{d-1}{2}\big)}{4\pi^\frac{d+1}{2}}\xi_\tau^\Delta(1-\xi_\tau^2)^\frac{1-d}{2}+\dotsb\,,
\end{equation}
where the dots represent less divergent terms. Note that the overall normalization in \eqref{eq:expGxi1}
is fixed by the local flat-space limit, and this provides
an alternative route to the computation presented in
Appendix \ref{app: prop}. The region near $\xi=1$ corresponds
to the near-coincident UV limit. In this region the leading
behaviour is independent of the mass of the field and the
curvature of spacetime. The normalization of the propagator
is determined by the delta function in the definition of the
Green's function, which has support only at the coincident point.

Indeed, in geodesic radial coordinates \eqref{eq: geod_polar},
$\xi_\tau=1/(\cosh r\cosh\tau)$, and for small $r$ and $\tau$,
\begin{equation}
    \xi_\tau^2=1-r^2-\tau^2
    +\mathcal O(r^4,r^2\tau^2,\tau^4)\,.
\end{equation}
Using the normalization prescription of Appendix \ref{app: prop},
we thus obtain, for $d>1$,
\begin{equation}
    G_{\tau,\Delta}(r)\sim
    \frac{\Gamma\left(\frac{d-1}{2}\right)}
    {4\pi^{\frac{d+1}{2}}}
    \frac{1}{(r^2+\tau^2)^{\frac{d-1}{2}}}
    =G_{\mathrm{flat},\tau}(r)\,,
\end{equation}
where the massless flat-space propagator is regulated using
the analogous geodesic point-splitting prescription.
In particular, the overall normalization is precisely
that required by the standard flat-space distributional identity,
$-\Box r^{1-d}=(d-1)\Omega_d\delta^{(d+1)}(\vec r)$.

This leading term is sufficient to determine the leading divergence in $\tau$ of the coefficient for all $d$ and $\Delta$. Up to $d=4$ this is the only term that contributes to the divergence, whereas for $d>4$ subleading terms in the expansion of the propagator also start contributing. Then the leading part of $I^{d,2}_\Delta$ corresponds to
\begin{equation}
    I^{d,2}_\Delta = \frac{\Gamma(\frac{d-1}{2})^2}{16\pi^{d+1}}\int_{x_2}\xi_\tau^{2\Delta}(1-\xi_\tau^2)^{1-d}+(\text{finite for }d<5).
\end{equation}
Writing the integrand as a series in $\xi$ using the binomial formula \eqref{binomial}, the integral can be computed with the vertex \eqref{fundvert0}, obtaining for the coefficient $\chi^{d,2}_\Delta$
\begin{equation}
    \chi^{d,2}_\Delta(\tau) = \frac{\Gamma(\frac{d-1}{2})^2}{16\pi^\frac{d+1}{2}}\frac{\Gamma(\Delta-\frac{d}{2})}{\Gamma(\Delta+\frac{1}{2})}\left(\frac{1}{\cosh\tau}\right)^{2\Delta}{}_2F_1\left(\begin{matrix}
        d-1,\ \Delta-\frac{d}{2} \\
        \Delta+\frac{1}{2}
    \end{matrix}\,;\,\frac{1}{\cosh^2\tau}\right)+(\text{finite for }d<5)\,.
\end{equation}
The leading divergence is thus determined by the behavior of the $_2F_1$ near $\tau=0$. The local solution of a general hypergeometric $_{p+1}F_p(a_i;b_j;z)$ near the singular point $z=1$ is controlled by the parametric excess $s=\sum_{j=1}^p b_j-\sum_{i=1}^{p+1} a_i$,
\begin{alignat}{2}
    _{p+1}F_p(a_i;b_j;z) &\sim \Gamma(-s)\frac{\prod_{j=1}^p\Gamma(b_j)}{\prod_{i=1}^{p+1}\Gamma(a_i)}(1-z)^s \qquad && (s<0),\label{eq: pfq div1}\\
    &\sim -\frac{\prod_{j=1}^p\Gamma(b_j)}{\prod_{i=1}^{p+1}\Gamma(a_i)}\ln(1-z) \qquad && (s=0).\label{eq: pfq div2}
\end{alignat}
For the case of the $_2F_1$ this is $s=\frac{3-d}{2}$. Then near $\tau=0$ we find
\begin{alignat}{2}
    _2F_1\left(\begin{matrix}
        d-1,\ \Delta-\frac{d}{2} \\
        \Delta+\frac{1}{2}
    \end{matrix}\,;\,\frac{1}{\cosh^2\tau}\right) &\sim \frac{\Gamma(\Delta+\frac{1}{2})\Gamma(\frac{d-3}{2})}{\Gamma(d-1)\Gamma(\Delta-\frac{d}{2})}\frac{1}{\tau^{d-3}} \qquad &&(d>3),\\
    &\sim -2\frac{\Gamma(\Delta+\frac{1}{2})}{\Gamma(\Delta-\frac{3}{2})}\ln\tau \qquad &&(d=3),
\end{alignat}
resulting in the leading divergence
\begin{alignat}{2}
    \chi^{d,2}_\Delta(\tau) &\sim \frac{\Gamma(\frac{d-1}{2})^2\Gamma(\frac{d-3}{2})}{16\pi^\frac{d+1}{2}\Gamma(d-1)}\frac{1}{\tau^{d-3}} \qquad &&(d>3),\label{eq:G^2 div 1}\\
    &\sim -\frac{1}{8\pi^2}\ln\tau \qquad &&(d=3).\label{eq:G^2 div 2}
\end{alignat}
Note that in all cases 
the leading divergence is independent of $\Delta$. This reflects the fact that the leading UV divergences should be independent of the mass (with $\Delta$ acting as the mass). For $d=3$ and $d=4$ the leading divergence in $\chi^{d,2}_\Delta$ is the only divergence. For $d>4$ there are also subleading divergences which are straightforward (although somewhat tedious) to work out. When $d>3$ is odd there is always a subleading log divergence, which may now depend on $\Delta$. For example, when $d=5$,
\begin{equation}
    \chi_{\Delta}^{5,2}(\tau)
    =
    \frac{1}{96\pi^3\tau^2}
    +
    \frac{m^2+5}{32\pi^3}
    \ln \tau
    +\mathcal{O}(1),
\end{equation}
where $m^2=\Delta(\Delta-5)$.

\subsubsection{\texorpdfstring{$\int G_\Delta^3K_\Delta$}{} Integral}\label{sec:G3Kint}

The second loop integral we will study is $\int G^3_\Delta K_\Delta$ (see Fig. \ref{figG3K}), relevant for the sunset diagram in Fig. \ref{fig:wittdiag2pt}. The regularized integral to consider is
\begin{equation}\label{G3Kint}
    I^{d,3}_{\Delta;\Delta}(x_1,\vec{y}_2;\tau) = \int\dd^{d+1}x_2\sqrt{g_2}\ G_{\tau,\Delta}^3(x_1,x_2)K_\Delta(x_2,\vec{y}_2)\,.
\end{equation}
\begin{figure}[h]
    \centering
    \begin{tikzpicture}
        \draw[blue,thick] (0,0) circle (2cm);
        \draw[black] (0,0) circle (0.66cm);
        \node [above] at (0,0.66) {$G^3_\Delta$};
        \filldraw[black] (-0.66,0) circle (1.5pt);
        \filldraw[black] (2,0) circle (1.5pt);
        \filldraw[black] (0.66,0) circle (1.5pt);
        \draw (0.66,0) -- (2,0) node[right]{$\vec{y}_2$};
        \node [above] at (1.33,0) {$K_\Delta$};
        \draw (-0.66,0) node[left] {$x_1$} -- (0.66,0) node[below right] {$x_2$};
    \end{tikzpicture}
    \caption{$\int G_\Delta^3K_\Delta$ integral}
    \label{figG3K}
\end{figure}
IR convergence requires $\Delta>0$ and $2\Delta-\frac{d}{2}>0$, and the results in subsection \ref{sec: ads_iso} imply that 
\begin{equation}\label{eq:defeta}
    I^{d,3}_{\Delta;\Delta}(x_1,\vec{y}_2;\tau) = \chi^{d,3}_{\Delta;\Delta}(\tau)K_\Delta(x_1,\vec{y}_2)\,.
\end{equation}
We determine $\chi^{d,3}_{\Delta;\Delta}(\tau)$ by computing \eqref{G3Kint} using the series representation of the regularized propagator \eqref{regGNrep}, leading to 
\begin{equation} \label{GNK}
    I^{d,3}_{\Delta;\Delta} = c_\Delta\left(\frac{c_\Delta}{2^{\Delta+1}\nu}\right)^3\sum_{k=0}^\infty g_{k,3}\left(\frac{1}{\cosh\tau}\right)^{3\Delta+2k}V_{3\Delta+2k,\Delta}(x_1,\vec{y}_2)\,,
\end{equation}
where $V_{3\Delta+2k,\Delta}(x_1,\vec{y}_2)$ is the fundamental vertex defined in \eqref{fundvertex} with one external leg extended to the boundary, which has been computed in \eqref{fundvert1}. Using this result, one obtains the coefficient
\begin{equation}\label{etaNcoeff}
    \chi^{d,3}_{\Delta;\Delta}(\tau) = \pi^\frac{d+1}{2}\left(\frac{c_\Delta}{2^{\Delta+1}\nu}\right)^3\sum_{k=0}^\infty g_{k,3}\frac{\Gamma\left(2\Delta-\frac{d}{2}+k\right)\Gamma\left(\Delta+k\right)}{\Gamma\left(\frac{3\Delta}{2}+k\right)\Gamma\left(\frac{3\Delta+1}{2}+k\right)}\left(\frac{1}{\cosh\tau}\right)^{3\Delta+2k}\,.
\end{equation}
In the limit $\tau\rightarrow0$, Raabe's test shows that the bare loop $\chi^{d,3}_{\Delta;\Delta}(\tau=0)$ converges for $d<2$, as expected from \eqref{uvconvcrit} when $N=3$. To compute the divergent part of the coefficient, as before we can go back to the loop integral and expand it around $\xi=1$ using \eqref{eq:expGxi1}. Keeping only this term in the expansion of the propagator is enough to determine the leading divergent part of $I^{d,3}_{\Delta;\Delta}$
\begin{equation}
    I^{d,3}_{\Delta;\Delta} = \frac{\Gamma(\frac{d-1}{2})^3}{64\pi^{\frac{3}{2}(d+1)}}\int_{x_2}\xi_\tau^{3\Delta}(1-\xi^2_\tau)^{\frac{3}{2}(1-d)}K_\Delta(x_2,\vec{y}_2)+(\text{finite for }d<3)\,.
\end{equation}
Writing the integrand as a series in $\xi$ using \eqref{binomial}, the integral is computed with the vertex formula \eqref{fundvert1}, obtaining for the coefficient $\chi^{d,3}_{\Delta;\Delta}$
\begin{align}\label{eq:divxid3}
    \chi^{d,3}_{\Delta;\Delta}(\tau) =&\, \frac{\Gamma(\frac{d-1}{2})^3}{64\pi^{d+1}}\frac{\Gamma(2\Delta-\frac{d}{2})\Gamma(\Delta)}{\Gamma(\frac{3\Delta}{2})\Gamma(\frac{3\Delta+1}{2})}\left(\frac{1}{\cosh\tau}\right)^{3\Delta}{}_3F_2\left(\begin{matrix}
        \frac{3}{2}(d-1),\ 2\Delta-\frac{d}{2},\ \Delta\\
        \frac{3\Delta}{2},\ \frac{3\Delta+1}{2}
    \end{matrix}\,;\,\frac{1}{\cosh^2\tau}\right)\nonumber\\
    &+(\text{finite for }d<3)\,.
\end{align}
The leading divergence is then determined by the behavior of the $_3F_2$ near $\tau=0$. Using \eqref{eq: pfq div1} and \eqref{eq: pfq div2} where in this case $s=2-d$, we find
\begin{alignat}{2}
    _3F_2\left(\begin{matrix}
        \frac{3}{2}(d-1),\ 2\Delta-\frac{d}{2},\ \Delta\\
        \frac{3\Delta}{2},\ \frac{3\Delta+1}{2}
    \end{matrix}\,;\,\frac{1}{\cosh^2\tau}\right) &\sim \frac{\Gamma(\frac{3\Delta}{2})\Gamma(\frac{3\Delta+1}{2})\Gamma(d-2)}{\Gamma(\frac{3(d-1)}{2})\Gamma(2\Delta-\frac{d}{2})\Gamma(\Delta)}\frac{1}{\tau^{2(d-2)}} \qquad && (d>2),\\
    &\sim -2\frac{\Gamma(\frac{3\Delta}{2})\Gamma(\frac{3\Delta+1}{2})}{\Gamma(\frac{3}{2})\Gamma(2\Delta-1)\Gamma(\Delta)}\ln\tau \qquad && (d=2),
\end{alignat}
resulting in the leading divergence
\begin{alignat}{2}
    \chi^{d,3}_{\Delta;\Delta} &\sim \frac{\Gamma(\frac{d-1}{2})^3\Gamma(d-2)}{64\pi^{d+1}\Gamma(\frac{3(d-1)}{2})}\frac{1}{\tau^{2(d-2)}} \qquad && (d>2),\label{eq: GGK_lead}\\
    &\sim -\frac{1}{16\pi^2}\ln\tau \qquad && (d=2).
\end{alignat}
As discussed before, the leading divergence is independent of $\Delta$ as expected. For $d=2$ this is the only divergence, while for integer $d>2$ there are subleading divergences coming from subleading terms in the expansion \eqref{eq:expGxi1}. For example, when $d=3$,
\begin{align} \label{chi33_sub}
&\chi_{\Delta;\Delta}^{3,3}(\tau)
\underset{\tau\to0}{=}
\frac{1}{128\pi^4\tau^2}
-\frac{3(\Delta-1)(\Delta-2)}{128 \pi^4}
\log^2 \tau
\\[2mm]
&-
\frac{1}{32\pi^4}
\Bigg[
\frac{7\Delta^2-9\Delta-4}{8} +\frac{3(\Delta-1)(\Delta-2)}{4}
\left(
2\gamma_E-1
+\psi\left(\frac{\Delta-1}{2}\right)
+\psi\left(\frac{\Delta-2}{2}\right)
\right)
\Bigg]
\log \tau
+\mathcal{O}(1). \nonumber
\end{align}

\subsubsection{\texorpdfstring{$\int G_\Delta^2K_\Delta K_\Delta$}{} Integral}\label{sec:G2KKint}

\begin{figure}[h]
    \centering
    \begin{tikzpicture}
        \draw[blue,thick] (0,0) circle (2cm);
        \draw[black] (0,0) circle (0.66cm);
        \node [above] at (0,0.66) {$G^2_\Delta$};
        \filldraw[black] (-0.66,0) circle (1.5pt);
        \filldraw[black] (1.41,1.41) circle (1.5pt);
        \filldraw[black] (1.41,-1.41) circle (1.5pt);
        \filldraw[black] (0.66,0) circle (1.5pt);
        \draw (0.66,0) -- (1.41,1.41) node[above right]{$\vec{y}_3$};
        \draw (0.66,0) -- (1.41,-1.41) node[below right]{$\vec{y}_4$};
        \node [above] at (0.8,0.7) {$K_\Delta$};
        \node [below] at (0.8,-0.7) {$K_\Delta$};
        \node [left] at (-0.66,0) {$x_1$};
        \node [right] at (0.66,0) {$x_2$};
    \end{tikzpicture}
    \caption{$\int G_\Delta^2K_\Delta K_\Delta$ integral}
    \label{figG2KK}
\end{figure}
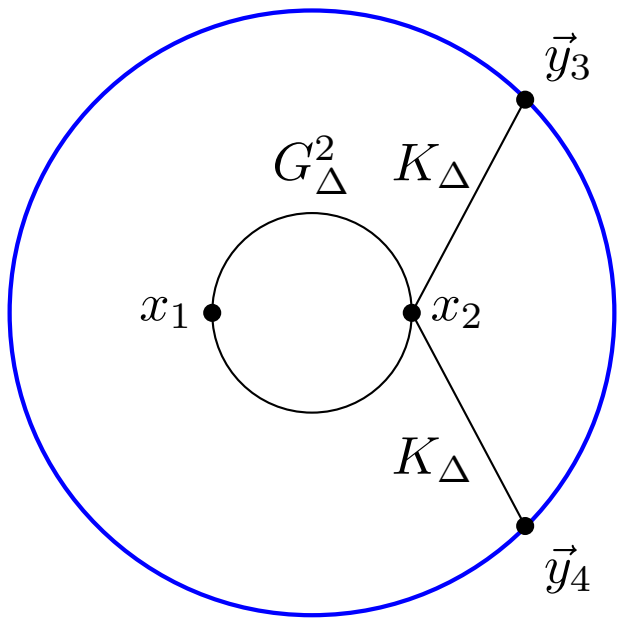

The last loop integral we will study is $\int G^2_\Delta K_\Delta K_\Delta$ (see Fig. \ref{figG2KK}), relevant for the double exchange diagram in Fig. \ref{fig:wittdiag4pt}. The regularized integral is
\begin{equation} \label{G2KK}
    I^{d,2}_{\Delta;\Delta,\Delta}(x_1,\vec{y}_3,\vec{y}_4;\tau) = \int\dd^{d+1}x_2\sqrt{g_2}\ G_{\tau,\Delta}^2(x_1,x_2)K_\Delta(x_2,\vec{y}_3)K_\Delta(x_2,\vec{y}_4)\,.
\end{equation}
IR convergence requires $\Delta>0$ and $2\Delta-\frac{d}{2}>0$, and specializing \eqref{NBtB_int}
to our case
\begin{equation}\label{eq:formgnkkint}
    I^{d,2}_{\Delta;\Delta,\Delta}(x_1,\vec{y}_3,\vec{y}_4;\tau) = K_\Delta(x_1,\vec{y}_3)K_\Delta(x_1,\vec{y}_4)\chi_{\Delta;\Delta,\Delta}^{d,2}(X_{34};\tau)\,.
\end{equation}
This is the first case of an integral that involves a function of a non-trivial AdS invariant, namely $X_{34}$ (which is equal to $X_{34} = K(x_1,\vec{y}_3)K(x_1,\vec{y}_4)|\vec{y}_{34}|^2$).
The function $\chi_{\Delta;\Delta,\Delta}^{d,2}$ may be determined from a direct computation of the integral \eqref{G2KK} using the representation of the regularized propagator \eqref{regGNrep}, identifying the fundamental vertex $V_{2\Delta+2k,\Delta,\Delta}(x_1,\vec{y}_3,\vec{y}_4)$ defined in \eqref{fundvertex} and whose general result has been derived in \eqref{fundvert2}, obtaining for the coefficient
\begin{align}\label{chicoeff}
    \chi^{d,2}_{\Delta;\Delta,\Delta} =\,&\pi^\frac{d+1}{2}\left(\frac{c_\Delta}{2^{\Delta+1}\nu}\right)^2\sum_{k=0}^\infty g_{k,2}\frac{\Gamma\left(2\Delta-\frac{d}{2}+k\right)\Gamma\left(\Delta+k\right)}{\Gamma\left(\Delta+\frac{1}{2}+k\right)\Gamma\left(2\Delta+k\right)}{}_2F_1\left(\begin{matrix}
        \Delta,\ \Delta\\
        2\Delta+k
    \end{matrix}\,;\,1-X_{34}
    \right)\left(\frac{1}{\cosh\tau}\right)^{2\Delta+2k}\,.
\end{align}
In general, it is convenient to express this function as a series in $X_{34}$ (instead of $1-X_{34}$). This can be achieved with the hypergeometric transformations \eqref{hypt2int_m0} and \eqref{hypt2int_n>}, allowing us to express the coefficient as a sum of two terms
\begin{equation}
    \chi^{d,2}_{\Delta;\Delta,\Delta} = \chi_1+\chi_2\,,
\end{equation}
where $\chi_1$ and $\chi_2$ are given by
\begin{align}
    \chi_1 &= \pi^\frac{d+1}{2}\left(\frac{c_\Delta}{2^{\Delta+1}\nu}\right)^2\sum_{k=1}^\infty g_{k,2}\frac{\Gamma(2\Delta-\frac{d}{2}+k)\Gamma(k)}{\Gamma(\Delta+\frac{1}{2}+k)\Gamma(\Delta+k)}\left(\frac{1}{\cosh\tau}\right)^{2\Delta+2k}\sum_{i=0}^{k-1}\frac{(\Delta)_i^2}{(1-k)_i\,i!}X_{34}^i\,,\\
    \chi_2 &= \pi^\frac{d+1}{2}\left(\frac{c_\Delta}{2^{\Delta+1}\nu}\right)^2\sum_{k=0}^\infty g_{k,2}\frac{\Gamma(2\Delta-\frac{d}{2}+k)(-1)^k}{\Gamma(\Delta+\frac{1}{2}+k)\Gamma(\Delta+k)}\left(\frac{1}{\cosh\tau}\right)^{2\Delta+2k}\sum_{i=0}^\infty\frac{(\Delta)_{k+i}^2}{(k+i)!\,i!}X_{34}^{k+i}\nonumber\\
    &\hspace{5cm}\times[-\ln X_{34}+\psi(i+1)+\psi(k+i+1)-2\psi(k+i+\Delta)].
\end{align}
The first term $\chi_1$ can be processed using
\begin{align}
    \sum_{k=1}^\infty\sum_{i=0}^{k-1}a_{k,i} &= \sum_{i=0}^\infty\sum_{k=i+1}^\infty a_{k,i}\,,\\
    \frac{\Gamma(k)}{(1-k)_i} &= (-1)^i\Gamma(k-i)\,,
\end{align}
while for $\chi_2$ useful relations are 
\begin{align}
    \sum_{k=0}^\infty\sum_{i=0}^\infty a_{k,i} &= \sum_{i=0}^\infty\sum_{k=0}^ia_{k,i-k}\,,\\
    \frac{1}{(i-k)!} &= \frac{(-1)^k(-i)_k}{i!}\,,\\
    \psi(i-k+1) &= \psi(i+1) + \sum_{l=0}^{k-1}\frac{1}{l-i}\,,\\
    \sum_{k=1}^i\sum_{l=0}^{k-1}a_{k,l} &= \sum_{l=0}^{i-1}\sum_{k=l+1}^ia_{k,l}\,,\\
    \frac{(-i)_k}{l-i} &= (-i)_l(l-i+1)_{k-l-1}\,.
\end{align}
These allow us to write the coefficient $\chi^{d,2}_{\Delta;\Delta,\Delta}$ as the following series in $X_{34}$
\begin{equation}\label{eq:g2kkchiform}
    \chi^{d,2}_{\Delta;\Delta,\Delta}\left(X_{34};\tau\right) = \sum_{i=0}^\infty\left[c_i(\tau)+d_i(\tau)\ln X_{34}\right]\left(X_{34}\right)^i\,,
\end{equation}
with $c_i$ and $d_i$ given by
\begin{align}
    &c_i(\tau) = \pi^\frac{d+1}{2}\left(\frac{c_\Delta}{2^{\Delta+1}\nu}\right)^2\frac{(\Delta)_i^2}{i!^2}2[\psi(i+1)-\psi(i+\Delta)]\sum_{k=0}^i g_{k,2}\frac{\Gamma(2\Delta-\frac{d}{2}+k)(-i)_k}{\Gamma(\Delta+\frac{1}{2}+k)\Gamma(\Delta+k)}\left(\frac{1}{\cosh\tau}\right)^{2\Delta+2k}\nonumber\\
    &+\pi^\frac{d+1}{2}\left(\frac{c_\Delta}{2^{\Delta+1}\nu}\right)^2\frac{(\Delta)_i^2}{i!^2}\sum_{l=0}^i(-i)_l\sum_{k=l+1}^\infty g_{k,2}\frac{\Gamma(2\Delta-\frac{d}{2}+k)(l-i+1)_{k-l-1}}{\Gamma(\Delta+\frac{1}{2}+k)\Gamma(\Delta+k)}\left(\frac{1}{\cosh\tau}\right)^{2\Delta+2k},\label{eq:cicoeff}\\
    &d_i(\tau) = -\pi^\frac{d+1}{2}\left(\frac{c_\Delta}{2^{\Delta+1}\nu}\right)^2\frac{(\Delta)_i^2}{i!^2}\sum_{k=0}^i g_{k,2}\frac{\Gamma(2\Delta-\frac{d}{2}+k)(-i)_k}{\Gamma(\Delta+\frac{1}{2}+k)\Gamma(\Delta+k)}\left(\frac{1}{\cosh\tau}\right)^{2\Delta+2k}\,.\label{eq:dicoeff}
\end{align}
The two coefficients are not independent. Let us define, for real $\beta$ and
$\tau>0$,
\begin{equation}\label{eq:dbeta}
d_\beta(\tau)=-\pi^{\frac{d+1}{2}}\left(\frac{c_\Delta}{2^{\Delta+1}\nu}\right)^2
\frac{\Gamma(\Delta+\beta)^2}{\Gamma(\Delta)^2\,\Gamma(\beta+1)^2}
\sum_{k=0}^{\infty}g_{k,2}\,
\frac{\Gamma(2\Delta-\frac d2+k)\,(-\beta)_k}{\Gamma(\Delta+\frac12+k)\,\Gamma(\Delta+k)}
\left(\frac{1}{\cosh\tau}\right)^{2\Delta+2k}.
\end{equation}
At $\beta=i$ the sum truncates at $k=i$, because $(-i)_k=0$ for $k>i$, and
\eqref{eq:dbeta} reduces to \eqref{eq:dicoeff}. For $\tau>0$ the series converges and
can be differentiated term by term. Since $\partial_\beta(-\beta)_k|_{\beta=i}$
does not vanish for $k>i$, the derivative involves the full sum: the derivative
of the prefactor gives the first line of \eqref{eq:cicoeff}, and the derivative of
$(-\beta)_k$ gives the second. Thus
\begin{equation}\label{eq:cider}
c_i(\tau)=\partial_\beta d_\beta(\tau)\big|_{\beta=i}\,,
\end{equation}
for all $d$ and $\Delta$, and \eqref{eq:g2kkchiform} takes the compact form
\begin{equation}\label{eq:g2kkchiformcompact}
\chi^{d,2}_{\Delta;\Delta,\Delta}(X_{34};\tau)=\sum_{i=0}^{\infty}
\partial_\beta\Big[d_\beta(\tau)\,X_{34}^{\beta}\Big]\Big|_{\beta=i}\,.
\end{equation}
Since $d_i$ consists of a terminating series, with each term being finite in the limit $\tau\rightarrow0$, it is convergent in this limit. Similarly,  in $c_i$ the first series and the double series with $l<i$ also terminate and thus they are also convergent. All the UV divergences of $\chi^{d,2}_{\Delta;\Delta,\Delta}$ are contained then in the $l=i$ term of the double series in $c_i$. Indeed, performing Raabe's test on this term suggests the coefficients $c_i$ converge for
\begin{equation}\label{ciconvcond}
    d < 3+2i\,.
\end{equation}
That is, $c_0$ converges for $d<3$, $c_1$ converges for $d<5$, $c_2$ converges for $d<7$, and so on.

As in the previous cases, we can obtain the divergent part of the coefficient $\chi^{d,2}_{\Delta;\Delta,\Delta}$ independently by zooming in on the divergent region $\xi=1$ of the loop integral, thanks to the expansion \eqref{eq:expGxi1} of the bulk propagator. Keeping the first term in this expansion is enough to compute the leading divergence for all $d$
\begin{equation}
    I^{d,2}_{\Delta,\Delta,\Delta} = \frac{\Gamma(\frac{d-1}{2})^2}{16\pi^{d+1}}\int_{x_2}\xi_\tau^{2\Delta}(1-\xi_\tau^2)^{1-d}K_\Delta(x_2,\vec{y}_3)K_\Delta(x_2,\vec{y}_4)+(\text{finite for }d<5)\,.
\end{equation}
Computing this integral with the vertex formula \eqref{fundvert2}, we find for the coefficient $\chi^{d,2}_{\Delta;\Delta,\Delta}$
\begin{align}
    \chi^{d,2}_{\Delta;\Delta,\Delta} =&\, \frac{d-1}{16\pi^\frac{d+1}{2}}\frac{\Gamma(\frac{d-1}{2})^2\Gamma(2\Delta-\frac{d}{2}+1)}{\Gamma(\Delta+1)\Gamma(\Delta+\frac{3}{2})}{}_4F_3\left(\begin{matrix}
        d,\ 2\Delta-\frac{d}{2}+1,\ 1,\ 1\\
        \Delta+1,\ \Delta+\frac{3}{2},\ 2
    \end{matrix}\,;\,\frac{1}{\cosh^2\tau}\right)\left(\frac{1}{\cosh\tau}\right)^{2(\Delta+1)}\nonumber\\
    &+(\text{finite for }d<5)\,.
\end{align}
We note that this is only the leading-order divergence when $d>4$.
The leading divergence is then determined by the behavior of the $_4F_3$ near $\tau=0$. Using \eqref{eq: pfq div1} and \eqref{eq: pfq div2} where in this case $s=\frac{3-d}{2}$, we find
\begin{alignat}{2}
    _4F_3\left(\begin{matrix}
        d,\ 2\Delta-\frac{d}{2}+1,\ 1,\ 1\\
        \Delta+1,\ \Delta+\frac{3}{2},\ 2
    \end{matrix}\,;\,\frac{1}{\cosh^2\tau}\right) &\sim \frac{\Gamma(\Delta+1)\Gamma(\Delta+\frac{3}{2})\Gamma(\frac{d-3}{2})}{\Gamma(d)\Gamma(2\Delta-\frac{d}{2}+1)}\frac{1}{\tau^{d-3}} \qquad && (d>3),\\
    &\sim -\frac{\Gamma(\Delta+1)\Gamma(\Delta+\frac{3}{2})}{\Gamma(2\Delta-\frac{1}{2})}\ln\tau \qquad && (d=3),
\end{alignat}
resulting in the leading divergence
\begin{alignat}{2}
    \chi^{d,2}_{\Delta;\Delta,\Delta} &\sim \frac{\Gamma(\frac{d-1}{2})^2\Gamma(\frac{d-3}{2})}{16\pi^\frac{d+1}{2}\Gamma(d-1)}\frac{1}{\tau^{d-3}} \qquad &&(d>3),\label{eq: GGKK_lead}\\
    &\sim -\frac{1}{8\pi^2}\ln\tau \qquad &&(d=3).\label{chi32DDD_div}
\end{alignat}
Note this is exactly the same leading divergence obtained for the coefficient $\chi^{d,2}_\Delta$ in \eqref{eq:G^2 div 1} and \eqref{eq:G^2 div 2}, corresponding also to the integral of $G^2_\Delta$ but in this case with no external $K_\Delta$'s attached. This is to be expected from the analysis in subsection \ref{sec:converg}, where attaching an arbitrary number of external legs to the loop integral does not change its leading UV behavior. For $d=3$ and $d=4$ this is the only divergence of $\chi^{d,2}_{\Delta;\Delta,\Delta}$, while for $d>4$, given \eqref{eq:g2kkchiform} and \eqref{ciconvcond}, we also expect subleading divergences proportional to powers of $X_{34}$.

\subsection{Solvable examples: $\Delta=d-1$ and $\Delta=d-2$} %
\label{sec:UVexample}

In this section, we illustrate the evaluation of the UV divergent integrals discussed in the previous subsections. 
We will discuss the case of scalar operators with conformal dimensions $\Delta=d-1$ and $\Delta=d-2$. These were chosen because in these cases all loop integrals can be computed analytically and also because these cover the cases we discuss in section \ref{sec:phi4}.
Note that these dimensions cover all cases of relevant operators with integer $\Delta$ and $\Delta>\frac{d}{2}$ (so the dual scalar fields satisfy Dirichlet boundary conditions), up to $d+1=7$ bulk dimensions. Moreover, for $d=3$ and $d=5$ these also include the case of a conformally coupled scalar ($\Delta=\frac{d+1}{2}$). 

The simplification in these cases is due to the fact that the coefficient $g_{k, N}$, which in general is given by the complicated formula \eqref{general_gkN}, now simplifies enormously. To see this, note that 
since either $\Delta=d-1$ or $\Delta=d-2$, 
an upper parameter of the hypergeometric function (an $a_i$ parameter in the notation of \eqref{def_hyper}) that appears in \eqref{gkncoef} is equal to a lower one (a $b_i$ parameter), and thus upon use of \eqref{red_pq}, \eqref{binomial}, \eqref{binomial_prod} we find
\begin{align}
    _2F_1\left(\begin{matrix}
        \frac{\Delta}{2},\ \frac{\Delta+1}{2}\\
        \Delta-\frac{d}{2}+1
    \end{matrix}\,;\,\xi^2\right)^N 
    = \sum_{k=0}^\infty\frac{1}{k!}\left(\frac{N(d-1)}{2}\right)_k\xi^{2k}\,,
\end{align}
and therefore in these two cases
\begin{equation}
    g_{k,N} = \frac{1}{k!}\left(\frac{N(d-1)}{2}\right)_k\,.
\end{equation}
Then for $\Delta=d-1$ and $\Delta=d-2$, 
the functions $\chi^{d,2}_\Delta$, $\chi^{d,3}_{\Delta;\Delta}$ and $\chi^{d,2}_{\Delta;\Delta,\Delta}$, the latter in terms of the coefficients $c_i$ and $d_i$, can be computed in closed form in terms of hypergeometric functions,
\begin{align}
    \chi_\Delta^{d,2}(\tau) &=\pi^\frac{d+1}{2}\left(\frac{c_\Delta}{2^{\Delta+1}\nu}\right)^2\frac{\Gamma\left(\Delta-\frac{d}{2}\right)}{\Gamma\left(\Delta+\frac{1}{2}\right)}\left(\frac{1}{\cosh\tau}\right)^{2\Delta}{}_2F_1\left(\begin{matrix}
        d-1,\ \Delta-\frac{d}{2}\\
        \Delta+\frac{1}{2}
    \end{matrix}\,;\,\frac{1}{\cosh^2\tau}\right)\,,\label{eq:G2example}\\
    \chi^{d,3}_{\Delta;\Delta}(\tau) &= \pi^\frac{d+1}{2}\left(\frac{c_\Delta}{2^{\Delta+1}\nu}\right)^3\frac{\Gamma\left(2\Delta-\frac{d}{2}\right)\Gamma(\Delta)}{\Gamma\left(\frac{3\Delta}{2}\right)\Gamma\left(\frac{3\Delta+1}{2}\right)}\left(\frac{1}{\cosh\tau}\right)^{3\Delta}{}_3F_2\left(\begin{matrix}
        \frac{3(d-1)}{2},\ 2\Delta-\frac{d}{2},\ \Delta\\
        \frac{3\Delta}{2},\ \frac{3\Delta+1}{2}
    \end{matrix}\,;\,\frac{1}{\cosh^2\tau}\right)\,,\label{eq:G3Kexample}
\end{align}
\begin{align}
    c_i(\tau) =\,& \pi^\frac{d+1}{2}\left(\frac{c_\Delta}{2^{\Delta+1}\nu}\right)^2\frac{2\,\Gamma\left(2\Delta-\frac{d}{2}\right)(\Delta)_i^2\left[\psi(1+i)-\psi(\Delta+i)\right]}{\Gamma(\Delta)\Gamma\left(\Delta+\frac{1}{2}\right)i!^2}\left(\frac{1}{\cosh\tau}\right)^{2\Delta}\nonumber\\
    &\ \times{}_3F_2\left(\begin{matrix}
        d-1,\ 2\Delta-\frac{d}{2},\ -i\\
        \Delta,\ \Delta+\frac{1}{2}
    \end{matrix}\,;\,\frac{1}{\cosh^2\tau}\right)\nonumber\\
    +&\pi^\frac{d+1}{2}\left(\frac{c_\Delta}{2^{\Delta+1}\nu}\right)^2\frac{(d-1)\Gamma\left(2\Delta-\frac{d}{2}+1\right)(\Delta)_i^2}{\Gamma(\Delta+1)\Gamma\left(\Delta+\frac{3}{2}\right)i!^2}\left(\frac{1}{\cosh\tau}\right)^{2(\Delta+1)}\nonumber\\
    &\ \times F^{3,2,1}_{3,1,0}\left(\begin{matrix}
        d,\ 2\Delta-\frac{d}{2}+1,\ 1-i\\
        \Delta+1,\ \Delta+\frac{3}{2},\ 2
    \end{matrix}\,;\,\begin{matrix}
        1,\ -i\\
        1-i
    \end{matrix}\,;\,\begin{matrix}
        1\\
        -
    \end{matrix}\,;\,\frac{1}{\cosh^2\tau},\ \frac{1}{\cosh^2\tau}\right)\,,\label{eq:ciexample}\\
    d_i(\tau) =\,& -\pi^\frac{d+1}{2}\left(\frac{c_\Delta}{2^{\Delta+1}\nu}\right)^2\frac{\Gamma\left(2\Delta-\frac{d}{2}\right)(\Delta)_i^2}{\Gamma(\Delta)\Gamma\left(\Delta+\frac{1}{2}\right)i!^2}\left(\frac{1}{\cosh\tau}\right)^{2\Delta}{}_3F_2\left(\begin{matrix}
        d-1,\ 2\Delta-\frac{d}{2},\ -i\\
        \Delta,\ \Delta+\frac{1}{2}
    \end{matrix}\,;\,\frac{1}{\cosh^2\tau}\right)\,.\label{eq:diexample}
\end{align}
where in $c_i$, the function $F^{3,2,1}_{3,1,0}$ is the Kamp\'e de F\'eriet function whose general definition is given in \eqref{kampedef}. For the case at hand,  
\begin{align}
    &F^{3,2,1}_{3,1,0}\left(\begin{matrix}
        d,\ 2\Delta-\frac{d}{2}+1,\ 1-i\\
        \Delta+1,\ \Delta+\frac{3}{2},\ 2
    \end{matrix}\,;\,\begin{matrix}
        1,\ -i\\
        1-i
    \end{matrix}\,;\,\begin{matrix}
        1\\
        -
    \end{matrix}\,;\,\frac{1}{\cosh^2\tau},\ \frac{1}{\cosh^2\tau}\right)\nonumber\\
    &\hspace{3cm}= \sum_{l=0}^\infty\sum_{k=0}^\infty\frac{(d)_{l+k}\left(2\Delta-\frac{d}{2}+1\right)_{l+k}(1-i)_{l+k}(1)_l(-i)_l(1)_k}{(\Delta+1)_{l+k}\left(\Delta+\frac{3}{2}\right)_{l+k}(2)_{l+k}(1-i)_l\,l!\,k!}\left(\frac{1}{\cosh\tau}\right)^{2(l+k)}\,.
\end{align}
In this specific case, the $l$-series terminates at $l=i$ because the factor $(-i)_l$ vanishes when $l>i$. Then, by performing the $k$-series one can express the $F^{3,2,1}_{3,1,0}$ as a finite sum of generalized hypergeometric functions
\begin{align}
    &F^{3,2,1}_{3,1,0}\left(\begin{matrix}
        d,\ 2\Delta-\frac{d}{2}+1,\ 1-i\\
        \Delta+1,\ \Delta+\frac{3}{2},\ 2
    \end{matrix}\,;\,\begin{matrix}
        1,\ -i\\
        1-i
    \end{matrix}\,;\,\begin{matrix}
        1\\
        -
    \end{matrix}\,;\,\frac{1}{\cosh^2\tau},\ \frac{1}{\cosh^2\tau}\right)\\
    &=\sum_{l=0}^i\frac{(d)_l\left(2\Delta-\frac{d}{2}+1\right)_l(-i)_l}{(\Delta+1)_l\left(\Delta+\frac{3}{2}\right)_l(2)_l}\left(\frac{1}{\cosh\tau}\right)^{2l}{}_4F_3\left(\begin{matrix}
        d+l,\ 2\Delta-\frac{d}{2}+1+l,\ l-i+1,\ 1\\
        \Delta+1+l,\ \Delta+\frac{3}{2}+l,\ 2+l
    \end{matrix}\,;\,\frac{1}{\cosh^2\tau}\right)\,. \nonumber
\end{align}
These results constitute a class of parameters where the bulk loop integrals discussed in section \ref{sec:UVintegrals} can be solved analytically, namely for the class $\Delta=d-1$, $\Delta=d-2$. For specific values of $d,\Delta$ satisfying one of these conditions, by plugging them in these results one can work out their explicit expansion in the UV regulator $\tau$. To exemplify this, we will show it for the cases of $d=3,\Delta=2$ and $d=4,\Delta=3$. Other cases from this class of parameters can be analyzed in an identical manner.

\subsubsection*{Case \texorpdfstring{$d=3,\ \Delta=2$}{}}\label{sec:example1}

Evaluating \eqref{eq:G2example}-\eqref{eq:diexample} at $d=3$ and $\Delta=2$
\begin{align}
    \chi^{3,2}_2(\tau) =\,& \frac{1}{12\pi^2}\left(\frac{1}{\cosh\tau}\right)^4{}_2F_1\left(2,\frac{1}{2};\frac{5}{2};\frac{1}{\cosh^2\tau}\right)\,,\\
    \chi^{3,3}_{2;2}(\tau) =\,& \frac{1}{320\pi^4}\left(\frac{1}{\cosh\tau}\right)^6{}_2F_1\left(\frac{5}{2},2;\frac{7}{2};\frac{1}{\cosh^2\tau}\right)\,,\\
    c_i(\tau) =\,& -\frac{1}{8\pi^2}(1+i)\left(\frac{1}{\cosh\tau}\right)^4{}_1F_0\left(-i\,;\,\frac{1}{\cosh^2\tau}\right)\nonumber\\
    &+\frac{1}{16\pi^2}(1+i)^2\left(\frac{1}{\cosh\tau}\right)^6F^{1,2,1}_{1,1,0}\left(\begin{matrix}
        1-i\\
        2
    \end{matrix}\,;\,\begin{matrix}
        1,\ -i\\
        1-i
    \end{matrix}\,;\,\begin{matrix}
        1\\
        -
    \end{matrix}\,;\,\frac{1}{\cosh^2\tau},\ \frac{1}{\cosh^2\tau}\right)\,,
    \label{ci32} \\
    d_i(\tau) =\,& -\frac{1}{16\pi^2}(1+i)^2\left(\frac{1}{\cosh\tau}\right)^4{}_1F_0\left(-i\,;\,\frac{1}{\cosh^2\tau}\right)\,.
\end{align}
The $\tau$-expansion of the first two coefficients can be worked out directly
\begin{align}
    \chi^{3,2}_2(\tau) &= -\frac{\ln\tau}{8\pi^2}+\frac{2\ln2-1}{16\pi^2}+\mathcal{O}(\tau)\,,\\
    \chi^{3,3}_{2;2}(\tau) &= \frac{1}{128\pi^4\tau^2}+\frac{3\ln\tau}{128\pi^4}+\frac{5-9\ln2}{384\pi^4}+\mathcal{O}(\tau)\,.
\end{align}
The divergent terms agree with what we derived earlier in \eqref{eq:G^2 div 2} and \eqref{chi33_sub} (in the latter upon use of $x\psi(\frac{x}{2})\xrightarrow[]{x\to0} -2$).

For the last two coefficients, the hypergeometric $_1F_0$ is convergent as $\tau\rightarrow0$ and we find
\begin{equation}
    _1F_0\left(-i\,;\,\frac{1}{\cosh^2\tau}\right) = {}_1F_0(-i;1)+\mathcal{O}(\tau) = \delta_{i,0}+\mathcal{O}(\tau)\,.
\end{equation}
In turn, the Kamp\'e de F\'eriet function appearing in \eqref{ci32} is an example of 
the special case in \eqref{kampe112}, and thus we may express it as the product of two hypergeometric functions,
\begin{align}
    F^{1,2,1}_{1,1,0}\left(\begin{matrix}
        1-i\\
        2
    \end{matrix}\,;\,\begin{matrix}
        1,\ -i\\
        1-i
    \end{matrix}\,;\,\begin{matrix}
        1\\
        -
    \end{matrix}\,;\,\frac{1}{\cosh^2\tau},\ \frac{1}{\cosh^2\tau}\right) &= {}_1F_0\left(-i\,;\,\frac{1}{\cosh^2\tau}\right){}_2F_1\left(1,1;2;\frac{1}{\cosh^2\tau}\right)\,,\\
    &= -2\ln\tau\,\delta_{i,0}+\mathcal{O}(\tau)\,.
\end{align}
Note that when the Kamp\'e de F\'eriet function is not given in terms 
of simpler functions, its regulator expansion may still be obtained directly from its series representation as a sum of hypergeometric functions. To illustrate this point, for the current example this representation takes the form
\begin{equation}
    F^{1,2,1}_{1,1,0}\left(\begin{matrix}
        1-i\\
        2
    \end{matrix}\,;\,\begin{matrix}
        1,\ -i\\
        1-i
    \end{matrix}\,;\,\begin{matrix}
        1\\
        -
    \end{matrix}\,;\,\frac{1}{\cosh^2\tau},\ \frac{1}{\cosh^2\tau}\right) =\sum_{l=0}^i\frac{(-i)_l}{\Gamma(2+l)}\left(\frac{1}{\cosh\tau}\right)^{2l}{}_2F_1\left(\begin{matrix}
        l-i+1,\ 1\\
        2+l
    \end{matrix}\,;\,\frac{1}{\cosh^2\tau}\right)\,.
\end{equation}
From a convergence analysis, as $\tau\rightarrow0$ the series is expected to diverge for $i=0$ and converge for $i>0$. This is of course consistent with the convergence region $d<3+2i$ of the coefficient $c_i(\tau)$ derived previously, for the particular case $d=3$. We may thus discuss separately the two cases.
First for $i=0$, 
\begin{equation}
    F^{1,2,1}_{1,1,0}\left(\begin{matrix}
        1-i\\
        2
    \end{matrix}\,;\,\begin{matrix}
        1,\ -i\\
        1-i
    \end{matrix}\,;\,\begin{matrix}
        1\\
        -
    \end{matrix}\,;\,\frac{1}{\cosh^2\tau},\ \frac{1}{\cosh^2\tau}\right)\bigg\vert_{i=0} = {}_2F_1\left(\begin{matrix}
        1,\ 1\\
        2
    \end{matrix}\,;\,\frac{1}{\cosh^2\tau}\right) = -2\ln\tau+\mathcal{O}(\tau)\,,
\end{equation}
and then for the case $i>0$, safely expanding around $\tau=0$
\begin{align}
    F^{1,2,1}_{1,1,0}\left(\begin{matrix}
        1-i\\
        2
    \end{matrix}\,;\,\begin{matrix}
        1,\ -i\\
        1-i
    \end{matrix}\,;\,\begin{matrix}
        1\\
        -
    \end{matrix}\,;\,\frac{1}{\cosh^2\tau},\ \frac{1}{\cosh^2\tau}\right)\bigg\vert_{i>0} &= \sum_{l=0}^i\frac{(-i)_l}{\Gamma(2+l)}{}_2F_1\left(\begin{matrix}
        l-i+1,\ 1\\
        2+l
    \end{matrix}\,;\,1\right)+\mathcal{O}(\tau) \nonumber \\
    &= \frac{1}{i}{}_1F_0(-i;1)+\mathcal{O}(\tau)
= \mathcal{O}(\tau)\,,
\end{align}
where in the last step we used ${}_1F_0(-i;1)=0$ since $i>0$. Thus, we 
recover the same expansion as before. 

Putting everything together, this results in the following $\tau$-expansion of the coefficients $c_i$ and $d_i$,
\begin{equation}
    c_i(\tau) = -\frac{1}{8\pi^2}(\ln\tau+1)\delta_{i,0}+\mathcal{O}(\tau)\,,\hs d_i(\tau) = -\frac{1}{16\pi^2}\delta_{i,0}+\mathcal{O}(\tau)\,,
\end{equation}
and thus upon use of \eqref{eq:g2kkchiform} we finally get, 
\begin{equation}
    \chi^{3,2}_{2;2,2}(X_{34};\tau) = -\frac{\ln\tau}{8\pi^2}-\frac{\ln X_{34}+2}{16\pi^2}+\mathcal{O}(\tau).
\end{equation}
The divergent part agrees with \eqref{chi32DDD_div}.

\subsubsection*{Case \texorpdfstring{$d=4,\ \Delta=3$}{}}\label{sec:example2}

Evaluating \eqref{eq:G2example}-\eqref{eq:diexample} at $d=4$ and $\Delta=3$
\begin{align}
    \chi^{4,2}_3(\tau) =\,& \frac{1}{120\pi^2}\left(\frac{1}{\cosh\tau}\right)^6{}_2F_1\left(3,1;\frac{7}{2};\frac{1}{\cosh^2\tau}\right)\,,\\
    \chi^{4,3}_{3;3}(\tau) =\,& \frac{1}{6720\pi^4}\left(\frac{1}{\cosh\tau}\right)^9{}_2F_1\left(4,3;5;\frac{1}{\cosh^2\tau}\right)\,,\\
    c_i(\tau) =\,& -\frac{\Gamma(3+i)(3+2i)}{80\pi^2\, i!}\left(\frac{1}{\cosh\tau}\right)^6{}_2F_1\left(4,-i;\frac{7}{2};\frac{1}{\cosh^2\tau}\right)\nonumber\\
    &+\frac{\Gamma(3+i)^2}{140\pi^2\,i!^2}\left(\frac{1}{\cosh\tau}\right)^8F^{2,2,1}_{2,1,0}\left(\begin{matrix}
        5,\ 1-i\\
        \frac{9}{2},\ 2
    \end{matrix}\,;\,\begin{matrix}
        1,\ -i\\
        1-i
    \end{matrix}\,;\,\begin{matrix}
        1\\
        -
    \end{matrix}\,;\,\frac{1}{\cosh^2\tau},\ \frac{1}{\cosh^2\tau}\right)\,,\\
    d_i(\tau) =\,& -\frac{\Gamma(3+i)^2}{160\pi^2\,i!^2}\left(\frac{1}{\cosh\tau}\right)^6{}_2F_1\left(4,-i;\frac{7}{2};\frac{1}{\cosh^2\tau}\right)\,.
\end{align}
For the first two coefficients we find
\begin{align}
    \chi^{4,2}_3(\tau) &= \frac{1}{128\pi\tau}-\frac{1}{24\pi^2}+\mathcal{O}(\tau)\,,\\
    \chi^{4,3}_{3;3}(\tau) &= \frac{1}{3360\pi^4\tau^4}-\frac{31}{20160\pi^4\tau^2}-\frac{\ln\tau}{280\pi^4}+\frac{109}{172800\pi^4}+\mathcal{O}(\tau)\,.
\end{align}
One can check that the leading divergences agree with \eqref{eq:G^2 div 1} and \eqref{eq: GGK_lead} (and computing the subleading divergences in the latter also confirms the next-to-leading and next-to-next-to-leading coefficients of $\chi^{4,3}_{3;3}$).

Now, moving to the $c_i(\tau)$ and $d_i(\tau)$ coefficients, we first note that the hypergeometric $_2F_1$ is convergent in the limit $\tau\rightarrow0$
\begin{equation}
    _2F_1\left(4,-i;\frac{7}{2};\frac{1}{\cosh^2\tau}\right) = {}_2F_1\left(4,-i;\frac{7}{2};1\right)+\mathcal{O}(\tau) = -\frac{15\,\Gamma\left(-\frac{1}{2}+i\right)}{16\,\Gamma\left(\frac{7}{2}+i\right)}+\mathcal{O}(\tau)\,.
\end{equation}
There is no simpler expression known for the Kamp\'e de F\'eriet function; however, as mentioned in the previous example its regulator expansion can be obtained directly from its representation as a sum of hypergeometric functions,
\begin{align}
    &F^{2,2,1}_{2,1,0}\left(\begin{matrix}
        5,\ 1-i\\
        \frac{9}{2},\ 2
    \end{matrix}\,;\,\begin{matrix}
        1,\ -i\\
        1-i
    \end{matrix}\,;\,\begin{matrix}
        1\\
        -
    \end{matrix}\,;\,\frac{1}{\cosh^2\tau},\ \frac{1}{\cosh^2\tau}\right)\nonumber\\
    &\hspace{3cm}=\sum_{l=0}^i\frac{(5)_l(-i)_l}{\left(\frac{9}{2}\right)_l(2)_l}\left(\frac{1}{\cosh\tau}\right)^{2l}{}_3F_2\left(\begin{matrix}
        5+l,\ l-i+1,\ 1\\
        \frac{9}{2}+l,\ 2+l
    \end{matrix}\,;\,\frac{1}{\cosh^2\tau}\right)\,.
\end{align}
A convergence analysis suggests that the series diverges for $i=0$ and converges for $i>0$ as $\tau\rightarrow0$. We thus consider these two cases separately.
First for $i=0$,
\begin{align}
    F^{2,2,1}_{2,1,0}\left(\begin{matrix}
        5,\ 1-i\\
        \frac{9}{2},\ 2
    \end{matrix}\,;\,\begin{matrix}
        1,\ -i\\
        1-i
    \end{matrix}\,;\,\begin{matrix}
        1\\
        -
    \end{matrix}\,;\,\frac{1}{\cosh^2\tau},\ \frac{1}{\cosh^2\tau}\right)\bigg\vert_{i=0} &= {}_3F_2\left(\begin{matrix}
        5,\ 1,\ 1\\
        \frac{9}{2},\ 2
    \end{matrix}\,;\,\frac{1}{\cosh^2\tau}\right)\,,\\
    &= \frac{35\pi}{128\tau}+\frac{14}{15}+\mathcal{O}(\tau)\,,
\end{align}
and then for $i>0$ expanding around $\tau=0$
\begin{align}
    F^{2,2,1}_{2,1,0}\left(\begin{matrix}
        5,\ 1-i\\
        \frac{9}{2},\ 2
    \end{matrix}\,;\,\begin{matrix}
        1,\ -i\\
        1-i
    \end{matrix}\,;\,\begin{matrix}
        1\\
        -
    \end{matrix}\,;\,\frac{1}{\cosh^2\tau},\ \frac{1}{\cosh^2\tau}\right)\bigg\vert_{i>0} &= \sum_{l=0}^i\frac{(5)_l(-i)_l}{\left(\frac{9}{2}\right)_l(2)_l}{}_3F_2\left(\begin{matrix}
        5+l,\ l-i+1,\ 1\\
        \frac{9}{2}+l,\ 2+l
    \end{matrix}\,;\,1\right)+\mathcal{O}(\tau)\,,\nonumber\\
    &\hspace{-1.6cm}= -\frac{105\,\Gamma\left(-\frac{1}{2}+i\right)^2(1+i)\left[4(1+i)^2-5\right]}{128\,\Gamma\left(\frac{7}{2}+i\right)^2}+\mathcal{O}(\tau)\,,
\end{align}
where we computed the value of the hypergeometric $_3F_2$ at 1 using the identity in \eqref{3f2identity}. 

Putting everything together, this results in the $\tau$-expansion of the coefficients $c_i$ and $d_i$
\begin{align}
    c_0(\tau) &= \frac{1}{128\pi\tau}-\frac{29}{600\pi^2}+\mathcal{O}(\tau)\,,\\
    c_{i>0}(\tau) &= \frac{3\,\Gamma(3+i)\Gamma\left(-\frac{1}{2}+i\right)(3+2i)}{256\pi^2\Gamma\left(\frac{7}{2}+i\right)i!}-\frac{3\,\Gamma(3+i)^2\Gamma\left(-\frac{1}{2}+i\right)^2(1+i)\left[4(1+i)^2-5\right]}{512\pi^2\Gamma\left(\frac{7}{2}+i\right)^2i!^2}+\mathcal{O}(\tau)\,,\\
    d_i(\tau) &= \frac{3\,\Gamma(3+i)^2\Gamma\left(-\frac{1}{2}+i\right)}{512\pi^2\Gamma\left(\frac{7}{2}+i\right)i!^2}+\mathcal{O}(\tau)\,,
\end{align}
and $\chi^{4,2}_{3;3,3}$ can be obtained using
\begin{equation}
    \chi^{4,2}_{3;3,3}(X_{34};\tau) = \sum_{i=0}^\infty\left[c_i(\tau)+d_i(\tau)\ln X_{34}\right]X_{34}^i\,.
\end{equation}
The singularity in $c_0$, and hence in $\chi^{4,2}_{3;3,3}$, agrees with what we have found earlier in \eqref{eq: GGKK_lead}.
In contrast to the previous example $d=3,\ \Delta=2$, where all non-vanishing contributions in the limit $\tau\rightarrow0$ arose from the coefficients with $i=0$, in the current case one has non-vanishing contributions from each $i\geq0$. In the example of $d=5,\ \Delta=4$ a quick analysis suggests the non-vanishing contributions are again concentrated in the first coefficients, in this case in $i=0$ and $i=1$, possibly indicating that the cases where $\Delta$ is an even number are special. It would be interesting to investigate this further.

\section{Worked out example: \texorpdfstring{$\Phi^4$}{} theory through order \texorpdfstring{$\lambda^2$}{}}\label{sec:phi4}

As an example of holographic renormalization at loop order, in this section we will work out 
in detail the case of a scalar $\Phi^4$ theory on a fixed AdS spacetime.
More general theories, for instance those coming from the low-energy limit of string theory, also include other fields and interactions and the metric is dynamical. However, this toy model suffices to illustrate renormalization and how the AdS/CFT dictionary works in the presence of loop corrections, including 
the renormalization of the boundary CFT data due to bulk loops. 

We begin this study by constructing the renormalized on-shell 1PI effective action for the $\lambda\Phi^4$ theory in subsection \ref{sec:phi4reneff}, followed by the solution of the resulting (quantum-corrected) equation of motion perturbatively in the coupling $\lambda$ in subsection \ref{sec:phi4exactsol}. In subsection \ref{sec:HRtree} we consider the tree-level limit of the previous expressions and recover the standard tree-level holographic renormalization for the interacting scalar. We analyze the effects of loop corrections at order $\lambda$ in  subsection \ref{sec:HRloop1} and the loop corrections at order $\lambda^2$  in subsection \ref{sec:HRloop2}. Holographic renormalization at loop order is carried out for arbitrary values of the bulk mass and spacetime dimensions, and we end this section by studying two concrete cases in subsections \ref{sec:phi4ex1} and \ref{sec:phi4ex2}.

\subsection{Renormalized 1PI effective action}\label{sec:phi4reneff}

Consider a scalar $\Phi^4$ theory with Dirichlet boundary conditions on AdS described by the gravitational path integral,
\begin{equation}\label{zphi4}
    Z_\AdS[\varphi_{B(0)}] = \int_{\Phi\sim\varphi_{B(0)}}\hspace{-0.6cm}\DD\Phi\ e^{-S_\AdS[\Phi]}\,,\hs S_\AdS[\Phi] = \int\dd^{d+1}x\sqrt{g}\left(\frac{1}{2}\partial_\mu\Phi\partial^\mu\Phi+\frac{m_B^2}{2}\Phi^2+\frac{\lambda_B}{4!}\Phi^4\right)\,.
\end{equation}
Our goal is to arrive at the renormalized 1PI effective action for this theory as defined in \eqref{reneffact}. We start, however, by first computing the bare, unrenormalized object. While this is only a formal computation, it will help us to illustrate the methodology involved. Once these steps are understood, we will go back and repeat this process introducing regulators and counterterms, to finally obtain its renormalized version. As discussed in section \ref{sec:ren1pi}, in the background field method the effective action is derived from the decomposition $\Phi = \phi[\varphi_{B(0)}]+h$, integrating out $h$ and restricting to 1PI terms in $\phi$. For \eqref{zphi4}, this decomposition results in
\begin{equation}\label{zphi4bfm}
    Z_\AdS[\varphi_{B(0)}] = \int\DD h\ e^{-S_\AdS[\phi+h]} = e^{-S_\AdS[\phi]}\int\DD h\ e^{-S_\AdS[h]}e^{-\lambda_B\int_x\left(\frac{1}{4}\phi^2h^2+\frac{1}{6}\phi h^3\right)}\,,
\end{equation}
where $S_\AdS[\phi]$ is the original action evaluated at $\Phi\rightarrow\phi$ (and similarly for $h$) and $\int_x \equiv \int\dd^{d+1}x\sqrt{g}$. In the last equality, terms linear in $h$ have been omitted as they lead to tadpoles and non-1PI contributions for $\phi$. The resulting path integral in $h$ can be evaluated perturbatively in the bare coupling $\lambda_B$, in terms of the bulk $n$-point functions
\begin{equation}\label{bulknpt}
    G_n(x_1,\dotsc,x_n) = \frac{\int\DD h\ h(x_1)\dotsm h(x_n)e^{-S_\AdS[h]}}{\int\DD h\ e^{-S_\AdS[h]}}\,.
\end{equation}
By expanding the last exponential in \eqref{zphi4bfm} in $\lambda_B$, one finds to order $\lambda_B^2$,
\begin{align}
    \frac{Z_\AdS[\varphi_{B(0)}]}{Z_\AdS[0]} =&\, e^{-S_\AdS[\phi]}\left(1-\lambda_B\int_x\left[\frac{1}{4}\phi^2(x)G_2(x,x)+\frac{1}{6}\phi(x)G_3(x,x,x)\right]\right.\nonumber\\
    &\left.\hspace{1.7cm}+\frac{\lambda_B^2}{2}\int_x\int_y\left[\frac{1}{16}\phi^2(x)\phi^2(y)G_4(x,x,y,y)+\frac{1}{12}\phi^2(x)\phi(y)G_5(x,x,y,y,y)\right.\right.\nonumber\\
    &\left.\left.\hspace{3.6cm}+\frac{1}{36}\phi(x)\phi(y)G_6(x,x,x,y,y,y)\right]+\mathcal{O}(\lambda_B^3)\right)\,. \label{Z_2nd_order}
\end{align}
The bulk $n$-point functions $G_n$ of the $h^4$ theory can be computed using standard perturbative QFT manipulations: one defines the path integral $Z_h$ of the theory $S_\AdS[h]$, adds a source $J_h$ that couples to the field $h$, expresses the interaction terms as derivatives of $J_h$ and moves them outside the path integral, and finally performs the remaining Gaussian integral in terms of the inverse of the differential operator $-\Box+m_B^2$, corresponding to the bare bulk-to-bulk propagator $G_{\Delta_B}(x,y)$,
\begin{equation}
    Z_h[J_h] = \int\DD h\ e^{-S_\AdS[h]+\int_xhJ_h} = {\cal N} e^{-\frac{\lambda_B}{4!}\int_x\left(\frac{1}{\sqrt{g}}\frac{\delta}{\delta J_h}\right)^4}e^{\frac{1}{2}\int_x\int_y J_h(x)G_{\Delta_B}(x,y)J_h(y)}\,,
\end{equation}
where ${\cal N}$ is a constant (whose exact value is not important for us, as it cancels out in \eqref{eq: def_G_n}). The quantities $G_n$ are then computed from the expression above by normalizing, functionally differentiating with respect to $J_h$, and setting the sources to 0
\begin{equation} \label{eq: def_G_n}
    G_n(x_1,\dotsc,x_n) = \frac{1}{\sqrt{g_1}}\frac{\delta}{\delta J_h(x_1)}\dotsm\frac{1}{\sqrt{g_n}}\frac{\delta}{\delta J_h(x_n)}\frac{Z_h[J_h]}{Z_h[0]}\Bigg\vert_{J_h=0}\,.
\end{equation}
This leads to the following results, 
\begin{align}
    G_2(x,x) &= G_{\Delta_B}(x,x)-\frac{\lambda_B}{2}\int_y G_{\Delta_B}^2(x,y)G_{\Delta_B}(y,y)+\mathcal{O}(\lambda_B^2)\,,\\
    G_4(x,x,y,y) &= G_{\Delta_B}(x,x)G_{\Delta_B}(y,y)+2\,G_{\Delta_B}^2(x,y)+\mathcal{O}(\lambda_B)\,,\\
    G_6(x,x,x,y,y,y) &= 9\,G_{\Delta_B}(x,x)G_{\Delta_B}(x,y)G_{\Delta_B}(y,y)+6\,G_{\Delta_B}^3(x,y)+\mathcal{O}(\lambda_B)\,.
\end{align}
Note that the odd-point functions vanish, $G_{2n+1}=0$, as expected for a $\mathbb{Z}_2$-invariant theory. Substituting these results back in \eqref{Z_2nd_order} and resumming the resulting expression back into an exponential yields (upon restricting to 1PI terms) the bare effective action as defined in \eqref{effbfm},
\begin{align}\label{bareeffphi4}
    \Gamma_\AdS[\varphi_{B(0)}] = &\,S_\AdS[\phi]+\frac{\lambda_B}{4}\int_x\phi^2(x)G_{\Delta_B}(x,x)-\frac{\lambda_B^2}{8}\int_x\int_y\phi^2(x)G_{\Delta_B}^2(x,y)G_{\Delta_B}(y,y)\nonumber\\
    &-\frac{\lambda_B^2}{12}\int_x\int_y\phi(x)\phi(y)G_{\Delta_B}^3(x,y)-\frac{\lambda_B^2}{16}\int_x\int_y\phi^2(x)\phi^2(y)G_{\Delta_B}^2(x,y)+\mathcal{O}(\lambda_B^3)\,,
\end{align}
with $\phi=\phi[\varphi_{B(0)}]$. Tree-level correlators are obtained from $S_\AdS$, while the rest of the terms in $\Gamma_\AdS$ constitute the loop corrections computed perturbatively in $\lambda_B$. 

Now, this bare object is clearly ill-defined, not only due to the usual IR divergences at tree level present in $S_\AdS$, but also due to IR divergences of the integrals at loop level and the UV divergences coming from the short-distance singularities. The effective action needs to be renormalized, and we will follow the discussion in section \ref{sec:HRloop}: divergences are regularized by restricting the radial coordinate to $z\geq\varepsilon$ and replacing the propagator by its regularized version $G_{\tau,\Delta}$, and then these divergences are renormalized by adding boundary counterterms $B$ at $z=\varepsilon$ and $Z$-factors for the bulk parameters. To order $\lambda^2$, the required $Z$-factors to absorb all bulk divergences are
\begin{equation}\label{zfactorphi4}
    \varphi_{B(0)} = Z_\varphi\varphi_{(0)}\,,\hs m_B^2=Z_m m^2 = m^2+\delta m^2\,,\hs\lambda_B = Z_\lambda\lambda = \lambda+\delta\lambda\,,
\end{equation}
where $Z_\varphi=1+\mathcal{O}(\lambda)$, $\delta m^2=\mathcal{O}(\lambda)$ and $\delta\lambda=\mathcal{O}(\lambda^2)$. Interestingly, no wavefunction renormalization is required to absorb divergences to this order. This is different from the case of $\Phi^4$ theory in flat space, where wavefunction renormalization is needed to absorb UV divergences proportional to $p^2$ in the sunset diagram. In our case, the sunset diagram turns out to be proportional to the mass-shift diagram. This follows from \eqref{eq:defeta}, which is used to compute the sunset in \eqref{eq:eightsunset}
(and as we discussed earlier, \eqref{eq:defeta} follows from AdS invariance). Thus, the UV divergences of the sunset diagram are renormalized by the mass counterterm $\delta m^2$.

The computation of the renormalized effective action $\Gamma^\text{Ren}_\AdS$ follows the same steps as the bare case, but now in the presence of the regulators and counterterms, and perturbation theory is now controlled by the finite coupling $\lambda$ rather than the bare coupling $\lambda_B$. As before, decomposing $\Phi=\phi+h$, ignoring terms linear in $h$, and evaluating the resulting path integral in $h$ perturbatively in $\lambda$ in terms of the bulk $n$-point functions \eqref{bulknpt}, we find
\begin{align}
    \frac{Z^\text{Sub}_\AdS[\varphi_{(0)}]}{Z^\text{Sub}_\AdS[0]} =&\, e^{-S_\AdS[\phi]-B[\phi]}\left(1-(\lambda+\delta\lambda)\int_x\left[\frac{1}{4}\phi^2(x)G_2(x,x)+\frac{1}{6}\phi(x)G_3(x,x,x)\right]\right.\nonumber\\
    &\left.\hspace{2.5cm}+\frac{\lambda^2}{2}\int_x\int_y\left[\frac{1}{16}\phi^2(x)\phi^2(y)G_4(x,x,y,y)+\frac{1}{12}\phi^2(x)\phi(y)G_5(x,x,y,y,y)\right.\right.\nonumber\\
    &\left.\left.\hspace{4.4cm}+\frac{1}{36}\phi(x)\phi(y)G_6(x,x,x,y,y,y)\right]+\mathcal{O}(\lambda^3)\right)\,,
\end{align}
where the bulk integrals are regulated, $\int_x\equiv\int_{z\geq\varepsilon}\dd^{d+1}x\sqrt{g}$,  and the bulk $n$-point functions $G_n$ are obtained from
\begin{equation}\label{regzh}
    Z_h[J_h] = Ne^{-\frac{\delta m^2}{2}\int_x\left(\frac{1}{\sqrt{g}}\frac{\delta}{\delta J_h}\right)^2}e^{-\frac{\lambda+\delta\lambda}{4!}\int_x\left(\frac{1}{\sqrt{g}}\frac{\delta}{\delta J_h}\right)^4}e^{\frac{1}{2}\int_x\int_y J_h(x)G_{\tau,\Delta}(x,y)J_h(y)}\,.
\end{equation}
To the relevant order in $\lambda$, they are given by
\begin{align}
    G_2(x,x) &= G_{\tau,\Delta}(x,x)-\int_y G_{\tau,\Delta}^2(x,y)\left[\delta m^2+\frac{\lambda}{2}G_{\tau,\Delta}(y,y)\right]+\mathcal{O}(\lambda^2)\,,\\
    G_4(x,x,y,y) &= G_{\tau,\Delta}(x,x)G_{\tau,\Delta}(y,y)+2\,G_{\tau,\Delta}^2(x,y)+\mathcal{O}(\lambda)\,,\\
    G_6(x,x,x,y,y,y) &= 9\,G_{\tau,\Delta}(x,x)G_{\tau,\Delta}(x,y)G_{\tau,\Delta}(y,y)+6\,G_{\tau,\Delta}^3(x,y)+\mathcal{O}(\lambda)\,,
\end{align}
and odd-point functions vanish. Denoting the regularized propagator evaluated at coincident points by 
$G_{\tau,\Delta}(x,x)\equiv G_{\tau,\Delta}(1)$, resumming 
the resulting expansion back into an exponential, and restricting to 1PI terms we obtain the subtracted effective action. Then the renormalized effective action is simply obtained by removing the regulators
\begin{align}\label{reneffphi4}
    \Gamma^\text{Ren}_\AdS = \lim_{\varepsilon\rightarrow0}\lim_{\tau\rightarrow0}&\ \left(S_\AdS[\phi]+\frac{\lambda+\delta\lambda}{4}G_{\tau,\Delta}(1)\int_x\phi^2(x)-\frac{\lambda}{4}\left[\delta m^2+\frac{\lambda}{2}G_{\tau,\Delta}(1)\right]\int_x\int_y\phi^2(x)G_{\tau,\Delta}^2(x,y) \right.\nonumber\\
    &\hspace{-0.8cm}\left.-\frac{\lambda^2}{12}\int_x\int_y\phi(x)\phi(y)G_{\tau,\Delta}^3(x,y)-\frac{\lambda^2}{16}\int_x\int_y\phi^2(x)\phi^2(y)G_{\tau,\Delta}^2(x,y)+B[\phi]+\mathcal{O}(\lambda^3) \right)\,,
\end{align}
where $\phi=\phi[Z_\varphi\varphi_{(0)}]$. As mentioned, this result follows from repeating the same steps as the derivation of the bare effective action, but now in the presence of regulators and counterterms. One could have also used the result for the bare effective action \eqref{bareeffphi4} as the starting point, and introduce at this stage the same regulators and counterterms to construct directly its renormalized version. 
By doing so one may use the result obtained in subsection \ref{sec:finint},
\begin{equation}\label{Gb=G-deltam}
    G_{\Delta_B}(x,y) = G_\Delta(x,y)-\delta m^2\int_w G_\Delta(x,w)G_\Delta(w,y)+\mathcal{O}(\lambda^2)\,.
\end{equation}
Expanding the bare propagator in mass counterterm insertions as
in \eqref{Gb=G-deltam}, and subsequently applying the UV regularization
prescription to each internal propagator, one may check that this
alternative derivation exactly reproduces the same expression
for the renormalized effective action.

Note that the background field $\phi$ only appears in external lines, while in internal loops we have the fluctuations $h$, which are thus responsible for the UV divergences. In the computation of $\Gamma_\AdS$ these internal lines of $h$ are represented by the bulk $n$-point functions $G_n$, which are computed from the path integral $Z_h$ of the theory $S_\AdS[h]$. Once $Z_h$ has been expressed in terms of the bulk propagator $G_\Delta$, the UV regularization scheme just amounts to 
the prescription $G_\Delta\rightarrow G_{\tau,\Delta}$, leading to regularized internal lines $G_n$ constructed from $G_{\tau,\Delta}$ but unregularized external lines of $\phi$ constructed from $K_\Delta$. As discussed in section \ref{sec:converg}, since external $K_\Delta$ do not contribute to UV divergences in the bulk, this scheme suffices to regularize the UV of all loop integrals on AdS. 

\subsection{Perturbative solution of quantum-corrected field equations}\label{sec:phi4exactsol}

The variation of the on-shell renormalized effective action \eqref{reneffphi4} consists only of a boundary term
\begin{equation}\label{vareffphi4}
    \delta\Gamma^\text{Ren}_\AdS = \lim_{\varepsilon\rightarrow0}\lim_{\tau\rightarrow0}\ \left(\delta B[\phi]-\int\dd^dx\ \sqrt{g}\,\partial^z\phi\delta\phi\big|_{z=\varepsilon}\right)\,.
\end{equation}
The bulk term vanishes when the field $\phi$ satisfies the quantum-corrected field equation,
\begin{align}\label{effphieq}
    (-\Box+m^2)\phi(x) =&\,-\left[\delta m^2+\frac{\lambda+\delta\lambda}{2}G_{\tau,\Delta}(1)\right]\phi(x)+\frac{\lambda}{2}\left[\delta m^2+\frac{\lambda}{2}G_{\tau,\Delta}(1)\right]\phi(x)\int_yG_{\tau,\Delta}^2(x,y)\\
    &\,+\frac{\lambda^2}{6}\int_y\phi(y)G_{\tau,\Delta}^3(x,y)-\frac{\lambda+\delta\lambda}{6}\phi^3(x)+\frac{\lambda^2}{4}\phi(x)\int_y\phi^2(y)G_{\tau,\Delta}^2(x,y)+\mathcal{O}(\lambda^3)\,.\nonumber
\end{align}
This is a non-linear integro-differential equation for the field $\phi$, and it may be solved perturbatively in the coupling $\lambda$ by expanding the field and the counterterms in this parameter,
\begin{align}\label{UV ct}
    \phi &= \phi_{\{0\}}+\lambda\phi_{\{1\}}+\lambda^2\phi_{\{2\}}+\mathcal{O}(\lambda^3)\,,\\
    \delta m^2 &= \lambda\delta m^2_{\{1\}}+\lambda^2\delta m^2_{\{2\}}+\mathcal{O}(\lambda^3)\,,\\
    \delta\lambda &= \lambda^2\delta\lambda_{\{2\}}+\mathcal{O}(\lambda^3)\,, \label{lambda_corr}
\end{align}
where the subscript $\{n\}$ denotes the $n$th order term in the $\lambda$ expansion. Substituting these expansions back into the equation of motion leads to a set of equations for each $\phi_{\{n\}}$ in terms of the previous $n-1$ coefficients,
\begin{alignat}{2}
    &\mathcal{O}(\lambda^0):\ (-\Box+m^2)\phi_{\{0\}}(x) =&&\, 0\,,\label{phi0eq}\\
    &\mathcal{O}(\lambda^1):\ (-\Box+m^2)\phi_{\{1\}}(x) =&& -\left[\delta m^2_{\{1\}}+\frac{1}{2}G_{\tau,\Delta}(1)\right]\phi_{\{0\}}(x)-\frac{1}{6}\phi_{\{0\}}^3(x)\,,\label{phi1eq}\\
    &\mathcal{O}(\lambda^2):\ (-\Box+m^2)\phi_{\{2\}}(x) =&& -\left[\delta m^2_{\{1\}}+\frac{1}{2}G_{\tau,\Delta}(1)\right]\phi_{\{1\}}(x)-\left[\delta m^2_{\{2\}}+\frac{\delta\lambda_{\{2\}}}{2}G_{\tau,\Delta}(1)\right]\phi_{\{0\}}(x)\nonumber\\
    & &&\hspace{-0.7cm}+\frac{1}{2}\left[\delta m^2_{\{1\}}+\frac{1}{2}G_{\tau,\Delta}(1)\right]\phi_{\{0\}}(x)\int_yG_{\tau,\Delta}^2(x,y)+\frac{1}{6}\int_y\phi_{\{0\}}(y)G_{\tau,\Delta}^3(x,y)\nonumber\\
    & &&\hspace{-0.7cm}-\frac{1}{2}\phi_{\{0\}}^2(x)\phi_{\{1\}}(x)-\frac{\delta\lambda_{\{2\}}}{6}\phi_{\{0\}}^3(x)+\frac{1}{4}\phi_{\{0\}}(x)\int_y\phi_{\{0\}}^2(y)G_{\tau,\Delta}^2(x,y)\,.\label{phi2eq}
\end{alignat}
The regular solution to \eqref{phi0eq} with Dirichlet boundary conditions $\phi\sim\varphi_{B(0)}=Z_\varphi\varphi_{(0)}$ is given by
\begin{equation}
    \phi_{\{0\}}(x) = \int\dd^dy\ K_\Delta(x,\vec{y})Z_\varphi\varphi_{(0)}(\vec{y})\,,
\end{equation}
with $K_\Delta(x,\vec{y})$ the bulk-to-boundary propagator. Substituting this back in \eqref{phi1eq}, the coefficient $\phi_{\{1\}}$ is found by inverting the operator $-\Box+m^2$ using the bulk-to-bulk propagator $G_\Delta(x,y)$. This process is then repeated to find $\phi_{\{2\}}$ and all higher-order components. In this way, the exact solution to \eqref{effphieq} is constructed perturbatively in $\lambda$ starting from the leading coefficient $\phi_{\{0\}}$. The resulting expression for $\phi(x)$ is long as it explicitly contains, to a given order in the bulk loop expansion, all connected contributions to every holographic $n$-point function of the dual theory. Once the expression for the field has been obtained, it is then convenient to write it in powers of the source $\varphi_{(0)}$
\begin{equation}\label{exactphi4}
    \phi(x) = \phi_{[1]}(x)+\phi_{[3]}(x)+\dotsb\,,\hs\phi_{[n]}(x) = \mathcal{O}(\varphi_{(0)}^n)\,,
\end{equation}
where $\phi_{[n]}$ \footnote{Not to be confused with $\phi_{\{n\}}$, which denotes the $n$th order in $\lambda$.} is $n$th order in the source $\varphi_{(0)}^n$ . This then means that the $(n+1)$-point function can be obtained from the term $\phi_{[n]}$. To order $\lambda^2$ in bulk loops and to order $\varphi_{(0)}^3$ in the source (relevant for the computation up to the 4-point function) we find
\begin{align}\label{exactsource1}
    \phi_{[1]}(x) = &\int_{\vec{y}}K_\Delta(x,\vec{y})Z_\varphi\varphi_{(0)}(\vec{y})\nonumber\\
    &-\left[\lambda\delta m^2_{\{1\}}+\lambda^2\delta m^2_{\{2\}}+\frac{\lambda+\lambda^2\delta\lambda_{\{2\}}}{2}G_{\tau,\Delta}(1)\right]\int_{x'}G_\Delta(x,x')\left[\int_{\vec{y}}K_\Delta(x',\vec{y})Z_\varphi\varphi_{(0)}(\vec{y})\right]\nonumber\\
    &+\frac{\lambda}{2}\left[\lambda\delta m^2_{\{1\}}+\frac{\lambda}{2}G_{\tau,\Delta}(1)\right]\int_{x'}G_\Delta(x,x')\left[\int_{\vec{y}}K_\Delta(x',\vec{y})Z_\varphi\varphi_{(0)}(\vec{y})\right]\int_{x''}G_{\tau,\Delta}^2(x',x'')\nonumber\\
    &+\frac{\lambda^2}{6}\int_{x'}G_\Delta(x,x')\int_{x''}G_{\tau,\Delta}^3(x',x'')\left[\int_{\vec{y}}K_\Delta(x'',\vec{y})Z_\varphi\varphi_{(0)}(\vec{y})\right]\nonumber\\
    &+\left[\lambda\delta m^2_{\{1\}}+\frac{\lambda}{2}G_{\tau,\Delta}(1)\right]^2\int_{x'}G_\Delta(x,x')\int_{x''}G_\Delta(x',x'')\left[\int_{\vec{y}}K_\Delta(x'',\vec{y})Z_\varphi\varphi_{(0)}(\vec{y})\right]\,,
\end{align}
and
\begin{align}\label{exactsource3}
    \phi_{[3]}(x) =&-\frac{\lambda+\lambda^2\delta\lambda_{\{2\}}}{6}\int_{x'}G_\Delta(x,x')\left[\int_{\vec{y}}K_\Delta(x',\vec{y})Z_\varphi\varphi_{(0)}(\vec{y})\right]^3\nonumber\\
    &+\frac{\lambda^2}{4}\int_{x'}G_{\Delta}(x,x')\left[\int_{\vec{y}}K_\Delta(x',\vec{y})Z_\varphi\varphi_{(0)}(\vec{y})\right]\int_{x''}G_{\tau,\Delta}^2(x',x'')\left[\int_{\vec{y}}K_\Delta(x'',\vec{y})Z_\varphi\varphi_{(0)}(\vec{y})\right]^2\nonumber\\
    &+\frac{\lambda}{2}\left[\lambda\delta m^2_{\{1\}}+\frac{\lambda}{2}G_{\tau,\Delta}(1)\right]\int_{x'}G_\Delta(x,x')\left[\int_{\vec{y}}K_\Delta(x',\vec{y})Z_\varphi\varphi_{(0)}(\vec{y})\right]^2\nonumber\\
    &\hspace{4.7cm}\times\int_{x''}G_\Delta(x',x'')\left[\int_{\vec{y}}K_\Delta(x'',\vec{y})Z_\varphi\varphi_{(0)}(\vec{y})\right]\nonumber\\
    &+\frac{\lambda}{6}\left[\lambda\delta m^2_{\{1\}}+\frac{\lambda}{2}G_{\tau,\Delta}(1)\right]\int_{x'}G_\Delta(x,x')\int_{x''}G_\Delta(x',x'')\left[\int_{\vec{y}}K_\Delta(x'',\vec{y})Z_\varphi\varphi_{(0)}(\vec{y})\right]^3\,,
\end{align}
where we used the notation $\int_{\vec{y}}\equiv\int\dd^dy$. Diagrammatically, the Witten diagrams contributing to every correlator can be read off directly from the expressions for $\phi_{[n]}(x)$ by representing the propagators $K$ and $G$ as lines on AdS, and with the bulk point $x$ extended all the way to the boundary. By doing so, the terms contained in $\phi_{[1]}$ and $\phi_{[3]}$ are seen to correspond precisely to all connected contributions, including those coming from the counterterms $\delta m^2$ and $\delta\lambda$, to the 2-point function (Fig. \ref{fig:wittdiag2pt}) and the 4-point function (Fig. \ref{fig:wittdiag4pt}) of a scalar quartic theory to order $\lambda^2$. Holographic renormalization through the counterterms $B$ in \eqref{vareffphi4} and $Z_\varphi,\delta m^2,\delta\lambda$ in $\phi(x)$ requires the identification of the different divergent pieces. The divergences coming from the loop integrals will be determined using the results of section \ref{sec:integrals}. We will begin by briefly reviewing the known story of renormalization at tree level, to then move to the loop-level case.
\begin{figure}[h]
    \centering
    \begin{tikzpicture}
        \draw[blue,thick] (0,0) circle (1cm);
        \draw[black] (-1,0) -- (1,0);
        \filldraw[black] (-1,0) circle (1.5pt);
        \filldraw[black] (1,0) circle (1.5pt);
    \end{tikzpicture}
    \hspace{0.7cm}
    \begin{tikzpicture}
        \draw[blue,thick] (0,0) circle (1cm);
        \draw[black] (-1,0) -- (1,0);
        \filldraw[black] (-1,0) circle (1.5pt);
        \filldraw[black] (1,0) circle (1.5pt);
        \filldraw[black] (0,0) circle (1.5pt);
        \draw[black] (0,0.35) circle (0.35cm);
    \end{tikzpicture}
    \hspace{0.7cm}
    \begin{tikzpicture}
        \draw[blue,thick] (0,0) circle (1cm);
        \draw[black] (-1,0) -- (1,0);
        \filldraw[black] (-1,0) circle (1.5pt);
        \filldraw[black] (-0.33,0) circle (1.5pt);
        \filldraw[black] (0.33,0) circle (1.5pt);
        \draw[black] (-0.33,0.25) circle (0.25cm);
        \draw[black] (0.33,0.25) circle (0.25cm);
    \end{tikzpicture}
    \hspace{0.7cm}
    \begin{tikzpicture}
        \draw[blue,thick] (0,0) circle (1cm);
        \draw[black] (-1,0) -- (1,0);
        \filldraw[black] (-1,0) circle (1.5pt);
        \filldraw[black] (1,0) circle (1.5pt);
        \filldraw[black] (0,0) circle (1.5pt);
        \filldraw[black] (0,0.5) circle (1.5pt);
        \draw[black] (0,0.25) circle (0.25cm);
        \draw[black] (0,0.65) circle (0.15cm);
    \end{tikzpicture}
    \hspace{0.7cm}
    \begin{tikzpicture}
        \draw[blue,thick] (0,0) circle (1cm);
        \draw[black] (-1,0) -- (1,0);
        \filldraw[black] (-1,0) circle (1.5pt);
        \filldraw[black] (1,0) circle (1.5pt);
        \filldraw[black] (-0.5,0) circle (1.5pt);
        \filldraw[black] (0.5,0) circle (1.5pt);
        \draw[black] (0,0) circle (0.5cm);
    \end{tikzpicture}
    \caption{Witten diagrams contained in $\phi_{[1]}$ contributing to the 2-point function.}
    \label{fig:wittdiag2pt}
\end{figure}
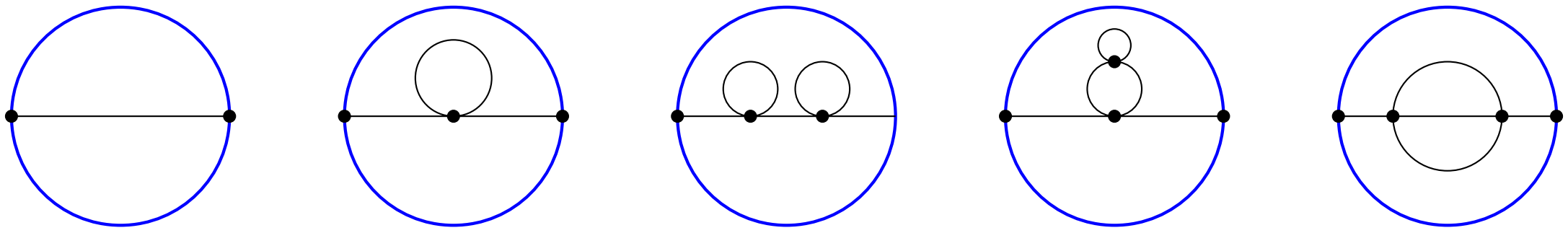
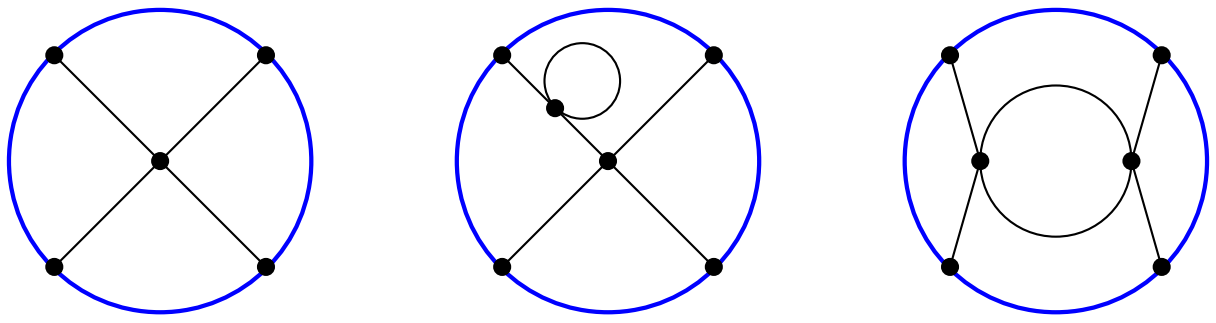
\begin{figure}[h]
    \centering
    \begin{tikzpicture}
        \draw[blue,thick] (0,0) circle (1cm);
        \draw[black] (-0.7,-0.7) -- (0.7,0.7);
        \draw[black] (-0.7,0.7) -- (0.7,-0.7);
        \filldraw[black] (-0.7,-0.7) circle (1.5pt);
        \filldraw[black] (0.7,-0.7) circle (1.5pt);
        \filldraw[black] (-0.7,0.7) circle (1.5pt);
        \filldraw[black] (0.7,0.7) circle (1.5pt);
        \filldraw[black] (0,0) circle (1.5pt);
    \end{tikzpicture}
    \hspace{0.7cm}
    \begin{tikzpicture}
        \draw[blue,thick] (0,0) circle (1cm);
        \draw[black] (-0.7,-0.7) -- (0.7,0.7);
        \draw[black] (-0.7,0.7) -- (0.7,-0.7);
        \draw[black] (-0.17,0.53) circle (0.25cm);
        \filldraw[black] (-0.7,-0.7) circle (1.5pt);
        \filldraw[black] (0.7,-0.7) circle (1.5pt);
        \filldraw[black] (-0.7,0.7) circle (1.5pt);
        \filldraw[black] (-0.35,0.35) circle (1.5pt);
        \filldraw[black] (0.7,0.7) circle (1.5pt);
        \filldraw[black] (0,0) circle (1.5pt);
    \end{tikzpicture}
    \hspace{0.7cm}
    \begin{tikzpicture}
        \draw[blue,thick] (0,0) circle (1cm);
        \draw[black] (-0.7,-0.7) -- (-0.5,0);
        \draw[black] (-0.7,0.7) -- (-0.5,0);
        \draw[black] (0.7,0.7) -- (0.5,0);
        \draw[black] (0.7,-0.7) -- (0.5,0);
        \filldraw[black] (-0.7,-0.7) circle (1.5pt);
        \filldraw[black] (0.7,-0.7) circle (1.5pt);
        \filldraw[black] (-0.7,0.7) circle (1.5pt);
        \filldraw[black] (0.7,0.7) circle (1.5pt);
        \filldraw[black] (-0.5,0) circle (1.5pt);
        \filldraw[black] (0.5,0) circle (1.5pt);
        \draw[black] (0,0) circle (0.5cm);
    \end{tikzpicture}
    \caption{Witten diagrams contained in $\phi_{[3]}$ contributing to the 4-point function.}
    \label{fig:wittdiag4pt}
\end{figure}

\subsection{Holographic renormalization at tree level}\label{sec:HRtree}

\subsubsection{Renormalization of on-shell bulk field}

At tree level, all $Z$-factors in \eqref{zfactorphi4} are equal to 1 and the tree-level parameters match their bare values. With a slight abuse of notation, we shall call these in this subsection $\varphi_{(0)},m^2,\lambda$. Since in this case there are no UV divergences, the limit of the UV regulator in \eqref{vareffphi4} is trivially evaluated
\begin{equation}\label{vareffphi4tree}
    \delta\Gamma^\text{Ren}_\AdS[\varphi_{(0)}] = \lim_{\varepsilon\rightarrow0}\ \left(\delta B[\phi]-\int_{z=\varepsilon}\hspace{-0.3cm}\dd^dx\ \sqrt{g}\,\partial^z\phi\delta\phi\right)\,.
\end{equation}
The solution for the field \eqref{exactphi4} restricted only to tree-level contributions is given by
\begin{equation}\label{treephi4}
    \phi(x) = \int_{\vec{y}}K_\Delta(x,\vec{y})\varphi_{(0)}(\vec{y})-\frac{\lambda}{6}\int_{x'}G_\Delta(x,x')\left[\int_{\vec{y}}K_\Delta(x',\vec{y})\varphi_{(0)}(\vec{y})\right]^3\,.
\end{equation}
Using the known asymptotic expansions for the propagators $K_\Delta$ and $G_\Delta$, \eqref{eq:bulk bound prop}, \eqref{eq: BtB prop}, \eqref{eq: near bdry BtB}, the asymptotic expansion of the field near the boundary $z=0$ for generic values of $\nu=\Delta-d/2$ takes the form\footnote{For $\nu\in\mathbb{N}_0$, there is an additional $\ln z$ term at order $z^\Delta$.}
\begin{equation}\label{expphitree}
    \phi(x) = z^{d-\Delta}\varphi_{(0)}(\vec{x})+\dotsb+z^\Delta\varphi_{(2\nu)}(\vec{x})+\dotsb\,,
\end{equation}
and the normalizable mode $\varphi_{(2\nu)}$ is given as a functional of $\varphi_{(0)}$ by
\begin{equation}\label{treevevphi4}
    \varphi_{(2\nu)}(\vec{x}) = \int_{\vec{y}}\frac{c_\Delta}{|\vec{x}-\vec{y}|^{2\Delta}}\varphi_{(0)}(\vec{y})-\frac{\lambda}{12\nu}\int_{x'}K_\Delta(x',\vec{x})\left[\int_{\vec{y}}K_\Delta(x',\vec{y})\varphi_{(0)}(\vec{y})\right]^3\,.
\end{equation}
In fact, the form \eqref{expphitree} is ensured solely from a near-boundary analysis of the equation of motion, with $\varphi_{(0)}$ and $\varphi_{(2\nu)}$ the two linearly independent solutions. Plugging in the asymptotic expansion \eqref{treephi4} in the regulated boundary term in \eqref{vareffphi4tree} leads to a number of IR divergent terms which may be renormalized by a finite number of local covariant boundary counterterms of the form \cite{deHaro:2000vlm}
\begin{equation}\label{treeBct}
    B[\phi] = \int_{z=\varepsilon}\hspace{-0.3cm}\dd^dx\sqrt{\gamma}\left[\frac{(d-\Delta)}{2}\phi^2(x)+\frac{1}{2}\sum_{n=1}^{\lfloor\nu\rfloor}c_n(\Delta)\phi(x)\Box^n_\gamma\phi(x)\right]\,,
\end{equation}
with $\gamma_{ij}$ the induced metric on the regulated surface and $\lfloor\nu\rfloor$ the integer part of $\nu$. The coefficients $c_n(\Delta)$ have poles at $\nu=n$ and the last term in the sum becomes logarithmic when working at integer values of $\nu$ \cite{Papadimitriou:2004ap}, replacing $\phi\Box^{\lfloor\nu\rfloor}_\gamma\phi\rightarrow \phi\Box^\nu_\gamma\phi\ln(\mu \varepsilon)$. In this case, additional finite terms, which may be added to $B[\phi]$, are possible and these contain an arbitrary scale $\mu$, capturing the scheme-dependence associated with the logarithmic subtractions. For special $\Delta$'s and bulk interaction terms, additional contributions to the logarithmic terms are present and these are related to conformal anomalies due to higher-point functions \cite{Bzowski:2015pba} \footnote{An example where this occurs is the $d=4, \Delta=3$ case that we discuss in detail later. Following \cite{Bzowski:2022rlz}, the 4-point function leads to a new conformal anomaly proportional to $\varphi_{(0)}^4$ and correspondingly one needs an additional boundary counterterm proportional to $\lambda \phi^4 \ln (\mu \varepsilon)$. \label{scale_an}}. 
Once this renormalization process has been carried out, the on-shell action is now finite and the limit $\varepsilon \to 0$ may be safely taken, leading to the variation
\begin{equation}
    \delta\Gamma^\text{Ren}_\AdS[\varphi_{(0)}] = -\int\dd^dx\ 2\nu\varphi_{(2\nu)}(\vec{x})\delta\varphi_{(0)}(\vec{x})\,,
\end{equation}
up to local terms in $\varphi_{(0)}$ when $\nu\in\mathbb{N}$. This then leads to the exact 1-point function,
\begin{equation} \label{eq: ren_1pt}
    \langle\mathcal{O}_\Delta(\vec{y})\rangle =2\nu\varphi_{(2\nu)}(\vec{y})\, .
\end{equation}

\subsubsection{Renormalized correlators}

We can obtain $n$-point functions by functionally differentiating \eqref{eq: ren_1pt} w.r.t. $\varphi_{(0)}$ and setting it to zero. Using \eqref{treevevphi4} yields the familiar results for the tree-level holographic 2- and 4-point functions,
\begin{align}
   \langle\mathcal{O}_\Delta(\vec{y}_1)\mathcal{O}_\Delta(\vec{y}_2)\rangle &= \frac{2\nu c_\Delta}{|\vec{y}_1-\vec{y}_2|^{2\Delta}}\,,\\    \langle\mathcal{O}_\Delta(\vec{y}_1)\mathcal{O}_\Delta(\vec{y}_2)\mathcal{O}_\Delta(\vec{y}_3)\mathcal{O}_\Delta(\vec{y}_4)\rangle &= -\lambda\int\dd^{d+1}x\sqrt{g}\ K_\Delta(x,\vec{y}_1)K_\Delta(x,\vec{y}_2)K_\Delta(x,\vec{y}_3)K_\Delta(x,\vec{y}_4)\,. \label{4pt_tree}
\end{align}
\begin{figure}[h]\label{Fig:tree-level}
    \centering
    \begin{tikzpicture}
        \draw[blue,thick] (0,0) circle (2cm);
        \draw (-2,0) node[left]{$\vec{y}_1$} -- (2,0) node[right]{$\vec{y}_2$};
        \filldraw[black] (-2,0) circle (1.5pt);
        \filldraw[black] (2,0) circle (1.5pt);
    \end{tikzpicture}\hspace{2cm}
    \begin{tikzpicture}
        \draw[blue,thick] (0,0) circle (2cm);
        \draw (-1.41,1.41) node[above left]{$\vec{y}_1$} -- (1.41,- 1.41) node[below right]{$\vec{y}_4$};
        \draw (-1.41,-1.41) node[below left]{$\vec{y}_2$} -- (1.41,1.41) node[above right]{$\vec{y}_3$};
        \filldraw[black] (0,0) circle (1.5pt);
        \filldraw[black] (1.41,1.41) circle (1.5pt);
        \filldraw[black] (-1.41,1.41) circle (1.5pt);
        \filldraw[black] (1.41,-1.41) circle (1.5pt);
        \filldraw[black] (-1.41,-1.41) circle (1.5pt);
    \end{tikzpicture}
    \caption{Tree-level contributions to the holographic 2- and 4-point functions dual to $\Phi^4$ theory in AdS.}
\end{figure}
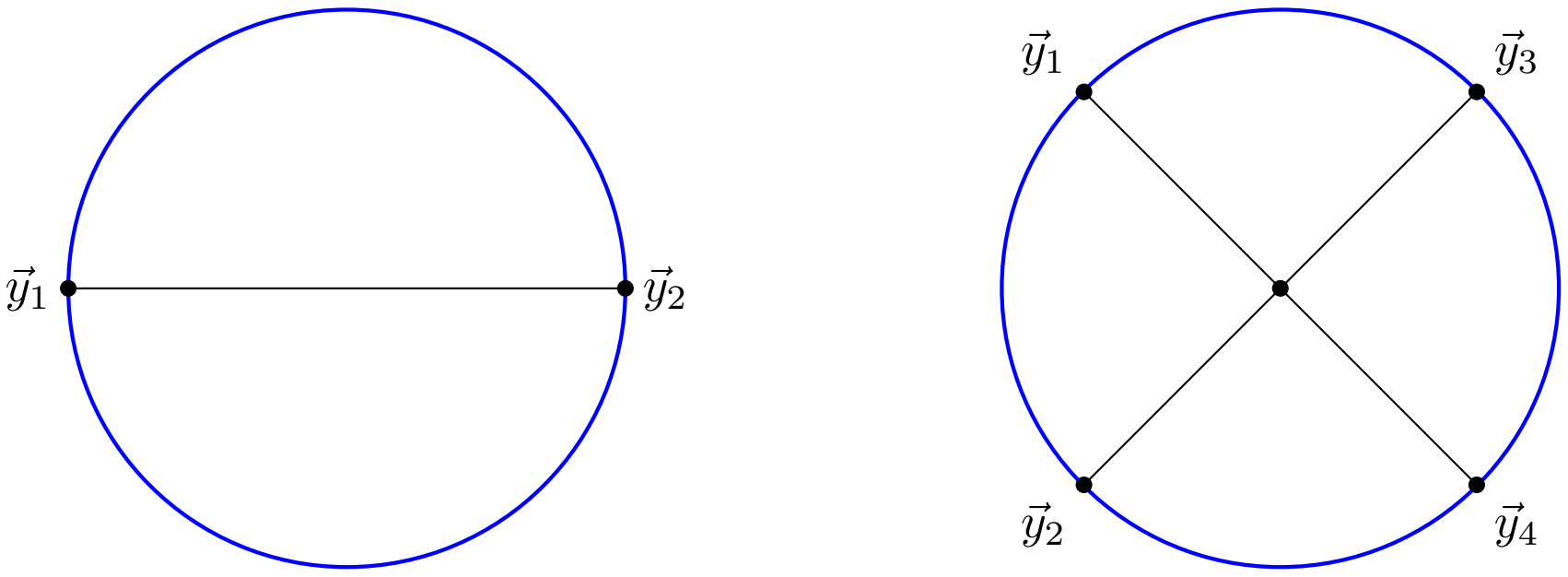
The contact diagram is proportional to the D-function, defined by the integral
\begin{equation}\label{Dfunction}
    D_{\Delta_1,\Delta_2,\Delta_3,\Delta_4} \equiv \int\dd^{d+1}x\sqrt{g}\ \left(K(x,\vec{y}_1)\right)^{\Delta_1} \left(K(x,\vec{y}_2)\right)^{\Delta_2} \left(K(x,\vec{y}_3)\right)^{\Delta_3} \left(K(x,\vec{y}_4)\right)^{\Delta_4}\,,
\end{equation}
where $K(x,\vec{y}_i)=z/[z^2+(\vec{x}-\vec{y}_i)^2]$. This integral may be computed in terms of Appell $F_4$ hypergeometric functions, or more compactly in terms of the functions $H(\alpha,\beta,\gamma,\delta;u,v)$ introduced in \cite{Dolan:2000uw, Dolan:2000ut},
\begin{align}\label{Hfunction}
    D_{\Delta_1,\Delta_2,\Delta_3,\Delta_4} =\,& \frac{\pi^\frac{d}{2}}{2}\frac{\Gamma\left(\frac{\Delta_T-d}{2}\right)}{\prod\Gamma(\Delta_n)}\frac{u^{\frac{1}{2}(\Delta_1+\Delta_2-\frac{1}{3}\Delta_T)}v^{\frac{1}{2}(\Delta_2+\Delta_3-\frac{1}{3}\Delta_T)}}{\underset{i<j}{\prod}(y_{ij}^2)^{\frac{1}{2}(\Delta_i+\Delta_j-\frac{1}{3}\Delta_T)}}\nonumber\\
    &\times H\left(\Delta_2,\frac{\Delta_T}{2}-\Delta_4,\Delta_1+\Delta_2-\frac{\Delta_T}{2}+1,\Delta_1+\Delta_2;u,v\right)\,,
\end{align}
where $\Delta_T=\sum\Delta_n$ and $u,v$ are the cross-ratios \eqref{eq: cross-ratios}. The relation of the $H$-function with the Appell $F_4$ function is recalled in \eqref{H_def}-\eqref{G_def}. 
This result allows us to express the 4-point function as
\begin{equation}\label{eq: tree 4-pt}
    \langle\mathcal{O}_\Delta(\vec{y}_1)\mathcal{O}_\Delta(\vec{y}_2)\mathcal{O}_\Delta(\vec{y}_3)\mathcal{O}_\Delta(\vec{y}_4)\rangle_{\rm conn} = -\lambda c_\Delta^4\frac{\pi^\frac{d}{2}}{2}\frac{\Gamma\left(2\Delta-\frac{d}{2}\right)}{\Gamma(\Delta)^4}\frac{(uv)^\frac{\Delta}{3}}{\underset{i<j}{\prod}(y_{ij}^2)^\frac{\Delta}{3}}H(\Delta,\Delta,1,2\Delta;u,v)\,.
\end{equation}
recovering the expected CFT form.

\subsection{Holographic renormalization at order $\lambda$}\label{sec:HRloop1}

\subsubsection{Renormalization of on-shell bulk field}

We now repeat the previous analysis at loop level. For simplicity, first we will deal with the expressions at order $\lambda$, before moving to the more complicated $\lambda^2$ case. To this order, the value of the field computed in \eqref{exactphi4} differs from the previous case only in the terms linear in the source,
\begin{equation}
    \phi_{[1]}(x) = \int_{\vec{y}}K_\Delta(x,\vec{y})Z_\varphi\varphi_{(0)}(\vec{y})-\left[\lambda\delta m^2_{\{1\}}+\frac{\lambda}{2}G_{\tau,\Delta}(1)\right]\int_{x'}G_\Delta(x,x')\left[\int_{\vec{y}}K_\Delta(x',\vec{y})Z_\varphi\varphi_{(0)}(\vec{y})\right]\,.
\end{equation}
($\phi_{[3]}$ is already of order $\lambda$ so it is not modified to this order from its tree-level value). All UV divergences come from the regularized propagator at coincident points $G_{\tau,\Delta}(1)$ and are renormalized by the coefficient $\delta m^2_{\{1\}}$ of the mass counterterm. 

We will denote by Div[$f(\tau)$] the divergent part of the function $f(\tau)$ as $\tau \to 0$  and by Con[$f(\tau)$] the part that
has a limit as $\tau \to 0$. 
Such a split is always ambiguous because one may add a finite piece to 
Div[$f(\tau)$] and subtract it from Con[$f(\tau)$]. This ambiguity underlies scheme dependence in renormalization theory. We will make explicit the scheme dependence by introducing finite parameters that parametrize this dependence. The scheme dependence should be fixed using renormalization conditions, and these will be discussed in section \ref{sec: ren cond}.

Expressing the (regulated) propagator at coincident points as 
\begin{equation}\label{G1decomp}
    G_{\tau,\Delta}(1) = \text{Div}\left[G_{\tau,\Delta}(1)\right]+\text{Con}\left[G_{\tau,\Delta}(1)\right]\,,
\end{equation}
we find that $\delta m^2_{\{1\}}$ should be equal to
\begin{equation}\label{massct1}
    \delta m^2_{\{1\}} = -\frac{1}{2}\text{Div}\left[G_{\tau,\Delta}(1)\right]+F_{m,1}\,,
\end{equation}
where $F_{m,1}$ is an arbitrary constant that captures the scheme dependence of such subtraction. Note that we could also have included additional terms in $\delta m^2_{\{1\}}$ that vanish as $\tau \to 0$. Without loss of generality, one may choose not to include such terms, and we will do so not only in $\delta m^2_{\{1\}}$ but in all counterterms that we will need.

With UV divergences renormalized, one may safely take the limit of vanishing regulator $\tau$, allowing us to write $\phi_{[1]}$ as
\begin{equation} \label{eq: phi1}
    \phi_{[1]}(x) = \int_{\vec{y}} \left(K_\Delta(x,\vec{y}) 
    -\Pi\int_{x'}G_\Delta(x,x') K_\Delta(x',\vec{y})\right) Z_\varphi\varphi_{(0)}(\vec{y})\,,
\end{equation}
where we defined the finite mass correction coefficient
\begin{equation} \label{eq: Pi}
    \Pi \equiv \lim_{\tau\rightarrow0}\ \lambda\left(\frac{1}{2}\text{Con}\left[G_{\tau,\Delta}(1)\right]+F_{m,1}\right)\,.
\end{equation}
There is still an IR divergence in $\phi_{[1]}$ due to the term $\int_{x'}G_\Delta K_\Delta$ in \eqref{eq: phi1}. This integral was computed in subsections \ref{sec:GKint} and \ref{sec:GGKint} and the result is given in \eqref{eq:schemeC1} (the constant $C_1$ captures scheme-dependence). Using this integral, the expression for $\phi_{[1]}$ can be resummed to order $\lambda$ using the identity,
\begin{align}\label{TSexp2}
    (1+xc+x^2d)\frac{(a)_x}{(b)_x}z^x =&\, 1 + x \ln\left[ze^{\psi(a)-\psi(b)+c}\right]\nonumber\\
    &+\frac{x^2}{2}\left(\ln^2\left[ze^{\psi(a)-\psi(b)+c}\right]+\psi'(a)-\psi'(b)+2d-c^2\right)+\mathcal{O}(x^3)\,,
\end{align}
where $(a)_x$ is the Pochhammer symbol and $\psi(a)$ the digamma function. This leads to
\begin{equation}\label{phi1lambda}
    \phi_{[1]}(x) = \int_{\vec{y}}K_{\Delta_\mathcal{R}}(x,\vec{y})\varepsilon^{\Delta_\mathcal{R}-\Delta}Z_\varphi\varphi_{(0)}(\vec{y})\,,
\end{equation}
where the contribution from $C_1$ has been absorbed in $Z_\varphi$. Here we have defined the renormalized mass and conformal dimension
\begin{equation} \label{eq: Delta corr lambda}
    m_\mathcal{R}^2 \equiv m^2 + \Pi\,,\hs\Delta_\mathcal{R} \equiv \frac{d}{2}+\sqrt{\frac{d^2}{4}+m_\mathcal{R}^2} = \Delta+\frac{\Pi}{2\nu}+\mathcal{O}(\lambda^2)\,.
\end{equation}
It is important to emphasize that the renormalized mass and conformal dimension are scheme dependent, as can be seen from \eqref{eq: Pi}.
In general, it is not correct to set $F_{m,1}=0$. The value of $F_{m,1}$ is fixed by renormalization conditions.
In the (super)gravity approximation, we are dealing with the low-energy spectrum of the theory, and the spectrum in general depends on the UV completion of the theory. In a top-down model, the mass spectrum in AdS will follow from string theory in that background. Alternatively, one may use the AdS/CFT correspondence and fix the scheme dependence using CFT data. In CFT, the spectrum may be obtained non-perturbatively via bootstrap equations, or in special cases via integrability. Then this would fix $\Pi$ and thus $F_{m,1}$. For example, for an operator with a protected dimension, $\Pi=0$, and thus $F_{m,1}=-\frac{1}{2}\text{Con}\left[G_{\tau,\Delta}(1)\right]$. As we will see shortly, $F_{m,1}$ enters in other observables as well and the value of $F_{m,1}$ that should be used there is the one determined by the renormalization condition. We will discuss in detail renormalization conditions in section \ref{sec: ren cond}.

IR divergences in $\phi(x)$ are renormalized through the source counterterm $Z_\varphi$
fixing its value to
\begin{equation}\label{Zphilambda}
    Z_\varphi = F_{\varphi}\,\varepsilon^{\Delta-\Delta_\mathcal{R}}\,,
\end{equation}
which thus couples IR and UV issues, with the scheme-dependence captured by the arbitrary factor $F_\varphi=1+\mathcal{O}(\lambda)$. The freedom of changing the source by a constant factor is already present at tree level, allowing us to fix the normalization of the 2-point function. We will use this freedom to define a renormalized source
\begin{equation}\label{rensourcelambda}
    \varphi_{\mathcal{R}(0)}(\vec{x}) \equiv F_\varphi\,\varphi_{(0)}(\vec{x})\,,
\end{equation}
allowing us to write the renormalized expression for $\phi_{[1]}$ as
\begin{equation}
    \phi_{[1]}(x) = \int_{\vec{y}}K_{\Delta_\mathcal{R}}(x,\vec{y})\varphi_{\mathcal{R}(0)}(\vec{y})\,.
\end{equation}

One may check the renormalized source $\varphi_{\mathcal{R}(0)}$, or equivalently $\varphi_{(0)}$ (as they only differ by finite numerical factors), transforms as the source of an operator with dimension $\Delta_\mathcal{R}$, thanks to $Z_\varphi$ carrying the precise factors of $\varepsilon$: under a bulk rescaling $x^\mu\rightarrow\lambda x^\mu$, $\varepsilon\rightarrow\lambda\varepsilon$, using that the bare source $\varphi_{B(0)}=Z_\varphi\varphi_{(0)}$ has conformal weight $d-\Delta$
\begin{equation}\label{transfrensource}
    \varphi_{(0)}(\lambda\vec{x}) = Z_\varphi^{-1}(\lambda\varepsilon)\varphi_{B(0)}(\lambda\vec{x}) = \lambda^{\Delta_\mathcal{R}-\Delta}Z_\varphi^{-1}(\varepsilon)\lambda^{-(d-\Delta)}\varphi_{B(0)}(\vec{x}) = \lambda^{-(d-\Delta_\mathcal{R})}\varphi_{(0)}(\vec{x})\,,
\end{equation}
which is the correct transformation. With the bulk field completely renormalized to order $\lambda$, one may write it then to this order as
\begin{equation}
    \phi(x) = \int_{\vec{y}}K_{\Delta_\mathcal{R}}(x,\vec{y})\varphi_{\mathcal{R}(0)}(\vec{y})-\frac{\lambda}{6}\int_{x'}G_\Delta(x,x')\left[\int_{\vec{y}}K_\Delta(x',\vec{y})\varphi_{(0)}(\vec{y})\right]^3\,.
\end{equation}
From this point on, we can continue the analysis in complete analogy with the classical case: for generic values of $\nu_\mathcal{R}=\Delta_\mathcal{R}-d/2$ the field has a near-boundary expansion of the form
\begin{equation}\label{asymptloop}
    \phi(x) = z^{d-\Delta_\mathcal{R}}\varphi_{\mathcal{R}(0)}(\vec{x})+\dotsb+z^{\Delta_\mathcal{R}}\varphi_{(2\nu_\mathcal{R})}(\vec{x})+\dotsb\,.
\end{equation}
The normalizable mode $\varphi_{(2\nu_\mathcal{R})}$ is then given as a functional of the source,
\begin{equation}
    \varphi_{(2\nu_\mathcal{R})}(\vec{x}) = \int_{\vec{y}}\frac{c_{\Delta_\mathcal{R}}}{|\vec{x}-\vec{y}|^{2\Delta_\mathcal{R}}}\varphi_{\mathcal{R}(0)}(\vec{y})-\frac{\lambda}{12\nu}\int_{x'}K_\Delta(x',\vec{x})\left[\int_{\vec{y}}K_\Delta(x',\vec{y})\varphi_{(0)}(\vec{y})\right]^3\,.
\end{equation}
Since this is the same asymptotics as at tree level but for a shifted value of the bulk mass, the IR divergences coming from the boundary term \eqref{vareffphi4} are renormalized with the same structure of boundary counterterms as \eqref{treeBct} but with $\Delta\rightarrow\Delta_\mathcal{R}$
\begin{equation}\label{Bctloop}
    B[\phi] = \int_{z=\varepsilon}\hspace{-0.3cm}\dd^dx\sqrt{\gamma}\left[\frac{(d-\Delta_\mathcal{R})}{2}\phi^2(x)+\frac{1}{2}\sum_{n=1}^{\lfloor\nu_\mathcal{R}\rfloor}c_n(\Delta_\mathcal{R})\phi(x)\Box^n_\gamma\phi(x)\right]\,,
\end{equation}
and with $\phi$ the renormalized bulk field to loop order $\lambda$, leading to the finite variation
\begin{equation}\label{renvarloop}
    \delta\Gamma^\text{Ren}_\AdS[\varphi_{\mathcal{R}(0)}] = -\int\dd^dx\ 2\nu_\mathcal{R}\varphi_{(2\nu_\mathcal{R})}(\vec{x})\delta\varphi_{\mathcal{R}(0)}(\vec{x})\,.
\end{equation}
This then leads to the exact 1-point function,
\begin{equation} \label{eq: ren_1pt_lambda}
    \langle\mathcal{O}_{\Delta_\mathcal{R}}(\vec{y})\rangle =2\nu_\mathcal{R}\varphi_{(2\nu_\mathcal{R})}(\vec{y})\, .
\end{equation}

\subsubsection{Renormalized correlators}

Differentiating \eqref{eq: ren_1pt_lambda} with respect to the renormalized sources $\varphi_{\mathcal{R}(0)}$ and setting them to 0 results in the quantum-corrected holographic 2- and 4-point functions to order $\lambda$,
\begin{align}
    \langle\mathcal{O}_{\Delta_\mathcal{R}}(\vec{y}_1)\mathcal{O}_{\Delta_\mathcal{R}}(\vec{y}_2)\rangle &= \frac{2\nu_\mathcal{R}c_{\Delta_\mathcal{R}}}{|\vec{y}_1-\vec{y}_2|^{2\Delta_\mathcal{R}}}\,,\\
    \langle\mathcal{O}_{\Delta_\mathcal{R}}(\vec{y}_1)\mathcal{O}_{\Delta_\mathcal{R}}(\vec{y}_2)\mathcal{O}_{\Delta_\mathcal{R}}(\vec{y}_3)\mathcal{O}_{\Delta_\mathcal{R}}(\vec{y}_4)\rangle &= -\lambda c_\Delta^4D_{\Delta,\Delta,\Delta,\Delta}\,. \label{4pt_1-loop}
\end{align}
To this loop order, the effect of the bulk quantum corrections is seen to renormalize the dimension of the boundary source and operator from $\Delta$ to $\Delta_\mathcal{R}$. Note, however, that this renormalization is not reflected by the expression of the 4-point function. This is expected, since this term is already of order $\lambda$, so it does not see the effect of loops until order $\lambda^2$. As we will see next, this is precisely what happens to the correlator when one starts considering the contributions from the next loop order.

\subsection{Holographic renormalization at order $\lambda^2$}\label{sec:HRloop2}

\subsubsection{Renormalization of on-shell bulk field}

Having reviewed the standard results at tree level in subsection \ref{sec:HRtree} and studied the effects of loops to lowest order in $\lambda$ in subsection \ref{sec:HRloop1}, we will now move to compute the corrections at order $\lambda^2$ using the full solution for the bulk field derived in \eqref{exactphi4}, using \eqref{exactsource1} and \eqref{exactsource3}. We will begin the analysis by simplifying the expression for $\phi_{[1]}$ noting that the integrals over $x''$ representing the figure-eight and sunset diagrams (3rd and 4th lines in \eqref{exactsource1}) are IR convergent when $\Delta>d/2$ (and the boundary conditions are Dirichlet) and  thus they may be computed in terms of the coefficients $\chi$ introduced in subsections \ref{sec:G2int} and \ref{sec:G3Kint},
\begin{equation}\label{eq:eightsunset}
    \int_{x''}G_{\tau,\Delta}^2(x',x'') = \chi_\Delta^{d,2}(\tau)\,,\hs\int_{x''}G_{\tau,\Delta}^3(x',x'')K_\Delta(x'',\vec{y}) = \chi_{\Delta,\Delta}^{d,3}(\tau)K_\Delta(x',\vec{y})\,.
\end{equation}
In terms of these coefficients and the coefficient $\delta m^2_{\{1\}}$ of the mass counterterm fixed from the UV renormalization at order $\lambda$ (Eqn. \eqref{massct1}) we find that renormalization requires
\begin{align}\label{massct2}
    \delta m^2_{\{2\}} =& -\frac{1}{2}\text{Div}\left[\delta\lambda_{\{2\}}G_{\tau,\Delta}(1)\right]+\frac{1}{2}\text{Div}\left[\left(\frac{1}{2}\text{Con}\left[G_{\tau,\Delta}(1)\right]+F_{m,1}\right)\chi_\Delta^{d,2}(\tau)\right]\nonumber\\
    &+\frac{1}{6}\text{Div}\left[\chi_{\Delta,\Delta}^{d,3}(\tau)\right]+F_{m,2}\,,
\end{align}
where the notation Con[$f(\tau)$], Div[$f(\tau)$] is explained in the paragraph above \eqref{G1decomp} and $F_{m,2}$ is an arbitrary constant that captures the scheme dependence of the subtraction to this order. Note that \eqref{massct2} involves $\delta \lambda_{\{2\}}$, which is the 1-loop correction to $\lambda$, defined in \eqref{lambda_corr} and given by \eqref{couplingct2} and \eqref{lambda_corr_1}. In general, to renormalize at $(n+1)$ loops one first needs to renormalize the theory at $n$ loops, and the appearance of  $\delta \lambda_{\{2\}}$ in \eqref{massct2} reflects this. 

With UV divergences in $\phi_{[1]}$ renormalized, one may safely remove the UV regulator, $\tau \to 0$, allowing us to write it to order $\lambda^2$ as
\begin{align}
    \phi_{[1]}(x) =& \int_{\vec{y}} \left(K_\Delta(x,\vec{y})-\Pi\int_{x'}G_\Delta(x,x') \left(K_\Delta(x',\vec{y}) 
    +\Pi^2\int_{x''} G_\Delta(x',x'') K_\Delta(x'',\vec{y})\right) \right)Z_\varphi\varphi_{(0)}(\vec{y})\,,
\end{align}
where we defined the finite mass correction coefficient
\begin{align}\label{masscorr2}
    &\Pi = \lim_{\tau\rightarrow0}\ \lambda\left(\frac{1}{2}\text{Con}\left[G_{\tau,\Delta}(1)\right]+F_{m,1}\right)\\
    &+\lambda^2\left(\frac{1}{2}\text{Con}\left[\delta\lambda_{\{2\}}G_{\tau,\Delta}(1)\right]-\frac{1}{2}\text{Con}\left[\left(\frac{1}{2}\text{Con}\left[G_{\tau,\Delta}(1)\right]+F_{m,1}\right)\chi_\Delta^{d,2}(\tau)\right]-\frac{1}{6}\text{Con}\left[\chi_{\Delta,\Delta}^{d,3}(\tau)\right]+F_{m,2}\right)\nonumber\,.
\end{align}
Note that $\text{Con}\left[\delta\lambda_{\{2\}}G_{\tau,\Delta}(1)\right]$ 
means that we first multiply $\delta\lambda_{\{2\}}G_{\tau,\Delta}(1)$ and then take the regular part. Since we multiply singular functions we would also need to keep track of terms in each function that vanish as $\tau \to 0$, since these will contribute to the regular part of the product. As noted below 
\eqref{massct1} we work with counterterms that do not contain terms that vanish as $\tau \to 0$, so in particular $\delta\lambda_{\{2\}}$ does not contain such terms. The regulated propagator, however, does have such terms and one would need to keep track of them when computing  $\text{Con}\left[\delta\lambda_{\{2\}}G_{\tau,\Delta}(1)\right]$. We will see an example of this in section \ref{sec:phi4ex2}.

IR divergences in $\phi_{[1]}$ come from the integrals $\int_{x'}GK$ and $\int_{x'}G\int_{x''}GK$ present in its last two terms, and based on our results at order $\lambda$ we expect to renormalize them using the source counterterm $Z_\varphi$ and the boundary counterterm action \eqref{Bctloop}. The relevant integrals were computed in subsection \ref{sec:GGKint} and the results are given in \eqref{eq:schemeC1} and \eqref{eq:schemeC2} (with the scheme-dependence captured by the constants $C_1$ and $C_2$). Using these results, the expression for $\phi_{[1]}$ may be resummed to order $\lambda^2$ with the series expansion \eqref{TSexp2}, obtaining
\begin{equation}
    \phi_{[1]}(x) = \int_{\vec{y}}K_{\Delta_\mathcal{R}}(x,\vec{y})\varepsilon^{\Delta_\mathcal{R}-\Delta}Z_\varphi\varphi_{(0)}(\vec{y})\,,
\end{equation}
where the contributions from $C_1$ and $C_2$ have been absorbed in $Z_\varphi$. Here we have defined the renormalized mass and conformal dimension
\begin{equation}\label{renmassdelta}
    m_\mathcal{R}^2 \equiv m^2 + \Pi\,,\hs\Delta_\mathcal{R} \equiv \frac{d}{2}+\sqrt{\frac{d^2}{4}+m_\mathcal{R}^2} = \Delta+\frac{\Pi}{2\nu}-\frac{\Pi^2}{8\nu^3}+\mathcal{O}(\lambda^3)\,.
\end{equation}
Note that this resummed expression has the same form as that obtained at order $\lambda$ in \eqref{phi1lambda}, where now $m_\mathcal{R}^2$, or equivalently $\Delta_\mathcal{R}$, has been explicitly computed to order $\lambda^2$. As emphasized in the discussion around \eqref{eq: Delta corr lambda}, the result for $m_\mathcal{R}^2$ is scheme dependent and this continues to be the case at order $\lambda^2$. Indeed, we can set 
$m_\mathcal{R}^2$ to any value by a choice of $F_{m,1}$ and $F_{m,2}$.
While \eqref{masscorr2} has definite finite contributions coming from loops, it is not correct to set $F_{m,1}=F_{m,2}=0$ and use \eqref{renmassdelta} to compute the quantum-corrected dimension.
Instead, the spectrum of the theory provides the renormalization condition that should be used to fix the values of $F_{m,1}$ and $F_{m,2}$, which should then be used in the computation of other observables. We will discuss in detail the renormalization conditions in section \ref{sec: ren cond}.
Thus, the IR divergences are renormalized with the same form of the $Z$-factor for the source counterterm $Z_\varphi$ as before (given in \eqref{Zphilambda}) leading to the same definition for the renormalized source $\varphi_{\mathcal{R}(0)}$ as \eqref{rensourcelambda}, and consequently to its correct transformation rule as a source now to order $\lambda^2$, as ensured from the analysis in \eqref{transfrensource}. One then obtains the renormalized expression
\begin{equation}
    \phi_{[1]}(x) = \int_{\vec{y}}K_{\Delta_\mathcal{R}}(x,\vec{y})\varphi_{\mathcal{R}(0)}(\vec{y})\,.
\end{equation}

Moving now to $\phi_{[3]}$, the UV divergences coming from $G_{\tau,\Delta}(1)$ (due to integrals represented by the tadpole diagrams; last two terms of \eqref{exactsource3}) are renormalized with the mass counterterm fixed from the analysis of the 2-point function. Then writing the remaining UV finite factors in terms of $\Pi$ and computing the integrals $\int G_\Delta K_\Delta$ and $\int G_\Delta G_\Delta$ (this last one from the analysis in section \ref{sec:finint}) allows for a resummation to order $\lambda^2$ of the tadpole diagrams and the contact diagram:
\begin{align}
    &-\frac{\lambda}{6}\int_{x'}G_\Delta(x,x')\left[\int_{\vec{y}}K_\Delta(x',\vec{y})Z_\varphi\varphi_{(0)}(\vec{y})\right]^3\nonumber\\
    &+\frac{\lambda}{2}\left[\lambda\delta m^2_{\{1\}}+\frac{\lambda}{2}G_{\tau,\Delta}(1)\right]\int_{x'}G_\Delta(x,x')\left[\int_{\vec{y}}K_\Delta(x',\vec{y})Z_\varphi\varphi_{(0)}(\vec{y})\right]^2\int_{x''}G_\Delta(x',x'')\left[\int_{\vec{y}}K_\Delta(x'',\vec{y})Z_\varphi\varphi_{(0)}(\vec{y})\right]\nonumber\\
    &+\frac{\lambda}{6}\left[\lambda\delta m^2_{\{1\}}+\frac{\lambda}{2}G_{\tau,\Delta}(1)\right]\int_{x'}G_\Delta(x,x')\int_{x''}G_\Delta(x',x'')\left[\int_{\vec{y}}K_\Delta(x'',\vec{y})Z_\varphi\varphi_{(0)}(\vec{y})\right]^3\nonumber\\
    &\hspace{1cm}=
    -\frac{\lambda}{6}\int_{x'}G_{\Delta_\mathcal{R}}(x,x')\left[\int_{\vec{y}}K_{\Delta_\mathcal{R}}(x',\vec{y})\varphi_{\mathcal{R}(0)}(\vec{y})\right]^3+\mathcal{O}(\lambda^3)\,.
\end{align}
This is precisely the same as the tree-level result \eqref{treephi4}, except that $\Delta \to \Delta_{\cal R}$. Thus, we find that the renormalization of $\Delta$ we found from the 2-point function is 
exactly what is needed  in the 4-point function. These contributions come diagrammatically from the second diagram in Fig. \ref{fig:wittdiag4pt}.

At this order, one also has the contribution to $\phi_{[3]}$ coming from the double exchange/bubble diagram (2nd line of \eqref{exactsource3}; last diagram in \ref{fig:wittdiag4pt}), which being IR convergent can be computed in terms of the coefficient $\chi$ introduced in subsection \ref{sec:G2KKint},
\begin{equation}    \int_{x''}G_{\tau,\Delta}^2(x',x'')K_\Delta(x'',\vec{y}_3)K_\Delta(x'',\vec{y}_4) = \chi_{\Delta,\Delta,\Delta}^{d,2}(X_{34};\tau)K_\Delta(x',\vec{y}_3)K_\Delta(x',\vec{y}_4)\,,
\end{equation}
where $X_{34} = K(x',\vec{y}_3)K(x',\vec{y}_4)|\vec{y}_{34}|^2$, and $K(x',\vec{y}_i)=z'/[z'^2+(\vec{x}\pr-\vec{y}_i)^2]$. The 
coefficient $\chi_{\Delta, \Delta, \Delta}^{d, 2}$ was computed 
in subsection \ref{sec:G2KKint} and it is given by
\begin{equation} \label{chi}
    \chi_{\Delta,\Delta,\Delta}^{d,2}(X_{34};\tau) = \sum_{i=0}^\infty\left[c_i(\tau)+d_i(\tau)\ln X_{34}\right]X_{34}^i\,,
\end{equation}
with coefficients $c_i(\tau)$ and $d_i(\tau)$ given by \eqref{eq:cicoeff}-\eqref{eq:dicoeff}. All UV divergences come from the coefficients $c_i(\tau)$, which diverge only when $i \leq (d-3)/2$.
This means there are no divergences when $d<3$, while only $c_0$ diverges 
for $3\leq d<5$, and so on.
For instance, when $3\leq d<5$ the only divergence 
is proportional to the contact diagram and thus may be renormalized through the coefficient $\delta\lambda_{\{2\}}$ of the coupling counterterm, fixing it to the value
\begin{equation}\label{couplingct2}
    \delta\lambda_{\{2\}} = \frac{3}{2}\text{Div}\left[c_0(\tau)\right]+F_{\lambda,2}\hspace{1cm}(d<5)\,,
\end{equation}
where $F_{\lambda,2}$ is a scheme-dependent constant. 

With UV divergences in $\phi_{[3]}$ renormalized, one may safely remove the UV regulator, $\tau\rightarrow0$. The bulk field completely renormalized to order $\lambda^2$ may then be written as
\begin{align}
    \phi(x) =&\int_{\vec{y}}K_{\Delta_\mathcal{R}}(x,\vec{y})\varphi_{\mathcal{R}(0)}(\vec{y})-\frac{\lambda}{6}\int_{x'}G_{\Delta_\mathcal{R}}(x,x')\left[\int_{\vec{y}}K_{\Delta_\mathcal{R}}(x',\vec{y})\varphi_{\mathcal{R}(0)}(\vec{y})\right]^3\nonumber\\
    &-\frac{\lambda^2F_{\lambda,2}}{6}\int_{x'}G_\Delta(x,x')\left[\int_{\vec{y}}K_\Delta(x',\vec{y})\varphi_{(0)}(\vec{y})\right]^3 \\
    &+\frac{\lambda^2}{4}\int_{x'}G_{\Delta}(x,x')\left[\int_{\vec{y}}K_\Delta(x',\vec{y})\varphi_{(0)}(\vec{y})\right]\left[\int_{\vec{y}_3}K_\Delta(x',\vec{y}_3)\varphi_{(0)}(\vec{y}_3)\right]\left[\int_{\vec{y}_4}K_\Delta(x',\vec{y}_4)\varphi_{(0)}(\vec{y}_4)\right]\nonumber\\ &\hspace{1.6cm}\times\sum_{i=0}^\infty\left(\text{Con}\left[c_i\right]+d_i\ln\left[K(x',\vec{y}_3)K(x',\vec{y}_4)|\vec{y}_{34}|^2\right]\right)\left[K(x',\vec{y}_3)K(x',\vec{y}_4)|\vec{y}_{34}|^2\right]^i\,. \nonumber
\end{align}
The proper renormalization of the bulk field allows for the correct identification of its near-boundary expansion, taking the form of \eqref{asymptloop} where now $\Delta_\mathcal{R}$ has been computed to order $\lambda^2$ in bulk perturbation theory. As such, the remaining boundary divergences of the effective action which can be seen from the variation \eqref{vareffphi4} are renormalized with the same structure of boundary counterterms as \eqref{Bctloop}, corresponding to the standard counterterms of a scalar theory with Dirichlet boundary conditions under the replacement $\Delta\rightarrow \Delta_\mathcal{R}$, and with $\phi$ the renormalized bulk field to loop order $\lambda^2$, leading to a finite variation in the form of \eqref{renvarloop}.

\subsubsection{Renormalized correlators} \label{sec: RenCor}

Differentiation with respect to the renormalized sources $\varphi_{\mathcal{R}(0)}$ leads to the 2-point function
\begin{equation}\label{eq:2ptfnloop}
    \langle\mathcal{O}_{\Delta_\mathcal{R}}(\vec{y}_1)\mathcal{O}_{\Delta_\mathcal{R}}(\vec{y}_2)\rangle = \frac{2\nu_\mathcal{R}c_{\Delta_\mathcal{R}}}{|\vec{y}_1-\vec{y}_2|^{2\Delta_\mathcal{R}}}\,,
\end{equation}
and the 4-point function,
\begin{align}\label{lambda24ptfn}
&\langle\mathcal{O}_{\Delta_\mathcal{R}}(\vec{y}_1)\mathcal{O}_{\Delta_\mathcal{R}}(\vec{y}_2)\mathcal{O}_{\Delta_\mathcal{R}}(\vec{y}_3)\mathcal{O}_{\Delta_\mathcal{R}}(\vec{y}_4)\rangle =-\lambda \left(1+ \lambda F_{\lambda,2} \right) c_{\Delta_{\cal R}}^4D_{\Delta_\mathcal{R},\Delta_\mathcal{R},\Delta_\mathcal{R},\Delta_\mathcal{R}} \\
    &\quad+\frac{\lambda^2}{2}c_{\Delta_\mathcal{R}}^4\left(\sum_{i=0}^\infty\left[\text{Con}\left[c_i\right]D_{\Delta_\mathcal{R},\Delta_\mathcal{R},\Delta+i,\Delta_\mathcal{R}+i}|\vec{y}_{34}|^{2i}+d_i\partial_\epsilon\left(D_{\Delta_\mathcal{R},\Delta_\mathcal{R},\Delta_\mathcal{R}+i+\epsilon,\Delta_\mathcal{R}+i+\epsilon}|\vec{y}_{34}|^{2i+2\epsilon}\right)_{\epsilon=0}\right] \right. \nonumber \\
    &\qquad \qquad \qquad + (\vec{y}_{2} \leftrightarrow \vec{y}_3) + (\vec{y}_{2} \leftrightarrow \vec{y}_4) \Big) \nonumber
\end{align}
where the term in the second line and the two permutations in the third line are due to the three channels ($s$-, $t$- and $u$-channels)
of the double exchange diagram. In deriving this expression we used the identity,
 \begin{equation}
    \ln\left[K(x,\vec{y}_3)K(x,\vec{y}_4)|\vec{y}_{34}|^2\right] = \partial_\epsilon\left[K(x,\vec{y}_3)K(x,\vec{y}_4)|\vec{y}_{34}|^2\right]^\epsilon\Big\vert_{\epsilon = 0}\,.
\end{equation}
Thus to order $\lambda^2$, the effect of the bulk quantum corrections is the renormalization of the conformal dimension of the boundary operator from $\Delta$ to $\Delta_\mathcal{R}$ and the new scheme-dependent term $F_{\lambda, 2}$, and the  terms in the second line of \eqref{lambda24ptfn} in the 4-point function.

One can rewrite the 4-point function in a form that makes conformal invariance manifest,
\begin{equation}\label{eq:4ptfnloop}
    \langle\mathcal{O}_{\Delta_\mathcal{R}}(\vec{y}_1)\mathcal{O}_{\Delta_\mathcal{R}}(\vec{y}_2)\mathcal{O}_{\Delta_\mathcal{R}}(\vec{y}_3)\mathcal{O}_{\Delta_\mathcal{R}}(\vec{y}_4)\rangle_{\rm conn} = \frac{F(u,v)}{\underset{i<j}{\prod}(y_{ij}^2)^\frac{\Delta_\mathcal{R}}{3}}\,,
\end{equation}
with the function of cross-ratios $F(u,v)$ determined to order $\lambda^2$ in bulk loops
\begin{equation}\label{eq:fncrossloop}
    F(u,v) = \frac{\pi^\frac{d}{2}}{2}\frac{c_{\Delta_\mathcal{R}}^4}{\Gamma(\Delta_\mathcal{R})^2}(uv)^\frac{\Delta_\mathcal{R}}{3}\left(-(\lambda+\lambda^2F_{\lambda,2})\hat{H}_0+\frac{\lambda^2}{2}\sum_{i=0}^\infty\left[\text{Con}[c_i]\hat{H}_i+d_i\partial_\epsilon\big(\hat{H}_{i+\epsilon}\big)_{\epsilon=0}\right]\times3\right)\,,
\end{equation}
where $\hat{H}_0(u,v)$ is the tree-level structure of cross-ratios, and the notation `$\times 3$' indicates the three permutations due to the $s$-, $t$- and $u$-channels, as in \eqref{lambda24ptfn}.   To obtain this result, one may use 
\begin{equation}
    D_{\Delta,\Delta,\Delta+\beta,\Delta+\beta}|\vec{y}_{34}|^{2\beta} = \frac{\pi^\frac{d}{2}}{2\,\Gamma(\Delta)^2}\frac{(uv)^\frac{\Delta}{3}}{\underset{i<j}{\prod}(y_{ij}^2)^\frac{\Delta}{3}}\hat{H}_\beta(u,v)\,,
\end{equation}
where we defined a normalized version of the function $H$
\begin{equation} \label{eq: H}
    \hat{H}_\beta(u,v) \equiv \frac{\Gamma\left(2\Delta-\frac{d}{2}+\beta\right)}{\Gamma(\Delta+\beta)^2}H(\Delta,\Delta,1-\beta,2\Delta;u,v)\,.
\end{equation}

The fact that the UV divergences of the 4-point function depend on the coefficients $c_i(\tau)$, and the divergence of these, in turn, depend on the number of spacetime dimensions, constrains the renormalizability of the bulk theory. {\it A priori}, it seems that only the divergences due to the coefficient $c_0(\tau)$ in \eqref{chi} can be canceled by the coupling constant counterterm $\delta\lambda$, and thus 
we should be able to renormalize the theory only up to $d+1=5$ bulk dimensions. However, the D-functions satisfy many nice identities among which the following is useful for us \cite{Freedman2}
\begin{equation}  D_{\Delta,\Delta,\Delta+1,\Delta+1}|\vec{y}_{34}|^2+D_{\Delta,\Delta+1,\Delta,\Delta+1}|\vec{y}_{24}|^2+D_{\Delta,\Delta+1,\Delta+1,\Delta}|\vec{y}_{23}|^2 = \frac{(4\Delta-d)}{2\Delta}D_{\Delta,\Delta,\Delta,\Delta}\,.
\end{equation}
This identity allows us to show that contributions from $c_1(\tau)$ are proportional to the contact diagram and therefore allow us to absorb its divergences through $\delta\lambda$, extending the renormalizability of the theory up to $d+1=7$ bulk dimensions, using
\begin{equation} \label{lambda_corr_1}
    \delta\lambda_{\{2\}} = \frac{3}{2}\text{Div}\left[c_0(\tau)\right]+\frac{(4\Delta-d)}{4\Delta}\text{Div}\left[c_1(\tau)\right]+F_{\lambda,2}\hspace{1cm}(d<7)\,.
\end{equation}
One may wonder how this result is consistent with the fact that $\Phi^4$-theory in flat space is non-renormalizable when $d>4$. After all, the UV structure should not be sensitive to the large distance asymptotics. 
We show in Appendix \ref{app: phi4} the corresponding property for the on-shell one-loop four-point amplitude in six flat bulk dimensions. This is specific to one-loop 4-point scattering amplitudes. The theory in general requires additional counterterms beyond the ones present in the action. We similarly expect that in AdS the renormalization of higher-point functions would require additional counterterms.

The contributions from the coefficients $c_2(\tau)$ and higher are no longer expressible only in terms of $D_{\Delta,\Delta,\Delta,\Delta}$ and hence their divergences cannot be absorbed through $\delta\lambda$, rendering the theory for bulk dimensions greater than seven non-renormalizable. This is consistent with the computation of the double exchange/bubble diagram from the conformal bootstrap equations, where for $d\geq7$ it is found that additional counterterms are required to renormalize its divergences \cite{Aharony:2016dwx}.

\subsection{Renormalization conditions} \label{sec: ren cond}

Renormalized correlators are finite, but they depend on a set of constants that specify the renormalization scheme. There is one such constant per subtraction needed to renormalize the theory, and they parametrize the finite ambiguity in separating a finite part from an infinite quantity. These constants are fixed by supplying renormalization conditions and the purpose of this section is to explain what the renormalization conditions are for our case, and use them to fix the constants that appear in the examples we analyze, see \cite{Bertan:2018afl, Bertan:2018khc} for prior work. 

In renormalizable theories, the ambiguity may be fixed by supplying a finite number of observable parameters, while in non-renormalizable ones we need an infinite number of such parameters. In QFT in flat space, one typically imposes conditions on the renormalized correlators at some kinematical point, and in some cases it is possible to directly relate the renormalized parameters, such as the mass and coupling constants, to physically measured quantities. If the theory is the low-energy sector of a UV finite theory, such as the supergravity theories that appear in the low energy limit of string theory, then the scheme-dependence is fixed by the UV theory by comparing the low-energy computation of scattering amplitudes with those of string theory. For example, the one loop 4-graviton scattering amplitude in flat space in 10d II supergravity requires an $R^4$ counterterm, and its coefficient is fixed by comparing the answer with the low-energy limit of the 4-point function computed in II string theories, see for example \cite{Gross:1986iv, Sakai:1986bi, Gross:1986mw}.

In the case of AdS, the observables are the AdS amplitudes, which as we have seen in section \ref{sec: AdSasCFT}, take the form of CFT correlators. This suggests that the scheme dependence should be fixed by comparing the gravity results with the predictions of the dual CFT (or equivalently, with string theory in AdS). The CFT data are its spectrum and the OPE coefficients. In general, the number of CFT data one will need to fix the scheme dependence is equal to the number of parameters that appear in the low-energy effective action, which is the starting point for the loop calculations. In our case, the action has two parameters, the mass and the $\Phi^4$ coupling $\lambda$, thus we expect that we need to specify two pieces of CFT data. Indeed, we will see that we can uniquely fix the scheme by providing the dimension $\Delta_{\cal O}$ of the dual operator ${\cal O}$ and the dimension $\Delta_{\mathcal{O}^2}$ of the composite operator $\mathcal{O}^2\equiv\mathcal{O}_{0,0}$. There is also scheme-dependence associated with the renormalization of the sources $\varphi_{(0)}$ and this is related to the normalization of the dual operator. 
Once the scheme has been fixed, then the loop corrections to all other CFT data are unambiguous\footnote{Depending on the value of the tree-level dimension,
there may be degeneracies between double-trace and higher-trace
operators. In the presence of degeneracies, the analysis of a
single 4-point function generally yields combinations of CFT
data, and additional correlators may be needed to resolve the
mixing. See \cite{Aprile:2017xsp} for an explicit resolution of
the double-trace mixing problem in the supergravity limit of
the AdS$_5$/CFT$_4$ correspondence.}. For the case at hand, these include corrections to OPE coefficients and 
conformal dimensions of all double-traces $\mathcal{O}_{n,\ell}=\no{\mathcal{O}(\partial^2)^n\partial^\ell\mathcal{O}}$.

We have found earlier in this section that quantum corrections in the bulk renormalize the dimension of $\mathcal{O}$ from $\Delta$ to $\Delta_\mathcal{R}$. Relabeling the tree-level dimension as $\Delta^{[0]}$, we will impose the renormalization condition $\Delta_\mathcal{R}=\Delta (\lambda)$, where now $\Delta(\lambda)$ represents the physical dimension of $\mathcal{O}$ which we assume known to all orders in $\lambda$,
\begin{equation} \label{Delta_corr}
    \Delta (\lambda) = \Delta^{[0]}+\lambda\Delta^{[1]}+\lambda^2\Delta^{[2]}+\dotsb.
\end{equation}
Note that the bulk loop-counting parameter is $16\pi G$, which in the usual large-$N$ gauge-theory examples is proportional to $1/N^2$, and thus loop-corrections represent non-planar corrections on the CFT side. One may normalize the scalar field such that $\lambda$ only appears as an overall multiplicative factor in the action \eqref{zphi4} (explicitly, by rescaling $\Phi \to \Phi/\sqrt{\lambda}$). With such normalization $\lambda$ will also be a loop-counting parameter. With our current normalization, the results with $\lambda =0$ represent generalized free fields and the tree-level results of order $\lambda$ are planar corrections to them. The tree-level connected 4-point function is of order $\lambda$ and so is the 1-loop 2-point function, while the 2-loop correction to the 2-point function and the 1-loop correction to the 4-point function are of order $\lambda^2$.

Matching \eqref{Delta_corr} with the expression for $\Delta_\mathcal{R}$ in \eqref{renmassdelta}, where $\Pi$ has been computed up to two loops in \eqref{masscorr2}, completely fixes the scheme-dependent constants $F_{m,1}$ and $F_{m,2}$ in terms of the tree-level dimension $\Delta^{[0]}$ and the prescribed values $\Delta^{[1]}$ and $\Delta^{[2]}$,
\begin{align}
    F_{m,1} =&\, \Delta^{[1]}(2\Delta^{[0]}-d)-\frac{1}{2}\text{Con}\left[G_{\tau,\Delta^{[0]}}(1)\right], \label{Fm1}\\
    F_{m,2} =&\, \Delta^{[2]}(2\Delta^{[0]}-d)+(\Delta^{[1]})^2-\frac{1}{2}\text{Con}\left[\delta\lambda_{\{2\}}G_{\tau,\Delta^{[0]}}(1)\right]\nonumber\\
    &+\frac{1}{2}\text{Con}\left[(\delta m_{\{1\}}^2+\frac{1}{2} G_{\tau, \Delta^{[0]}}(1)) \chi_{\Delta^{[0]}}^{d,2}(\tau)\right]+\frac{1}{6}\text{Con}\left[\chi_{\Delta^{[0]};\Delta^{[0]}}^{d,3}(\tau)\right]. \label{Fm2}
\end{align}

What remains is to fix $F_{\lambda, 2}$. To do this, we will use as renormalization condition the physical dimension $\Delta_{{\cal O}^2} (\lambda)$  of the leading double-trace operator ${\cal O}^2$. Assuming $\Delta_{{\cal O}^2}(\lambda)$ is a given function of $\lambda$, we expand\footnote{Upon expanding the physical dimension in $\lambda$ we get the alternative form,
\begin{align}
    \Delta_{\mathcal O^2}(\lambda)
    &= 2\Delta^{[0]}
    + \lambda\left(
    2\Delta^{[1]}
    + \Delta_{\mathcal O^2}^{[1]}(\Delta^{[0]})
    \right)
    +\lambda^2\left[
    2\Delta^{[2]}
    + \Delta^{[1]}
    \left.\partial_\Delta
    \Delta_{\mathcal O^2}^{[1]}(\Delta)
    \right|_{\Delta=\Delta^{[0]}}
    + \Delta_{\mathcal O^2}^{[2]}(\Delta^{[0]})
    \right]
    + \mathcal{O}(\lambda^3)\,.
\end{align}}
\begin{equation} \label{deltaOsq}
    \Delta_{\mathcal{O}^2} (\lambda)= \Delta^{[0]}_{\mathcal{O}^2} (\Delta(\lambda))+\lambda\Delta^{[1]}_{\mathcal{O}^2} (\Delta(\lambda))+\lambda^2\Delta^{[2]}_{\mathcal{O}^2} (\Delta(\lambda))+{\cal O}(\lambda^3),
\end{equation}
where the various coefficients are assumed to be functions of the physical dimension $\Delta(\lambda)$ of ${\cal O}$
and, as we did for $\mathcal{O}$, our task is to extract $\Delta^{\mathcal{R}}_{\mathcal{O}^2}$ from our computation and to match it with \eqref{deltaOsq}.

The complete 4-point function of $\mathcal{O}$ consists of a sum of disconnected and connected contributions,
\begin{align}
   &\langle\mathcal{O}(\vec{y}_1)\mathcal{O}(\vec{y}_2)\mathcal{O}(\vec{y}_3)\mathcal{O}(\vec{y}_4)\rangle = \langle\mathcal{O}(\vec{y}_1)\mathcal{O}(\vec{y}_2)\mathcal{O}(\vec{y}_3)\mathcal{O}(\vec{y}_4)\rangle_{dc} + \langle\mathcal{O}(\vec{y}_1)\mathcal{O}(\vec{y}_2)\mathcal{O}(\vec{y}_3)\mathcal{O}(\vec{y}_4)\rangle_c  \nonumber \\
   & =(2 \Delta -d)^2 c_{\Delta}^2 \left(\frac{1}{y_{12}^{2 \Delta} y_{34}^{2 \Delta}}
   +\frac{1}{y_{13}^{2 \Delta} y_{24}^{2 \Delta}}+\frac{1}{y_{14}^{2 \Delta} y_{23}^{2 \Delta}}\right)+
   \langle\mathcal{O}(\vec{y}_1)\mathcal{O}(\vec{y}_2)\mathcal{O}(\vec{y}_3)\mathcal{O}(\vec{y}_4)\rangle_c \label{4pt}.
\end{align}
Taking the double OPE $\vec{y}_1\to\vec{y}_2$ and $\vec{y}_3\to\vec{y}_4$, {\it i.e.} $u\to0$ and $v\to1$, the 4-point function has an expansion in conformal blocks around the physical dimension $\Delta(\lambda)$ of the form
\begin{equation} \label{eq: OPEexp}
    \langle\mathcal{O}(\vec{y}_1)\mathcal{O}(\vec{y}_2)\mathcal{O}(\vec{y}_3)\mathcal{O}(\vec{y}_4)\rangle = \frac{1}{y_{12}^{2\Delta} y_{34}^{2\Delta}}\sum_k C_{\mathcal{O}\mathcal{O}\mathcal{O}_k}(\lambda)
    g_{\Delta_k,\ell_k}(u,v),
\end{equation}
where ${\cal O}_k$ denotes collectively the operators that are exchanged, with $\Delta_k,\ell_k$ their dimension and spin.
The coefficients $C_{\mathcal{O}\mathcal{O}\mathcal{O}_k}$ (which are related to the square of the OPE coefficients) have a $\lambda$-expansion around $\Delta$,
\begin{equation}
    C_{\mathcal{O}\mathcal{O}\mathcal{O}_k}(\lambda) = C^{[0]}_{\mathcal{O}\mathcal{O}\mathcal{O}_k} + \lambda C^{[1]}_{\mathcal{O}\mathcal{O}\mathcal{O}_k} + \cdots,
\end{equation}
and one of our tasks is to extract them from the bulk computation.

We now focus our discussion on the exchange of the spin-0 double-trace operator ${\cal O}^2$,
\begin{equation}
    \langle\mathcal{O}(\vec{y}_1)\mathcal{O}(\vec{y}_2)\mathcal{O}(\vec{y}_3)\mathcal{O}(\vec{y}_4)\rangle \supset \frac{1}{y_{12}^{2\Delta} y_{34}^{2\Delta}}C_{\mathcal{O}\mathcal{O}\mathcal{O}^2}(\lambda)
    g_{\Delta^\mathcal{R}_{\mathcal{O}^2},0}(u,v).
\end{equation}
For small $u$, a generic block of dimension $\hat{\Delta}$ and spin $\ell=0$ goes as $g_{\hat{\Delta},0}(u,v)=u^\frac{\hat{\Delta}}{2}(1+\dotsb)$.
As we are describing a generalized free field when $\lambda=0$, then
\begin{equation} \label{0th order}
    \Delta^{\mathcal{R}[0]}_{\mathcal{O}^2} = 2 \Delta, \qquad   C^{[0]}_{\mathcal{O}\mathcal{O}\mathcal{O}^2} = 2(2\Delta-d)^2c_{\Delta}^2,
\end{equation}
where the coefficient $C^{[0]}_{\mathcal{O}\mathcal{O}\mathcal{O}^2}$ receives a contribution only from the disconnected part in \eqref{4pt}. To order $\lambda$, the leading terms in the OPE are given by
\begin{equation}\label{eq: block lambda}
    \langle\mathcal{O}(\vec{y}_1)\mathcal{O}(\vec{y}_2)\mathcal{O}(\vec{y}_3)\mathcal{O}(\vec{y}_4)\rangle \supset \lambda\left[C^{[1]}_{\mathcal{O}\mathcal{O}\mathcal{O}^2}+(2\Delta-d)^2 c_{\Delta}^2 \Delta^{\mathcal{R}[1]}_{\mathcal{O}^2}\ln u\right]\frac{u^{\Delta}}{y_{12}^{2\Delta} y_{34}^{2\Delta}}.
\end{equation}
This should be compared with the order $\lambda$ contribution to the 4-point function in \eqref{lambda24ptfn}, under the scheme $\Delta_\mathcal{R}=\Delta$. Using the relation between the $D$-function and the $H$-function in \eqref{Hfunction}, we determine the leading $u$ and $1-v$ expansion using \eqref{eq: H1 log u}, obtaining
\begin{equation}
    \langle\mathcal{O}(\vec{y}_1)\mathcal{O}(\vec{y}_2)\mathcal{O}(\vec{y}_3)\mathcal{O}(\vec{y}_4)\rangle \supset \lambda c_{\Delta}^4\frac{\pi^\frac{d}{2}}{2}\frac{\Gamma(2\Delta-\frac{d}{2})}{\Gamma(2\Delta)}\left[4\psi(\Delta)-2\psi(2\Delta)-2\psi(1)+\ln u\right]\frac{u^{\Delta}}{y_{12}^{2\Delta}y_{34}^{2\Delta}}.
\end{equation}
Comparing with \eqref{eq: block lambda}, we can read the order $\lambda$ corrections to the (square of the) OPE coefficient and dimension of $\mathcal{O}^2$
\begin{align}
    C^{[1]}_{\mathcal{O}\mathcal{O}\mathcal{O}^2} &= c_{\Delta}^4\frac{\pi^\frac{d}{2}}{2}\frac{\Gamma(2\Delta-\frac{d}{2})}{\Gamma(2\Delta)}\left[4\psi(\Delta)-2\psi(2\Delta)-2\psi(1)\right],\label{eq:C1tree}\\
    \Delta^{\mathcal{R}[1]}_{\mathcal{O}^2} &= \frac{c_{\Delta}^2}{(2\Delta-d)^2}\frac{\pi^\frac{d}{2}}{2}\frac{\Gamma(2\Delta-\frac{d}{2})}{\Gamma(2\Delta)}.\label{eq:Delta1tree}
\end{align}
Note that to this order the anomalous dimension of $\mathcal{O}^2$ is uniquely determined in terms of $\Delta(\lambda)$ (so in particular $\Delta^{\mathcal{R}[1]}_{\mathcal{O}^2}=\Delta^{[1]}_{\mathcal{O}^2}$).
Also note that at tree level $\Delta=\Delta^{[0]}$, we recover the result of \cite{Fitzpatrick:2010zm}.

We now move to the computation at order $\lambda^2$.  Having determined $C^{[1]}_{\mathcal{O}\mathcal{O}\mathcal{O}^2}$ and $\Delta^{\mathcal{R}[1]}_{\mathcal{O}^2}$, to compute $\Delta^{\mathcal{R}[2]}_{\mathcal{O}^2}$ it suffices to look at the $\ln u$ terms of order $\lambda^2$ in the leading $u$ and $1-v$ expansion of the block,
\begin{equation}\label{eq: block lambda2}
    \langle\mathcal{O}(\vec{y}_1)\mathcal{O}(\vec{y}_2)\mathcal{O}(\vec{y}_3)\mathcal{O}(\vec{y}_4)\rangle \supset \frac{\lambda^2}{2}\left[2(2\Delta-d)^2c_{\Delta}^2\Delta^{\mathcal{R}[2]}_{\mathcal{O}^2}+C^{[1]}_{\mathcal{O}\mathcal{O}\mathcal{O}^2}\Delta^{\mathcal{R}[1]}_{\mathcal{O}^2}\right]\frac{u^\Delta\ln u}{y_{12}^{2\Delta}y_{34}^{2\Delta}}.
\end{equation}
This should now be compared with the order $\lambda^2$ contributions to the 4-point function in \eqref{lambda24ptfn} under the scheme $\Delta_\mathcal{R}=\Delta$, with the scheme-dependent constant $F_{\lambda,2}$ proportional to the contact $D$-function, and the double-exchange diagram given in terms of an infinite series of $D$-functions and their derivatives. These $D$-functions can be expressed in terms of the $H$-function using \eqref{Hfunction}, and then their leading $\ln u$ terms can be extracted with the formulas \eqref{eq: H log u} and \eqref{eq: H' log u}. From the $s$-channel diagram one finds that only the $i=0$ terms of the infinite series of $D$-functions make a contribution, while from the $t$- and $u$-channels they make an identical contribution for each $i\geq0$, leading to
\begin{align}
    \langle\mathcal{O}(\vec{y}_1)\mathcal{O}(\vec{y}_2)\mathcal{O}(\vec{y}_3)\mathcal{O}(\vec{y}_4)\rangle \supset &\, \lambda^2 c_\Delta^4\frac{\pi^\frac{d}{2}}{2}\frac{\Gamma(2\Delta-\frac{d}{2})}{\Gamma(2\Delta)}\frac{u^\Delta\ln u}{y_{12}^{2\Delta}y_{34}^{2\Delta}}\left\{F_{\lambda,2}-\frac{3}{2}\text{Con}[c_0]\right.\nonumber\\
    &\left.-\frac{1}{2}d_0\left[2\psi(\Delta)+3\psi\left(2\Delta-\frac{d}{2}\right)-4\psi(2\Delta)-\psi(1)\right]\right.\\
    &\left.-\sum_{i=1}^\infty\frac{(2\Delta-\frac{d}{2})_i}{(2\Delta)_i}\left(\text{Con}[c_i]+d_i\left[\psi\left(2\Delta-\frac{d}{2}+i\right)-\psi(2\Delta+i)\right]\right)\right\}\nonumber.
\end{align}
Comparing this expression with \eqref{eq: block lambda2} we find,
\begin{align}
    \Delta_{\mathcal O^2}^{\mathcal R[2]}(\Delta^{[0]})
    &= \left\{\Delta_{\mathcal O^2}^{\mathcal R[1]}
    \bigg[F_{\lambda,2}
    -\frac{3}{2}\text{Con}[c_0]
    -\frac{1}{2}d_0\left[
    2\psi(\Delta)+3\psi\left(2\Delta-\frac{d}{2}\right)
    -4\psi(2\Delta)-\psi(1)\right]\right.\nonumber\\
    &\quad-\sum_{i=1}^\infty
    \frac{(2\Delta-\frac{d}{2})_i}{(2\Delta)_i}
    \left[\text{Con}[c_i]+d_i\left[
    \psi\left(2\Delta-\frac{d}{2}+i\right)
    -\psi(2\Delta+i)\right]\right]\nonumber\\
    &\quad\left.\left.
    -\Delta_{\mathcal O^2}^{\mathcal R[1]}
    [2\psi(\Delta)-\psi(2\Delta)-\psi(1)]
    \bigg]\right\}\right|_{\Delta=\Delta^{[0]}}\,.
\end{align}
Since this expression contributes at order $\lambda^2$, all quantities on the right-hand side are evaluated at $\Delta=\Delta^{[0]}$, consistently with the perturbative expansion \eqref{deltaOsq}.
This equation can now be used to determine the scheme-dependent constant $F_{\lambda,2}$ in terms of $\Delta$ and $\Delta_{{\cal O}^2}$:
\begin{align} \label{F_lambda,2}
    &F_{\lambda,2} = \left\{\frac{\Delta^{[2]}_{\mathcal{O}^2}}{\Delta^{[1]}_{\mathcal{O}^2}}+\frac{3}{2}\text{Con}[c_0]+\frac{1}{2}d_0\left[2\psi(\Delta)+3\psi\left(2\Delta-\frac{d}{2}\right)-4\psi(2\Delta)-\psi(1)\right]\right.\\
    &\left.+\sum_{i=1}^\infty\frac{(2\Delta-\frac{d}{2})_i}{(2\Delta)_i}\left(\text{Con}[c_i]+d_i\left[\psi\left(2\Delta-\frac{d}{2}+i\right)-\psi(2\Delta+i)\right]\right)+\Delta^{[1]}_{\mathcal{O}^2}\left[2\psi(\Delta)-\psi(2\Delta)-\psi(1)\right]\right\}_{\Delta=\Delta^{[0]}}\nonumber.
\end{align}

From the bulk perspective, the effect of the 1PI diagrams in the 2-point function of $\mathcal{O}$ can be seen as renormalizing the bulk mass from $m^2$ to $m_\mathcal{R}^2$. Similarly, by focusing on the kinematical point $u=0$ and $v=1$, the leading non-trivial contribution to the 4-point function is due to the exchange of $\mathcal{O}^2$, and the effect of the 1PI diagrams in the correlator may now be interpreted as renormalizing the bulk quartic coupling from $\lambda$ to $\lambda_\mathcal{R}$ such that the contribution of $\mathcal{O}^2$ retains its tree-level functional dependence on the coupling and the physical single-trace dimension (up to corrections to the OPE coefficient). 
More precisely, we may arrange for the renormalized dimension of the double-trace operator to take its tree-level form but in terms of a renormalized coupling,
\begin{equation} \label{O2alt}
    \Delta^\mathcal{R}_{\mathcal{O}^2}(\Delta) = 2\Delta + \lambda_\mathcal{R}\Delta^{\mathcal{R}[1]}_{\mathcal{O}^2}(\Delta)+\mathcal{O}(\lambda^3).
\end{equation}
This yields,
\begin{align} \label{lambda_ren}
    &\lambda_\mathcal{R} = \lambda + \lambda^2\left\{F_{\lambda,2}-\frac{3}{2}\text{Con}[c_0]-\frac{1}{2}d_0\left[2\psi(\Delta)+3\psi\left(2\Delta-\frac{d}{2}\right)-4\psi(2\Delta)-\psi(1)\right]\right.\\
    &\left.-\sum_{i=1}^\infty\frac{(2\Delta-\frac{d}{2})_i}{(2\Delta)_i}\left(\text{Con}[c_i]+d_i\left[\psi\left(2\Delta-\frac{d}{2}+i\right)-\psi(2\Delta+i)\right]\right)-\Delta^{[1]}_{\mathcal{O}^2}\left[2\psi(\Delta)-\psi(2\Delta)-\psi(1)\right]\right\}_{\Delta=\Delta^{[0]}}\nonumber.
\end{align}
One may also express the relation between $\lambda_{\cal R}$ and $\lambda$ as follows:
\begin{equation}
    \lambda_{\mathcal R}
    = \lambda + \lambda^2
    \left.
    \frac{\Delta_{\mathcal O^2}^{[2]}(\Delta)}
         {\Delta_{\mathcal O^2}^{[1]}(\Delta)}
    \right|_{\Delta=\Delta^{[0]}}
    + \mathcal{O}(\lambda^3)\,.
\end{equation}

In our discussion so far, we have assumed that the bulk and the boundary theory have a small parameter, the coupling $\lambda$. The loop corrections are weighted by $1/N^2$ but in our results we also expand in $\lambda$. Generically, CFTs will not have such a parameter. Equation \eqref{O2alt} provides a way to check if a given CFT effectively has such a small parameter, namely if 
\begin{equation}
    |\lambda_{\cal R}| = \left|\frac{\Delta_{\mathcal{O}^2}(\Delta)-2 \Delta}{\Delta^{[1]}_{\mathcal{O}^2}(\Delta)}\right| \ll 1 
\end{equation}
then there is an effective expansion parameter akin to the bulk parameter $\lambda$. Note that the numerator (in AdS units) has a bulk interpretation as the binding energy of the 2-particle state.

Note that, with the physical dimension $\Delta$ held fixed,
the dependence of the 4-point function on the finite coupling
counterterm is proportional to the tree-level contact diagram.
Since this diagram only contributes to the anomalous dimensions
of spin-zero double-trace operators, the anomalous dimensions
of spinning double-trace operators at order $\lambda^2$ are
independent of this finite counterterm. The relation between
bulk counterterms and finite-spin ambiguities in the solution
of the conformal crossing equations was discussed in
\cite{Aharony:2016dwx}.

Having fixed the scheme-dependence we can then move on to compute the anomalous dimensions for general spin and twist double-trace operators, $\Ocal_{n,\ell}=[\Ocal(\partial^2)^n
 \partial_{\mu_1}\cdots\partial_{\mu_\ell}\Ocal]_{\rm primary}$, where $\ell$  is the spin and $n$ is related to the twist, $\operatorname{twist}(\mathcal O_{n,\ell})
\equiv \Delta_{n,\ell}-\ell
= 2\Delta+2n+\mathcal{O}(\lambda)$,  and the corresponding OPE coefficients. These can be obtained using the same procedure as we did here for the scalar double trace operator. The operators $\Ocal_{n,\ell}$ have tree-level dimension $\Delta_{n,\ell}^{[0]}=2\Delta+2n+\ell$ and the corresponding conformal blocks are given by \cite{Ferrara:1972uq, Dolan:2000ut}
 \begin{align}
 g_{\Delta_{n,\ell},\ell}(u,v)
={}&u^{(\Delta_{n,\ell}-\ell)/2}(1-v)^\ell
 {}_2F_1\left(\frac{\Delta_{n,\ell}+\ell}{2},
              \frac{\Delta_{n,\ell}+\ell}{2};
              \Delta_{n,\ell}+\ell;1-v\right)\nonumber\\
 &+O\big(u^{(\Delta_{n,\ell}-\ell)/2+1}\big).
\label{eq:collinear}
\end{align}
Similar to the $\ell=n=0$ case we can define
\begin{align}
\Delta_{n,\ell}(\lambda)
&=2\Delta(\lambda)+2n+\ell
+\lambda\Delta_{n,\ell}^{\mathcal R[1]}(\Delta(\lambda))
+\lambda^2\Delta_{n,\ell}^{\mathcal R[2]}(\Delta(\lambda))+\cdots, \label{LeadingTwist}\\
\Cno(\lambda)&=\Cno^{[0]}(\Delta(\lambda))
 +\lambda\Cno^{[1]}(\Delta(\lambda))
 +\lambda^2\Cno^{[2]}(\Delta(\lambda))+\cdots.
\label{eq:data}
\end{align}
We emphasize that the coefficients depend on the physical dimension $\Delta(\lambda)$.
To extract the CFT data we now need to expand the 1-loop answer in $u$ and $(1-v)$ and match with the corresponding terms on the r.h.s. of \eqref{eq: OPEexp}. 
The form of the one-loop answer in terms of (sums of generalized) hypergeometric functions is such that this computation is tractable for general $d$ and $\Delta$, and the challenge is to be able to resum the infinite sums that appear in such expressions. The extraction of the CFT data requires properly disentangling the contributions from different conformal blocks. This needs a dedicated discussion and it will be presented elsewhere. In this paper we will only quote (part of) the final results for the two examples $(d=3, \Delta=2)$ and $(d=4, \Delta=3)$ we discuss in the next section. Detailed derivations will appear elsewhere.

\begin{figure}[h]
    \centering

\begin{tikzpicture}[line cap=round,line join=round]

\def\R{2}       %
\def\Reps{1.85} %

\draw[blue,thick] (0,0) circle (\R cm);

\path[name path=cutoff]
    (0,0) circle (\Reps cm);

\draw[black,loosely dotted,thick]
    (0,0) circle (\Reps cm);

\node at (0,1.6) {$z_1=\varepsilon$};

\coordinate (x1) at (-2,0);
\coordinate (x2) at (0.4,0);

\path[name path=upperG]
    (x1) .. controls (-1.35,0.72) and (-0.20,0.72) .. (x2);

\path[name path=lowerG]
    (x1) .. controls (-1.35,-0.72) and (-0.20,-0.72) .. (x2);

\draw[black]
    (x1) .. controls (-1.35,0.72) and (-0.20,0.72) .. (x2);

\draw[black]
    (x1) .. controls (-1.35,-0.72) and (-0.20,-0.72) .. (x2);

\path[
    name intersections={of=cutoff and upperG,name=yu}
] coordinate (y1) at (yu-1);

\path[
    name intersections={of=cutoff and lowerG,name=yl}
] coordinate (y2) at (yl-1);

\coordinate (y3) at ({2*cos(40)},{2*sin(40)});
\coordinate (y4) at ({2*cos(-40)},{2*sin(-40)});

\draw[black] (x2) -- (y3);
\draw[black] (x2) -- (y4);

\filldraw[black] (x1) circle (1.5pt);
\filldraw[black] (x2) circle (1.5pt);

\filldraw[black] (y1) circle (1.5pt);
\filldraw[black] (y2) circle (1.5pt);

\filldraw[black] (y3) circle (1.5pt);
\filldraw[black] (y4) circle (1.5pt);

\node[left]  at (x1) {$x_1$};
\node[right] at (x2) {$x_2$};

\node[above right] at (y1) {$\vec y_1$};
\node[below right] at (y2) {$\vec y_2$};

\node[above right] at (y3) {$\vec y_3$};
\node[below right] at (y4) {$\vec y_4$};

\node[above] at (-0.80,0.55) {$G_\Delta$};
\node[below] at (-0.80,-0.55) {$G_\Delta$};

\node[above left] at (1.05,0.70) {$K_\Delta$};
\node[below left] at (1.05,-0.70) {$K_\Delta$};

\end{tikzpicture}

    \caption{Limit of $\int G_\Delta^2 K_\Delta K_\Delta$ diagram as $x_1$ tends to the boundary.}
    \label{figG2KK_2}
\end{figure}
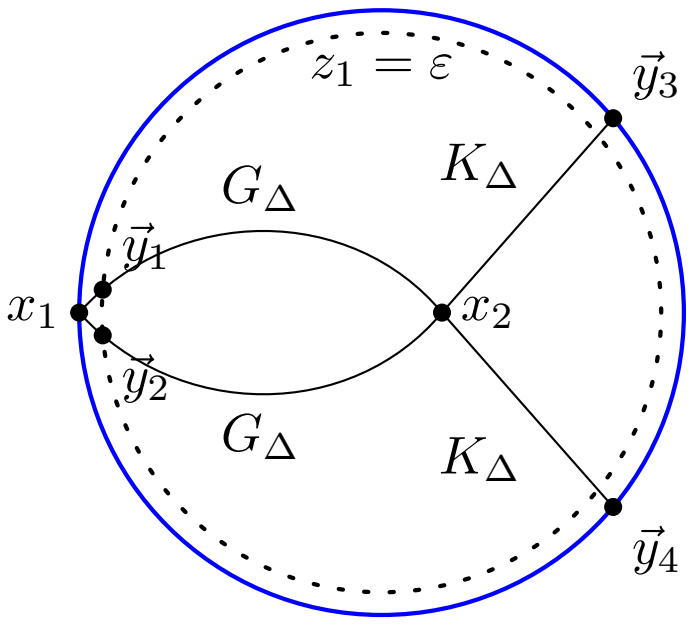

We finish this section with an alternative way to extract the anomalous dimension of ${\cal O}^2$ based on the vertex function we derived in section \ref{sec:G2KKint}. Note that if we take the point $x_1$ of the diagram in Fig. \ref{figG2KK} to approach the boundary of AdS, as in Fig. \ref{figG2KK_2}, then this, up to an overall normalization, represents a contact 4-point function with two coincident boundary points. To account for (bulk) infrared singularities as $z_1 \to 0$, we regulate $z_1 \geq \varepsilon$ with $\varepsilon\ll1$ and take the two bulk propagators from $x_2$ to $x_1$, to reach $(\varepsilon, \vec{y}_1)$ and $(\varepsilon,\vec{y}_2)$, respectively, with $y_{12}^2 \sim \varepsilon^2$.
Then taking $z_1 \to \varepsilon$ in \eqref{G2KK}, the bulk-to-bulk propagator becomes proportional to the bulk-to-boundary propagator (see \eqref{eq: near bdry BtB}) and thus, keeping only leading-order terms as $\varepsilon \to 0$,
\begin{align}
    I^{d,2}_{\Delta;\Delta,\Delta}(x_1,\vec{y}_3,\vec{y}_4;\tau=0) & \sim \frac{\varepsilon^{2 \Delta}}{(2 \Delta -d)^2}\int\dd^{d+1}x_2\sqrt{g_2}\ \left(K_{\Delta}(x_2,\vec{y}_1)\right)^2K_{\Delta}(x_2,\vec{y}_3)K_{\Delta}(x_2,\vec{y}_4), \nonumber \\
    &= \frac{\varepsilon^{2 \Delta}c_\Delta^4}{(2 \Delta -d)^2}  D_{\Delta,\Delta,\Delta,\Delta}(\vec{y}_1,\vec{y}_1,\vec{y}_3,\vec{y}_4),
\end{align}
where we have used \eqref{Dfunction}. Now, using \eqref{eq:formgnkkint} and \eqref{eq:g2kkchiform} we also find
\begin{equation}\label{4pt_chi}
    I^{d,2}_{\Delta;\Delta,\Delta}(x_1,\vec{y}_3,\vec{y}_4;\tau=0)
    \sim \frac{\varepsilon^{2\Delta}c_\Delta^2}{y_{13}^{2\Delta}y_{14}^{2\Delta}}\left(c_0(0)+d_0(0)\ln\frac{\varepsilon^2y_{34}^2}{y_{13}^2y_{14}^2}\right),
\end{equation}
where again it is understood that we retain only leading-order terms as $\varepsilon \to 0$ (assuming $\vec{y}_1\neq\vec{y}_3,\vec{y}_4$), and thus $X_{34} = K(x_1,\vec{y}_3)K(x_1,\vec{y}_4)y_{34}^2\sim (\varepsilon^2 y_{34}^2)/(y_{13}^2 y_{14}^2)$. We also note that the coefficient $c_0$ is UV divergent when $d\geq3$, so to avoid this problem we initially work with $d<3$. 
By comparing the two expressions, this then yields the leading expansion for the $D$-function
\begin{equation} \label{VerToD0}
    D_{\Delta,\Delta,\Delta,\Delta}(\vec{y}_1,\vec{y}_1,\vec{y}_3,\vec{y}_4)
    \sim \frac{(2\Delta-d)^2}{c_\Delta^2}\frac{1}{y_{13}^{2\Delta}y_{14}^{2\Delta}}\left(c_0(0) + d_0(0) \ln \frac{\varepsilon^2 y_{34}^2}{y_{13}^2 y_{14}^2}\right).
\end{equation}
To connect with our earlier discussion, note that since $y_{12}^2=\varepsilon^2$, we have $u=(\varepsilon^2 y_{34}^2)/(y_{13}^2 y_{14}^2)$, then the contact contribution in the 4-point function near the coincident point $y_{12}\sim\epsilon$ may be expressed as
\begin{align}
    \langle\mathcal{O}(\vec{y}_1)\mathcal{O}(\vec{y}_1)\mathcal{O}(\vec{y}_3)\mathcal{O}(\vec{y}_4)\rangle_\text{contact}
    &= -\lambda c_\Delta^4 D_{\Delta,\Delta,\Delta,\Delta}(\vec{y}_1,\vec{y}_1,\vec{y}_3,\vec{y}_4),\nonumber \\
    &\sim -\lambda (2 \Delta -d)^2  c_{\Delta}^2 \left(c_0(0) + d_0(0) \ln u\right) \frac{u^{\Delta}}{y_{12}^{2 \Delta} y_{34}^{2 \Delta}}.\label{VerToD}
\end{align}
This is precisely of the form \eqref{eq: block lambda}. The coefficients $c_0(0)$ and $d_0(0)$ can be read off from \eqref{eq:cicoeff} and \eqref{eq:dicoeff}. 
The $c_0(0)$ part of the correlator depends on how exactly we take $z_1 \to \varepsilon$, as, for example,  rescaling $\varepsilon^2 \to e^\alpha \varepsilon^2$ changes $c_0 \to c_0+ \alpha d_0$ in \eqref{VerToD}. Thus, the  boundary limit of the vertex function cannot reliably compute this part of the correlator. On the other hand, the coefficient of the logarithm does not suffer from this ambiguity. Reading off this coefficient from \eqref{eq:dicoeff} where $g_{0,2}=1$, we find
\begin{equation}
     d_0(0) = - \frac{c_{\Delta}^2}{(2\Delta-d)^2}\frac{\pi^\frac{d}{2}}{2}\frac{\Gamma(2\Delta-\frac{d}{2})}{\Gamma(2\Delta)},
\end{equation}
This expression admits an analytic continuation to general $d$ and $\Delta>d/2$ (even though the coefficient $c_0(0)$ ceases to be finite for $d \geq 3$.)
Comparing \eqref{VerToD} with \eqref{eq: block lambda}, we learn that
\begin{equation}
    \Delta^{\mathcal{R}[1]}_{\mathcal{O}^2} = -d_0(0),
\end{equation}
recovering \eqref{eq:Delta1tree}. Thus, the leading anomalous dimension of ${\cal O}^2$ can be reliably extracted from the boundary limit of the bulk vertex function $I^{d,2}_{\Delta;\Delta,\Delta}$. It would be interesting to understand whether the anomalous dimensions for higher double-trace operators can also be extracted from the coefficients $d_i$.

\subsection{Examples}

The holographic two- and four-point functions have been renormalized through order $\lambda^2$ for general $\Delta>\frac{d}{2}$ and $d<7$
for scalar $\lambda\Phi^4$ theory in a fixed AdS$_{d+1}$ background, thanks to the possibility of encoding all the contributions from bulk loops in the abstract coefficients $\chi$. We will end this section by discussing two examples in which the values of all relevant coefficients can be explicitly computed. 

\subsubsection{\texorpdfstring{$d=3,\ \Delta=2$}{}}\label{sec:phi4ex1}

Our first example is a scalar field in AdS$_4$ with tree-level mass $m^2=-2$, describing a CFT$_3$ containing a relevant single-trace operator with leading dimension $\Delta=2$ in the $1/N^2$ expansion. This example was analyzed previously in \cite{Bertan:2018khc, Bertan:2018afl, Heckelbacher:2022fbx}. After accounting for the different way the scheme was fixed in these papers, we find agreement between their results and ours. This case is special in that the infinite sum over $i$ in the 4-point \eqref{lambda24ptfn} truncates to the $i=0$ term only. 

The regulated propagator simplifies to an elementary function,
\begin{equation}
    G_{\tau,2}(\xi)=
\frac{\xi^2}
{4\pi^2\left(\cosh^2\tau-\xi^2\right)},
\end{equation}
and its value at coincident points is given by
\begin{equation}
    G_{\tau,2}(1) = \frac{1}{4\pi^2 \sinh^2 \tau} = \frac{1}{4\pi^2\tau^2}-\frac{1}{12\pi^2}+\mathcal{O}(\tau)\,.
\end{equation}
The coefficients $\chi^{3,2}_2$, $\chi^{3,3}_{2;2}$ and $\chi^{3,2}_{2;2,2}$ (in terms of $c_i$ and $d_i$)  were computed in subsection \ref{sec:example1} and evaluate to:
\begin{align}
    \chi^{3,2}_2(\tau) &= -\frac{\ln\tau}{8\pi^2}+\frac{2\ln2-1}{16\pi^2}+\mathcal{O}(\tau)\,,\\
    \chi^{3,3}_{2;2}(\tau) &= \frac{1}{128\pi^4\tau^2}+\frac{3\ln\tau}{128\pi^4}+\frac{5-9\ln2}{384\pi^4}+\mathcal{O}(\tau)\,,\\
    c_i(\tau) &= -\frac{1}{8\pi^2}(\ln\tau+1)\delta_{i,0}+\mathcal{O}(\tau)\,,\\
    d_i(\tau) &= -\frac{1}{16\pi^2}\delta_{i,0}+\mathcal{O}(\tau)\,.
\end{align}
From these, one can read directly the renormalization of the UV divergences of the bulk theory from the expressions for the mass and coupling counterterms derived in \eqref{massct1}, \eqref{massct2} and \eqref{couplingct2}
\begin{align}
    \delta m^2 &= \lambda\left(-\frac{1}{8\pi^2\tau^2}+F_{m,1}\right)+\lambda^2\left[\frac{3\ln\tau}{128\pi^4\tau^2}+\frac{1}{8\pi^2\tau^2}\left(\frac{1}{96\pi^2}-F_{\lambda,2}\right)-\frac{\ln\tau}{16\pi^2}\left(\frac{1}{48\pi^2}+F_{m,1}\right)+F_{m,2}\right],\nonumber\\
    \delta\lambda &= \lambda^2\left(-\frac{3\ln\tau}{16\pi^2}+F_{\lambda,2}\right),\label{eq:lambdactex1}
\end{align}
leading (upon use of \eqref{masscorr2} and \eqref{renmassdelta}) to the renormalized value of the bulk mass
\begin{equation}
    m_\mathcal{R}^2 = -2+\lambda\left(-\frac{1}{24\pi^2}+F_{m,1}\right)+\lambda^2\left(\frac{15\ln2-8}{2304\pi^4}+\frac{F_{m,1}(1-2\ln2)}{32\pi^2}-\frac{F_{\lambda,2}}{24\pi^2}+F_{m,2}\right),
\end{equation}
and consequently to the renormalized conformal dimension of the boundary operator
\begin{equation}
    \Delta_\mathcal{R} = 2+\lambda\left(-\frac{1}{24\pi^2}+F_{m,1}\right)+\lambda^2\left(\frac{5\ln2-4}{768\pi^4}+\frac{F_{m,1}(11-6\ln2)}{96\pi^2}-\frac{F_{\lambda,2}}{24\pi^2}-F_{m,1}^2+F_{m,2}\right).
\end{equation}

As we discussed in section \ref{sec: ren cond}, we fix the scheme-dependent constants $F_{m,1}$, $F_{m,2}$ and $F_{\lambda,2}$, by imposing two renormalization conditions: 
\begin{align}
    \Delta_\mathcal{R} &= \Delta(\lambda), \label{cond1}\\
   \Delta^{\cal R}_{{\cal O}^2} &= \Delta_{{\cal O}^2} (\lambda),  \label{cond2}
\end{align}
where $\Delta(\lambda)$ and $\Delta_{{\cal O}^2}(\lambda)$ are the physical dimensions of the operators  ${\cal O}$,  ${\cal O}^2$, which are assumed known:
\begin{align}
    \Delta(\lambda) &= 2 + \lambda \Delta^{[1]} + \lambda^2 \Delta^{[2]} + \cdots, \label{Del} \\
    \Delta_{{\cal O}^2} (\lambda) & =\Delta^{[0]}_{\mathcal{O}^2}+\lambda\Delta^{[1]}_{\mathcal{O}^2}+\lambda^2\Delta^{[2]}_{\mathcal{O}^2}+\dotsb, \nonumber \\
    &= 4 + \lambda \left(2 \Delta^{[1]} + \frac{1}{16 \pi^2}\right) + \lambda^2 \left(2 \Delta^{[2]} -\frac{\Delta^{[1]}}{48 \pi^2} + \Delta^{[2]}_{{\cal O}^2} \right) + \cdots, \label{exDO2}
\end{align}
where in the last equality we used \eqref{0th order}, \eqref{eq:Delta1tree} and \eqref{Del}. Imposing the first condition \eqref{cond1} yields,
\begin{align}
    F_{m,1} &= \Delta^{[1]} + \frac{1}{24 \pi^2}, \\
    F_{m,2} &=
    \Delta^{[2]}
    +\left(\Delta^{[1]}\right)^2
    +\frac{2\ln 2-1}{32\pi^2}\Delta^{[1]}
    +\frac{F_{\lambda,2}}{24\pi^2}
    +\frac{5-9\ln 2}{2304\pi^4}.
\end{align}
in agreement with the evaluation of the formulas \eqref{Fm1}, \eqref{Fm2}. For the condition \eqref{cond2}, the first non-trivial implication is at order $\lambda^2$:
\begin{equation}
    F_{\lambda,2}
    =
    (4 \pi)^2 \Delta_{\mathcal O^2}^{[2]}+
    \frac{18\ln 2-25}{96\pi^2}.
\end{equation}
The dependence of the renormalized correlator on the renormalization conditions encodes the fact that the bulk quantum corrections are sensitive to the UV completion of the theory. Depending on the theory, there may be operators with a protected dimension (exactly equal to 2 in our example)
and others with dimension that has non-trivial corrections. Then, correspondingly, the values of $F_{m,1}, F_{m,2}$ will be different for the different operators. Similarly, double-trace operators, constructed from different operators of the same dimension, may have different dimensions at non-planar level and this is encoded in $F_{\lambda, 2}$. 

We also record the renormalized coupling $\lambda_{{\cal R}}$ as defined in \eqref{lambda_ren},
\begin{equation}
\lambda_{\mathcal R}
=
\lambda
+
\lambda^2 (4 \pi)^2 \Delta_{\mathcal O^2}^{[2]}
+O(\lambda^3).
\end{equation}
Using \eqref{O2alt} with this value of $\lambda_{\cal R}$ and \eqref{eq:Delta1tree} reproduces \eqref{exDO2}.

The renormalization of the IR divergences of the theory can be read off from the expressions for the source and boundary counterterms derived in \eqref{Zphilambda} and \eqref{Bctloop}, which are written in terms of $\Delta_\mathcal{R}$. With the counterterms taking these values to make the bulk theory finite, the resulting renormalized boundary correlators are given by the 2-point function \eqref{eq:2ptfnloop} and the 4-point function \eqref{eq:4ptfnloop}, precisely corresponding to CFT correlation functions for an operator of dimension $\Delta_\mathcal{R}$, the latter in terms of the function of cross-ratios \eqref{eq:fncrossloop},
\begin{equation}
F(u,v)=-\frac{\pi^{3/2}c_\Delta^4\lambda_{\mathcal R}}{2\Gamma(\Delta)^2}
(uv)^{\frac{\Delta}{3}}
\left[
\left(1+\lambda_{\mathcal R}\frac{18\ln2-7}{96\pi^2}\right)\hat H_0
+\frac{\lambda_{\mathcal R}}{32\pi^2}
\left.\partial_\beta\hat H_\beta\right|_{\beta=0}\times3
\right]+\mathcal{O}(\lambda_{\mathcal R}^3).
\end{equation}
where `$\times 3$' denotes the sum of channels, as in \eqref{lambda24ptfn} (in the current context this involves only the term with $\partial_\beta \hat{H}_\beta$), and
we have used the renormalization conditions.

Extracting the CFT data for the scalar double-trace operator we find,
\begin{align}
\Dtwo(\lambda) &= 2\Delta(\lambda)+\frac{\lambda}{16\pi^2}
+\frac{\lambda^2}{16\pi^2}
\left[
F_{\lambda,2}-\frac{\Delta^{[1]}}{3}
+\frac{25-18\ln 2}{96\pi^2}
\right]+\mathcal{O}(\lambda^3),\\
\Coo(\lambda) 
 &=\Coo^{[0]}(\Delta)+
 \lR\Coo^{[1]}(\Delta)+\frac{10\lR^2}{2304\pi^8}+O(\lambda^3).
 \label{scalarOPE}
\end{align}
where $\Coo^{[0]}(\Delta)$ and $\Coo^{[1]}(\Delta)$ are given in \eqref{0th order} and \eqref{eq:C1tree}, respectively. An equivalent way to state the OPE coefficient is
\begin{equation}
    \Coo^{[2]}(\Delta(\lambda))
    = \frac{\Delta_{\mathcal O^2}^{[2]}}{3\pi^4}
    + \frac{5}{1152\pi^8}.
\end{equation}

For the leading-twist spinning double-trace operators ${\cal O}_{0,\ell}=\left[{\cal O} \partial_{\mu_1} \cdots \partial_{\mu_\ell} {\cal O}\right]_{\rm primary}$, the results are
\begin{align} \label{leading-twistd3}
\Delta_{0,\ell}
&=2\Delta(\lambda)+\ell
-\frac{3\lambda^2}{128\pi^4(\ell)_4} +\mathcal{O}(\lambda^3) \nonumber \\
 &=2\Delta+\ell
-\frac{6(\Delta_{\mathcal{O}^2}-2\Delta)^2}
{\ell(\ell+1)(\ell+2)(\ell+3)}
+\mathcal{O}(\lambda^3),
\qquad \ell=2,4,\ldots.
\end{align}
where in the second line we imposed the renormalization conditions.
In the large-spin limit,
\begin{equation}
    \Delta_{0,\ell}-2\Delta-\ell
    \underset{\ell\to\infty}{\sim}
    -\frac{6(\Delta_{\mathcal O^2}-2\Delta)^2}{\ell^4}\,,
\end{equation}
we correctly obtain the expected $\ell^{-2 \Delta^{[0]}}$ behavior.

Notice that this expression is independent of the finite counterterms and is written entirely in terms of physical conformal dimensions. The OPE coefficients also take a simple form,
\begin{align}
\Clo^{[1]}&=0, \quad \ell=2,4,\ldots ,\\
 \Clo^{[2]}&=
 \Clo^{[0]}(2) \Delta_{0,\ell}^{\mathcal R[2]}
 \left[1+H_{\ell+1}-H_{2\ell+2}-\frac1{\ell+3}\right],
 \quad \ell=2,4,\ldots .
\label{eq:d3leadOPE}
\end{align}
where $H_k$ are harmonic numbers, 
$\Delta_{0,\ell}^{\mathcal R[2]}$ is the coefficient of $\lambda^2$ in $\Delta_{0,\ell}$ and
$\Clo^{[0]}$ is the tree-level OPE coefficient,
\begin{equation}
    C_{\mathcal{O}\mathcal{O}\mathcal{O}_{0,\ell}}^{[0]}(\Delta)
    = C_{\mathcal{O}\mathcal{O}\mathcal{O}^2}^{[0]}(\Delta)
    \frac{(\Delta)_\ell^2}
    {\ell!(2\Delta+\ell-1)_\ell}\,.
\end{equation}
which in \eqref{eq:d3leadOPE} is evaluated at the tree-level $\Delta=\Delta^{[0]}=2$. Equivalently,
\begin{equation}
    \Clo(\lambda) = \Clo^{[0]}(\Delta)\left[1-\frac{6(\Delta_{\mathcal O^2}-2\Delta)^2}{(\ell)_4}\left(1+H_{\ell+1}-H_{2\ell+2}-\frac{1}{\ell+3}\right)\right]+\mathcal{O}(\lambda^3).
\end{equation}
The results can also be extended to higher twist, but we will not report these here.

The anomalous dimensions agree with the results of
\cite{Bertan:2018khc,Bertan:2018afl,Heckelbacher:2022fbx},
after accounting for the different renormalization prescriptions.
In particular, specializing (6.17) and (6.20) of
\cite{Heckelbacher:2022fbx} to leading twist yields precisely
\eqref{leading-twistd3}. The scalar OPE coefficient
\eqref{scalarOPE} agrees with the results of
\cite{Bertan:2018khc,Bertan:2018afl}, while
\eqref{eq:d3leadOPE} reproduces the spin-2 result of
\cite{Bertan:2018khc} and extends it to arbitrary even spin.

Determining the running of the bulk couplings, and their effect on the boundary correlators, requires a more detailed analysis of the renormalization group equations for the bulk theory under the regularization schemes chosen. Nevertheless, since the leading UV behaviour is insensitive to the large-scale curvature of spacetime, one expects to reproduce the standard flat-space beta functions at energies much larger than the scale set by the AdS radius.
Indeed, using that the bare coupling in \eqref{zfactorphi4} is independent of the regulator  
we find
\begin{equation} \label{beta}
    0=\tau \frac{\partial \lambda_B}{\partial \tau} =
    \tau \frac{\partial }{\partial \tau} (\lambda + \delta \lambda)
    \quad \Rightarrow \quad \beta_\lambda \equiv \tau \frac{\partial \lambda}{\partial \tau} =-\tau \frac{\partial \delta \lambda}{\partial \tau}\, . 
\end{equation}
Using the divergent part of \eqref{eq:lambdactex1} then yields
\begin{equation}
    \beta_\lambda = \frac{3\lambda^2}{16\pi^2}\,,
\end{equation}
which is the expected $1$-loop beta function for the quartic coupling in $d+1=4$ dimensions.

We emphasize that the renormalization conditions employed here fix the bulk parameters in terms of physical conformal dimensions of the dual CFT. As such, the renormalized parameters are scale independent. The cutoff dependence of the bulk counterterms encodes the short-distance behaviour of the bulk quantum field theory and is expected to reproduce the corresponding flat-space results. It would be interesting to investigate this connection further in the context of the flat-space limit of AdS amplitudes.

\subsubsection{\texorpdfstring{$d=4,\ \Delta=3$}{}}\label{sec:phi4ex2}

Consider now the example of a scalar $\lambda\Phi^4$ theory with a mass $m^2=-3$ in a fixed AdS$_5$ background, describing a CFT$_4$ containing in its spectrum a relevant single-trace operator with leading dimension $\Delta=3$ in the $1/N^2$ expansion. The coupling $\lambda$ in this case is dimensional and has mass dimension $-1$. We also emphasize that the correlators and CFT data presented here concern separated boundary points. As mentioned in footnote \ref{scale_an} there is a new conformal anomaly due to the 4-point function in this case. 
Local anomalous terms and associated contact terms are not visible in the function of cross-ratios we compute below. The analysis of such terms will likely require the use of momentum-space methods \cite{Bzowski_2014, Bzowski:2015pba, Bzowski:2022rlz}.

As in the previous example, the regulated propagator is simple,
\begin{equation}
    G_{\tau,3}(\xi)
    =
    \frac{\xi^3}
    {8\pi^2\left(\cosh^2\tau-\xi^2\right)^{3/2}},
\end{equation}
and its value at coincident points 
is given by
\begin{equation}
    G_{\tau,3}(1) = \frac{1}{8 \pi^2 \sinh^3 \tau}=\frac{1}{8\pi^2\tau^3}-\frac{1}{16\pi^2\tau}+\frac{17\tau}{960\pi^2}+\mathcal{O}(\tau^2)\,.
\end{equation}
The values of the coefficients $\chi^{4,2}_3$, $\chi^{4,3}_{3,3}$ and $\chi^{4,2}_{3,3,3}$ ($c_i$ and $d_i$) (computed in subsection \ref{sec:example2}) are
\begin{align}
    \chi^{4,2}_3(\tau) &= \frac{1}{128\pi\tau}-\frac{1}{24\pi^2}+\mathcal{O}(\tau)\,,\\
    \chi^{4,3}_{3,3}(\tau) &= \frac{1}{3360\pi^4\tau^4}-\frac{31}{20160\pi^4\tau^2}-\frac{\ln\tau}{280\pi^4}+\frac{109}{172800\pi^4}+\mathcal{O}(\tau)\,,\\
    c_0(\tau) &= \frac{1}{128\pi\tau}-\frac{29}{600\pi^2}+\mathcal{O}(\tau)\,,\\
    c_{i>0}(\tau) &= \frac{3\,\Gamma(3+i)\Gamma\left(-\frac{1}{2}+i\right)(3+2i)}{256\pi^2\Gamma\left(\frac{7}{2}+i\right)i!}-\frac{3\,\Gamma(3+i)^2\Gamma\left(-\frac{1}{2}+i\right)^2(1+i)\left[4(1+i)^2-5\right]}{512\pi^2\Gamma\left(\frac{7}{2}+i\right)^2i!^2}+\mathcal{O}(\tau)\,,\\
    d_i(\tau) &= \frac{3\,\Gamma(3+i)^2\Gamma\left(-\frac{1}{2}+i\right)}{512\pi^2\Gamma\left(\frac{7}{2}+i\right)i!^2}+\mathcal{O}(\tau)\,.
\end{align}
From these, one can read off the renormalization of the parameters:
\begin{align}
    \delta m^2 =&\, \lambda\left(-\frac{1}{16\pi^2\tau^3}+\frac{1}{32\pi^2\tau}+F_{m,1}\right)\nonumber\\
    &+\lambda^2\left[\frac{1}{64\pi^3\tau^4}\left(\frac{1}{315\pi}-\frac{3}{64}\right)-\frac{F_{\lambda,2}}{16\pi^2\tau^3}+\frac{1}{128\pi^3\tau^2}\left(\frac{3}{64}-\frac{31}{945\pi}\right)+\frac{1}{32\pi\tau}\left(\frac{F_{\lambda,2}}{\pi}+\frac{F_{m,1}}{8}\right)\right.\nonumber\\
    &\left.\hspace{1.1cm}-\frac{\ln\tau}{1680\pi^4}+F_{m,2}\right]\,,\\
    \delta\lambda =&\, \lambda^2\left(\frac{3}{256\pi\tau}+F_{\lambda,2}\right)\,,
\end{align}
The leading singularity structure in these expressions follows from dimensional analysis. For example, since $m^2$ has mass dimension $2$ and $\lambda$ mass dimension $-1$, the leading singularity at order $\lambda^n$ must be of order $1/\tau^{n+2}$ (unless its numerical coefficient turns out to be zero). Similarly, the leading singularity in $\delta \lambda$ at order $\lambda^n$ should be 
$1/\tau^{n-1}$. More precisely, the leading-order singular terms in perturbation theory are independent of the mass and are controlled by the dimensionless effective coupling $\lambda_{\mathrm{eff}}=\lambda/\tau$, similar to what happens when there is generalized conformal structure \cite{Coriano:2020zap}. 

The renormalized value of the bulk mass is
\begin{equation}
    m_\mathcal{R}^2 = -3+\lambda F_{m,1}+\lambda^2\left(-\frac{109}{1036800\pi^4}+\frac{17}{245760\pi^3}+\frac{F_{m,1}}{48\pi^2}+F_{m,2}\right)\,.
\end{equation}
The term $17/245760\pi^3$ originates from the terms Con[$\delta \lambda_{(2)} G_{\tau,3}(1)$] and Con[$(\frac12\mathrm{Con}[G_{\tau,3}(1)]+F_{m,1})\chi_3^{4,2}(\tau)$] in \eqref{masscorr2}, where the singular parts of $\delta \lambda_{\{2\}}$ and $\chi_{3}^{4,2}(\tau)$
are multiplied by a vanishing term in $G_{\tau,3}(1)$, see the comments below \eqref{masscorr2}.
Thus, the renormalized conformal dimension of the boundary operator is given by
\begin{equation}
   \Delta_\mathcal{R} = 3+\lambda\frac{F_{m,1}}{2}+\lambda^2\left(-\frac{109}{2073600\pi^4}+\frac{17}{491520\pi^3}+\frac{F_{m,1}}{96\pi^2}-\frac{F_{m,1}^2}{8}+\frac{F_{m,2}}{2}\right)\,.
\end{equation}

We now impose as renormalization condition,
\begin{equation}
    \Delta_\mathcal{R}= 3+ \lambda \Delta^{[1]} + \lambda^2 \Delta^{[2]} + \cdots 
\end{equation}
yielding
\begin{align}
    F_{m,1}&=2\Delta^{[1]}\,, \\
    F_{m,2}
&=
2\Delta^{[2]}
+\left(\Delta^{[1]}\right)^2
-\frac{\Delta^{[1]}}{24\pi^2}
-\frac{17}{245760\pi^3}
+\frac{109}{1036800\pi^4}\,.
\end{align}

To fix $F_{\lambda, 2}$ we proceed to impose the renormalization condition $\Delta^{\cal R}_{{\cal O}^2} =\Delta_{{\cal O}^2} (\lambda)$ with
\begin{align}
     \Delta_{{\cal O}^2} (\lambda) & =\Delta^{[0]}_{\mathcal{O}^2}+\lambda\Delta^{[1]}_{\mathcal{O}^2}+\lambda^2\Delta^{[2]}_{\mathcal{O}^2}+\dotsb \nonumber \\
    &=6
+\lambda\left(
2\Delta^{[1]}+\frac{1}{40\pi^2}
\right)
+\lambda^2\left(
2\Delta^{[2]}
+\frac{\Delta^{[1]}}{400\pi^2}
+\Delta_{\mathcal O^2}^{[2]}
\right)
+\mathcal{O}(\lambda^3)\,. \label{do2}
\end{align}
This yields \eqref{F_lambda,2} which involves an infinite sum. Remarkably, the sum can be evaluated in closed form and we obtain,
\begin{equation} \label{fld4}
    F_{\lambda,2}
=
40\pi^2\,\Delta_{\mathcal O^2}^{[2]}
-\frac{1}{462}
-\frac{569}{7200\pi^2}\,,
\end{equation}
and the renormalized coupling is given by
\begin{equation} \label{lRd4}
    \lambda_{\mathcal R}
=
\lambda
+
40\pi^2\,\lambda^2
\Delta_{\mathcal O^2}^{[2]}
+\mathcal{O}(\lambda^3)\,.
\end{equation}
Using \eqref{O2alt} with this value of $\lambda_{{\cal R}}$ and \eqref{eq:Delta1tree} reproduces \eqref{do2}. 

The fact that the infinite sum can be computed exactly rests on the properties of the coefficients
Con[$c_i$] and $d_i$. Specializing to the case at hand,
\begin{equation}
    \operatorname{Con}[c_i]
=\left.\partial_\beta d_\beta\right|_{\beta=i}, \qquad d_\beta=
\frac{3}{512\pi^2}
\frac{(\beta+1)^2(\beta+2)^2}
{(\beta-\frac12)_4}\,,
\end{equation}
the relevant sum becomes
\begin{align}
S=\sum_{i=1}^{\infty}
\frac{(2\Delta-\frac d2)_i}{(2\Delta)_i}
\left\{
\operatorname{Con}[c_i]
+d_i\left[
\psi\left(2\Delta-\frac d2+i\right)
-\psi(2\Delta+i)
\right]\right\} 
=\sum_{i=1}^{\infty}
\left.
\partial_\beta
\left[\frac{(4)_\beta}{(6)_\beta}d_\beta\right]
\right|_{\beta=i}.
\end{align}
Upon use of partial fractions this sum reduces to six elementary infinite sums, which may be computed in terms of trigamma functions 
\begin{equation}
    \psi^{(1)}(z)
=\frac{d^2}{dz^2}\ln\Gamma(z)
=\sum_{k=0}^{\infty}\frac{1}{(k+z)^2},\qquad z\notin\{0,-1,-2,\ldots\},
\end{equation}
yielding
\begin{equation}
    S=-\frac{1}{462}-\frac{233}{7200 \pi^2}\, .
\end{equation}
Combining with the rest of the factors one obtains \eqref{fld4} and \eqref{lRd4}.
The same manipulations work more generally when $\Delta^{[0]}=d-1$, with $d$ even.

The function of cross-ratios \eqref{eq:fncrossloop} is given by 
\begin{align}
F(u,v)=-\frac{\pi^2c_\Delta^4\lambda_{\mathcal R}}{2\Gamma(\Delta)^2}
(uv)^{\frac{\Delta}{3}}
\bigg[
&\left(1-\lambda_{\mathcal R}
\left(\frac{1}{462}+\frac{569}{7200\pi^2}\right)\right)\hat H_0
\nonumber\\
&-\frac{3\lambda_{\mathcal R}}{1024\pi^2}
\sum_{i=0}^\infty
\left.\partial_\beta\left(
\frac{(\beta+1)^2(\beta+2)^2}{(\beta-\frac12)_4}\hat H_\beta
\right)\right|_{\beta=i}\times3
\bigg]+\mathcal{O}(\lambda_{\mathcal R}^3).
\end{align}
where `$\times 3$' denotes the sum of channels, as in \eqref{lambda24ptfn} (in the current context this involves only the terms with $\partial_\beta$). 
This still involves an infinite sum. The sum may be evaluated in closed form in terms of a finite sum of Srivastava-Daoust generalized Lauricella hypergeometric functions of three variables \cite{SrivastavaDaoust1969} and their parameter derivatives, but we will not present the detailed form here.

The CFT data may be extracted as described in the previous section. Remarkably, the dimensions of the leading-twist operators can be computed in closed form. They are given by  \eqref{LeadingTwist} with $\Delta_{0,\ell}^{\mathcal R[1]}=0\ (\ell\neq 0)$ and 
\begin{align}
\begin{aligned}
\Delta_{0,\ell}^{\mathcal R[2]}
=\frac{1}{16384\pi^4(\ell-\tfrac12)_7}
 \bigg\{&(2\ell+5)
 [(\ell+2)(\ell+3)-21][3(\ell+2)(\ell+3)+20]\\
 &-6(\ell+2)(\ell+3)
 \big[(\ell+2)^2(\ell+3)^2-14(\ell+2)(\ell+3)+60\big]\\
 &\qquad\times\psi^{(1)}(\ell+3)\bigg\},
\quad \ell=2,4,\ldots .
\end{aligned}
\label{eq:d4lead}
\end{align}
In the large-spin limit,
\begin{equation}
    \Delta_{0,\ell}^{\mathcal R[2]}
    = -\frac{3}{40\pi^4\ell^6}
    +\frac{9}{8\pi^4\ell^7}
    +\mathcal{O}(\ell^{-8})\,.
\end{equation}
In terms of the physical dimensions (and thus manifestly independent of finite counterterms), 
\begin{align}
    \Delta_{0,\ell}
    &= 2\Delta+\ell
    +\frac{25(\Delta_{\mathcal O^2}-2\Delta)^2}
    {256(\ell-\frac12)_7}
    \bigg\{(2\ell+5)
    [(\ell+2)(\ell+3)-21]
    [3(\ell+2)(\ell+3)+20]\\
    & -6(\ell+2)(\ell+3)
    \left[(\ell+2)^2(\ell+3)^2
    -14(\ell+2)(\ell+3)+60\right]
    \psi^{(1)}(\ell+3)\bigg\}
    +\mathcal{O}(\lambda^3)\,,
    \quad \ell=2,4,\ldots\,. \nonumber
\end{align}
In particular,
\begin{equation}
    \Delta_{0,\ell}-2\Delta-\ell
    \underset{\ell\to\infty}{\sim}
    -\frac{120(\Delta_{\mathcal O^2}-2\Delta)^2}{\ell^6}\,.
\end{equation}
This exhibits the expected $\ell^{-2\Delta^{[0]}}$ behavior
\cite{Komargodski:2012ek,Fitzpatrick:2012yx,Caron-Huot:2017vep}.
It is also consistent with the large-spin behavior of the
universal contributions of bubble diagrams discussed in
\cite{Bissi:2025tci}, where logarithmic enhancements at higher
loop orders were studied.
One may similarly obtain closed-form formulas for the dimension of higher-twist operators, but the computation needs to be done separately for each twist.  

For the scalar double-trace operator the second-order OPE coefficient is
\begin{equation}
    \Coo^{[2]}(\Delta(\lambda))
    = \frac{344}{15\pi^4}\Delta_{\mathcal O^2}^{[2]}
    + \frac{1}{100\pi^8}\left[
    \frac{12811\pi^2}{320166}
    + \frac{80\zeta(3)}{77}
    - \frac{592553}{623700}\right].
\end{equation}
The corresponding coefficients for the leading-twist spinning operators
are given by
\begin{align}
\Clo^{[2]}
={}&-\frac{\Clo^{[0]}}{2\pi^2}
 \sum_{i=0}^\infty\left.\partial_\beta\left\{
 d_\beta\frac{(\beta-\ell+1)_\ell}{(\beta+4)_{\ell+2}}\right.\right.\nonumber\\
&\left.\left.\qquad\times
 [H_{\ell+2}-H_{2\ell+4}+H_{\ell+4}
 +\psi(\beta+3)-\psi(\beta+\ell+6)]
 \right\}\right|_{\beta=i}, \qquad \ell=2, 4, \dots\,,
\label{eq:d4opelead}
\end{align}
where 
\begin{equation}
    \Clo^{[0]} = \frac{32}{\pi^4}
    \frac{(3)_\ell^2}{\ell!(\ell+5)_\ell}
    = \frac{8}{\pi^4}
    \frac{(\ell+2)!^2(\ell+4)!}{\ell!(2\ell+4)!}, \qquad \ell=2, 4, \dots\,.
\end{equation}
The sum can be performed for each $\ell$ separately. For example,
\begin{align}
   C_{\mathcal O\mathcal O\mathcal O_{0,2}}^{[2]}
    &= \frac{1}{100\pi^8}\left[
    -\frac{113767}{189189}
    +\frac{6047290\pi^2}{63126063}
    -\frac{2400\zeta(3)}{7007}\right]. 
\end{align}

We also note a remarkable relation between coefficients of different transcendentality of anomalous dimensions and OPE coefficients, 
\begin{equation}
    [\zeta(3)]\left(
    \pi^4\frac{\mathcal C_{n,\ell}^{[2]}}
    {\mathcal C_{n,\ell}^{[0]}}\right)
    =
    [\zeta(2)]\left(
    \pi^4\Delta_{n,\ell}^{\mathcal R[2]}\right),
    \qquad n\geq 0,\quad \ell=2,4,\ldots\,.
\end{equation}
Here $[\zeta(k)]$ denotes the coefficient of $\zeta(k)$
in the expression on which it acts, after evaluating the
harmonic numbers and polygamma functions at fixed integer
$n$ and $\ell$ and expressing the result in terms of
rational numbers and zeta values. Thus, the coefficient
of $\zeta(3)$ in the relative second-order correction to
the OPE coefficient equals the coefficient of $\zeta(2)$
in the second-order anomalous dimension. This relation
holds for all twists and non-vanishing even spins in the
$d=4$, $\Delta^{[0]}=3$ example.

Finally, we discuss the beta function for the dimensionless effective coupling,  $\lambda_\mathrm{eff}=\lambda/\tau$. First, following the same steps as 
in \eqref{beta} yields 
\begin{equation}
  \tau \frac{\partial \lambda}{\partial \tau} 
    = \frac{3}{256 \pi \tau} \lambda^2  
\end{equation}
and thus
\begin{equation}
    \beta_{\lambda_{\mathrm{eff}}} = \tau \frac{\partial \lambda_{\mathrm{eff}}}{\partial \tau} 
    =-\lambda_\mathrm{eff} + \frac{3}{256 \pi} \lambda_\mathrm{eff}^2   +\mathcal{O}((\lambda_\mathrm{eff})^3).
\end{equation}
The first term captures the fact that the coupling has mass dimension -1 while the second term is due to the loop correction. 
The perturbative description is
valid when
$|\lambda_\mathrm{eff}|\ll 1$.

\section{Outlook}\label{sec:outlook}
In this paper we presented a comprehensive discussion of
renormalization in AdS, taking into account both UV and IR
divergences, and formulated holographic renormalization at loop
level in terms of the renormalized on-shell bulk 1PI effective
action. We developed a new methodology for computing loop-level
Witten diagrams and applied it to the computation of renormalized
2- and 4-point functions to two-loop and one-loop order,
respectively, in a toy model. We presented general arguments
explaining why AdS amplitudes take the form of CFT correlators
at arbitrary order in perturbation theory, and demonstrated in
our explicit computations that the IR divergences associated with
the infinite volume of AdS are consistent with the locality
properties expected of a CFT in one dimension less. This provides
further structural support for the AdS/CFT correspondence.
An important ingredient in this construction is the renormalization
of the boundary conditions, which specify the sources for the
dual CFT, and its intimate connection with the renormalization
of the bulk masses. We also discussed in detail the renormalization
conditions and showed how to extract the CFT data from bulk
computations.

There remain many directions to explore. Our discussion focused
on massive $\Phi^4$ theory in a fixed AdS background with
Dirichlet boundary conditions. A natural extension is to consider
Neumann and mixed boundary conditions. The corresponding
variational problems can be obtained from the Dirichlet one by
adding appropriate finite boundary terms, suggesting that much
of the formalism developed here should carry over to these cases,
although the different IR convergence properties of the bulk
integrals may introduce new subtleties at loop level.

We carried out the renormalization up to two loops.
$\Phi^4$ theory in four-dimensional flat space is perturbatively
renormalizable, and one expects the corresponding property to
carry over to the theory on a fixed $AdS_4$ background. An
important next step is to establish this explicitly within the
present formalism and to investigate the boundary locality of
the IR divergences to all orders in perturbation theory.

A noteworthy feature of our computations is that no independent
bulk wavefunction counterterm was needed to renormalize the
holographic correlators at the orders considered. Whether this
property persists at higher orders, and how it is related to the
renormalization of the boundary sources, are questions that merit
further investigation.

When the bulk masses take specific values, corresponding to
special conformal dimensions, conformal anomalies and beta
functions for the CFT sources may arise. The simplest such
cases occur for $\Delta=d/2+k$, with $k=0,1,2,\ldots$
\cite{Petkou:1999fv}, and new effects appear in higher-point
functions \cite{Bzowski:2015pba,Bzowski:2019kwd,Bzowski:2022rlz}.
Our explicit computations of CFT data concern correlators at
separated points, and a systematic treatment of the local
anomalous terms and the associated contact terms remains to
be carried out.

We computed 2- and 4-point functions for $d<7$ and general
$\Delta>d/2$. The results for the bulk integrals are expressed
in terms of infinite sums involving generalized hypergeometric
functions. For special values of the conformal dimensions,
in particular $\Delta=d-1$ and $\Delta=d-2$, substantial
simplifications occur, and many of these sums can be resummed
in terms of multivariable generalizations of hypergeometric
functions. Two related questions are whether there are further
such cases and what underlying physics is responsible for these
simplifications. For generic values of $d$ and $\Delta$, the
convergent sums provide a starting point for the numerical
extraction of CFT data.

The methodology we developed for computing loop-level Witten
diagrams is not specific to $\Phi^4$ theory, and the integrals
computed here may provide building blocks for more general
amplitudes. The results presented in this paper concern external
legs associated with fields of the same dimension, but they can
be generalized to unequal external dimensions. We computed
vertex functions with up to two boundary points, which sufficed
for the computations performed here. Going to higher-point
functions and higher loop orders will require extending these
results to a larger number of boundary points. The reduction of
the integrals to ones that are invariant under AdS isometries
rests on the fact that one may view AdS${}_{d+1}$ transformations
as constrained conformal transformations in $(d+1)$-dimensional
flat space \cite{Banados:2024kza}. This allowed us to use
CFT-inspired methodology directly in the bulk. The method
extends to more general bulk loop diagrams involving an
arbitrary number of bulk and boundary points, and its systematic
development offers a promising avenue for computing more
general AdS amplitudes.

A striking feature of the CFT data obtained from bulk loop
computations is their transcendental structure. After extracting
the overall normalization factors, the perturbative coefficients
of the anomalous dimensions and OPE coefficients in the
$(d=3,\Delta^{[0]}=2)$ example are rational numbers for fixed
$n$ and $\ell$, while in the $(d=4,\Delta^{[0]}=3)$ example
they involve transcendental constants of different weights.
In the latter case, the highest transcendental weight of the
OPE coefficients is one unit higher than that of the anomalous
dimensions and, remarkably, for operators of non-vanishing spin
the corresponding coefficients are related. The same structure
is found in the higher-twist examples we have examined and
appears to be related to the pole structure of the rational
functions entering the hypergeometric sums.

Transcendentality has played an important role in uncovering the
structure of scattering amplitudes and anomalous dimensions in
flat-space quantum field theory
\cite{Kotikov:2004er,Henn:2013pwa} and string theory
\cite{Schlotterer:2012ny,Stieberger:2013wea}.
More recently, transcendentality and single-valuedness have been
instrumental in determining curvature corrections to string
amplitudes in AdS
\cite{Alday:2022xwz,AldayHansen:2023VS,
AldayHansen:2026Worldsheet,Alday:2026Factorisation}.
While our results do not exhibit uniform transcendentality, the
relations between contributions of different transcendental
weights suggest that a similar organization of AdS loop
computations may prove fruitful. The extent to which these
structures persist for general $d$ and $\Delta$, for other
bulk interactions and at higher orders in perturbation theory
deserves further investigation.

We fixed the scheme dependence by imposing renormalization
conditions that identify the perturbatively computed dimensions
of the dual operator and its lowest double-trace operator with
their physical dimensions. With the normalization of the
operators fixed, the remaining CFT data computed here are
then determined in terms of these two physical dimensions,
independently of the choice of finite bulk counterterms.

The interpretation of the bulk beta functions in the context
of the AdS/CFT correspondence raises another question. Since the
leading UV behaviour is insensitive to the curvature of spacetime,
one expects to recover the corresponding flat-space short-distance
behaviour. Indeed, in four bulk dimensions we recover the standard
one-loop coefficient of the beta function for the quartic coupling,
while in five bulk dimensions the beta function of the dimensionless
effective coupling contains both a classical contribution and a
regulator-dependent quantum correction. There is, however, an
important difference in the interpretation of these results.
In flat space, renormalization conditions are typically imposed at
a reference energy scale, and the renormalization group describes
how the renormalized parameters change with this scale. Here the
renormalization conditions fix the bulk parameters in terms of
physical conformal dimensions of the dual CFT, which are themselves
scale independent. Thus, there is no need to introduce an independent
renormalization scale in our prescription for the CFT data.
The cutoff dependence of the bulk counterterms encodes the
short-distance behaviour of the bulk theory, without implying
any scale dependence of the physical CFT data themselves.
A more detailed understanding of how the usual flat-space
renormalization group emerges in the flat-space limit of AdS
amplitudes, and how the bulk renormalization group equations are
reflected in the structure of the boundary correlators, would
help elucidate this connection.

A further direction is to extend the formalism developed here
to theories involving several interacting fields, including
fermions, gauge fields and gravitons. Loop amplitudes in such
theories have already been extensively studied in AdS; see,
for instance,
\cite{PorratiStarinets:2002AdS,Chen:2017AdSPropagator,
Carmi:2018qzm,Giombi:2017hpr,Albayrak:2020bso,
Ankur:2023lum,Carmi:2024tzj,Ciccone:2024guw,
Chowdhury:2024snc,Ciccone:2025QCD}.
Extending the present approach to gauge theories and gravity
would require, in particular, an understanding of the interplay
between bulk regularization, gauge fixing and the Ward identities
associated with the local symmetries of the bulk theory. The
recently obtained simple gauge, graviton and ghost propagators
in AdS \cite{Moga:2025gdy,Moga:2025sqh} should facilitate
such computations.

An important class of theories for such an extension comprises
the supergravities arising in string and M-theory realisations
of the AdS/CFT correspondence. These include type IIB
supergravity on $AdS_5\times S^5$, dual to ${\cal N}=4$ SYM,
eleven-dimensional supergravity on
$AdS_4\times S^7/\mathbb{Z}_k$ and $AdS_7\times S^4$,
dual to ABJM theory and the six-dimensional $(2,0)$ theory
of M5-branes, respectively, and supergravity on
$AdS_3\times S^3\times{\cal M}_4$, with ${\cal M}_4=T^4$
or $K3$, dual to the D1-D5 CFT. Many results for loop-level
holographic correlators in these theories have already been
obtained, primarily using CFT methods
\cite{Alday:2017xua,Aprile:2017bgs,Alday:2019nin,
Drummond:2022dxw,Alday:2022MTheory,Alday:2020M5,
Aprile:2026AdS3}.
A direct bulk computation would have to account for the
contributions of the Kaluza--Klein towers, even when the
external fields belong to a consistent classical truncation,
and for the constraints that supersymmetry and higher-dimensional
symmetries impose on bulk renormalization.
In these examples the UV completion of the bulk theory is
specified, providing an opportunity to understand how the
finite parts of the bulk counterterms are determined by the
underlying string or M-theory. Such a development would also
make contact with recent work on the computation of string
amplitudes in AdS
\cite{Alday:2018GenusOne,Aprile:2022StringLoops,
AldayHansen:2023VS,AldayHansen:2026Worldsheet},
with the renormalized supergravity loop amplitudes, supplemented
by the higher-derivative interactions determined by matching to
string theory, providing the low-energy expansion of the
corresponding string amplitudes.
A complementary perspective on bulk quantum corrections is
provided by string theory on $AdS_3\times S^3\times T^4$ in
the tensionless limit, where the genus expansion of worldsheet
amplitudes can be directly related to the $1/N$ expansion of
the dual symmetric orbifold CFT
\cite{Gaberdiel:2018Tensionless,Eberhardt:2018Worldsheet,
Eberhardt:2019Deriving,Eberhardt:2020HigherGenus}.
Understanding how the renormalized bulk perturbation theory
discussed here emerges from such a worldsheet description as
one moves towards the supergravity regime presents another
interesting challenge.

De Sitter space provides a further setting in which to develop
the formalism presented here. The study of IR divergences and
secular effects in de Sitter space dates back to the 1980s
\cite{Ford:1985dS,Starobinsky:1986Stochastic,
StarobinskyYokoyama:1994,Weinberg:2005Loops,
MarolfMorrison:2010dSLoops}
(see \cite{Seery:2010IR,Hu:2018IR} for reviews), yet their physical
interpretation continues to be debated
\cite{Cespedes:2023dSIR,Palma:2025dSIR,Beneke:2026SdSET}.
A more complete computation of loop diagrams with both UV and IR
cutoffs in place may shed new light on these long-standing issues.
There are close relations between late-time in-in de Sitter
correlators and analytically continued Euclidean AdS Witten
diagrams
\cite{Maldacena:2002vr,DiPietro:2021Cosmological,
SleightTaronna:2021dSAdS}, or, more generally, CFT correlators
\cite{McFadden:2009fg,Bzowski:2023nef}. The interplay between
these relations and renormalization in the presence of divergences
deserves further investigation at loop level.
There is already a substantial literature on the computation
and renormalization of loop corrections to de Sitter correlators
\cite{MarolfMorrison:2010dSLoops,HeckelbacherSachs:2020dS,
Heckelbacher:2022Cosmological,Chowdhury:2023SubtleSimplicity,
DiPietro:2023FiniteCoupling,Jain:2025dSRenormalisation,
Bianchi:2026ecv}, as well as on gravitational backreaction,
the role of gauge invariance and loop effects in theories
involving additional fields
\cite{TsamisWoodard:1996Backreaction,Prokopec:2002Photon,
Prokopec:2008SQED,Higuchi:2010Euclidean,Higuchi:2011Graviton,
Frob:2012Spectrum,Frob:2014Riemann,Bourne:2026evy,Bourne:2026vik}.
While the leading UV behaviour is insensitive to the sign of
the curvature, the infrared behaviour of the two theories can
be very different. Combining the bulk renormalization developed
here with the renormalization of divergences associated with
the future boundary of de Sitter \cite{Bzowski:2023nef} may
help elucidate the interplay between these divergences and
the long-wavelength effects that arise in loop computations,
particularly for light fields \cite{Beneke:2023dSRegions}.

We hope that the framework developed here will provide a
useful starting point for addressing these questions and for
a more systematic understanding of bulk quantum corrections
in holography.

\section*{Acknowledgments}

EB is supported by the European Union (ERC grant ``HoloBoot'', project number 101125112), and by the INFN initiative STEFI. IM acknowledges support from ANID FONDECYT Postdoctorado 3250481. KS is supported in part by the STFC consolidated grant ST/X000583/1 “New Frontiers in Particle Physics, Cosmology and Gravity” and the UKRI4240 grant “University of Southampton Particle Physics Theory Consolidated Grants 2025”. This work was supported in part by a grant of access to OpenAI models through the ChatGPT for Academic Researchers program. We used GPT-6.2 for checking and developing computations in this paper and for editing the manuscript for clarity. 
We also used Claude Opus 5.6 (Anthropic) for assistance with checking the results of this paper. The majority of the computations of this paper were performed before the use of AI. All content was reviewed by the authors, who take full responsibility for it.

\appendix

\section{Conformal and AdS transformations} \label{app: preliminaries}

In this appendix we summarize conformal and AdS transformations. Most of the material here follows closely the discussion in \cite{Banados:2024kza}.

Conformal transformations are diffeomorphisms that result in a Weyl transformation such that under $\vec{y}\rightarrow \vec{y}\pr$,
\begin{equation}
    \dd s^2\rightarrow \dd s^{\prime\,2} = \Omega^2(\vec{y})\dd s^2\,.
\end{equation}
We work with Euclidean signature and use coordinates $y^\alpha$, $\alpha=1, \ldots, d$. We will also use a vector notation, $\vec{y}=\{y^\alpha\}$.
In flat space, where $\dd s^2 = \dd\vec{y}^{\,2}$, conformal transformations are given by:
\begin{alignat}{2} \label{conf_1}
    \text{Poincare:}\hs &y'^\alpha = a^\alpha_{\ \beta}y^\beta+a^\alpha\,, \hs&&\Omega(\vec{y}) = 1\,,\\
    \text{Dilatation:}\hs &y'^\alpha = \lambda y^\alpha\,,\hs&&\Omega(\vec{y}) = \lambda\,,\\
    \text{Inversion:}\hs &y'^\alpha = \frac{y^\alpha} {\vec{y}^{\,2}}\,,\hs&&\Omega(\vec{y}) = \frac{1}{\vec{y}^{\,2}}\,, \label{inv}\\
    \text{Special conformal:}\hs &y'^\alpha = \frac{y^\alpha+b^\alpha\vec{y}^{\,2}}{1+2\vec{b}\cdot\vec{y}+\vec{b}^{\,2}\vec{y}^{\,2}}\,,\hs&&\Omega(\vec{y}) = \frac{1}{1+2\vec{b}\cdot\vec{y}+\vec{b}^{\,2}\vec{y}^{\,2}}\,. \label{conf_4}
\end{alignat}
The factors $\Omega(\vec{y})$ are related to the Jacobian $|\partial\vec{y}\pr/\partial\vec{y}|$ via
$\Omega(\vec{y})=|\partial \vec{y}'/\partial \vec{y}|^{1/d}$ and $\partial y'^\alpha/\partial y^\beta = \Omega(\vec{y})R^\alpha_{\ \beta}(\vec{y})$, where $R^\alpha_{\ \beta}\in O(d)$ is the orthogonal matrix:
 \begin{equation} \label{eq:R}
 R^\alpha_{\ \beta}(\vec{y}) = \left\{a^\alpha_{\ \beta},\ \delta^\alpha_\beta,\ I^\alpha_\beta(\vec{y}),\ I^\alpha_\gamma\left(\frac{\vec{y}}{\vec{y}^{\,2}}+\vec{b}\right)I^\gamma_\beta(\vec{y})\right\}\,,
 \end{equation}
for Poincare, dilations, inversions and special conformal transformations, respectively, and $\det R=\pm 1$ with $-1$ for inversions, $+1$ for the rest, where 
\begin{equation} \label{eq: I_def}
   I^\alpha_\beta(\vec{y})=\delta^\alpha_\beta-2 \frac{y^\alpha y_\beta}{\vec{y}^{\,2}}\, .  
\end{equation}
One may check that conformal transformations satisfy
\begin{equation} \label{eq: pror_conf}
    \vec{y}_{ij}^{\ \prime 2} = \Omega(\vec{y}_i)\Omega(\vec{y}_j)\vec{y}_{ij}^{2}\,, \quad
    I_{\alpha\beta}(\vec{y}_{ij}^{\ \prime}) = R_\alpha^{\ \gamma}(\vec{y}_i)R_\beta^{\ \delta}(\vec{y}_j)I_{\gamma\delta}(\vec{y}_{ij})\,.
\end{equation} 
where $\vec{y}_{ij}=\vec{y}_i-\vec{y}_j$. Scalar primary operators $O$ of dimension $\Delta$ transform as 
\begin{equation} \label{prim}
O'(\vec{y}\pr) = \Omega(\vec{y})^{-\Delta} O(\vec{y})\, , 
\end{equation}
and there are similar transformation formulas for spinning operators. One way to understand the constraints  of conformal transformations on correlation functions is to note that conformal transformations are sufficient to fix 3 positions: translation and special conformal transformation can be used to fix two positions and then dilatations may fix the norm of a third and rotations its direction. An $n$-point function of scalar operators will be a function of their $n$-positions, $\vec{y}_1, \dots, \vec{y}_n$. Since 3 vectors may be fixed, the correlator will be a function of all inner products of the remaining $(n-3)$ vectors, {\it i.e.} $(n-3)(n-2)/2 + (n-3)=n(n-3)/2$, which is the number of cross ratios,  
\begin{equation} \label{CFT_cross}
    u_{ijkl} = \frac{y_{ij}^2 y_{kl}^2}{y_{ik}^2 y_{jl}^2}\, .
\end{equation}

We now describe AdS isometries. We
work in Euclidean signature and use coordinates where AdS metric is given by
\begin{equation}
\dd s^2 = g_{\mu \nu} \dd x^\mu \dd x^\nu= \frac{\ell^2}{z^2} (\dd z^2 + \dd \vec{x}^{\,2}) = \ell^2\frac{\delta_{\mu \nu} \dd x^\mu \dd x^\nu}{z^2},  
\end{equation}
where $\ell$ is the AdS radius (set to 1 in most of our discussions). We denote bulk points by $x^\mu=(z, x^\alpha)=(z, \vec{x})$, where $\mu=0, 1, \ldots, d$ is a bulk index, $\alpha=1, 2 , \ldots, d$ is a boundary index and $x^0=z$ is the radial coordinate. The conformal boundary is at $z=0$ and this is the place where we need to impose boundary conditions. 
As explained in \cite{Banados:2024kza}, AdS isometries are constrained 
$(d+1)$-dimensional conformal transformations, {\it i.e.} 
take the same form as \eqref{conf_1}-\eqref{conf_4}, but with $d$-dimensional indices 
$\alpha, \beta$ replaced by $(d+1)$-dimensional indices $\mu, \nu$
and some of the parameters set equal to specific values:
\begin{alignat}{2} \label{AdSconf_1}
    x'^\mu &= a^\mu_{\ \nu}x^\nu+a^\mu\,, \qquad {\rm with}\ a^z_{\ \nu}=\delta^z_\nu, \quad a^\mu_{\ z} =\delta^\mu_z,\quad   a^z = 0 \,,\\
    x'^\mu &= \lambda x^\mu\, ,\\
    x'^\mu &= \frac{x^\mu} {x^{\,2}}\,,\, \label{invads}\\
    x'^\mu &= \frac{x^\mu+b^\mu x^{\,2}}{1+2 b\cdot x+ b^{\,2} x^{\,2}}\,, \qquad {\rm with}\ b^z=0\,, \label{AdSconf_4}
\end{alignat}
where $x^2=\delta_{\mu \nu} x^\mu x^\nu = z^2 + \vec{x}^{\,2}$, $b \cdot x = \delta_{\mu \nu} b^\mu x^\nu = \vec{b}\cdot\vec{x}$.
This implies that transformations that amount to AdS isometries 
share many of the properties of flat-space conformal transformations. For example, the analogue of \eqref{eq: pror_conf} hold for such transformations:
\begin{equation}
    (x_1'-x_2')^2 = \Omega(x_1)\Omega(x_2)(x_1-x_2)^2\,,
    \quad 
    I_{\mu\nu}(x_1'-x_2') = R_\mu^{\ \rho}(x_1)R_\nu^{\ \sigma}(x_2)I_{\rho\sigma}(x_1-x_2)\,.
\end{equation}
where $\Omega$ and $R_\mu{}^\nu$ are the $(d+1)$-dimensional version of $\Omega, R_\alpha{}^\beta$ in \eqref{conf_1}-\eqref{eq:R} with the constraints \eqref{AdSconf_1}-\eqref{AdSconf_4} imposed on them. In the limit where we go to the boundary of AdS, $z \to 0$, the AdS transformations become (unconstrained) $d$-dimensional conformal transformations, with $\Omega, R_\mu{}^\nu$, limiting to the corresponding CFT quantities. 

In AdS we have boundary and bulk points and there are two building blocks that transform nicely under AdS isometries. Given a bulk point, $x_1=\{z_1, \vec{x}_1\}$, and a boundary point, $\vec{y}_1$, we consider the bulk-to-boundary function,
\begin{equation} \label{eq: def_K}
    K(x_1, \vec{y}_1) = \frac{z_1}{z_1^2 + (\vec{x}_1-\vec{y}_1)^2}.
\end{equation}
Under AdS isometries $K(x,\vec{y})$ transforms as a scalar field at the bulk point and as a primary operator of dimension $\Delta=1$ at the boundary point:
\begin{equation} \label{Ktrasf}
  K(x_1', \vec{y}_1') = \Omega(\vec{y}_1)^{-1} K(x_1, \vec{y}_1). 
\end{equation}
The bulk-to-boundary propagator for a bulk field dual to an operator of dimension $\Delta$ is constructed as the appropriate power of $K(x_1, \vec{y}_1)$:
\begin{equation}\label{eq:bulk bound prop1}
K_\Delta(x_1, \Vec{x}_2) =c_\Delta \left(\frac{z_1}{z_1^2+(\Vec{x}_1-\Vec{x}_2)^2}\right)^\Delta, \qquad c_\Delta=\frac{\Gamma(\Delta)}{\pi^{\frac{d}{2}}\Gamma\left(\Delta-\frac{d}{2}\right)}.
\end{equation}
The normalization $c_\Delta$ is fixed by the behavior near the conformal boundary:
\begin{align}
   \lim_{z_1 \to 0} K_{\Delta}(x_1,\vec{x}_2)\rightarrow z^{d-\Delta}\delta(\vec{x}_1-\vec{x}_2)\, .
\end{align}
By construction, the bulk-to-boundary propagator transforms like a scalar at its bulk point and a primary field of dimension $\Delta$ at the boundary point:
\begin{equation} \label{K_transform}
  K_\Delta(x_1', \vec{y}_1') = \Omega(\vec{y}_1)^{-\Delta} K_\Delta(x_1, \vec{y}_1).  
\end{equation}
Note also that the bulk-to-boundary propagator is the regular solution of the bulk equation
\begin{equation}
    (-\Box_g+m^2) K_\Delta(x_1,\vec{x}_2) =0
\end{equation}
where $m^2=\Delta (\Delta -d)$. 

Given two bulk points, $x_1, x_2$, there is a unique AdS-invariant distance, which we take to be the chordal distance,
\begin{equation} \label{eq:chordal}
    \xi=\frac{2z_1 z_2}{z_1^2+z_2^{2}+(\Vec{x}_1-\Vec{x}_2)^2}\, .
\end{equation}
One may check that the chordal distance is invariant under transformations \eqref{AdSconf_1}-\eqref{AdSconf_4} that act simultaneously on both $x_1$ and $x_2$,
\begin{equation}
    \xi(x_1', x_2')=\xi(x_1, x_2)\, .
\end{equation}
 The bulk-to-bulk propagator for a scalar field dual to an operator of dimension $\Delta$ is the regular solution of
the equation 
\begin{equation}
    (-\Box_g+m^2)G_\Delta(x_1,x_2) = \frac{1}{\sqrt{g}}\delta(x_1-x_2)\, ,
\end{equation}
with normalizable behavior at infinity, $G_\Delta \sim z_1^\Delta$ when $x_1$ approaches infinity (and $\sim z_2^\Delta$ when $x_2$ approaches infinity).  AdS invariance implies that the propagator is a function of an AdS-invariant distance. 
We will discuss in detail the solution of this equation in appendix \ref{app:bareprop}. Here we only note that 
as $z_1\to 0$ the solution behaves as
\begin{equation} \label{eq: near bdry BtB}
    G_{\Delta}(x_1,x_2) = \frac{z_1^{\Delta}}{2\nu}K_{\Delta}(x_2,\vec{x}_1)+\mathcal{O}(z_1^{\Delta <}),
\end{equation}
where $\mathcal{O}(z_1^{\Delta<})$ denotes terms that go to zero as $z_1^n$ with $n >\Delta$.

When we have both boundary and bulk points then there are additional AdS-invariant combinations. An example, which is relevant for our analysis in section \ref{sec:integrals}, is the case of one bulk point,  $x$, and $n$ boundary points, $\vec{y}_i$. In this case there are precisely $\frac{1}{2} n (n-1)$ invariants:
\begin{equation} \label{Bbinv}
    X_{ij}(x, \vec{y}_i, \vec{y}_j)=y_{ij}^2 K(x, \vec{y}_i) K(x, \vec{y}_j) 
\end{equation}
To check the invariance one may use \eqref{Ktrasf} and \eqref{eq: pror_conf} to show,
\begin{align}
   X_{ij}(x', \vec{y}_i', \vec{y}_j') &= y_{ij}^{\prime\ 2} K(x', \vec{y}_i') K(x', \vec{y}_i') = (\Omega(\vec{y}_i) \Omega(\vec{y}_j) y_{ij}^2) (\Omega(\vec{y}_i)^{-1} K(x, \vec{y}_i)) (\Omega(\vec{y}_j)^{-1} K(x, \vec{y}_j)) \nonumber \\
   &=X_{ij}(x, \vec{y}_i, \vec{y}_j) \label{app: Xij_inv}
\end{align}
To confirm that there are no additional invariants, note that since the AdS${}_{d+1}$ group is the same as the conformal group in $d$ dimensions %
AdS isometries may be used to fix the values of 3 boundary positions. 
It follows that  the set $\{x, \vec{y}_i\}$ may be reduced to one purely radial bulk vector and $(n-2)$ boundary vectors. The total number of invariants is then the $(n-1)$ norms of all vectors and the $(n-2)(n-1)/2$ inner products of the boundary vectors, yielding a total of $(n-2)(n-1)/2 + (n-1) = n (n-1)/2$ independent invariants. 
Note that the CFT cross-ratios in \eqref{CFT_cross} are given in terms of these invariants by 
\begin{equation}
    u_{ijkl}=\frac{X_{ij} X_{kl}}{X_{ik} X_{jl}}\, .
\end{equation}

\section{Bulk-to-bulk propagator} \label{app: prop}

The objective of this appendix is to work out the properly normalized solution to the deformed Green's equation defining the regularized bulk-to-bulk propagator on AdS. But before doing this, let us first recall how this is properly done for the unregulated case.

\subsection{Bare propagator}\label{app:bareprop}

The equation for the bare propagator was given in \eqref{greeneq}
\begin{equation}
    (-\Box_\xi+m^2)G(\xi(x,x')) = \frac{1}{\sqrt{g}}\delta(x-x')\,,
\end{equation}
with the explicit form of $\Box_\xi$ in \eqref{boxxi}. Its functional form can be determined away from the coincident point $x=x'$. In this region, the delta at the RHS of the equation vanishes and one is left to solve the ordinary differential equation
\begin{equation}
    \left[\xi^2(1-\xi^2)\partial^2_\xi+(1-d-2\xi^2)\xi\partial_\xi-m^2\right]G(\xi) = 0\,.
\end{equation}
Modulo a factor of $\xi$ to some power, this is the hypergeometric differential equation in the variable $\xi^2$. To see this, rewrite the propagator as $G(\chi)=\chi^\frac{\Delta}{2}F(\chi)$ in the variable $\chi=\xi^2$. Then the function $F(\chi)$ satisfies
\begin{equation}
    \left[\chi(1-\chi)\partial^2_\chi+\left[\Delta-\frac{d}{2}+1-\left(\Delta+\frac{3}{2}\right)\chi\right]\partial_\chi-\frac{\Delta(\Delta+1)}{4}\right]F(\chi) = 0\,.
\end{equation}
Compare this with the hypergeometric equation
\begin{equation}
    z(1-z)y''+\left[c-(a+b+1)z\right]y'-aby = 0\,.
\end{equation}
We make the identification
\begin{equation}
    a = \frac{\Delta}{2}\,,\hs b = \frac{\Delta+1}{2}\,,\hs c=\Delta-\frac{d}{2}+1\,,\hs z = \chi\,,\hs y = F\,.
\end{equation}
The equation has two independent solutions; however, we still need to impose appropriate boundary conditions. Demanding regularity of the propagator in the interior of AdS, and a Dirichlet fall-off near the conformal boundary, picks in the interval $0<z<1$ the single solution $y={}_2F_1(a,b;c;z)$. In terms of the original variable $\xi$, this then implies for the propagator
\begin{equation} \label{eq: BtB prop}
    G(\xi) = C\,\xi^\Delta\,_2F_1\left(\begin{matrix}
        \frac{\Delta}{2} & \frac{\Delta+1}{2}\\
        \Delta-\frac{d}{2}+1
    \end{matrix}\,;\,\xi^2\right)\,,
\end{equation}
up to some normalization constant $C$. This remaining constant is determined by the discontinuity introduced by the delta, which can be captured for instance by integrating the Green's equation in a region that contains the coincident point $x=x'$. The integral of the delta function is simply 1, and on the LHS of the equation one has to integrate $(-\Box_\xi+m^2)G_\Delta(\xi)$. The computation of this integral, however, is subtle for the following reason: away from the coincident point, the integrand for the solution found is just 0, so the only region that contributes to the integral is the infinitesimal one that encloses the point $x=x'$. In this region, the contribution proportional to $m^2$ vanishes in the limit in which the integration region shrinks to the coincident point, owing to the local integrability of $G(x,x')$,
and one is left to integrate its Laplacian. Now, since this is a total derivative, one is tempted to use Stokes' theorem; however, the volume region being integrated contains the non-regular point $x=x'$, and one first has to determine whether there is an extra contribution coming from this point. It turns out that, by ignoring the singular point and assuming that the only contribution to the integral comes from the boundary of the infinitesimal region, a naive use of Stokes' theorem leads to the correct normalization constant. This is, however, unsatisfactory as this unjustified assumption is only validated by prior knowledge of the constant. As soon as we deform the equation, this assumption may no longer be valid and one would be led to conclude an incorrect normalization.

The correct way to proceed is to acknowledge the fact that one is dealing with a distributional equation, and thus translating the problem to the language of distribution theory. One only needs the very basic ingredients, so let us introduce them briefly. By definition, a distribution $d$ is a continuous linear functional on the set of test functions $f\in C^\infty_c$, that is, functions that are bounded, have compact support, and are infinitely differentiable in the whole domain. For our purposes, we will be interested in the linear mapping $\langle d,f\rangle:C^\infty_c\rightarrow\mathbb{R}$, and we will be considering the distribution $DG_{x'}$, subject to the distributional Green's equation
\begin{equation}
    DG_{x'} = \frac{1}{\sqrt{g}}\delta_{x'}\,,\hs D\equiv-\Box+m^2\,,
\end{equation}
where $\delta_{x'}$ is the Dirac delta distribution with support at $x'$. Derivatives of distributions are defined by their action on the test functions $f$. Given the Hermiticity of the differential operator $D$, the action of $DG_{x'}$ on $f$ is defined by
\begin{equation}
    \langle DG_{x'},f\rangle \equiv \langle G_{x'},Df\rangle\,,
\end{equation}
where the boundary terms are discarded given the nice properties of $f$. For solutions of the Green's equation, the distribution on the LHS is equal to a delta, and one obtains the test function evaluated at $x'$. Thus, explicitly the expression above becomes
\begin{equation}
    f(x') = \int\dd^{d+1}x\sqrt{g}\ G(x,x')Df(x)\,.
\end{equation}
Consistency with this formula for any well-behaved test function $f$ is what properly fixes the undetermined constant in $G(x,x')$. Let us then proceed to this calculation. We would like to use Stokes' theorem, but as we argued, the integrand contains the singular point $x=x'$, or $\xi=1$ in geodesic coordinates. Separate the integral into two regions, one ``ball" of chordal radius $1-\delta\leq\xi\leq1$ containing the singular point, and the rest of the AdS volume $0\leq\xi<1-\delta$
\begin{equation}\label{testf2reg}
    f(x') = \int_{1-\delta\leq\xi}\dd^{d+1}x\sqrt{g}\ G(x,x')Df(x)+\int_{\xi<1-\delta}\dd^{d+1}x\sqrt{g}\ G(x,x')Df(x)\,.
\end{equation}
Focus on the first integral. Since by definition the test function $f$ is bounded and infinitely differentiable
\begin{equation}
    \left|\int_{1-\delta\leq\xi}\dd^{d+1}x\sqrt{g}\ G(x,x')Df(x)\right| \leq \underset{1-\delta\leq\xi}{\sup}|Df(x)|\left|\int_{1-\delta\leq\xi}\dd^{d+1}x\sqrt{g}\ G(x,x')\right|\,,
\end{equation}
where $\sup_{1-\delta\leq\xi}|Df(x)|<\infty$ denotes the maximum value the function $|Df(x)|$ takes in $1-\delta\leq\xi$. Writing the integral in geodesic coordinates and performing the angular integrals
\begin{equation}
    \left|\int_{1-\delta\leq\xi}\dd^{d+1}x\sqrt{g}\ G(x,x')Df(x)\right| \leq \underset{1-\delta\leq\xi}{\sup}|Df(x)|\Omega_d\left|\int_{1-\delta}^1\dd\xi\sqrt{g_\xi}\ G(\xi)\right|\,.
\end{equation}
The divergent factor of the propagator can be extracted from the hypergeometric after Euler's transformation (see \eqref{eulertr1})
\begin{equation} \label{eq: xi_BtB}
    G(\xi) = C\frac{\xi^\Delta}{(1-\xi^2)^\frac{d-1}{2}}\,_2F_1\left(\begin{matrix}
        \frac{\Delta-d}{2}+1 & \frac{\Delta-d+1}{2}\\
        \Delta-\frac{d}{2}+1
    \end{matrix}\,;\,\xi^2\right)\,.
\end{equation}
Then, to leading order in $\delta$
\begin{equation}
    \left|\int_{1-\delta\leq\xi}\dd^{d+1}x\sqrt{g}\ G(x,x')Df(x)\right| \leq \underset{1-\delta\leq\xi}{\sup}|Df(x)|\Omega_d|C|\left|_2F_1\left(\begin{matrix}
        \frac{\Delta-d}{2}+1 & \frac{\Delta-d+1}{2}\\
        \Delta-\frac{d}{2}+1
    \end{matrix}\,;\,1\right)\right|\delta\,.
\end{equation}
We see then that the contribution from the singular point is proportional to $\delta$, and it vanishes as we take the limit $\delta\rightarrow0$. This explains why the naive computation of the constant $C$ described previously leads to the correct value. In this limit, the first integral in \eqref{testf2reg} vanishes and one is left with
\begin{equation}
    f(x') = \lim_{\delta\rightarrow0}\ \int_{\xi<1-\delta}\dd^{d+1}x\sqrt{g}\ G(x,x')Df(x)\,.
\end{equation}
Now with the singular point removed, one can safely use Stokes' theorem. This is done by noticing that, since $DG(x,x')=0$ in the region $\xi<1-\delta$, the integrand corresponds to a total derivative
\begin{equation}
    G(x,x')Df(x) = \nabla_\mu\left[f(x)\nabla^\mu G(x,x')-G(x,x')\nabla^\mu f(x)\right]\,,\hs x\neq x'\,.
\end{equation}
The contribution from the boundary $\xi=0$ at infinity of AdS is zero given the compact support of $f$. Thus, Stokes' theorem only picks up the contribution from the boundary at $\xi=1-\delta$
\begin{equation}
    f(x') = \lim_{\delta\rightarrow0}\ \int_{\xi=1-\delta}\dd^dx\sqrt{\gamma}\ n_\mu\left[f(x)\nabla^\mu G(x,x')-G(x,x')\nabla^\mu f(x)\right]\,.
\end{equation}
In geodesic coordinates this expression becomes
\begin{equation}
    f(x') = \lim_{\delta\rightarrow0}\ \int\dd\Omega_d\ \xi^{1-d}(1-\xi^2)^\frac{d+1}{2}\left[f(x)\partial_\xi G(\xi)-G(\xi)\partial_\xi f(x)\right]\Big\vert_{\xi=1-\delta}\,.
\end{equation}
Since $f$ is smooth, $f(x)$ approaches $f(x')$ as $\xi\to1$. Moreover, the second term vanishes in this limit for any smooth test function. 
Indeed, $G(\xi)=\mathcal O((1-\xi)^{-(d-1)/2})$ and $\partial_\xi f=\mathcal O((1-\xi)^{-1/2})$ \footnote{This is obtained as follows: in geodesic polar coordinates \eqref{eq: geod_polar} smoothness implies $\partial_r f \sim {\cal O}(1)$. Transforming to $\xi$ by $\xi=1/\cosh(r)$ yields the quoted estimate. \label{smooth}}, so that
$
\xi^{1-d} (1-\xi^2)^{(d+1)/2}
G(\xi)\partial_\xi f \sim
\mathcal O\big((1-\xi)^{1/2}\big).
$
For the first term, a direct computation for the derivative of the propagator yields
\begin{equation}\label{partialxiprop}
    \partial_\xi G(\xi) = C\Delta\frac{\xi^{\Delta-1}}{(1-\xi^2)^\frac{d+1}{2}}\,_2F_1\left(\begin{matrix}
        \frac{\Delta-d}{2} & \frac{\Delta-d+1}{2}\\
        \Delta-\frac{d}{2}+1
    \end{matrix}\,;\,\xi^2\right)\,,
\end{equation}
leading to
\begin{equation}
    f(x') = \lim_{\delta\rightarrow0}\ \int\dd\Omega_d\ f(x)C\Delta\xi^{\Delta-d}\,_2F_1\left(\begin{matrix}
        \frac{\Delta-d}{2} & \frac{\Delta-d+1}{2}\\
        \Delta-\frac{d}{2}+1
    \end{matrix}\,;\,\xi^2\right)\Big\vert_{\xi=1-\delta}\,.
\end{equation}
All these terms are regular at $\xi=1$, thus the limit $\delta\rightarrow0$ can be evaluated directly
\begin{equation}
    f(x') = \Omega_df(x')C\Delta\,_2F_1\left(\begin{matrix}
        \frac{\Delta-d}{2} & \frac{\Delta-d+1}{2}\\
        \Delta-\frac{d}{2}+1
    \end{matrix}\,;\,1\right)\,.
\end{equation}
This fixes the normalization constant $C$ to the value
\begin{equation}
    C = \frac{1}{\Omega_d\Delta}\,_2F_1\left(\begin{matrix}
        \frac{\Delta-d}{2} & \frac{\Delta-d+1}{2}\\
        \Delta-\frac{d}{2}+1
    \end{matrix}\,;\,1\right)^{-1}\,.
\end{equation}
A more familiar expression can be obtained using
\begin{equation}
    \Omega_d = \frac{2\pi^\frac{d+1}{2}}{\Gamma\left(\frac{d+1}{2}\right)}\,,\hs_2F_1\left(\begin{matrix}
        \frac{\Delta-d}{2} & \frac{\Delta-d+1}{2}\\
        \Delta-\frac{d}{2}+1
    \end{matrix}\,;\,1\right) = \frac{2^\Delta\Gamma\left(\Delta-\frac{d}{2}+1\right)\Gamma\left(\frac{d+1}{2}\right)}{\sqrt{\pi}\,\Gamma(\Delta+1)}\,,
\end{equation}
resulting in
\begin{equation}
    C = \frac{\Gamma(\Delta)}{\pi^\frac{d}{2}2^{\Delta+1}\Gamma\left(\Delta-\frac{d}{2}+1\right)}\,.
\end{equation}

\subsection{Regularized propagator}\label{app:regprop}

In the previous section we reviewed the derivation of the bare bulk-to-bulk propagator. Now we want to repeat this calculation for the regularized propagator. It is the solution of the deformed Green's equation constructed in \eqref{defgreeneq}
\begin{equation} \label{reg_oper}
    D_\tau G_\tau(\xi(x,x')) = \frac{1}{\sqrt{g}}\delta(x-x')\,,\hs D_\tau \equiv c(\tau)\sqrt{\frac{g_{\xi_\tau}}{g_\xi}}(-\Box_{\xi_\tau}+m^2)\,.
\end{equation}
As discussed in the bare case, the functional form of the propagator is determined away from the coincident point. Repeating this calculation for $G_\tau(\xi)$, the equation to solve is exactly the same as before, but with every $\xi$ replaced by $\xi_\tau$. Then after imposing the same boundary conditions, the solution found is:
\begin{equation}
    G_\tau(\xi) = C_\tau\xi_\tau^\Delta\,_2F_1\left(\begin{matrix}
        \frac{\Delta}{2} & \frac{\Delta+1}{2}\\
        \Delta-\frac{d}{2}+1
    \end{matrix}\,;\,\xi_\tau^2\right)\,,
\end{equation}
for some normalization constant $C_\tau$. 
The normalization constant $C_\tau$ is determined by requiring that the regularized Green's equation holds in the sense of distributions,
\begin{equation}
    D_\tau G_{\tau,x'} = \frac{1}{\sqrt{g}}\delta_{x'}\,.
\end{equation}
Since the coefficients of \(D_\tau\) are singular at the coincident point, we define its distributional action in weak divergence form. Using
\begin{equation}
    -\square_{\xi_\tau}=
    -\frac{1}{\sqrt{g_{\xi_\tau}}}\partial_{\xi_\tau}
    \left[\sqrt{g_{\xi_\tau}}\,\xi_\tau^2(1-\xi_\tau^2)
    \partial_{\xi_\tau}\right]\,,
\end{equation}
the regularized Green's equation becomes
\begin{align}
    f(x')={}&c(\tau)\int d\Omega_d\int_0^1d\xi\,
    \sqrt{g_{\xi_\tau}}
    \Big[\xi_\tau^2(1-\xi_\tau^2)
    \partial_{\xi_\tau}G_\tau(\xi)
    \partial_{\xi_\tau}f(x)
    +m^2G_\tau(\xi)f(x)\Big]\,,
\end{align}
for all $f\in C_c^\infty(\mathrm{AdS})$.

For nonzero $\tau$, the regularized propagator and its derivative with
respect to $\xi_\tau$ are bounded at $\xi=1$. Moreover, smoothness of
the test function implies that
\begin{equation}
    \partial_{\xi_\tau}f(x)
    =\mathcal{O}\big((1-\xi)^{-1/2}\big)\,,
\end{equation}
(see footnote \ref{smooth})
so the integral is convergent at the coincident point.
Changing integration variable from $\xi$ to $\xi_\tau$, and using
$d\xi=\cosh\tau\,d\xi_\tau$, we obtain
\begin{align}
    f(x')={}&c(\tau)\cosh\tau\int d\Omega_d
    \int_0^{1/\cosh\tau}d\xi_\tau\,\sqrt{g_{\xi_\tau}}
    \left[
    \xi_\tau^2(1-\xi_\tau^2)
    \partial_{\xi_\tau}G_\tau(\xi)
    \partial_{\xi_\tau}f(x)
    +m^2G_\tau(\xi)f(x)
    \right]\,.
\end{align}
Integrating by parts, the bulk contribution vanishes because the
regularized propagator satisfies the homogeneous differential equation
away from the coincident point. The lower endpoint does not contribute
owing to the compact support of $f$. Thus,
\begin{align}
    f(x')={}&c(\tau)\cosh\tau\int d\Omega_d
    \left[
    \sqrt{g_{\xi_\tau}}\,\xi_\tau^2(1-\xi_\tau^2)
    f(x)\partial_{\xi_\tau}G_\tau(\xi)
    \right]_{\xi_\tau=1/\cosh\tau}
    \nonumber\\
    ={}&c(\tau)\cosh\tau\,\Omega_d f(x')
    \left[
    \xi_\tau^{1-d}(1-\xi_\tau^2)^{\frac{d+1}{2}}
    \partial_{\xi_\tau}G_\tau(\xi)
    \right]_{\xi_\tau=1/\cosh\tau}\,.
\end{align}
Using the expression for the derivative of the propagator obtained
in \eqref{partialxiprop}, we finally obtain
\begin{equation}
    f(x')=
    \frac{c(\tau)\Omega_d f(x')C_\tau\Delta}
    {(\cosh\tau)^{\Delta-d-1}}
    {}_2F_1\left(\begin{matrix}
        \frac{\Delta-d}{2},\ \frac{\Delta-d+1}{2}\\
        \Delta-\frac{d}{2}+1
    \end{matrix};\,\frac{1}{\cosh^2\tau}\right)\,,
\end{equation}
which implies
\begin{equation}
    C_\tau = \frac{(\cosh\tau)^{\Delta-d-1}}{c(\tau)\Omega_d\Delta}\,_2F_1\left(\begin{matrix}
        \frac{\Delta-d}{2} & \frac{\Delta-d+1}{2}\\
        \Delta-\frac{d}{2}+1
    \end{matrix}\,;\,\frac{1}{\cosh^2\tau}\right)^{-1}\,.
\end{equation}
Note that for $\tau=0$, $C_0=C$, and one recovers the undeformed normalization constant. By conveniently choosing $c(\tau)$, one can fix $C_\tau=C$ for all values of $\tau$. Under this choice, the regularized propagator is just the bare propagator in the new variable $\xi_\tau$: $G_\tau(\xi) = G(\xi_\tau)$. This is achieved by picking
\begin{equation}\label{ctaunorm}
    c(\tau) = (\cosh\tau)^{\Delta-d-1}\,_2F_1\left(\begin{matrix}
        \frac{\Delta-d}{2} & \frac{\Delta-d+1}{2}\\
        \Delta-\frac{d}{2}+1
    \end{matrix}\,;\,1\right)/\,_2F_1\left(\begin{matrix}
        \frac{\Delta-d}{2} & \frac{\Delta-d+1}{2}\\
        \Delta-\frac{d}{2}+1
    \end{matrix}\,;\,\frac{1}{\cosh^2\tau}\right)\,.
\end{equation}
\subsubsection{UV-regularized bulk-to-boundary propagator}
In analogy to the unregulated bulk-to-boundary propagator, we may define the regulated bulk-to-boundary propagator as
\begin{align*}
   \lim_{z^\prime \to 0}G_\tau(\xi(x, x^\prime))=\frac{z^{\prime \Delta}}{2\Delta-d} K_{\tau, \Delta}(z, \vec{x}; \vec{x}^\prime)
\end{align*}
where:
\begin{equation} \label{reg_K}
    K_{\tau, \Delta}(z, \vec{x}; \vec{x}^\prime)=\frac{1}{\cosh^\Delta(\tau)}K_\Delta(z, \vec{x}; \vec{x}^\prime)
\end{equation}
The asymptotic behaviour of the UV regulated bulk-to-boundary propagator is:
\begin{equation}
    K_{\tau, \Delta}(z\to 0, \vec{x}; \vec{x}^\prime)=\frac{1}{\cosh^\Delta(\tau)}z^{d-\Delta}\delta(\vec{x}-\vec{x}^\prime)
\end{equation}
In the computation of bulk loop diagrams in Section 5, we apply the UV regulator to internal bulk-to-bulk propagators, while keeping the external bulk-to-boundary propagators unregulated.

\section{Useful formulae \label{app:usefulF}}

\subsection{Modified Bessel functions}

The modified Bessel functions $I_\nu(z)$ and $K_\nu(z)$ are the independent solutions to the second-order ODE
\begin{equation}
    \left[z^2\partial_z^2+z\partial_z-(z^2+\nu^2)\right]f(z) = 0\,.
\end{equation}
The modified Bessel function of the first kind $I_\nu(z)$ has a series expansion of the form
\begin{equation}\label{BesselI}
    I_\nu(z) = \frac{1}{\Gamma(\nu+1)}\left(\frac{z}{2}\right)^\nu\sum_{k=0}^\infty\frac{1}{(1+\nu)_k\ k!}\left(\frac{z}{2}\right)^{2k}\,,
\end{equation}
while the modified Bessel function of the second kind $K_\nu(z)$ has a series expansion for $\nu\neq\mathbb{Z}$
\begin{equation}\label{BesselK}
    K_\nu(z) = \frac{\Gamma(\nu)}{2}\left(\frac{z}{2}\right)^{-\nu}\sum_{k=0}^\infty\frac{1}{(1-\nu)_k\ k!}\left(\frac{z}{2}\right)^{2k}+\frac{\Gamma(-\nu)}{2}\left(\frac{z}{2}\right)^\nu\sum_{k=0}^\infty\frac{1}{(1+\nu)_k\ k!}\left(\frac{z}{2}\right)^{2k}\,.
\end{equation}
For $\nu=n\in\mathbb{N}_0$, the series expansion of $K_n(z)$ is given instead by
\begin{align}\label{BesselKint}
    K_n(z) =\, &\frac{1}{2}\left(\frac{z}{2}\right)^{-n}\sum_{k=0}^{n-1}\frac{(-1)^k(n-k-1)!}{k!}\left(\frac{z}{2}\right)^{2k}\nonumber\\
    &+\frac{(-1)^n}{2}\left(\frac{z}{2}\right)^n\sum_{k=0}^\infty\frac{1}{k!(k+n)!}\left(\frac{z}{2}\right)^{2k}\left[-2\ln\left(\frac{z}{2}\right)+\psi(k+1)+\psi(k+n+1)\right]\,,
\end{align}
where for $n=0$ the first term is discarded. From these, one can read the asymptotic series of the functions for small argument $z\ll1$
\begin{align}
    I_\nu(z) &= \frac{1}{\Gamma(\nu+1)}\left(\frac{z}{2}\right)^\nu\left[1+\mathcal{O}(z^2)\right]\,,\\
    K_\nu(z) &= \frac{\Gamma(\nu)}{2}\left(\frac{z}{2}\right)^{-\nu}\left[1+\mathcal{O}(z^2)\right]+\frac{\Gamma(-\nu)}{2}\left(\frac{z}{2}\right)^\nu\left[1+\mathcal{O}(z^2)\right]\,,
\end{align}
where in the latter, a $\ln(z)$ term appears at order $z^\nu$ for $\nu=n$. In turn, the asymptotic series of the functions for large argument $z\gg1$ correspond to
\begin{equation}
    I_\nu(z) = \frac{1}{\sqrt{2\pi z}}e^z\left[1+\mathcal{O}\left(\frac{1}{z}\right)\right]\,,\hs K_\nu(z) = \sqrt{\frac{\pi}{2z}}e^{-z}\left[1+\mathcal{O}\left(\frac{1}{z}\right)\right]\,.
\end{equation}

\subsection{Hypergeometric series}

Hypergeometric functions are represented by the series
\begin{equation} \label{def_hyper}
    _pF_q\left(\begin{matrix}
        a_1,\ \dotsc,\ a_p\\
        b_1,\ \dotsc,\ b_q
    \end{matrix}\,;\,z\right) = \sum_{k=0}^\infty\frac{(a_1)_k\dotsm(a_p)_k}{(b_1)_k\dotsm(b_q)_k}\frac{z^k}{k!}\,,
\end{equation}
with $(a)_k=\Gamma(a+k)/\Gamma(a)$ the Pochhammer symbol. When one of the upper coefficients is a non-positive integer $a_i = -n$, $n\in\mathbb{N}_0$, the series terminates at $k=n$. Instead, when one of the lower coefficients is a non-positive integer $b_i=-n$, the denominator becomes $0$ and the series is ill-defined. Outside these cases, for $p<q+1$ the series converges for all finite values of $z$, while for $p>q+1$ it only converges at $z=0$. When $p=q+1$ the series converges for $|z|<1$, diverges for $|z|>1$, and at the unit value $|z|=1$, for real parameters it converges for $\sum b_i-\sum a_j>0$. 
When any of its upper coefficients is equal to any of the lower coefficients, the hypergeometric function $_pF_q$ reduces to a $_{p-1}F_{q-1}$ hypergeometric function:
\begin{equation} \label{red_pq}
   _pF_q\left(\begin{matrix}
        a, a_1, \ \dotsc,\ a_{p-1}\\
        a, b_1, \ \dotsc,\ b_{q-1}
    \end{matrix}\,;\,z\right) =  
     \ _{p-1}\! F_{q-1}\left(\begin{matrix}
        a_1,\ \dotsc,\ a_{p-1}\\
        b_1,\ \dotsc,\ b_{q-1}
    \end{matrix}\,;\,z\right)\, , 
\end{equation}
where without loss of generality we chose the first two coefficients to be equal.

Hypergeometric functions of special interest are the binomial series
\begin{equation} \label{binomial}
    _1F_0(a;z) = \sum_{k=0}^\infty \frac{(a)_k}{k!} z^k=
    (1-z)^{-a}\,,
\end{equation}
and Gauss' hypergeometric function $_2F_1(a,b;c;z)$. A useful property of the binomial series is that any power of it is again a binomial series:
\begin{equation} \label{binomial_prod}
    \left[{}_1F_0(a;z)\right]^n = {}_1F_0(na;z)\,.
\end{equation}
Gauss' hypergeometric function satisfies many relations, of which relevant for this work are Pfaff's and Euler's transformations
\begin{align}
    _2F_1(a,b;c;z) &= (1-z)^{-a}{}_2F_1\left(a,c-b;c;\frac{z}{z-1}\right)\,,\label{pfaff1}\\
    &= (1-z)^{-b}{}_2F_1\left(c-a,b;c;\frac{z}{z-1}\right)\,,\label{pfaff2}\\
    &= (1-z)^{c-a-b}{}_2F_1(c-a,c-b;c;z)\,,\label{eulertr1}
\end{align}
and also its expansion in $1-z$
\begin{align}\label{eulertr2}
    _2F_1(a,b;c;z) = &\frac{\Gamma(c)\Gamma(c-a-b)}{\Gamma(c-a)\Gamma(c-b)}{}_2F_1(a,b;1+a+b-c;1-z)\nonumber\\
    &+\frac{\Gamma(c)\Gamma(a+b-c)}{\Gamma(a)\Gamma(b)}(1-z)^{c-a-b}{}_2F_1(c-a,c-b;1+c-a-b;1-z)\,.
\end{align}
Each term in this formula has a pole when $c=a+b \pm n, \ n=0, 1, 2,\dotsc$.
When $n=0$ this formula is replaced by
\begin{align}\label{hypt2int_m0}
    _2F_1(a,b;a+b;z) =
    &\frac{\Gamma(a+b)}{\Gamma(a)\Gamma(b)}\sum_{i=0}^\infty\frac{(a)_i(b)_i}{(i!)^2}\left[2\psi(i+1)
    -\psi(i+b)-\psi(i+a) -\ln(1-z)\right](1-z)^i\,,
\end{align}
and for $n$ a positive integer, $n=1, 2, 3, \ldots,$ we have
\begin{align}\label{hypt2int_n>}
    _2F_1(a,b;a+b+n;z) =\,& \frac{\Gamma(n) \Gamma(a+b+n)}{\Gamma(a+n)\Gamma(b+n)}\sum_{i=0}^{n-1}\frac{(a)_i(b)_i}{(1-n)_i\,i!}(1-z)^i\\
    &+\frac{\Gamma(a+b+n)}{\Gamma(a)\Gamma(b)}(z-1)^n\sum_{i=0}^\infty\frac{(a+n)_i(b+n)_i}{(n+i)!\,i!}\left[-\ln(1-z)+\psi(i+1)\right.\nonumber\\
    &\left.\hspace{2.6cm}+\psi(i+1+n)-\psi(i+n+a)-\psi(i+n+b)\right](1-z)^i,\nonumber
\end{align}
and 
\begin{align}\label{hypt2int_n<}
    _2F_1(a,b;a+b-n;z) =\,& \frac{\Gamma(n)\Gamma(a+b-n)}{\Gamma(a)\Gamma(b)} (1-z)^{-n}\sum_{i=0}^{n-1}\frac{(a-n)_i(b-n)_i}{(1-n)_i\,i!}(1-z)^i\\
    &+\frac{(-1)^n \Gamma(a+b-n)}{\Gamma(a-n)\Gamma(b-n)} \sum_{i=0}^\infty\frac{(a)_i(b)_i}{(n+i)!\,i!}\left[-\ln(1-z)+\psi(i+1)\right.\nonumber\\
    &\left.\hspace{2.6cm}+\psi(i+n+1)-\psi(i+a)-\psi(i+b)\right](1-z)^i.\nonumber
\end{align}

At $z=1$, for $c-a-b>0$ which precisely corresponds to the convergent region of $_2F_1(a,b;c;z)$, the Gauss' hypergeometric function can be seen to take the value
\begin{equation}\label{eq:2f1unit}
    _2F_1(a,b;c;1) = \frac{\Gamma(c)\Gamma(c-a-b)}{\Gamma(c-a)\Gamma(c-b)}\,.
\end{equation}
In the main text we also need the formula for the generalized hypergeometric function $_3F_2$ at $z=1$  when one of the three upper coefficients has value 1 and when one of the other two is related to one of the lower coefficients by an integer: $_3F_2(e+n,b,1;d,e;1)$, $n\in\mathbb{N}_0$, with convergence requiring $d-1-b-n>0$. Its value can be derived from the known relation \cite{Donovan1999}
\begin{equation}
    _3F_2\left(\begin{matrix}
        a,\ b,\ c\\
        d,\ e
    \end{matrix}\,;\,1\right) = \frac{c(e-a)}{de}{}_3F_2\left(\begin{matrix}
        a,\ b+1,\ c+1\\
        d+1,\ e+1
    \end{matrix}\,;\,1\right)+\frac{d-c}{d}{}_3F_2\left(\begin{matrix}
        a,\ b+1,\ c\\
        d+1,\ e
    \end{matrix}\,;\,1\right)\,,
\end{equation}
which for $b=0$ where the LHS is just 1, after a relabeling
\begin{equation}
    \frac{d-1-b}{d-1}{}_3F_2\left(\begin{matrix}
        a,\ b,\ 1\\
        d,\ e
    \end{matrix}\,;\,1\right) = 1-\frac{b(e-a)}{e(d-1)}{}_3F_2\left(\begin{matrix}
        a,\ b+1,\ 1\\
        d,\ e+1
    \end{matrix}\,;\,1\right)\,.
\end{equation}
This formula relates $_3F_2(a,b,1;d,e;1)$ to $_3F_2(a,b+1,1;d,e+1;1)$. The relation to $_3F_2(a,b+n,1;d,e+n;1)$ is obtained after iterating it $n-1$ times
\begin{equation}
    \frac{d-1-b}{d-1}{}_3F_2\left(\begin{matrix}
        a,\ b,\ 1\\
        d,\ e
    \end{matrix}\,;\,1\right) = \sum_{k=0}^{n-1}\frac{(b)_k(e-a)_k}{(e)_k(b+2-d)_k}+\frac{(b)_n(e-a)_n}{(e)_n(b+2-d)_n}\frac{d-1-b-n}{d-1}{}_3F_2\left(\begin{matrix}
        a,\ b+n,\ 1\\
        d,\ e+n
    \end{matrix}\,;\,1\right)\,.
\end{equation}
When $a=e+n$ with $n=0,\ 1,\ 2,\ \dotsc$, the generalized hypergeometric on the RHS becomes a Gauss' hypergeometric $_2F_1$ at $z=1$ whose value is given above, resulting in the nice identity
\begin{equation}\label{3f2identity}
    _3F_2\left(\begin{matrix}
        e+n,\ b,\ 1\\
        d,\ e
    \end{matrix}\,;\,1\right) = \frac{d-1}{d-1-b}{}_3F_2\left(\begin{matrix}
        -n,\ b,\ 1\\
        b+2-d,\ e
    \end{matrix}\,;\,1\right)\,.
\end{equation}
This expresses the quantity we were after in terms of a terminating series of $n+1$ terms. For instance, for the cases $n=0$ and $n=1$
\begin{alignat}{2}
    _3F_2\left(\begin{matrix}
        e+n,\ b,\ 1\\
        d,\ e
    \end{matrix}\,;\,1\right) &= \frac{d-1}{d-1-b} && (n=0)\,,\\
    &= \frac{d-1}{d-1-b}\left[1-\frac{b}{(b+2-d)e}\right]\hs&& (n=1)\,.
\end{alignat}
Generalizations of the hypergeometric series to two variables are known as Kamp\'e de F\'eriet functions, represented by the double series
\begin{equation}\label{kampedef}
    F^{p,q,r}_{s,t,u}\left(\begin{matrix}
        \vec{a}_p\\
        \vec{d}_s
    \end{matrix}\,;\,\begin{matrix}
        \vec{b}_q\\
        \vec{e}_t
    \end{matrix}\,;\,\begin{matrix}
        \vec{c}_r\\
        \vec{f}_u
    \end{matrix}\,;\,x\,,\,y\right) = \sum_{l=0}^\infty\sum_{k=0}^\infty\frac{(\vec{a}_p)_{l+k}(\vec{b}_q)_l(\vec{c}_r)_k}{(\vec{d}_s)_{l+k}(\vec{e}_t)_l(\vec{f}_u)_k}\frac{x^ly^k}{l!\,k!}\,,
\end{equation}
with Appell hypergeometric functions being special cases. For compactness it is understood $\vec{a}_p=a_1,\dotsc,a_p$, $(\vec{a}_p)_{l+k}=(a_1)_{l+k}\dotsm(a_p)_{l+k}$, and similarly for the other coefficients. By exchanging the order of the two series, the function is seen to satisfy
\begin{equation}\label{exchkampe}
    F^{p,q,r}_{s,t,u}\left(\begin{matrix}
        \vec{a}_p\\
        \vec{d}_s
    \end{matrix}\,;\,\begin{matrix}
        \vec{b}_q\\
        \vec{e}_t
    \end{matrix}\,;\,\begin{matrix}
        \vec{c}_r\\
        \vec{f}_u
    \end{matrix}\,;\,x\,,\,y\right) = F^{p,r,q}_{s,u,t}\left(\begin{matrix}
        \vec{a}_p\\
        \vec{d}_s
    \end{matrix}\,;\,\begin{matrix}
        \vec{c}_r\\
        \vec{f}_u
    \end{matrix}\,;\,\begin{matrix}
        \vec{b}_q\\
        \vec{e}_t
    \end{matrix}\,;\,y\,,\,x\right)\,.
\end{equation}
Moreover, by computing one of the series it can be expressed as a single sum involving generalized hypergeometric functions
\begin{equation}\label{eq:kamperep2}
    F^{p,q,r}_{s,t,u}\left(\begin{matrix}
        \vec{a}_p\\
        \vec{d}_s
    \end{matrix}\,;\,\begin{matrix}
        \vec{b}_q\\
        \vec{e}_t
    \end{matrix}\,;\,\begin{matrix}
        \vec{c}_r\\
        \vec{f}_u
    \end{matrix}\,;\,x\,,\,y\right) = \sum_{l=0}^\infty\frac{(\vec{a}_p)_l(\vec{b}_q)_l}{(\vec{d}_s)_l(\vec{e}_t)_l}\frac{x^l}{l!}\,_{p+r}F_{s+u}\left(\begin{matrix}
        \vec{a}_p+l,\ \vec{c}_r\\
        \vec{d}_s+l,\ \vec{f}_u
    \end{matrix}\,;\,y\right)\,.
\end{equation}
From this expression, one can see that the Kamp\'e de F\'eriet function reduces to a generalized hypergeometric function when either $x=0$ or one of the coefficients in $\vec{b}_q$ is 0
\begin{equation}
    F^{p,q,r}_{s,t,u}\left(\begin{matrix}
        \vec{a}_p\\
        \vec{d}_s
    \end{matrix}\,;\,\begin{matrix}
        \vec{b}_q\\
        \vec{e}_t
    \end{matrix}\,;\,\begin{matrix}
        \vec{c}_r\\
        \vec{f}_u
    \end{matrix}\,;\,0\,,\,y\right) = F^{p,q,r}_{s,t,u}\left(\begin{matrix}
        \vec{a}_p\\
        \vec{d}_s
    \end{matrix}\,;\,\begin{matrix}
        0,\ \vec{b}_{q-1}\\
        \vec{e}_t
    \end{matrix}\,;\,\begin{matrix}
        \vec{c}_r\\
        \vec{f}_u
    \end{matrix}\,;\,x\,,\,y\right) = {}_{p+r}F_{s+u}\left(\begin{matrix}
        \vec{a}_p,\ \vec{c}_r\\
        \vec{d}_s,\ \vec{f}_u
    \end{matrix}\,;\,y\right)\,.
\end{equation}
By the symmetry of \eqref{exchkampe}, the same can be said for $y=0$ and $\vec{c}_r=(0,\ \vec{c}_{r-1})$. Meanwhile, when one of the coefficients in $\vec{a}_p$ is 0, the Kamp\'e de F\'eriet function simply evaluates to 1
\begin{equation}
    F^{p,q,r}_{s,t,u}\left(\begin{matrix}
        0,\ \vec{a}_{p-1}\\
        \vec{d}_s
    \end{matrix}\,;\,\begin{matrix}
        \vec{b}_q\\
        \vec{e}_t
    \end{matrix}\,;\,\begin{matrix}
        \vec{c}_r\\
        \vec{f}_u
    \end{matrix}\,;\,x\,,\,y\right) = 1\,.
\end{equation}
There are many other cases where the Kamp\'e de F\'eriet function reduces to hypergeometric functions. A particularly useful case is
\begin{equation}
    F^{1,1,2}_{1,0,1}\left(\begin{matrix}
        a\\
        d
    \end{matrix}\,;\,\begin{matrix}
        b\\
        -
    \end{matrix}\,;\,\begin{matrix}
        c,\ d-b\\
        f
    \end{matrix}\,;\,x\,,\,x\right) = (1-x)^{-a}{}_3F_2\left(\begin{matrix}
        a,\ d-b,\ f-c\\
        d,\ f
    \end{matrix}\,;\,\frac{x}{x-1}\right)\,,
\end{equation}
which, for the special case $f=a$, using \eqref{pfaff2} it further reduces to
\begin{equation}\label{kampe112}
    F^{1,1,2}_{1,0,1}\left(\begin{matrix}
        a\\
        d
    \end{matrix}\,;\,\begin{matrix}
        b\\
        -
    \end{matrix}\,;\,\begin{matrix}
        c,\ d-b\\
        a
    \end{matrix}\,;\,x\,,\,x\right) = (1-x)^{-c}{}_2F_1(a-c,b;d;x)\,.
\end{equation}
For a more comprehensive list of properties and special cases for the Kamp\'e de F\'eriet function, we refer the reader to \cite{LIU2014100}.

\paragraph{$H$-function} We briefly recall the relation between the $H$-function, the $G$-function, and Appell $F_4$ hypergeometric function\cite{Dolan:2000uw, Dolan:2000ut}. 

$H$-function:
\begin{align} \label{H_def}
    H(\alpha, \beta, \gamma, \delta; u, v)= &\frac{\Gamma(1-\gamma) \Gamma(\alpha) \Gamma(\beta) \Gamma(\delta-\alpha) \Gamma(\delta-\beta)}{\Gamma(\delta)} G(\alpha, \beta, \gamma, \delta; u,1-v) \nonumber \\
    &+ \frac{\Gamma(\gamma-1) \Gamma(\alpha-\gamma+1) \Gamma(\beta-\gamma+1) \Gamma(\delta-\gamma-\alpha+1) \Gamma(\delta-\gamma-\beta+1)}{\Gamma(\delta-2 \gamma +2)} \nonumber \\
    & \qquad \times u^{1-\gamma} G(\alpha-\gamma+1, \beta-\gamma+1, 2-\gamma, \delta- 2 \gamma +2; u,1-v).
\end{align}
$G$-function:
\begin{align} \label{G_def}
 G(\alpha, \beta, \gamma, \delta; u,1-v) =  & \sum_{m,n=0}^\infty\frac{(\delta-\alpha)_m(\delta-\beta)_m}{(\gamma)_m\, m!}\frac{(\alpha)_{m+n}(\beta)_{m+n}}{(\delta)_{2m+n}\, n!}u^m(1-v)^n,\\
 = &\frac{\Gamma(\delta)\Gamma(\delta-\alpha-\beta)}{\Gamma(\delta-\alpha) \Gamma(\delta-\beta)} F_4 (\alpha, \beta, \gamma, \alpha +\beta-\delta+1; u,v) \\
 &+\frac{\Gamma(\delta)\Gamma(\alpha+\beta-\delta)}{\Gamma(\alpha) \Gamma(\beta)} v^{\delta-\alpha-\beta}F_4 (\delta-\alpha,\delta- \beta, \gamma, \delta-\alpha -\beta+1; u,v).\nonumber
\end{align}
The individual terms in the representation \eqref{H_def} can have poles when $\gamma$ takes integer values. In the cases considered here the poles cancel in their sum, leaving logarithms of $u$. For instance, when $\gamma=1$ to leading order in $u$ and $1-v$
\begin{align}
    H(\alpha,\beta,1,\delta;u,v) =& -\frac{\Gamma(\alpha)\Gamma(\beta)\Gamma(\delta-\alpha)\Gamma(\delta-\beta)}{\Gamma(\delta)}\left[\psi(\alpha)+\psi(\beta)+\psi(\delta-\alpha)+\psi(\delta-\beta)\right.\nonumber\\
    &\left.\hspace{4.7cm}-2\psi(\delta)-2\psi(1)+\ln u\right].\label{eq: H1 log u}
\end{align}
In general, when $\gamma=1-i$ with $i=0,1,2,\dotsc$, we find that the logs for $H$ and its derivative $H'=\partial_\gamma H$ are to leading order in $u$ and $1-v$
\begin{align}
    H(\alpha,\beta,1-i,\delta;u,v)\big|_{\ln u} = &\frac{(-1)^{i+1}}{i!}\frac{\Gamma(\alpha+i)\Gamma(\beta+i)\Gamma(\delta-\alpha+i)\Gamma(\delta-\beta+i)}{\Gamma(\delta+2i)}u^i\ln u,\label{eq: H log u}\\
    H'(\alpha,\beta,1-i,\delta;u,v)\big|_{\ln u} = &\frac{(-1)^i}{i!}\frac{\Gamma(\alpha+i)\Gamma(\beta+i)\Gamma(\delta-\alpha+i)\Gamma(\delta-\beta+i)}{\Gamma(\delta+2i)}\left[\psi(\alpha+i)+\psi(\beta+i)\right.\nonumber\\
    &\left.+\psi(\delta-\alpha+i)+\psi(\delta-\beta+i)-2\psi(\delta+2i)-\psi(i+1)\right]u^i\ln u,\label{eq: H' log u}
\end{align}
where in $H'$ terms with $\ln^2u$ have been omitted.

Many properties of these functions, and consequently for the $D$-functions \eqref{Hfunction}, can be found in \cite{Dolan:2000uw, Dolan:2000ut}.

\subsection{Fourier transforms} \label{app:integrals}

Here we list a number of Fourier transforms used in our work:
\begin{align}
    \int\frac{\dd^dp}{(2\pi)^d}\ p^{2n}e^{-i\vec p \cdot \vec x} &= (-\Box)^n\delta(\vec{x})\,,\label{Fn0}\\
    \int\frac{\dd^dp}{(2\pi)^d}\ p^{2\nu}e^{-i\vec p \cdot \vec x} &= \frac{4^\nu\Gamma\left(\frac{d}{2}+\nu\right)}{\pi^\frac{d}{2}\Gamma(-\nu)x^{d+2\nu}}\,,\label{FT0}\\
    \int\frac{\dd^dp}{(2\pi)^d}\ p^{2\nu}\ln\left(\frac{p^2}{M^2}\right)e^{-i\vec p \cdot \vec x} &= -\frac{4^\nu\Gamma\left(\frac{d}{2}+\nu\right)}{\pi^\frac{d}{2}\Gamma(-\nu)x^{d+2\nu}}\ln\left[\frac{M^2x^2}{4e^{\psi(\frac{d}{2}+\nu)+\psi(-\nu)}}\right]\,.\label{FT1}
\end{align}

\section{Meijer G-function} \label{app:Meijer}

A general definition of the Meijer G-function is given in terms of a Mellin-Barnes type integral:
\begin{equation}\label{defmeijer}
    G^{m,n}_{p,q}\left(\begin{matrix}
        \vec{a}_p\\
        \vec{b}_q
    \end{matrix}\ \bigg|\ x\right) \equiv \frac{1}{2\pi i}\int_L\dd s\ \frac{\overset{m}{\underset{i=1}{\prod}}\Gamma(b_i-s)\overset{n}{\underset{i=1}{\prod}}\Gamma(1-a_i+s)}{\overset{p}{\underset{i=n+1}{\prod}}\Gamma(a_i-s)\overset{q}{\underset{i=m+1}{\prod}}\Gamma(1-b_i+s)}x^s\ ,
\end{equation}
where $\vec{a}_p=(a_1,\dotsc,a_n;a_{n+1},\dotsc,a_p)$ and $\vec{b}_q=(b_1,\dotsc,b_m;b_{m+1},\dotsc,b_q)$ are $p$- and $q$-dimensional lists of real or complex entries, respectively. The integration path $L$ separates the poles of $\Gamma(b_i-s)$ from the poles of $\Gamma(1-a_i+s)$. There are three possible paths, see \cite[\href{https://dlmf.nist.gov/16.17.F1}{Figure 16.17.1}]{NIST:DLMF}. When more than one of these paths lead to a convergent integral, they all agree on its value (for more details, see for instance \cite{Erdelyi, Erdelyi2}).

The Meijer G-function satisfies many properties. For instance, from its definition we see that when one of the $a_i$ in $1\leq i\leq n$ is equal to one of the $b_i$ in $m+1\leq i\leq q$, or similarly when one of the $a_i$ in $n+1\leq i\leq p$ is equal to one of the $b_i$ in $1\leq i\leq m$, then the respective Gamma functions cancel and the Meijer G-function reduces to another Meijer G-function:
\begin{equation}
    G^{m,n}_{p,q}\left(\begin{matrix}
        c,\ \vec{a}_{p-1}\\
        \vec{b}_{q-1},\ c
    \end{matrix}\ \bigg|\ x\right) = G^{m,n-1}_{p-1,q-1}\left(\begin{matrix}
        \vec{a}_{p-1}\\
        \vec{b}_{q-1}
    \end{matrix}\ \bigg|\ x\right),\hspace{0.5cm}G^{m,n}_{p,q}\left(\begin{matrix}
        \vec{a}_{p-1},\ c\\
        c,\ \vec{b}_{q-1}
    \end{matrix}\ \bigg|\ x\right) = G^{m-1,n}_{p-1,q-1}\left(\begin{matrix}
        \vec{a}_{p-1}\\
        \vec{b}_{q-1}
    \end{matrix}\ \bigg|\ x\right)\ .
\end{equation}
More involved manipulations of \eqref{defmeijer}, together with known properties of the Gamma function, lead to a large number of identities for the Meijer G-function. The ones that will be relevant to us are:
\begin{align}
    x^\sigma G^{m,n}_{p,q}\left(\begin{matrix}
        \vec{a}_p\\
        \vec{b}_q
    \end{matrix}\ \bigg|\ x\right) &= G^{m,n}_{p,q}\left(\begin{matrix}
        \vec{a}_p+\sigma\\
        \vec{b}_q+\sigma
    \end{matrix}\ \bigg|\ x\right)\ ,\\
    G^{m,n}_{p,q}\left(\begin{matrix}
        \vec{a}_p\\
        \vec{b}_q
    \end{matrix}\ \bigg|\ x\right) &= (2\pi)^{\frac{p+q}{2}-m-n}2^{\frac{p-q}{2}+1+\Sigma b_i-\Sigma a_j}G^{2m,2n}_{2p,2q}\left(\begin{matrix}
        \frac{\vec{a}_p}{2},\ \frac{\vec{a}_p+1}{2}\\
        \frac{\vec{b}_q}{2},\ \frac{\vec{b}_q+1}{2}
    \end{matrix}\ \bigg|\ 4^{p-q}x^2\right)\ ,\\
    x\frac{\dd}{\dd x}G^{m,n}_{p,q}\left(\begin{matrix}
        \vec{a}_p\\
        \vec{b}_q
    \end{matrix}\ \bigg|\ x\right) &= -G^{m,n}_{p,q}\left(\begin{matrix}
        \vec{a}_p\\
        b_1+1,\ b_2,\ \dotsc,\ b_q
    \end{matrix}\ \bigg|\ x\right)+b_1G^{m,n}_{p,q}\left(\begin{matrix}
        \vec{a}_p\\
        \vec{b}_q
    \end{matrix}\ \bigg|\ x\right)\hspace{0.5cm}(m\geq1)\ ,\label{xdxG1}\\
    &= G^{m,n}_{p,q}\left(\begin{matrix}
        \vec{a}_p\\
        b_1,\ \dotsc,\ b_{q-1},\ b_q+1
    \end{matrix}\ \bigg|\ x\right)+b_qG^{m,n}_{p,q}\left(\begin{matrix}
        \vec{a}_p\\
        \vec{b}_q
    \end{matrix}\ \bigg|\ x\right)\hspace{0.5cm}(m<q)\ .\label{xdxG2}
\end{align}
Many functions can be represented in terms of Meijer G-functions. In our particular case, we will be interested in the representation of the incomplete gamma function, and the product of two modified Bessel functions:
\begin{align}
    \Gamma(\alpha,x) &= G^{2,0}_{1,2}\left(\begin{matrix}
        1\\
        0,\ \alpha
    \end{matrix}\ \bigg|\ x\right)\ ,\\
    x^\sigma K_\nu(x)K_\mu(x) &= \frac{\sqrt{\pi}}{2}G^{4,0}_{2,4}\left(\begin{matrix}
        \frac{\sigma}{2},\ \frac{\sigma+1}{2}\\
        \frac{\sigma+\nu+\mu}{2},\ \frac{\sigma+\nu-\mu}{2},\ \frac{\sigma-\nu+\mu}{2},\ \frac{\sigma-\nu-\mu}{2}
    \end{matrix}\ \bigg|\ x^2\right)\ ,\\
    x^\sigma I_\nu(x)K_\mu(x) &= \frac{1}{2\sqrt{\pi}}G^{2,2}_{2,4}\left(\begin{matrix}
        \frac{\sigma}{2},\ \frac{\sigma+1}{2}\\
        \frac{\sigma+\nu+\mu}{2},\ \frac{\sigma+\nu-\mu}{2},\ \frac{\sigma-\nu+\mu}{2},\ \frac{\sigma-\nu-\mu}{2}
    \end{matrix}\ \bigg|\ x^2\right)\ .
\end{align}
For $\sigma=0$ and $\mu=\nu$, the last two reduce to:
\begin{align}
    K^2_\nu(x) &= \frac{\sqrt{\pi}}{2}G^{3,0}_{1,3}\left(\begin{matrix}
        \frac{1}{2}\\
        \nu,\ 0,\ -\nu
    \end{matrix}\ \bigg|\ x^2\right)\ ,\label{kkG}\\
    I_\nu(x)K_\nu(x) &= \frac{1}{2\sqrt{\pi}}G^{2,1}_{1,3}\left(\begin{matrix}
        \frac{1}{2}\\
        \nu,\ 0,\ -\nu
    \end{matrix}\ \bigg|\ x^2\right)\ .\label{ikG}
\end{align}
In our study of loops in AdS/CFT, we encounter two Meijer G-functions in the computation of the $\int K_\Delta K_\Delta$ and $\int G_\Delta K_\Delta$ integrals. These are of the form:
\begin{equation}
    G^{4,0}_{2,4}\left(\begin{matrix}
        \frac{1}{2},\ 1\\
        \nu,\ 0,\ 0,\ -\nu
    \end{matrix}\ \bigg|\ x\right)\ , \hspace{0.5cm}G^{3,1}_{2,4}\left(\begin{matrix}
        \frac{1}{2},\ 1\\
        \nu,\ 0,\ 0,\ -\nu
    \end{matrix}\ \bigg|\ x\right)\ .
\end{equation}
where $\nu\geq0$. From \eqref{xdxG1}, \eqref{kkG} and \eqref{ikG}, we see these are related to the product of two Bessel functions via:
\begin{align}
    \frac{K_\nu^2(x)}{x} = -\frac{\sqrt{\pi}}{4}\frac{\dd}{\dd x}G^{4,0}_{2,4}\left(\begin{matrix}
        \frac{1}{2},\ 1\\
        \nu,\ 0,\ 0,\ -\nu
    \end{matrix}\ \bigg|\ x^2\right)\ ,\label{kkdxG}\\
    \frac{I_\nu(x)K_\nu(x)}{x} = -\frac{1}{4\sqrt{\pi}}\frac{\dd}{\dd x}G^{3,1}_{2,4}\left(\begin{matrix}
        \frac{1}{2},\ 1\\
        \nu,\ 0,\ 0,\ -\nu
    \end{matrix}\ \bigg|\ x^2\right)\ .\label{ikdxG}
\end{align}
We would like to know their series representation in $x$ and, if possible, their expression in terms of elementary functions. With this objective in mind, let us start analyzing the first one.

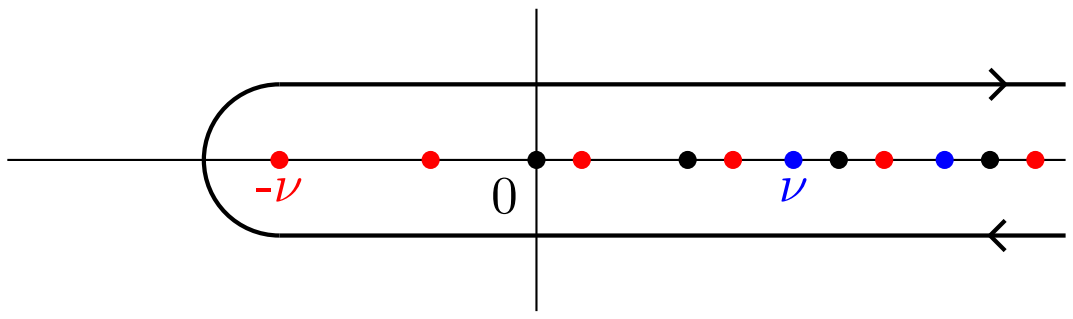
\begin{figure}[h]
    \centering
    \begin{tikzpicture}
        \draw (-3.5,0)--(3.5,0);
        \draw (0,-1)--(0,1);
        \filldraw[black] (0,0) circle (1.5pt) node[below left]{$0$};
        \filldraw[black] (1,0) circle (1.5pt);
        \filldraw[black] (2,0) circle (1.5pt);
        \filldraw[black] (3,0) circle (1.5pt);
        \filldraw[red] (-1.7,0) circle (1.5pt) node[below]{-$\nu$};
        \filldraw[red] (-0.7,0) circle (1.5pt);
        \filldraw[red] (0.3,0) circle (1.5pt);
        \filldraw[red] (1.3,0) circle (1.5pt);
        \filldraw[red] (2.3,0) circle (1.5pt);
        \filldraw[red] (3.3,0) circle (1.5pt);
        \filldraw[blue] (1.7,0) circle (1.5pt) node[below]{$\nu$};
        \filldraw[blue] (2.7,0) circle (1.5pt);
        \draw[thick] (-1.7,0.5)--(3.5,0.5);
        \draw[thick] (-1.7,-0.5)--(3.5,-0.5);
        \draw[thick] (3.1,0.5)--(3,0.6);
        \draw[thick] (3.1,0.5)--(3,0.4);
        \draw[thick] (3,-0.5)--(3.1,-0.6);
        \draw[thick] (3,-0.5)--(3.1,-0.4);
        \draw[thick] (-1.7,0.5) arc (90:270:0.5);
    \end{tikzpicture}
    \caption{Contour $L$ for the computation of the Meijer 
    G-function in \eqref{MeijerG1} for an arbitrary value of $\nu$. The {\color{red} red dots} are the positions of poles spaced at integer intervals from {\color{red}$-\nu$}, the {\color{blue} blue} ones spaced at integer intervals from {\color{blue}$\nu$} and the {\bf black} ones spaced at integer intervals from {\bf $0$}. \label{count1}}
\end{figure}

By definition:
\begin{equation}
    G^{4,0}_{2,4}\left(\begin{matrix}
        \frac{1}{2},\ 1\\
        \nu,\ 0,\ 0,\ -\nu
    \end{matrix}\ \bigg|\ x\right) = \frac{1}{2\pi i}\int_L\dd s\ \frac{\Gamma(-s)^2\Gamma(\nu-s)\Gamma(-\nu-s)}{\Gamma\left(\frac{1}{2}-s\right)\Gamma(1-s)}x^s\ , \label{MeijerG1}
\end{equation}
where the path $L$ starts at infinity on a line parallel to the positive real axis, encircles once in the negative direction the poles of the Gamma functions in the numerator and returns to infinity on another line parallel to the positive real axis, see Fig. \ref{count1}. By the residue theorem:
\begin{equation}
    G^{4,0}_{2,4}\left(\begin{matrix}
        \frac{1}{2},\ 1\\
        \nu,\ 0,\ 0,\ -\nu
    \end{matrix}\ \bigg|\ x\right) = -\sum_k\text{Res}\left[f(s),s_k\right]\ ,
\end{equation}
where $\text{Res}\left[f(s),s_k\right]$ is the residue of $f(s)$ around the pole $s_k$ (inside the path $L$) of order $n$,
\begin{equation}
    \text{Res}\left[f(s),s_k\right] = \frac{1}{(n-1)!}\lim_{s\rightarrow s_k}\frac{\dd^{n-1}}{\dd s^{n-1}}\left[(s-s_k)^nf(s)\right]\ ,
\end{equation}
where in our case the function $f(s)$ is given by
\begin{equation}
    f(s) = \frac{\Gamma(-s)^2\Gamma(\nu-s)\Gamma(-\nu-s)}{\Gamma\left(\frac{1}{2}-s\right)\Gamma(1-s)}x^s\ .
\end{equation}
The pole structure of $f(s)$ depends on whether $\nu$ is:
(1) $\nu>0$ real but not an integer, (2) $\nu=n \in \mathbb{N}$, and (3) $\nu=0$. Even though the Gamma functions in the denominator of $f(s)$ do not contribute with poles, they can (and in fact, they will) change the order of the poles contained inside the contour $L$.

In case (1), the poles are
\begin{alignat}{2}
    s_k &= 0\ &&\rightarrow\ \text{double},\nonumber\\
    s_k &= 1+k,\ k\in\mathbb{N}_0\ &&\rightarrow\ \text{simple},\nonumber\\
    s_k &= \nu+k,\ k\in\mathbb{N}_0\ &&\rightarrow\ \text{simple},\nonumber\\
    s_k &= -\nu+k,\ k\in\mathbb{N}_0\ &&\rightarrow\ \text{simple},
\end{alignat}
with the corresponding residues:
\begin{align}
    \text{Res}\left[f(s),0\right] &= \frac{\Gamma(\nu)\Gamma(-\nu)}{\sqrt{\pi}}\ln\left[\frac{x}{4e^{\psi(\nu)+\psi(-\nu)}}\right]\ ,\\
    \text{Res}\left[f(s),-\nu+k\right] &= \frac{1}{\sqrt{\pi}}\frac{\Gamma(2\nu-k)\Gamma(\nu-k)^2(-1)^{k+1}}{\Gamma(2\nu+1-2k)k!}\left(\frac{x}{4}\right)^{-\nu+k}\ ,
\end{align}
The other two residues yield a contribution that vanishes as $x \to 0$. This implies that the small-$x$ series representation of the Meijer G-function is given by 
\begin{align}
    G^{4,0}_{2,4}\left(\begin{matrix}
        \frac{1}{2},\ 1\\
        \nu,\ 0,\ 0,\ -\nu
    \end{matrix}\ \bigg|\ x\right) =&\ \frac{1}{\sqrt{\pi}}\sum_{k=0}^{\lfloor\nu\rfloor}\frac{\Gamma(2\nu-k)\Gamma(\nu-k)^2(-1)^k}{\Gamma(2\nu+1-2k)k!}\left(\frac{x}{4}\right)^{-\nu+k}-\frac{\Gamma(\nu)\Gamma(-\nu)}{\sqrt{\pi}}\ln\left[\frac{x}{4e^{\psi(\nu)+\psi(-\nu)}}\right]\nonumber\\
    &+\mathcal{O}(x^{0<})\hspace{0.5cm}(\nu>0,\ \nu\neq\mathbb{N})\ . \label{meij_nonInt}
\end{align}
where $\lfloor\nu\rfloor$ denotes the greatest integer less than or equal to $\nu$.

In case (2) ($\nu=n$ is a positive integer), the pole structure is instead
\begin{alignat}{2}
    s_k &= -n+k,\ k\in\{0,\dotsc,n-1\}\ &&\rightarrow\ \text{simple},\nonumber\\
    s_k &= 0\ &&\rightarrow\ \text{triple},\nonumber\\
    s_k &= 1+k,\ k\in\{0,\dotsc,n-2\}\ &&\rightarrow\ \text{double},\nonumber\\
    s_k &= n+k,\ k\in\mathbb{N}_0\ &&\rightarrow\ \text{triple},
\end{alignat}
and the corresponding residues are given by
\begin{align}
    \text{Res}\left[f(s),-n+k\right] &= \frac{1}{\sqrt{\pi}}\frac{\Gamma(2n-k)\Gamma(n-k)^2(-1)^{k+1}}{\Gamma(2n+1-2k)k!}\left(\frac{x}{4}\right)^{-n+k}\ ,\\
    \text{Res}\left[f(s),0\right] &= \frac{(-1)^{n+1}}{2n^3\sqrt{\pi}}\left(1+n^2\ln^2\left[\frac{x}{4e^{\psi(n)+\psi(n+1)}}\right]\right)\ ,
\end{align}
with the other two residues yielding a contribution that vanishes as $x \to 0$. Thus, in this case the small-$x$ series representation of the Meijer G-function is given by
\begin{align}\label{Meij_int}
    G^{4,0}_{2,4}\left(\begin{matrix}
        \frac{1}{2},\ 1\\
        n,\ 0,\ 0,\ -n
    \end{matrix}\ \bigg|\ x\right) =&\ \frac{1}{\sqrt{\pi}}\sum_{k=0}^{n-1}\frac{\Gamma(2n-k)\Gamma(n-k)^2(-1)^k}{\Gamma(2n+1-2k)k!}\left(\frac{x}{4}\right)^{-n+k}\\
    &+ \frac{(-1)^n}{2n^3\sqrt{\pi}}\left(1+n^2\ln^2\left[\frac{x}{4e^{\psi(n)+\psi(n+1)}}\right]\right)+\mathcal{O}(x^{0<})\hspace{0.5cm}(n\in\mathbb{N})\ .\nonumber
\end{align}
Finally, for case (3) ({\it i.e.} $\nu=0$) the pole structure of $f(s)$ is
\begin{alignat}{2}
    s_k &= 0\ &&\rightarrow\ \text{quadruple},\nonumber\\
    s_k &= 1+k,\ k\in\mathbb{N}_0\ &&\rightarrow\ \text{triple},
\end{alignat}
and the corresponding residues are
\begin{equation}
    \text{Res}\left[f(s),0\right] = -\frac{4\zeta(3)}{3\sqrt{\pi}}+\frac{1}{6\sqrt{\pi}}\ln^3\left[\frac{x}{4e^{2\psi(1)}}\right]\ ,
\end{equation}
with the other one yielding a contribution that vanishes as $x \to 0$. Thus, in this case, the small-$x$ series representation of the Meijer is given by
\begin{equation} \label{meij_nu0}
    G^{4,0}_{2,4}\left(\begin{matrix}
        \frac{1}{2},\ 1\\
        0,\ 0,\ 0,\ 0
    \end{matrix}\ \bigg|\ x\right) = \frac{4\zeta(3)}{3\sqrt{\pi}}-\frac{1}{6\sqrt{\pi}}\ln^3\left[\frac{x}{4e^{2\psi(1)}}\right]+\mathcal{O}(x^{0<})\ .
\end{equation}

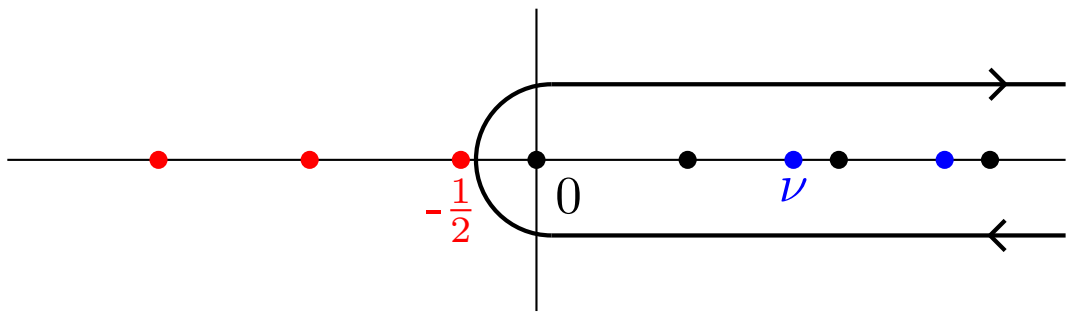
\begin{figure}[h]
    \centering
    \begin{tikzpicture}
        \draw[thick] (0.1,0.5)--(3.5,0.5);
        \draw[thick] (0.1,-0.5)--(3.5,-0.5);
        \draw[thick] (0.1,0.5) arc (90:270:0.5);
        \draw (-3.5,0)--(3.5,0);
        \draw (0,-1)--(0,1);
        \filldraw[black] (0,0) circle (1.5pt) node[below right]{$0$};
        \filldraw[black] (1,0) circle (1.5pt);
        \filldraw[black] (2,0) circle (1.5pt);
        \filldraw[black] (3,0) circle (1.5pt);
        \filldraw[red] (-0.5,0) circle (1.5pt) node[below]{-$\frac{1}{2}\ $};
        \filldraw[red] (-1.5,0) circle (1.5pt);
        \filldraw[red] (-2.5,0) circle (1.5pt);
        \filldraw[blue] (1.7,0) circle (1.5pt) node[below]{$\nu$};
        \filldraw[blue] (2.7,0) circle (1.5pt);
        \draw[thick] (3.1,0.5)--(3,0.6);
        \draw[thick] (3.1,0.5)--(3,0.4);
        \draw[thick] (3,-0.5)--(3.1,-0.6);
        \draw[thick] (3,-0.5)--(3.1,-0.4);
    \end{tikzpicture}
    \caption{Contour $L$ for the computation of the Meijer 
    G-function in \eqref{MeijerG2} for an arbitrary value of $\nu$. The {\color{blue} blue dots} are the positions of poles spaced at integer intervals from {\color{blue}$\nu$}, the {\bf black} ones spaced at integer intervals from {\bf $0$} and the {\color{red} red} ones, outside of $L$, spaced at integer intervals from {\color{red}$-\frac{1}{2}$}. \label{count2}}
\end{figure}

Moving now to the second Meijer G-function of interest, we will perform an identical analysis. By its definition:
\begin{equation}\label{MeijerG2}
    G^{3,1}_{2,4}\left(\begin{matrix}
        \frac{1}{2},\ 1\\
        \nu,\ 0,\ 0,\ -\nu
    \end{matrix}\ \bigg|\ x\right) = \frac{1}{2\pi i}\int_L\dd s\ \frac{\Gamma(-s)^2\Gamma(\nu-s)\Gamma\left(\frac{1}{2}+s\right)}{\Gamma(1-s)\Gamma(1+\nu+s)}x^s\ ,
\end{equation}
where the path $L$ starts at infinity on a line parallel to the positive real axis, encircles once in the negative direction  the poles of all the gamma functions in the numerator except those of $\Gamma\left(\frac{1}{2}+s\right)$ and returns to infinity on another line parallel to the positive real axis, see Fig. \ref{count2}. The function to analyze in this case is
\begin{equation}
    f(s) = \frac{\Gamma(-s)^2\Gamma(\nu-s)\Gamma\left(\frac{1}{2}+s\right)}{\Gamma(1-s)\Gamma(1+\nu+s)}x^s\ .
\end{equation}
Its pole structure will depend on whether $\nu$ is:
(1) $\nu>0$ real but not an integer, (2) $\nu=n \in \mathbb{N}$, or (3) $\nu=0$, and as before, the order of the poles will be affected by the Gamma functions in the denominator of $f(s)$.

In case (1), the poles are
\begin{alignat}{2}
    s_k &= 0\ &&\rightarrow\ \text{double},\nonumber\\
    s_k &= 1+k,\ k\in\mathbb{N}_0\ &&\rightarrow\ \text{simple},\nonumber\\
    s_k &= \nu+k,\ k\in\mathbb{N}_0\ &&\rightarrow\ \text{simple},
\end{alignat}
and the corresponding residues are
\begin{equation}
    \text{Res}\left[f(s),0\right] = -\frac{\sqrt{\pi}}{\nu^2}\left(1-\nu\ln\left[\frac{x}{4e^{2\psi(\nu)}}\right]\right)\ ,
\end{equation}
with the other two residues being subleading in $x$ in the $x \to 0$ limit. The resulting series representation for the Meijer G-function is
\begin{equation}\label{meij2_nonInt}
    G^{3,1}_{2,4}\left(\begin{matrix}
        \frac{1}{2},\ 1\\
        \nu,\ 0,\ 0,\ -\nu
    \end{matrix}\ \bigg|\ x\right) = \frac{\sqrt{\pi}}{\nu^2}\left(1-\nu\ln\left[\frac{x}{4e^{2\psi(\nu)}}\right]\right)+\mathcal{O}(x^{0<})\hspace{0.5cm}(\nu>0,\ \nu\neq\mathbb{N})\ .
\end{equation}
In case (2) ($\nu=n$ is a positive integer), the pole structure is instead
\begin{alignat}{2}
    s_k &= 0\ &&\rightarrow\ \text{double},\nonumber\\
    s_k &= 1+k,\ k\in\{0,\dotsc,n-2\}\ &&\rightarrow\ \text{simple},\nonumber\\
    s_k &= n+k,\ k\in\mathbb{N}_0\ &&\rightarrow\ \text{double},
\end{alignat}
and the corresponding residues are
\begin{equation}
    \text{Res}\left[f(s),0\right] = -\frac{\sqrt{\pi}}{n^2}\left(1-n\ln\left[\frac{x}{4e^{2\psi(n)}}\right]\right)\ ,
\end{equation}
with the other two residues being subleading in $x$ in the $x \to 0$ limit. In this case, the series representation for the Meijer is
\begin{equation}\label{Meij2_int}
    G^{3,1}_{2,4}\left(\begin{matrix}
        \frac{1}{2},\ 1\\
        n,\ 0,\ 0,\ -n
    \end{matrix}\ \bigg|\ x\right) = \frac{\sqrt{\pi}}{n^2}\left(1-n\ln\left[\frac{x}{4e^{2\psi(n)}}\right]\right)+\mathcal{O}(x^{0<})\hspace{0.5cm}(n\in\mathbb{N})\ .
\end{equation}
Finally, for case (3) ({\it i.e.} $\nu=0$) the pole structure of $f(s)$ is
\begin{alignat}{2}
    s_k &= 0\ &&\rightarrow\ \text{triple},\nonumber\\
    s_k &= 1+k,\ k\in\mathbb{N}_0\ &&\rightarrow\ \text{double},
\end{alignat}
and the corresponding residues are
\begin{equation}
    \text{Res}\left[f(s),0\right] = -\frac{\sqrt{\pi}}{2}\left(4\psi'(1)+\ln^2\left[\frac{x}{4e^{2\psi(1)}}\right]\right)\ ,
\end{equation}
with the other one being subleading in $x$ in the $x \to 0$ limit. In this case then, the series representation of the Meijer is:
\begin{equation}\label{Meij2_0}
    G^{3,1}_{2,4}\left(\begin{matrix}
        \frac{1}{2},\ 1\\
        0,\ 0,\ 0,\ 0
    \end{matrix}\ \bigg|\ x\right) = \frac{\sqrt{\pi}}{2}\left(4\psi'(1)+\ln^2\left[\frac{x}{4e^{2\psi(1)}}\right]\right)+\mathcal{O}(x^{0<})\ .
\end{equation}
Having answered the question about the series representation for the Meijer G-functions, we would now like to address whether it is possible to write them in terms of known, simpler functions. It turns out that the simple pole structure of the Meijer G-functions in the case where $\nu$ is not an integer, allow us to perform the sums of residues in terms of hypergeometric functions:
\begin{align}
    G^{4,0}_{2,4}\left(\begin{matrix}
        \frac{1}{2},\ 1\\
        \nu,\ 0,\ 0,\ -\nu
    \end{matrix}\ \bigg|\ x\right) =&\ \frac{\Gamma(\nu)^2}{2\nu\sqrt{\pi}}\left(\frac{x}{4}\right)^{-\nu}{}_2F_3\left(
    \begin{matrix}
    -\nu,\ -\nu+\frac{1}{2}\\
    -\nu+1,\ -\nu+1,\ -2\nu+1
    \end{matrix}\ ; x\right)+(\nu\rightarrow-\nu)\\
    &-\frac{\Gamma(\nu)\Gamma(-\nu)}{\sqrt{\pi}}\left[\ln\left(\frac{x}{4e^{\psi(\nu)+\psi(-\nu)}}\right)+\frac{x}{2(1-\nu^2)}{}_3F_4\left(
    \begin{matrix}
    1,\ 1,\ \frac{3}{2}\\
    2,\ 2,\ 2+\nu,\ 2-\nu
    \end{matrix}\ ; x\right)\right],\nonumber\\
    G^{3,1}_{2,4}\left(\begin{matrix}
        \frac{1}{2},\ 1\\
        \nu,\ 0,\ 0,\ -\nu
    \end{matrix}\ \bigg|\ x\right) =&\ \frac{\sqrt{\pi}}{\nu}\left[\frac{1}{\nu}-\ln\left(\frac{x}{4e^{2\psi(\nu)}}\right)-\frac{\Gamma(-\nu)}{\Gamma(\nu+1)}\left(\frac{x}{4}\right)^\nu{}_2F_3\left(
    \begin{matrix}
    \nu,\ \nu+\frac{1}{2}\\
    \nu+1,\ \nu+1,\ 2\nu+1
    \end{matrix}\ ; x\right)\right.\nonumber\\
    &\left.\hspace{0.9cm}-\frac{x}{2(1-\nu^2)}{}_3F_4\left(
    \begin{matrix}
    1,\ 1,\ \frac{3}{2}\\
    2,\ 2,\ 2+\nu,\ 2-\nu
    \end{matrix}\ ; x\right)\right]\ .
\end{align}
For integer $\nu$, however, the pole structures become more complicated and this is no longer possible. Nevertheless, given the identities satisfied by the Meijers (in particular \eqref{xdxG1} and \eqref{xdxG2}), one can relate the Meijers of parameter $\nu$ with those with $\nu+1$:
\begin{align}
    (\nu+1)G^{4,0}_{2,4}\left(\begin{matrix}
        \frac{1}{2},\ 1\\
        \nu+1,\ 0,\ 0,\ -\nu-1
    \end{matrix}\ \bigg|\ x\right) =&\ G^{3,0}_{1,3}\left(\begin{matrix}
        \frac{1}{2}\\
        \nu+1,\ 0,\ -\nu-1
    \end{matrix}\ \bigg|\ x\right)-G^{3,0}_{1,3}\left(\begin{matrix}
        \frac{1}{2}\\
        \nu,\ 0,\ -\nu
    \end{matrix}\ \bigg|\ x\right)\nonumber\\
    &-\nu G^{4,0}_{2,4}\left(\begin{matrix}
        \frac{1}{2},\ 1\\
        \nu,\ 0,\ 0,\ -\nu
    \end{matrix}\ \bigg|\ x\right)\ ,\\
    (\nu+1)G^{3,1}_{2,4}\left(\begin{matrix}
        \frac{1}{2},\ 1\\
        \nu+1,\ 0,\ 0,\ -\nu-1
    \end{matrix}\ \bigg|\ x\right) =&\ G^{2,1}_{1,3}\left(\begin{matrix}
        \frac{1}{2}\\
        \nu+1,\ 0,\ -\nu-1
    \end{matrix}\ \bigg|\ x\right)+G^{2,1}_{1,3}\left(\begin{matrix}
        \frac{1}{2}\\
        \nu,\ 0,\ -\nu
    \end{matrix}\ \bigg|\ x\right)\nonumber\\
    &+\nu G^{3,1}_{2,4}\left(\begin{matrix}
        \frac{1}{2},\ 1\\
        \nu,\ 0,\ 0,\ -\nu
    \end{matrix}\ \bigg|\ x\right)\ .
\end{align}
Iterating these $n-1$ times and using \eqref{kkG} and \eqref{ikG} one obtains
\begin{align}
    G^{4,0}_{2,4}\left(\begin{matrix}
        \frac{1}{2},\ 1\\
        \nu+n,\ 0,\ 0,\ -\nu-n
    \end{matrix}\ \bigg|\ x\right) &=\ \frac{\nu(-1)^n}{\nu+n}G^{4,0}_{2,4}\left(\begin{matrix}
        \frac{1}{2},\ 1\\
        \nu,\ 0,\ 0,\ -\nu
    \end{matrix}\ \bigg|\ x\right)\\
    +&\frac{2}{(\nu+n)\sqrt{\pi}}\sum_{i=0}^{n-1}(-1)^i\left[K^2_{\nu+n-i}(\sqrt{x})-K^2_{\nu+n-1-i}(\sqrt{x})\right]\ ,\nonumber\\
    G^{3,1}_{2,4}\left(\begin{matrix}
        \frac{1}{2},\ 1\\
        \nu+n,\ 0,\ 0,\ -\nu-n
    \end{matrix}\ \bigg|\ x\right) &=\ \frac{\nu}{\nu+n}G^{3,1}_{2,4}\left(\begin{matrix}
        \frac{1}{2},\ 1\\
        \nu,\ 0,\ 0,\ -\nu
    \end{matrix}\ \bigg|\ x\right)\\
    + &\frac{2\sqrt{\pi}}{\nu+n}\sum_{i=0}^{n-1}\left[I_{\nu+n-i}(\sqrt{x})K_{\nu+n-i}(\sqrt{x})+I_{\nu+n-1-i}(\sqrt{x})K_{\nu+n-1-i}(\sqrt{x})\right]\ .\nonumber
\end{align}
Thus, one may restrict the study of the Meijer G-functions to the window $0\leq\nu<1$, as the other cases can be brought to this window through the use of these relations. For instance, the lower bound $\nu=0$ relates the Meijers of positive integer parameter $n$ to the sum of products of Bessel functions of the form:
\begin{align}
    G^{4,0}_{2,4}\left(\begin{matrix}
        \frac{1}{2},\ 1\\
        n,\ 0,\ 0,\ -n
    \end{matrix}\ \bigg|\ x\right) =&\ \frac{2}{n\sqrt{\pi}}\sum_{i=0}^{n-1}(-1)^i\left[K^2_{n-i}(\sqrt{x})-K^2_{n-1-i}(\sqrt{x})\right]\ ,\\
    G^{3,1}_{2,4}\left(\begin{matrix}
        \frac{1}{2},\ 1\\
        n,\ 0,\ 0,\ -n
    \end{matrix}\ \bigg|\ x\right) =&\ \frac{2\sqrt{\pi}}{n}\sum_{i=0}^{n-1}\left[I_{n-i}(\sqrt{x})K_{n-i}(\sqrt{x})+I_{n-1-i}(\sqrt{x})K_{n-1-i}(\sqrt{x})\right]\ .
\end{align}
As a last remark on Meijer G-functions, it turns out that the two Meijers of interest are closely related to $\partial_\nu K_\nu(x)$. This can be seen by writing down the equation satisfied by this function:
\begin{equation}\label{dnukeq}
    \left[\partial_x^2+\frac{1}{x}\partial_x-\left(1+\frac{\nu^2}{x^2}\right)\right]\partial_\nu K_\nu(x) = \frac{2\nu}{x^2}K_\nu(x)\ ,
\end{equation}
obtained from the Bessel equation for $K_\nu(x)$ by differentiating it with respect to $\nu$. Solving this equation using variation of parameters, one finds
\begin{equation}
    \partial_\nu K_\nu(x) = aK_\nu(x)+bI_\nu(x)-2\nu K_\nu(x)\int\dd x\ \frac{I_\nu(x)K_\nu(x)}{x}+2\nu I_\nu(x)\int\dd x\ \frac{K^2_\nu(x)}{x}\ .
\end{equation}
Matching the asymptotics of both sides fixes the integration constants $a=b=0$, while the integrals of Bessel functions are solved precisely in terms of these Meijers through \eqref{kkdxG} and \eqref{ikdxG}, resulting in the identity:
\begin{equation}\label{meijidentity}
    \frac{2}{\nu}\partial_\nu K_\nu(x) = \frac{1}{\sqrt{\pi}}K_\nu(x)G^{3,1}_{2,4}\left(\begin{matrix}
        \frac{1}{2},\ 1\\
        \nu,\ 0,\ 0,\ -\nu
    \end{matrix}\ \bigg|\ x^2\right)-\sqrt{\pi}I_\nu(x)G^{4,0}_{2,4}\left(\begin{matrix}
        \frac{1}{2},\ 1\\
        \nu,\ 0,\ 0,\ -\nu
    \end{matrix}\ \bigg|\ x^2\right)\ ,
\end{equation}
valid for any $\nu>0$. For $\nu=0$, the RHS has a well-defined value; however, the LHS becomes $0/0$. Then using L'H\^opital's rule:
\begin{equation}\label{meij2identity}
    2\partial^2_\nu K_\nu(x)\big|_{\nu=0} = \frac{1}{\sqrt{\pi}}K_0(x)G^{3,1}_{2,4}\left(\begin{matrix}
        \frac{1}{2},\ 1\\
        0,\ 0,\ 0,\ 0
    \end{matrix}\ \bigg|\ x^2\right)-\sqrt{\pi}I_0(x)G^{4,0}_{2,4}\left(\begin{matrix}
        \frac{1}{2},\ 1\\
        0,\ 0,\ 0,\ 0
    \end{matrix}\ \bigg|\ x^2\right)\ .
\end{equation}
The same result may be obtained by taking one more derivative of the inhomogeneous Bessel equation \eqref{dnukeq} with respect to $\nu$, and repeating the same steps as we did when $\nu>0$ but now for $\nu=0$.

\section{Master formulas}\label{app:Vert}

In this paper, our strategy to solve many of the bulk loop integrals is to deal with them directly in position space, by writing the bulk-to-bulk propagators in their series representations, and expressing the resulting integrals in terms of the fundamental vertices
\begin{equation}\label{fundvertex}
    V_{\Delta,\Delta_1,\dotsc,\Delta_n}(x_1,\vec{y}_1,\dotsc,\vec{y}_n) = \int\dd^{d+1}x_2\sqrt{g_2}\ \xi(x_1,x_2)^\Delta K(x_2,\vec{y}_1)^{\Delta_1}\dotsm K(x_2,\vec{y}_n)^{\Delta_n}\,,
\end{equation}
\begin{figure}[h]
    \centering
    \begin{tikzpicture}
        \draw[blue,thick] (0,0) circle (2cm);
        \filldraw[black] (-0.66,0) circle (1.5pt);
        \draw (-0.66,0) node[left]{$x_1$} -- (0.66,0) node[right]{$x_2$};
        \filldraw[black] (0.66,0) circle (1.5pt);
        \node [above] at (0,0) {$\xi^\Delta$};
    \end{tikzpicture}\hspace{1cm}
    \begin{tikzpicture}
        \draw[blue,thick] (0,0) circle (2cm);
        \filldraw[black] (-0.66,0) circle (1.5pt);
        \filldraw[black] (2,0) circle (1.5pt);
        \draw (-0.66,0) node[left]{$x_1$} -- (0.66,0) node[below]{$x_2$};
        \draw (0.66,0) -- (2,0) node[right]{$\vec{y}_2$};
        \filldraw[black] (0.66,0) circle (1.5pt);
        \node [above] at (0,0) {$\xi^\Delta$};
        \node [above] at (1.33,0){$K^{\Delta_2}$};
    \end{tikzpicture}\hspace{0.6cm}
    \begin{tikzpicture}
        \draw[blue,thick] (0,0) circle (2cm);
        \filldraw[black] (-0.66,0) circle (1.5pt);
        \draw (-0.66,0) node[left]{$x_1$} -- (0.66,0) node[right]{$x_2$};
        \filldraw[black] (0.66,0) circle (1.5pt);
        \node [above] at (0,0) {$\xi^\Delta$};
        \node [above] at (0.7,0.7) {$K^{\Delta_3}$};
        \node [below] at (0.7,-0.7) {$K^{\Delta_4}$};
        \filldraw[black] (1.41,1.41) circle (1.5pt);
        \filldraw[black] (1.41,-1.41) circle (1.5pt);
        \draw (0.66,0) -- (1.41,1.41) node[above right]{$\vec{y}_3$};
        \draw (0.66,0) -- (1.41,-1.41) node[below right]{$\vec{y}_4$};
    \end{tikzpicture}
    \caption{Fundamental vertices $V_\Delta$, $V_{\Delta,\Delta_2}$ and $V_{\Delta,\Delta_3,\Delta_4}$ with 0, 1 and 2 external legs extended to the boundary, respectively. The bulk point $x_1$ and the boundary points $\vec{y}_i$ are fixed, while the bulk vertex point $x_2$ is integrated in the whole AdS space.}
    \label{fig:fundvert}
\end{figure}
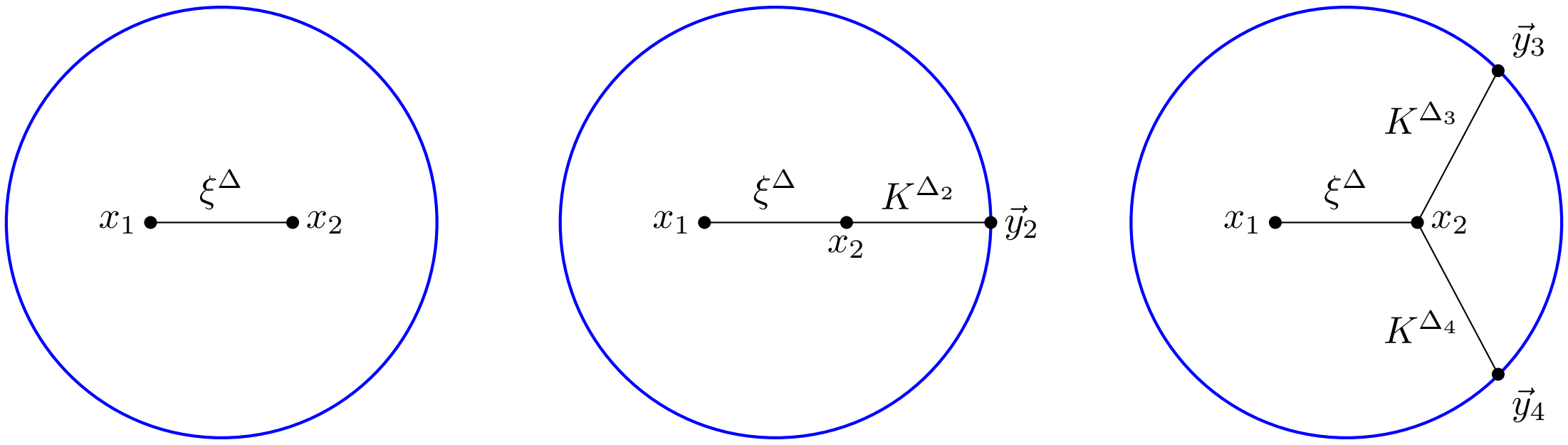
where $\xi(x_1,x_2)$ is the chordal distance and $K(x_2,\vec{y}_i) = z_2/[z_2^2+(\vec{x}_2-\vec{y}_i)^2]$. It turns out that vertices involving any number of internal legs between the same two points in the bulk, and at most two external legs extended to the boundary, can be solved in terms of the master integral
\begin{equation}\label{eq:masterformula}
    I_{a,b,c}(w,\vec{y}_1,\vec{y}_2) = \int\dd^{d+1}x\sqrt{g}\ \frac{z^a}{[z^2+w^2+(\vec{x}-\vec{y}_1)^2]^b[z^2+(\vec{x}-\vec{y}_2)^2]^c}\,.
\end{equation}
We will then proceed to give a closed form for $I_{a,b,c}$, to then compute $V_{\Delta,\Delta_1,\dotsc,\Delta_n}$ for the cases $n=0,1,2$ (see Fig. \ref{fig:fundvert}). Using Feynman parametrization
\begin{equation}\label{FeynmanParam}
    \frac{1}{\prod A_i^{\alpha_i}} = \frac{\Gamma\left(\sum\alpha_i\right)}{\prod\Gamma(\alpha_i)}\int_0^1\frac{\delta\left(\sum u_i-1\right)\prod u_i^{\alpha_i-1}\dd u_i}{\left(\sum u_iA_i\right)^{\sum\alpha_i}}\,,
\end{equation}
after completing the square in $\vec{x}$ and translating, one obtains
\begin{equation}
    I_{a,b,c} = \frac{\Gamma(b+c)}{\Gamma(b)\Gamma(c)}\int_0^1\dd^2u\ \delta(u_1+u_2-1)u_1^{b-1}u_2^{c-1}\int\dd^{d+1}x\sqrt{g}\ \frac{z^a}{(z^2+|\vec{x}|^2+u_1u_2|\vec{y}_{12}|^2+u_1w^2)^{b+c}}\,.
\end{equation}
The $\vec{x}$ integral can be performed in spherical coordinates after a rescaling $\vec{x}\mapsto\vec{x}\sqrt{z^2+u_1u_2|\vec{y}_{12}|^2+u_1w^2}$
\begin{equation}
    I_{a,b,c} = \pi^\frac{d}{2}\frac{\Gamma\left(b+c-\frac{d}{2}\right)}{\Gamma(b)\Gamma(c)}\int_0^1\dd^2u\ \delta(u_1+u_2-1)u_1^{b-1}u_2^{c-1}\int_0^\infty\dd z\ \frac{z^{a-d-1}}{(z^2+u_1u_2|\vec{y}_{12}|^2+u_1w^2)^{b+c-\frac{d}{2}}}\,.
\end{equation}
The integral in $z$ can be done in a similar fashion after a rescaling $z\mapsto z\sqrt{u_1u_2|\vec{y}_{12}|^2+u_1w^2}$
\begin{equation}
    I_{a,b,c} = \frac{\pi^\frac{d}{2}}{2}\frac{\Gamma\left(\frac{a-d}{2}\right)\Gamma\left(b+c-\frac{a}{2}\right)}{\Gamma(b)\Gamma(c)}\int_0^1\dd^2u\ \delta(u_1+u_2-1)\frac{u_1^{\frac{a}{2}-c-1}u_2^{c-1}}{(u_2|\vec{y}_{12}|^2+w^2)^{b+c-\frac{a}{2}}}\,.
\end{equation}
Evaluating the Dirac delta in $u_2=1-u_1$, the resulting integral in $u_1$ can be computed using the integral representation for the hypergeometric function $_2F_1$,
\begin{equation}
    \int_0^1\dd x\ x^{b-1}(1-x)^{c-b-1}(1-zx)^{-a} = \frac{\Gamma(b)\Gamma(c-b)}{\Gamma(c)}\,_2F_1(a,b;c;z)\,,
\end{equation}
leading to the master formula
\begin{equation}\label{masterform}
    I_{a,b,c}(w,\vec{y}_1,\vec{y}_2) = \frac{\pi^\frac{d}{2}}{2}\frac{\Gamma\left(\frac{a-d}{2}\right)\Gamma\left(b+c-\frac{a}{2}\right)\Gamma\left(\frac{a}{2}-c\right)}{\Gamma(b)\Gamma\left(\frac{a}{2}\right)(w^2+|\vec{y}_{12}|^2)^{b+c-\frac{a}{2}}}\,_2F_1\left(\begin{matrix}
        b+c-\frac{a}{2},\ \frac{a}{2}-c\\
        \frac{a}{2}
    \end{matrix}\,;\,1-\frac{w^2}{w^2+|\vec{y}_{12}|^2}\right)\,.
\end{equation}

Consider first the fundamental vertex \eqref{fundvertex} with no external legs to the boundary. Writing the chordal distance explicitly, it can be expressed in terms of the master formula \eqref{masterform} as
\begin{equation}
    V_\Delta(x_1) = (2z_1)^\Delta I_{\Delta,\Delta,0}(z_1,\vec{x}_1,\vec{0})\,.
\end{equation}
Using the binomial series $_1F_0(a;z)=(1-z)^{-a}$, and the Legendre duplication formula $\Gamma(z)\Gamma(z+1/2)=2^{1-2z}\sqrt{\pi}\,\Gamma(2z)$, $I_{\Delta,\Delta,0}$ can be evaluated in the simple form
\begin{equation}
    I_{\Delta,\Delta,0}(z_1,\vec{x}_1,\vec{0}) = \frac{\pi^\frac{d+1}{2}}{(2z_1)^\Delta}\frac{\Gamma\left(\frac{\Delta-d}{2}\right)}{\Gamma\left(\frac{\Delta+1}{2}\right)}\,,
\end{equation}
resulting in the vertex
\begin{equation}\label{fundvert0}
    V_\Delta(x_1) = \pi^\frac{d+1}{2}\frac{\Gamma\left(\frac{\Delta-d}{2}\right)}{\Gamma\left(\frac{\Delta+1}{2}\right)}\,.
\end{equation}
Notice it is independent of the point $x_1$, {\it i.e.} it is a constant. 

Moving now to the fundamental vertex with one external leg to the boundary, written in terms of $I_{a,b,c}$
\begin{equation}
    V_{\Delta,\Delta_2}(x_1,\vec{y}_2) = (2z_1)^\Delta I_{\Delta+\Delta_2,\Delta,\Delta_2}(z_1,\vec{x}_1,\vec{y}_2)\,.
\end{equation}
Again, using the binomial series and the Legendre duplication formula, the vertex evaluates to
\begin{equation}\label{fundvert1}
    V_{\Delta,\Delta_2}(x_1,\vec{y}_2) = \pi^\frac{d+1}{2}\frac{\Gamma\left(\frac{\Delta+\Delta_2-d}{2}\right)\Gamma\left(\frac{\Delta-\Delta_2}{2}\right)}{\Gamma\left(\frac{\Delta}{2}\right)\Gamma\left(\frac{\Delta+1}{2}\right)}K(x_1,\vec{y}_2)^{\Delta_2}\,.
\end{equation}

Lastly, for the fundamental vertex with two external legs to the boundary, it can be expressed in terms of \eqref{masterform} by first translating by $\vec{y}_4$ and then inverting every point
\begin{equation}
    V_{\Delta,\Delta_3,\Delta_4}(x_1,\vec{y}_3,\vec{y}_4) = (2z_1'')^\Delta|\vec{y}_{34}\pr|^{2\Delta_3}I_{\Delta+\Delta_3+\Delta_4,\Delta,\Delta_3}(z_1'',\vec{x}_1^{\,\prime\prime},\vec{y}_{34}\pr)\,,
\end{equation}
where $x_1''=x_1'/x_1'^2$, $x_1'=x_1-\vec{y}_4$, and $\vec{y}_{34}\pr=\vec{y}_{34}/|\vec{y}_{34}|^2$. Using the Legendre duplication formula and Euler's transformation \eqref{eulertr1}, $I_{\Delta+\Delta_3+\Delta_4,\Delta,\Delta_3}$ takes the form
\begin{align}
    I_{\Delta+\Delta_3+\Delta_4,\Delta,\Delta_3}(z_1'',\vec{x}_1^{\,\prime\prime},\vec{y}_{34}\pr) =\,&\frac{\pi^\frac{d+1}{2}}{(2z_1'')^\Delta}\frac{\Gamma\left(\frac{\Delta+\Delta_3+\Delta_4-d}{2}\right)\Gamma\left(\frac{\Delta+\Delta_3-\Delta_4}{2}\right)\Gamma\left(\frac{\Delta+\Delta_4-\Delta_3}{2}\right)}{\Gamma\left(\frac{\Delta}{2}\right)\Gamma\left(\frac{\Delta+1}{2}\right)\Gamma\left(\frac{\Delta+\Delta_3+\Delta_4}{2}\right)}K(x_1'',\vec{y}_{34}\pr)^{\Delta_3} z_1''^{\Delta_4}\nonumber\\
    &\times{}_2F_1\left(\begin{matrix}
        \Delta_3,\ \Delta_4\\
        \frac{\Delta+\Delta_3+\Delta_4}{2}
    \end{matrix}\,;\,1-\frac{z_1''^2}{z_1''^2+(\vec{x}_1^{\,\prime\prime}-\vec{y}_{34}\pr)^2}\right)\,.
\end{align}
Substituting this result in the vertex and expressing it back in terms of the original coordinates
\begin{align}\label{fundvert2}
    V_{\Delta,\Delta_3,\Delta_4}(x_1,\vec{y}_3,\vec{y}_4) =\,& \pi^\frac{d+1}{2}\frac{\Gamma\left(\frac{\Delta+\Delta_3+\Delta_4-d}{2}\right)\Gamma\left(\frac{\Delta+\Delta_3-\Delta_4}{2}\right)\Gamma\left(\frac{\Delta+\Delta_4-\Delta_3}{2}\right)}{\Gamma\left(\frac{\Delta}{2}\right)\Gamma\left(\frac{\Delta+1}{2}\right)\Gamma\left(\frac{\Delta+\Delta_3+\Delta_4}{2}\right)}K(x_1,\vec{y}_3)^{\Delta_3} K(x_1,\vec{y}_4)^{\Delta_4}\nonumber\\
    &\times{}_2F_1\left(\begin{matrix}
        \Delta_3,\ \Delta_4\\
        \frac{\Delta+\Delta_3+\Delta_4}{2}
    \end{matrix}\,;\,1-K(x_1,\vec{y}_3)K(x_1,\vec{y}_4)|\vec{y}_{34}|^2\right)\,.
\end{align}
These vertices suffice to perform the study of section \ref{sec:phi4}; however, at higher loop order, for higher-point functions or for other types of interactions, generalizations of the master integral \eqref{eq:masterformula} are required. Useful extensions include, for instance, replacing its second factor in the denominator by $[z^2+w'^2+(\vec{x}-\vec{y}_2)^2]^c$, or adding a third factor in the denominator of the form $[z^2+(\vec{x}-\vec{y}_3)^2]^e$. It would be interesting to work out such integrals. 

\section{$\Phi^4$ in six flat dimensions} \label{app: phi4}

In section \ref{sec:phi4} we found that four-point functions in $\phi^4$ theory in AdS can be renormalized by renormalizing the parameters in the action up to $d=6$. While this result up to $d=4$ is expected, the $d=6$ case is surprising. The UV structure of the theory should be the same as in flat space, and while $\phi^4$ theory in flat space is renormalizable up to $d=4$, it is not renormalizable when $d>4$. The purpose of this appendix is to show that 4-point one-loop scattering amplitudes in $d>4$ are indeed renormalizable by renormalizing only the parameters of the $\phi^4$ theory in any odd dimension and in $d=6$.  In odd dimensions dimensional regularization has no one-loop UV pole for this amplitude; power divergences in a cutoff scheme need not vanish. In the following we will focus on the case of even $d$.

Let us consider the action of a $\phi^4$ theory in flat $d$-dimensional space in Euclidean signature.
\begin{equation}
    S=\int d^d x \left[ \frac{1}{2}\partial_\mu \Phi \partial^\mu \Phi+\frac{1}{2}m^2 \Phi^2+\frac{\lambda}{4!}(\mu^2)^{2-\frac{d}{2}}\Phi^4\right]
\end{equation}
where $\lambda$ is dimensionless and $\mu$ has dimensions of mass.

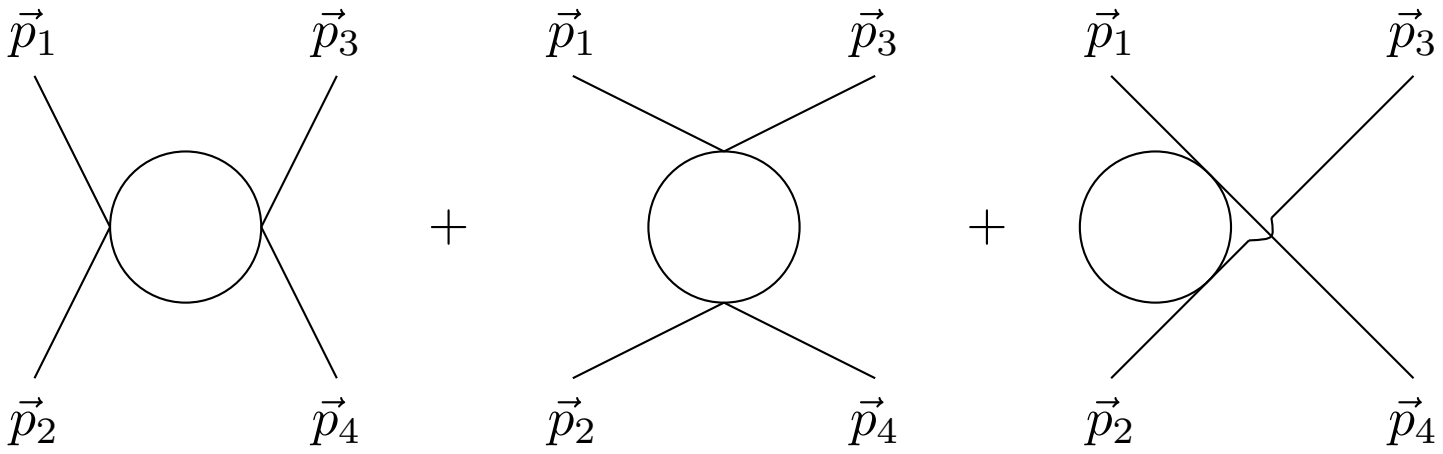
\begin{figure}[h]
    \centering

   \begin{tikzpicture}
        \coordinate (a1) at (-1, 1);  %
        \coordinate (a2) at (-1, -1); %
        \coordinate (b1) at (1, 1);   %
        \coordinate (b2) at (1, -1); %
        \coordinate (v1) at (-0.5,0); %
        \coordinate (v2) at (0.5,0);%
        \coordinate (v3) at (0, 0.5); %
        \coordinate (v4) at (0, -0.5); %

        \draw  (a1)node[above]{$\vec{p}_1$} --  (v1);
        \draw  (a2)node[below]{$\vec{p}_2$} --  (v1);
        \draw  (v2) -- (b1)node[above]{$\vec{p}_3$};
        \draw  (v2) -- (b2)node[below]{$\vec{p}_4$};
        \draw (2,0)node[left]{$+$};
         \draw  (0,0) circle(0.5);

    \end{tikzpicture}
    \hspace{1pt}
    \begin{tikzpicture}
        \coordinate (a1) at (-1, 1);  %
        \coordinate (a2) at (-1, -1); %
        \coordinate (b1) at (1, 1);   %
        \coordinate (b2) at (1, -1);  %
        \coordinate (v1) at (0, 0.5); %
        \coordinate (v2) at (0, -0.5);%

        \draw  (a1)node[above]{$\vec{p}_1$} --  (v1);
        \draw  (a2)node[below]{$\vec{p}_2$} --  (v2);
        \draw  (v1) -- (b1)node[above]{$\vec{p}_3$};
        \draw  (v2) -- (b2)node[below]{$\vec{p}_4$};
       \draw (2,0)node[left]{$+$};
        \draw  (0,0) circle(0.5);
     \end{tikzpicture}
\hspace{1pt}
    \begin{tikzpicture}
        \coordinate (b1) at (1, 1);
        \coordinate (b2) at (1, -1);
           \coordinate (a1) at (-1, 1);  %
           \coordinate (a2) at (-1, -1); %

        \coordinate (c) at (-0.707107,0);%
        \coordinate (v1) at (-0.176777,0.176777); %
        \coordinate (v3) at (-0.0883885,-0.0883885); %
        \coordinate (v4) at (0.06,0.06); %

        \draw  (a1)node[above]{$\vec{p}_1$} --  (b2)node[below]{$\vec{p}_4$};
        \draw (a2)node[below]{$\vec{p}_2$} -- (v3);
        \draw (v4) -- (b1)node[above]{$\vec{p}_3$};

             \draw  (c) circle(0.5);
              \draw (v3) .. controls (0.08,-0.08) .. (v4);

    \end{tikzpicture}

    \caption{One-loop 4-point functions of $\Phi^4$ theory.}
    \label{Phi^4_flat_diagram}
\end{figure}

There are three diagrams that contribute to the 4-point function at 1-loop, see Fig. \ref{Phi^4_flat_diagram}. Each diagram gives a Feynman integral of the same form, with the momentum appropriate to its channel,

\begin{equation}
   I= \frac{1}{2}\lambda^2 (\mu^2)^{4-d}\int \frac{d^dl}{(2\pi)^d}\frac{1}{(l^2+m^2)((\vec{l}-\vec{p})^2+m^2)}
    \end{equation}
    where $\vec{p}$ stands for either $\vec{p}_1 + \vec{p}_2$, $\vec{p}_1 + \vec{p}_3$ or $\vec{p}_1 + \vec{p}_4$, depending on the diagram. $\vec{p}_1, \vec{p}_2, \vec{p}_3, \vec{p}_4$ are the external momenta (which we take to be all incoming) and $\vec{l}$ is the momentum flowing in the loop. After standard manipulations (see, for example, \cite{Ramond:1981pw} for a pedagogical account of this computation) we arrive at
    \begin{equation}
        I=\frac{\lambda^2}{2}(\mu^2)^{4-d}\int_0^1 dx \left[\frac{\Gamma\left( 2-\frac{d}{2} \right)}{(4\pi)^{\frac{d}{2}}}\frac{1}{\left[ m^2+p^2x(1-x) \right]^{2-\frac{d}{2}}}\right]
    \end{equation}
    where $x$ is a Feynman parameter. The tree-level diagram has the dimension of $(\mu^2)^{2-\frac{d}{2}}$, then we will keep this term unchanged. So, we have
    \begin{equation}
            I=\lambda(\mu^2)^{2-\frac{d}{2}}\left\{\frac{\lambda}{2} (\mu^2)^{2-\frac{d}{2}}\int_0^1 dx \left[\frac{\Gamma\left( 2-\frac{d}{2} \right)}{(4\pi)^{\frac{d}{2}}}\frac{1}{\left[ m^2+p^2x(1-x) \right]^{2-\frac{d}{2}}}\right]\right\}
    \end{equation}
    In $d$ even there is a pole in the Gamma function, which we regulate using dimensional  regularization. In $d=6-2\epsilon$ and expanding in $\epsilon \to 0$ we find
    \begin{align}
        I&=\lambda(\mu^2)^{\epsilon-1}\left(\frac{\lambda}{128 \pi^3 \mu^2}\left(-\frac{1}{\epsilon}\int_0^1 dx (m^2+p^2 x(1-x)) \right.\right.
        \\
        &\left.\left. +\left( \gamma_E-1 \right)\int_0^1 dx (m^2+p^2 x(1-x))+\int_0^1 dx (m^2+p^2 x(1-x)) \log\left(\frac{(m^2+p^2 x(1-x))}{4\pi \mu^2}  \right)\right)\right) \nonumber
    \end{align}
    The integrals are given by
    \begin{align}
       \int_0^1 dx (m^2 +p^2 x(1-x))&=m^2+\frac{p^2}{6}
        \\
      A(m^2, p^2, \mu^2)&=  \int_0^1 dx (m^2+p^2 x(1-x)) \log\left(\frac{(m^2+p^2 x(1-x))}{4\pi \mu^2}\right) \nonumber
      \\
      &=4 \pi \mu^2\frac{d}{da}\left[\int_0^1dx\left( \frac{m^2+p^2 x(1-x)}{4\pi \mu^2}\right)^a\right]\Big \vert_{a=1}
    \end{align}
    Then,
    \begin{align}
        I&=\lambda(\mu^2)^{\epsilon-1}\frac{\lambda}{128 \pi^3 \mu^2}\left(-\frac{1}{\epsilon}\left(m^2+\frac{p^2}{6}\right) +\left( \gamma_E-1 \right)\left(m^2+\frac{p^2}{6}\right) 
        +A(m^2, p^2 , \mu^2)\right)
    \end{align}
    Thus, (as one may have expected based on power-counting) there is a $p^2$ divergence, which suggests that we would need a counterterm of the form 
    $\Phi^2 \partial^\mu \Phi \partial_\mu \Phi$ to remove this divergence, making the theory non-renormalizable already at this order. However, upon adding all three channels we obtain, 
    \begin{align*}
        \tilde{\Gamma}^{(4)}(p_1, \ldots, p_4)&=-\mu^{2\epsilon-2}\lambda\left[1 -\frac{\lambda}{128 \pi^3 \mu^2}\left( -\frac{1}{\epsilon}\left(3 m^2+\frac{s+t+u}{6}  \right)\right. \right.
        \\
        &\left. \left.+(\gamma_E-1)\left(3 m^2+\frac{s+t+u}{6}  \right) +A(m^2, s, \mu^2)+A(m^2, t, \mu^2)+ A(m^2, u, \mu^2) \right)\right]
    \end{align*}
    where 
    \begin{equation}
        s=(\vec{p}_1+\vec{p}_2)^2, \quad t=(\vec{p}_1+\vec{p}_3)^2, \quad u=(\vec{p}_1+\vec{p}_4)^2
    \end{equation}
    In scattering amplitudes, external momenta are on-shell, $p_i^2 =-m^2$, where $p_i = \sqrt{\vec{p}_i^{\:2}}$, thus 
    \begin{equation}
        s=(\vec{p}_1+\vec{p}_2)^2=p_1^2+p_2^2+2 \vec{p}_1 \cdot \vec{p}_2=-2m^2+2 \vec{p}_1 \cdot \vec{p}_2\, .
    \end{equation}
   A similar relation holds for $t$  and $u$, and we find the (well-known) relation
   \begin{equation}
       s+t+u=-4m^2
   \end{equation}
   where we used momentum conservation, $\vec{p}_1+\vec{p}_2+\vec{p}_3+\vec{p}_4=0$.
   Thus,
   \begin{align}
       \tilde{\Gamma}^{(4)}(p_1, \ldots, p_4)&=-\mu^{2\epsilon-2}\lambda\left[1 -\frac{\lambda}{128 \pi^3 \mu^2}\left(- \frac{7}{3\epsilon}m^2\right. \right.
        \\
        &\left. \left.+(\gamma_E-1)\frac{7}{3}m^2 +A(m^2, s, \mu^2)+A(m^2, t, \mu^2)+ A(m^2, u, \mu^2) \right)\right]
   \end{align}
and the divergence is now independent of the momenta and may be renormalized  by renormalizing the parameters of the original Lagrangian.

A different way to understand this result is to note that the counterterm 
$L_{\rm ct}=\Phi^2 \partial^\mu \Phi \partial_\mu \Phi$ may be removed by a field redefinition. Indeed, up to a total derivative,
\begin{equation}
  L_{\rm ct} = -\frac{1}{3} \Phi^3 \Box  \Phi 
\end{equation}
and the redefinition 
\begin{equation}
    \Phi = \Phi' - \frac{1}{3} \Phi'^3 
\end{equation}
removes $L_{\rm ct}$ (while modifying the coefficient of the $\Phi^4$ term and adding higher-order terms in $\Phi$). Thus, since scattering amplitudes are invariant under field redefinitions the one-loop 4-point scattering amplitude may be renormalized without the need of this counterterm. 

Note that this conclusion is special to the one-loop 4-point scattering amplitudes. The  $\phi^4$ theory in $d=6$ is non-renormalizable -- there are other scattering amplitudes that do require adding new counterterms to the action. 
If we consider $d=8$ (and higher) then even the one-loop 4-point scattering amplitude would require adding new counterterms to the action. 

\bibliography{biblio}{}
\bibliographystyle{utcaps}

\end{document}